\documentclass[11pt,a4paper]{article}
\usepackage[T1,OT1]{fontenc}%

\usepackage[paperwidth=595bp,paperheight=842bp,margin=1in]{geometry}
\usepackage{amssymb,amsmath,amsthm}
\usepackage{graphicx}
\usepackage{booktabs}
\usepackage{array}
\usepackage{algorithm}
\usepackage{algpseudocode}
\usepackage{microtype}
\usepackage{natbib}
\usepackage{enumitem}
\usepackage{xcolor}
\usepackage{xurl}
\usepackage[colorlinks,linkcolor=blue!50!black,citecolor=blue!50!black,urlcolor=blue!50!black]{hyperref}

\newtheorem{theorem}{Theorem}
\newtheorem{lemma}{Lemma}
\newtheorem{proposition}{Proposition}
\newtheorem{corollary}{Corollary}
\theoremstyle{definition}
\newtheorem{definition}{Definition}
\newtheorem*{assumptionA}{Assumption A}
\theoremstyle{remark}
\newtheorem{remark}{Remark}

\newcommand{\N}{\mathbb{N}}
\newcommand{\R}{\mathbb{R}}
\newcommand{\Mult}{\mathrm{Mult}}
\newcommand{\Bin}{\mathrm{Bin}}
\newcommand{\Pois}{\mathrm{Poisson}}
\newcommand{\Hyp}{\mathrm{Hyp}}
\newcommand{\Tmin}{\underline{T}}
\newcommand{\tbd}[1]{\textcolor{red}{[#1]}}

\IfFileExists{generated/numbers_benchmark.tex}{\newcommand{\CorrectMaxErr}{10^{-14}}%
\newcommand{\ExpShapes}{37}%
\newcommand{\ExpTol}{0.3}%
\newcommand{\ExpAgree}{33}%
\newcommand{\ExpBelow}{6}%
\newcommand{\ExpTwoTwelveFit}{5.0}%
\newcommand{\ExpTwoTwelveBound}{3.6}%
\newcommand{\ExpRanksDpKLo}{7}%
\newcommand{\ExpRanksDpKHi}{15}%
\newcommand{\ExpRanksDpFitLo}{3.1}%
\newcommand{\ExpRanksDpFitHi}{3.2}%
\newcommand{\ExpRanksDpBoundLo}{2.7}%
\newcommand{\ExpRanksDpBoundHi}{2.9}%
\newcommand{\ExpThreeThreeFit}{1.86}%
\newcommand{\ExpThreeThreeBound}{1.63}%
\newcommand{\ExpFourFourFit}{3.52}%
\newcommand{\ExpFourFourBound}{3.69}%
\newcommand{\ExpThreeThreeFixedP}{1.47}%
\newcommand{\ExpThreeThreeFixedPNLo}{512}%
\newcommand{\ExpThreeThreeFixedPNHi}{262\,144}%
\newcommand{\FrontierKsMin}{86}%
\newcommand{\FrontierSmallMin}{1.8}%
\newcommand{\FrontierSmallMax}{5.0}%
\newcommand{\TabTimeShapes}{21}%
\newcommand{\TabTimeFast}{19}%
\newcommand{\TabTimeLo}{26}%
\newcommand{\TabTimeHi}{2\,700}%
\newcommand{\TabTimeSlowShapes}{$6 \times 6$ and $2 \times 20$}%
\newcommand{\TabTimeSlowRatios}{3 and 7}%
\newcommand{\FailFexactTwoK}{92\,682}%
\newcommand{\FailFexactTwoKTime}{1.55}%
\newcommand{\FailFexactThreeThree}{3\,922}%
\newcommand{\FailOverflowTwoTwenty}{128}%
\newcommand{\FailOverflowThreeTen}{166}%
\newcommand{\FailOverflowSixSix}{70}%
\newcommand{\FailExactMultinomK}{16}%
}{}
\IfFileExists{generated/numbers_review.tex}{\input{generated/numbers_review.tex}}{}
\IfFileExists{generated/numbers_implementation_choices.tex}{\newcommand{\MrTailThreeExpUpdate}{0.49}%
\newcommand{\MrTailThreeExpDirect}{0.95}%
\newcommand{\MrTailThreeErrTermsPct}{4}%
\newcommand{\MrTailFourExpUpdate}{1.00}%
\newcommand{\MrTailFourExpDirect}{1.44}%
\newcommand{\MrTailFourErrTermsPct}{6}%
\newcommand{\MrTailTabExpUpdate}{0.49}%
\newcommand{\MrTablesFourFourUnequalProb}{1.62}%
\newcommand{\MrTablesFourFourRowsChisq}{2.96}%
\newcommand{\MrGrowFourFourN}{768}%
\newcommand{\MrGrowFourFourTables}{49}%
\newcommand{\MrTablesThreeSixUnequalProb}{2.11}%
\newcommand{\MrTablesThreeSixRowsChisq}{9.16}%
\newcommand{\MrTablesThreeSixRowsProb}{11}%
\newcommand{\MrGrowThreeSixTables}{2\,661}%
\newcommand{\MrTablesUnequalChisqMax}{1.00}%
\newcommand{\MrDropGainLoNthousand}{1.6}%
\newcommand{\MrDropGainHiNthousand}{2.2}%
\newcommand{\MrDpExpDropMidLo}{3.6}%
\newcommand{\MrDpExpDropMidHi}{3.7}%
\newcommand{\MrDpExpNodropMidLo}{4.0}%
\newcommand{\MrDpExpNodropMidHi}{4.1}%
\newcommand{\MrDpExpDropHighLo}{2.9}%
\newcommand{\MrDpExpDropHighHi}{3.3}%
\newcommand{\MrChoiceTables}{156}%
\newcommand{\MrChoiceMeanSix}{1.06}%
\newcommand{\MrChoiceWorstSix}{2.5}%
\newcommand{\MrChoiceWorstSixUs}{3}%
\newcommand{\MrIsoVersion}{2.6.3}%
\newcommand{\MrListOursNsFive}{28}%
\newcommand{\MrListOursSizeFive}{6.1}%
\newcommand{\MrListOursTimeFive}{0.17}%
\newcommand{\MrListIsospecNsFive}{44}%
\newcommand{\MrListGreedyNsFive}{3\,830}%
\newcommand{\MrListGreedySizeFive}{5.9}%
\newcommand{\MrListGreedyTimeFive}{22}%
\newcommand{\MrListOursTimeFiveSmall}{0.4}%
\newcommand{\MrListGreedyNsFiveSmall}{4\,173}%
\newcommand{\MrListGreedyTimeFiveSmall}{58}%
}{}
\IfFileExists{generated/numbers_unconditional.tex}{\newcommand{\AbTables}{900}
\newcommand{\AbCalls}{5400}

\newcommand{\AbExpSciSci}{2.2}
\newcommand{\AbMissSciSci}{357}
\newcommand{\AbGapSciSci}{0.19}

\newcommand{\AbExpOursSci}{1.0}

\newcommand{\AbNMid}{2\,048}

\newcommand{\AbSumGainSciOptMid}{190}

\newcommand{\AbEvalRatioLo}{6.2}
\newcommand{\AbEvalRatioHi}{10.2}
\newcommand{\AbPerThetaSciMid}{4.5~ms}
\newcommand{\AbPerThetaOursMid}{2.8~$\mu$s}

\newcommand{\AbLargeND}{4\,096}

\newcommand{\AbLargeNE}{16\,384}
\newcommand{\AbLargeMissSciE}{99}

\newcommand{\AbLargeNF}{65\,536}

\newcommand{\AbLargeGapSciF}{0.21}

\newcommand{\AbLargeMissOursF}{2}
\newcommand{\AbLargeGapOursF}{0.00066}

\newcommand{\AbScipyVersion}{1.18.1}
}{}
\IfFileExists{generated/numbers_binning.tex}{\newcommand{\FbMultFftFrom}{3 \times 10^{5}}%
\newcommand{\FbMultDirectUpTo}{10^{5}}%
\newcommand{\FbCvmFftFrom}{5\,000}%
\newcommand{\FbCvmDirectUpTo}{2\,000}%
\newcommand{\FbCvmNTop}{5 \times 10^{4}}%
\newcommand{\FbCvmSpeedTop}{4.2}%
\newcommand{\FbErrMin}{3 \times 10^{-12}}%
\newcommand{\FbErrMax}{9 \times 10^{-11}}%
\newcommand{\FbWidthPct}{10}%
\newcommand{\FbMcCvmBin}{0.05}%
\newcommand{\FbMcCvmMc}{3.2}%
\newcommand{\FbMcBenBin}{0.15}%
\newcommand{\FbMcBenMc}{2.6}%
}{}
\IfFileExists{generated/numbers_operation_counts.tex}{%
\newcommand{\DmTabSpread}{11}%
\newcommand{\DmTabSlopeLo}{-0.40}%
\newcommand{\DmTabSlopeHi}{-0.02}%
}{}
\IfFileExists{generated/numbers_dynamic_programming.tex}{%
\newcommand{\DpCvmMaxMs}{1.5}%
\newcommand{\DpCvmLinMaxMs}{2.3}%
\newcommand{\DpWatsonListSecHi}{0.18}%
\newcommand{\DpWatsonGridNHi}{1\,000}%
\newcommand{\DpWatsonGridSecHi}{6.8}%
\newcommand{\DpWatsonWidthUnifLargeFive}{0.052}%
\newcommand{\DpWatsonWidthUnifLargeHalf}{0.49}%
\newcommand{\DpMultDpSecHi}{0.37}%
\newcommand{\DpMultMitmSecLo}{4.8}%
\newcommand{\PcPoints}{12}%
\newcommand{\PcRatioLo}{0.93}%
\newcommand{\PcRatioHi}{1.13}%
\newcommand{\PcRatioMed}{1.10}%
\newcommand{\PcLoadLo}{6.9}%
\newcommand{\PcLoadHi}{8.1}%
\newcommand{\PcColdOursLo}{0.99}%
\newcommand{\PcColdOursHi}{1.49}%
\newcommand{\PcColdExistingLo}{1.00}%
\newcommand{\PcColdExistingHi}{1.05}%
}{}
\IfFileExists{generated/numbers_table_bounds.tex}{\newcommand{\TbCovCases}{392}%
\newcommand{\TbCovShapes}{$2 \times 4$, $2 \times 6$, $3 \times 3$, $3 \times 4$, $4 \times 4$}%
\newcommand{\TbCovNMin}{27}%
\newcommand{\TbCovNMax}{220}%
\newcommand{\TbCovPMin}{2 \times 10^{-10}}%
\newcommand{\TbCovPMax}{0.61}%
\newcommand{\TbCovFourierMedWidth}{2.0}%
\newcommand{\TbCovFourierMaxWidth}{3.6}%
\newcommand{\TbCovYoungMedRatio}{36}%
\newcommand{\TbCovYoungMinRatio}{14}%
\newcommand{\TbCovYoungMaxRatio}{5 \times 10^{3}}%
\newcommand{\TbWidthNThreeBySix}{1\,500}%
\newcommand{\TbWidthTenThreeBySix}{1.0}%
\newcommand{\TbWidthNFourByFive}{500}%
\newcommand{\TbWidthTenFourByFive}{2.9}%
\newcommand{\TbWidthNFourBySix}{400}%
\newcommand{\TbWidthTenFourBySix}{2.1}%
\newcommand{\TbWidthNFiveByFive}{300}%
\newcommand{\TbWidthTenFiveByFive}{11}%
\newcommand{\TbWidthNSixBySix}{150}%
\newcommand{\TbWidthTenSixBySix}{78}%
\newcommand{\TbWidthTooLarge}{$6 \times 6$, $N = 1\,000$, $8 \times 8$, $N = 400$}%
\newcommand{\TbWidthTooLargeNeed}{2^{26}, 2^{32}}%
\newcommand{\TbDecTables}{163}%
\newcommand{\TbDecShapes}{$3 \times 6$, $4 \times 5$, $4 \times 6$, $5 \times 5$, $6 \times 6$}%
\newcommand{\TbDecFarEdge}{3 \times 10^{-5}}%
\newcommand{\TbDecYoungThree}{67}%
\newcommand{\TbDecTenNearSmall}{98}%
\newcommand{\TbDecTenNearLarge}{82}%
\newcommand{\TbDecYoungTimeMed}{4\,ms}%
\newcommand{\TbDecYoungTimeMax}{0.03\,s}%
\newcommand{\TbDecPeriodFail}{7}%
\newcommand{\TbLoadLo}{5}%
\newcommand{\TbLoadHi}{9}%
}{}
\IfFileExists{generated/numbers_small_p.tex}{\newcommand{\SpOutMin}{3 \times 10^{7}}%
\newcommand{\SpOutMax}{2 \times 10^{8}}%
\newcommand{\SpOursErrMult}{3 \times 10^{-15}}%
\newcommand{\SpOursErrTab}{4 \times 10^{-13}}%
\newcommand{\SpFisherErr}{4 \times 10^{-11}}%
\newcommand{\SpEmErrEightHi}{10^{-3}}%
\newcommand{\SpEmAbsLo}{4 \times 10^{-14}}%
\newcommand{\SpEmAbsHi}{10^{-11}}%
\newcommand{\SpEmTwentyNeg}{2}%
\newcommand{\SpOursGrowLo}{3}%
\newcommand{\SpOursGrowHi}{24}%
\newcommand{\SpExGrowLo}{6}%
\newcommand{\SpExGrowHi}{46}%
\newcommand{\SpLogGrow}{15}%
\newcommand{\SpSpeedLo}{2}%
\newcommand{\SpSpeedHi}{25}%
\newcommand{\SpLoadLo}{4}%
\newcommand{\SpLoadHi}{6}%
\newcommand{\SpTargetFactor}{8}%
\newcommand{\SpSweepCases}{763}%
\newcommand{\SpSweepErr}{1.3 \times 10^{-13}}%
\newcommand{\SpSweepMinP}{8.5 \times 10^{-305}}%
\newcommand{\SpGofDiffMax}{3 \times 10^{-7}}%
\newcommand{\SpTtwoDiffMax}{4 \times 10^{-7}}%
\newcommand{\SpRxcDiffMax}{8 \times 10^{-8}}%
\newcommand{\SpTabWideCases}{17}%
\newcommand{\SpGofExactOurs}{10^{-15}}%
\newcommand{\SpGofExactEmHi}{9 \times 10^{-7}}%
\newcommand{\SpTtwoSmallN}{16\,384}%
\newcommand{\SpTtwoSmallErrOurs}{10^{-15}}%
\newcommand{\SpTtwoSmallErrFisher}{9 \times 10^{-9}}%
}{}
\IfFileExists{generated/numbers_fisher_exponents.tex}{\newcommand{\FeTwoThree}{1.4}%
\newcommand{\FeThreeThree}{2.9}%
\newcommand{\FeTwoSix}{3.2}%
\newcommand{\FeFourFour}{5.6}%
\newcommand{\FeThreeSix}{6.7}%
\newcommand{\FeShapes}{23}%
\newcommand{\FeCellMin}{10}%
\newcommand{\FeLineShapes}{16}%
\newcommand{\FeLineDhi}{15}%
\newcommand{\FeLineSlope}{0.48}%
\newcommand{\FeLineIntercept}{0.8}%
\newcommand{\FeLineRsq}{0.89}%
\newcommand{\FeLineResMax}{1.6}%
\newcommand{\FeCutEightShapes}{17}%
\newcommand{\FeCutEightSlope}{0.43}%
\newcommand{\FeCutEightIntercept}{1.1}%
\newcommand{\FeCutEightRsq}{0.82}%
\newcommand{\FeCutFifteenShapes}{13}%
\newcommand{\FeCutFifteenSlope}{0.60}%
\newcommand{\FeCutFifteenIntercept}{0.1}%
\newcommand{\FeCutFifteenRsq}{0.98}%
\newcommand{\FeSmallExpLo}{5.4}%
\newcommand{\FeSmallExpHi}{7.6}%
\newcommand{\FeSmallCellsLo}{1.8}%
\newcommand{\FeSmallCellsHi}{9.0}%
}{}
\IfFileExists{generated/numbers_tables_mitm.tex}{%
\newcommand{\RtRatioFiveProbLo}{12}%
\newcommand{\RtRatioFiveChisqHi}{21}%
\newcommand{\RtBypassFasterFourN}{16\,384}%
\newcommand{\RtBypassGainFour}{1.6}%
\newcommand{\RtMitmGainFour}{2.7}%
\newcommand{\RtNoLowerTimeThreeFourLo}{7}%
\newcommand{\RtNoLowerTimeThreeFourHi}{433}%
\newcommand{\RtExpTransBothThreeFourLo}{1.86}%
\newcommand{\RtExpTransBothThreeFourHi}{2.01}%
\newcommand{\RtExpTransNoLowerThreeFourHi}{3.87}%
\newcommand{\RtWideUbCases}{474}%
\newcommand{\RtWideUbShapes}{11}%
\newcommand{\RtWideUbRatioLo}{0.94}%
\newcommand{\RtWideUbRatioHi}{1.07}%
\newcommand{\RtWideUbRatioMed}{1.00}%
}{}
\IfFileExists{generated/numbers_join_inside.tex}{\newcommand{\JiFiveN}{280}%
\newcommand{\JiFiveRatio}{1.99}%
\newcommand{\JiFourN}{512}%
\newcommand{\JiFourRatio}{2.04}%
\newcommand{\JiStates}{29}%
\newcommand{\JiKeptIn}{2.0}%
\newcommand{\JiKeptBetween}{52}%
\newcommand{\JiMemIn}{8.7}%
\newcommand{\JiMemBetween}{0.4}%
\newcommand{\JiCrossN}{768}%
\newcommand{\JiCrossRatio}{0.93}%
\newcommand{\JiCrossSec}{69}%
}{}

\title{Fast exact p-values for tests on counts}
\author{Louis Abraham\\ \small\texttt{abraham.cie@gmail.com}}
\date{December 2026}

\begin{document}
\maketitle

\begin{abstract}
Software for tests on counts usually gives an approximate p-value, from a limit law or from Monte Carlo samples. The approximation can be poor when expected counts or p-values are small. Exact p-values avoid this problem, but they are thought to be slow.
We give faster algorithms for multinomial tests, contingency tables, tests on ordered categories, the Mann--Whitney test with ties, and Barnard's and Boschloo's tests, most of them with a proved cost for $n$ observations and a fixed p-value. Most results are exact; some are numerically exact: exact up to an error of the size of the rounding errors of floating-point arithmetic. When the computation is too long, we give certified bounds for most tests: an interval that contains the p-value with certainty. They are the first certified bounds for tables larger than $2 \times 2$ and for ordered categories.
For multinomial tests with $k$ categories, the best existing exact method costs $O(n^{(k-1)/2})$. We give two methods, with the costs $O(n^{(k-2)/2})$ and $O(n^{\lceil k/2\rceil/2}\log n)$; the second is faster for $k \ge 5$. For an even $k$ and general statistics $\sum_i g_i(x_i)$, we prove that its exponent is optimal under the $k$-SUM hypothesis of complexity theory.
For contingency tables with $N$ observations, the usual exact method, the network algorithm of Mehta and Patel, has no proved cost. Our cost is $O(N^{1/2})$ for $2 \times 3$ tables, and $O(N^e\log N)$ for $X^2$ on $r \times c$ tables with $r \le c$ and $c \ge 4$, where $e = (\lfloor (r-1)c/2\rfloor + (c \bmod 2))/2$. In our measurements, our implementation is orders of magnitude faster than the network algorithm.
For ordered categories, we reduce the cost of the Kolmogorov--Smirnov test on multinomial counts from $O(n^2\log n)$ to $O(kn)$, and we give numerically exact p-values or certified bounds for the Cram\'er--von Mises, Anderson--Darling and Watson tests.
For the Mann--Whitney test with ties, a numerically exact p-value costs $O(N^3\log N)$, against $O(N^4)$ for the existing exact tools. For Barnard's and Boschloo's tests, one value of the unknown parameter costs $O(n)$, against $O(n^2)$.
We provide an implementation, \texttt{exactcounts}: a C++ library with bindings for Python and R, which also runs in the web browser. It is faster than the existing exact tools for every test and shape of our benchmark.
\end{abstract}

\section{Introduction}\label{sec:intro}

Tests on counts are among the most frequent tests in applied research.
A geneticist compares genotype counts with Hardy--Weinberg proportions; an auditor compares the first digits of reported numbers with Benford's law; a clinician compares the outcomes of two groups in a $2 \times k$ table; a psychologist compares two groups on a five-level scale.
For each of these tests, the usual software gives an approximate p-value: a limit law, or a Monte Carlo estimate.
The approximations can be poor when some expected counts are small, when the p-value is small, and when the data are discrete but the limit law is continuous.
Exact p-values have none of these errors, but they are thought to be slow, and applied research seldom uses them.
For the test of Hardy--Weinberg equilibrium, many geneticists use the $\chi^2$ law, because no efficient exact tool was available \citep{wigginton2005}; with many alleles, full enumeration is too slow, and Monte Carlo estimates replace it \citep{guo1992}.
For contingency tables, the $\chi^2$ law is the common practice \citep{kroonenberg2018}, and reviews of medical research list its use with expected counts below $5$ as a common error \citep{strasak2007}.
For discrete data, analysts use the $\chi^2$ test, or a Kolmogorov--Smirnov test made for continuous data \citep{arnold2011}. For the Mann--Whitney test with many ties, the p-value often comes from the normal law, because the exact computation is costly \citep{marx2016}.

\subsection{Exact p-values, Monte Carlo p-values, and their costs}\label{sec:exact-intro}

Let $x^{\mathrm{obs}}$ be the observed counts, and let $X$ be the random counts under the null hypothesis $H_0$. For example, if $n$ observations fall independently in category $i$ with the probability $\pi_i$, then $X = (X_1, \dots, X_k)$ has the multinomial law $\Mult(n, \pi)$.
A test has a statistic $T$, large for counts that disagree with $H_0$. Its exact p-value is the probability of the outcomes that are at least as extreme as the observation:
\begin{equation}\label{eq:pvalue}
  p(x^{\mathrm{obs}}) = \Pr\bigl(T(X) \ge T(x^{\mathrm{obs}})\bigr) = \sum_{x\,:\,T(x) \ge T(x^{\mathrm{obs}})}\Pr(X = x).
\end{equation}
The sum is over the outcomes $x$ that have the same totals as the observation. For multinomial counts in $k$ categories, and for an $r \times c$ table with the row totals $n_i$ and the column totals $c_j$, the outcomes are
\[
  \Bigl\{x \in \N^k : \sum_i x_i = n\Bigr\} \qquad\text{and}\qquad \Bigl\{x \in \N^{r \times c} : \sum_j x_{ij} = n_i \ \forall i,\ \ \sum_i x_{ij} = c_j \ \forall j\Bigr\}.
\]

\emph{Critical values and power.} The same sums give two other quantities that analysts use. With a threshold $t$ in place of $T(x^{\mathrm{obs}})$, the sum gives $\Pr(T \ge t)$, so the distribution function of $T$. The \emph{critical value} of level $\alpha$ is the smallest $t$ with $\Pr(T \ge t) \le \alpha$, and a search on $t$ finds it. With the law of an alternative $H_1$ in place of the null law, the sum over the outcomes with $T(x) \ge t_\alpha$ gives the exact \emph{power} of the test:
\[
  \beta = \Pr_{H_1}\bigl(T(X) \ge t_\alpha\bigr), \qquad t_\alpha \text{ the critical value under } H_0.
\]
For a multinomial test, $H_1$ is a vector $q$ of category probabilities. Power calculations usually replace this sum by the noncentral $\chi^2_{k-1}$ law, for example in G*Power \citep{faul2007}, with the noncentrality $n\sum_i(q_i - \pi_i)^2/\pi_i$. This is good when $n$ is large and $q$ is near $\pi$. The algorithms of this paper compute $\Pr(T \ge t)$ for any $t$, and, for multinomial tests, also under the law $\Mult(n, q)$ of an alternative. So a critical value, or the power of a multinomial test, costs a few p-values.

\emph{Exact methods.} The exact methods compute this sum, or $1$ minus the sum over its complement: the outcomes that are less extreme than the observation. The number of outcomes grows as a power of $n$: as $n^{k-1}$ for $k$ categories, and as $n^{(r-1)(c-1)}$ for an $r \times c$ table.
\begin{itemize}[nosep]
  \item \emph{Full enumeration} evaluates each outcome (R packages \texttt{EMT} and \texttt{XNomial} for multinomial tests).
  \item \emph{Pruned enumeration} evaluates only the outcomes near the expected counts. For a fixed $p$ (the p-value does not go to $0$ as $n$ grows), these outcomes are within a distance of order $\sqrt n$ of the expected counts. For a multinomial test, there are $O(n^{(k-1)/2})$ of them: \citet{resin2023} (R package \texttt{ExactMultinom}) lists them shell by shell around the expected counts and proves this cost. The branch and bound of \citet{bejerano2004} has no proved bound.
  \item \emph{The network algorithm} of \citet{mehta1983} for contingency tables (R's \texttt{fisher.test}) adds the columns one at a time and merges the partial tables that have the same remaining row totals. No bound of its cost is known. \citet{requena2006} make it faster for $2 \times k$ tables, and \citet{suzuki2005} for large $r \times c$ tables.
\end{itemize}
For a multinomial test, our two methods reduce the exponent $(k-1)/2$ of pruned enumeration to $(k-2)/2$, and to $\lceil k/2\rceil/2$ with a factor $\log n$: the first is better for $k \le 4$, the second for $k \ge 6$, and they have the same exponent for $k = 5$. Table~\ref{tab:map} gives the costs before and after for the other tests.

\emph{Monte Carlo p-values} replace the sum~\eqref{eq:pvalue} by $\hat p = (1 + \#\{b : T(X^{(b)}) \ge T(x^{\mathrm{obs}})\})/(B + 1)$ over $B$ samples $X^{(b)}$ of the null law. The cost of one Monte Carlo sample does not grow with $k$ as the cost of the exact methods does: it is usually $O(k)$ to $O(n)$ operations, depending on the law and on the test. But the error of $\hat p$ is random: a standard error $\varepsilon$ needs $p(1-p)/\varepsilon^2$ samples. And $\hat p$ is never below $1/(B + 1)$. With the default $B = 2000$ of R's \texttt{chisq.test}, a Monte Carlo p-value cannot pass a threshold below $5 \times 10^{-4}$, for example after a correction for multiple tests. \citet{gandy2009} bounds the probability that the decision ``$p < \alpha$'' is wrong; the guarantee is still a probability.

\emph{Certified bounds} replace the random error by an interval $p_- \le p \le p_+$ that contains $p$ with certainty. They exist for multinomial tests \citep{keich2006} and for $2 \times 2$ tables \citep{hamalainen2016}. We give the first certified bounds for larger tables and for ordered categories (Section~\ref{sec:bounds}).

\subsection{The tests}\label{sec:tests}\label{sec:existing-intro}

We study the tests below, in this order. For each test, we say how the usual software approximates the p-value, and where the approximation fails. Table~\ref{tab:software} gives the functions of R and Python, and Table~\ref{tab:map} gives the costs of the existing exact tools and of our algorithms.
\begin{itemize}
  \item \emph{Multinomial tests} compare the counts of $n$ observations in $k$ categories with known probabilities $\pi = (\pi_1, \dots, \pi_k)$ of the categories. They are often called goodness-of-fit tests; we do not use this name, because the tests on ordered categories below are also goodness-of-fit tests. With the expected counts $m_i = n\pi_i$, Pearson's statistic is $X^2 = \sum_i (x_i - m_i)^2/m_i$ and the log-likelihood ratio is $G = 2\sum_i x_i\log(x_i/m_i)$. Both are members of the power-divergence family of \citet{cressie1984},
  \begin{equation}\label{eq:cr}
    \mathrm{CR}_\lambda(x) = \frac{2}{\lambda(\lambda+1)}\sum_i x_i\Bigl[\Bigl(\frac{x_i}{m_i}\Bigr)^{\lambda} - 1\Bigr], \qquad \lambda \in \R,
  \end{equation}
  with $X^2 = \mathrm{CR}_1$ and $G = \mathrm{CR}_0$ (the limit $\lambda \to 0$); \citet{cressie1984} recommend $\lambda = 2/3$.
  The \emph{probability ordering} uses the statistic $T(x) = -\log\Pr(X = x)$, which we call the probability statistic: the p-value is the probability of the outcomes that are not more probable than $x^{\mathrm{obs}}$.

  The usual software compares $X^2$, $G$ or $\mathrm{CR}_\lambda$ with the $\chi^2_{k-1}$ law. When the expected counts are large, each count is near a normal variable around $m_i$, so $X^2$ is near a sum of $k - 1$ squared standard normal variables. This argument breaks down when some expected counts are small (the usual rule asks $m_i \ge 5$), and far in the tail: even for large $n$, a small p-value can have a large relative error.

  \item \emph{Contingency tables}. An $r \times c$ table has counts $x_{ij}$, row totals $n_i = \sum_j x_{ij}$, column totals $c_j = \sum_i x_{ij}$, total $N$, and expected counts $e_{ij} = n_ic_j/N$ under independence of rows and columns. $X^2 = \sum_{ij}(x_{ij} - e_{ij})^2/e_{ij}$ and $G = 2\sum_{ij}x_{ij}\log(x_{ij}/e_{ij})$; the Fisher--Freeman--Halton test \citep{freeman1951} uses the probability ordering under the law of the table given its totals (Section~\ref{sec:model}). A $2 \times k$ table compares two groups on $k$ categories. We write the tables with $r \le c$ (a table and its transpose have the same p-value).

  The usual approximation is the $\chi^2_{(r-1)(c-1)}$ law, for the same reason as for multinomial tests, and with the same weak points; they matter more here, because tables with many cells often have small expected counts.

  R's \texttt{fisher.test} gives the exact p-value, but it stops with an error when its workspace is too small. \citet{dwyer2026} computes the characteristic function of $X^2$ or $G$ for small tables by dynamic programming over the cells, and an approximate p-value from it (largest examples: $3 \times 5$ with $N = 45$ and $4 \times 4$ with $N = 32$).

  \item \emph{Tests on ordered categories}. When the categories are ordered (the levels of a scale, the first digits $1$ to $9$), the tests compare the cumulative counts $S_c = x_1 + \dots + x_c$ with $n\Pi_c$, where $\Pi_c = \pi_1 + \dots + \pi_c$. The Kolmogorov--Smirnov (KS) statistic is $D = \max_c |S_c/n - \Pi_c|$. For a $2 \times k$ table with the row totals $n_1$ and $n_2$, and the cumulative counts $S_c$ and $S'_c$ of the two rows, $D = \max_c |S_c/n_1 - S'_c/n_2|$. The Cram\'er--von Mises and Anderson--Darling statistics \citep{choulakian1994} are $W^2 = \sum_{c < k} a_c(S_c - n\Pi_c)^2/n$. With $t_c = (\pi_c + \pi_{c+1})/2$, the weights are $a_c = t_c$ (Cram\'er--von Mises) or $a_c = t_c/(\Pi_c(1 - \Pi_c))$ (Anderson--Darling). For a $2 \times k$ table, the sum compares $S_c$ with its expected value given the column totals. Watson's $U^2$ is a variant for categories on a circle, such as months.

  The usual approximation for KS is the Kolmogorov law,
  \[
    \Pr(\sqrt{n}D > d) \approx 2\sum_{j \ge 1}(-1)^{j-1}e^{-2j^2d^2},
  \]
  with $n_1n_2/(n_1 + n_2)$ in place of $n$ for a $2 \times k$ table. This law is the limit for continuous data, where $\sqrt n$ times the difference of the distribution functions is near a Brownian bridge. It is wrong for ordered categories at every $n$: $D$ can take only the values at the ends of the categories, and the Kolmogorov law gives p-values that are too large \citep{conover1972}. For $W^2$, analysts use the limit law for ordered categories, a weighted sum of $\chi^2_1$ laws \citep{choulakian1994}, which has no bound of its error at a given $n$. Or they use the law for continuous data, which is wrong for categories at every $n$.

  Exact tools exist for KS. For multinomial counts, the R package \texttt{dgof} \citep{arnold2011} uses the method of \citet{gleser1985}, and \texttt{KSgeneral} \citep{dimitrova2020} that of its authors. For $2 \times k$ tables, R's \texttt{ks.test} uses that of \citet{schroer1995}. For $W^2$ and $U^2$ on ordered categories, the nearest exact tool is SciPy's \texttt{cramervonmises\_2samp}, which compares two lists of observations. It is exact for $n \le 20$, but for continuous data: the algorithm of \citet{xiao2007} that it uses does not condition on the ties.

  \item \emph{The Mann--Whitney test with ties} compares the two rows of a $2 \times k$ table whose columns are ordered. The columns are the $k$ \emph{levels} of an ordinal scale, the distinct values that an observation can take: for example the five answers of a Likert item, or the grades of a disease. So the observations have many ties. Each observation of level $j$ gets the mid-rank $s_j = \sum_{l < j}(x_{1l} + x_{2l}) + (x_{1j} + x_{2j} + 1)/2$. The statistic is the rank sum of the first row, $W = \sum_j s_jx_{1j}$.

  The usual software uses the normal law, with the variance corrected for ties, because $W$ is a sum of many small terms. This is poor for small $N$, and when a few levels hold most of the observations, because $W$ then takes few values.

  Two R functions give the exact p-value: \texttt{wilcox.test} (with ties since R 4.6.0) and \texttt{coin::wilcox\_test} \citep{hothorn2006}, with the shift algorithm of \citet{streitberg1984}. StatXact uses the network algorithm of \citet{mehta1984}. \citet{marx2016} give a web tool, also by dynamic programming. Without ties, \citet{nagarajan2009} compare several algorithms.

  \item \emph{Unconditional tests of a $2 \times 2$ table} \citep{barnard1945,boschloo1970}: the two rows are binomial counts with the same unknown probability $\theta$ under $H_0$, and the p-value is $\max_\theta\Pr_\theta(T \ge t)$. SciPy's \texttt{barnard\_exact} and \texttt{boschloo\_exact} sum all the outcomes for each $\theta$, and search the maximum over $\theta$.
\end{itemize}

The Monte Carlo options of Table~\ref{tab:software} do not all use the same estimator: R and SciPy use $(1 + \#)/(B + 1)$, with $B = 2000$ and $9999$ by default; \texttt{XNomial}, \texttt{ExactMultinom}, \texttt{coin} and \texttt{dgof} use $\#/B$, which can return $0$.

\begin{table}[!htbp]
\centering
\caption{The usual functions for tests on counts in R and in Python (SciPy, \citealp{virtanen2020}): their usual approximate method, and their exact option.}
\label{tab:software}
\footnotesize
\setlength{\tabcolsep}{3pt}
\begin{tabular}{>{\raggedright\arraybackslash}p{2.2cm}>{\raggedright\arraybackslash}p{1.1cm}>{\raggedright\arraybackslash}p{5.2cm}>{\raggedright\arraybackslash}p{6.4cm}}
\toprule
Test & & Usual approximate method & Exact option \\
\midrule
Multinomial tests & R & \texttt{chisq.test(x, p = )}: $\chi^2$, or Monte Carlo & packages \texttt{EMT}, \texttt{XNomial} (full enumeration), \texttt{ExactMultinom} \citep{resin2023} \\
 & Python & \texttt{chisquare}, \texttt{power\_divergence}: $\chi^2$ & none \\
\addlinespace
$2 \times k$, $r \times c$ tables & R & \texttt{chisq.test}: $\chi^2$, or Monte Carlo; \texttt{fisher.test} with \texttt{simulate.p.value}: Monte Carlo & \texttt{fisher.test}: network algorithm \\
 & Python & \texttt{chi2\_contingency}: $\chi^2$, or Monte Carlo (since 1.15); \texttt{fisher\_exact} for $r \times c$ (since 1.15): Monte Carlo by default & \texttt{fisher\_exact}: $2 \times 2$; $r \times c$ with \texttt{PermutationMethod}: enumeration of the permutations of the observations (small tables only) \\
\addlinespace
KS, ordered categories & R & \texttt{ks.test}: law for continuous data & $2 \times k$ tables: \texttt{ks.test} (with ties since R 4.2.0); multinomial counts: \texttt{dgof::ks.test} \citep{arnold2011}, \texttt{KSgeneral::disc\_ks\_test} \\
 & Python & \texttt{kstest}, \texttt{ks\_2samp}: law for continuous data & none \\
\addlinespace
Cram\'er--von Mises, Anderson--Darling, Watson & R & \texttt{dgof::cvm.test} \citep{arnold2011} (types \texttt{W2}, \texttt{A2}, \texttt{U2}): limit law for discrete data \citep{choulakian1994}, or Monte Carlo & none \\
 & Python & \texttt{cramervonmises}: law for continuous data & \texttt{cramervonmises\_2samp}: for $n \le 20$, not conditional on the ties \\
\addlinespace
Mann--Whitney with ties & R & \texttt{wilcox.test}: normal law (always, with ties, up to R 4.5) & \texttt{wilcox.test}: with ties since R 4.6.0, when both rows have fewer than $50$ observations; \texttt{coin::wilcox\_test} \citep{hothorn2006} \\
 & Python & \texttt{mannwhitneyu}: normal law when there are ties & none (\texttt{method = "exact"} ignores the ties) \\
\addlinespace
Barnard, Boschloo & R & none & packages \texttt{Exact}, \texttt{Barnard} \\
 & Python & none & \texttt{barnard\_exact}, \texttt{boschloo\_exact} (since 1.7) \\
\bottomrule
\end{tabular}
\end{table}

\subsection{Contributions}\label{sec:contrib}

\begin{enumerate}
  \item \emph{One framework} (Section~\ref{sec:model}). All the tests, except Barnard's and Boschloo's, use one of two null laws: the multinomial law, or the law of a table with fixed totals. In both, two groups of categories are independent given their totals. We also say which of our results are exact, which are numerically exact, and which are certified bounds (Section~\ref{sec:kinds}).
  \item \emph{Algorithms} (Section~\ref{sec:sum}). Table~\ref{tab:map} compares the state of the art with our results. We present three techniques:
  \begin{enumerate}[label=(\alph*),nosep]
    \item the last-level bypass, for multinomial tests with few categories, for $2 \times 3$ and $3 \times 3$ tables, and for the unconditional tests of a $2 \times 2$ table;
    \item meet in the middle, for multinomial tests with more categories, for the other tables, and for the Mann--Whitney test with few levels;
    \item dynamic programming, for multinomial tests with many categories, for the tests on ordered categories, and for the Mann--Whitney test with many levels.
  \end{enumerate}
  For general separable statistics with an even number $k$ of categories, the exponent of meet in the middle is optimal under the $k$-SUM hypothesis (Theorem~\ref{thm:lower}): the hypothesis that no algorithm decides much faster than meet in the middle whether $k$ lists of integers contain one number from each list with sum $0$. For $k = 5$ and the usual statistics, whose terms are convex, meet in the middle is not optimal: we give a counterexample, a numerically exact method with the exponent $4/3$ in place of $3/2$ (Proposition~\ref{prop:five}). The same algorithms give critical values and the exact power of multinomial tests, for the cost of a few p-values (Section~\ref{sec:exact-intro}).
  \item \emph{Other results} (Section~\ref{sec:extensions}):
  \begin{enumerate}[label=(\alph*),nosep]
    \item small p-values with their full relative precision;
    \item certified bounds for the tests that are too large: the first ones for tables larger than $2 \times 2$ and for ordered categories (Table~\ref{tab:boundsnew});
    \item faster unconditional tests of a $2 \times 2$ table, with a better search of the maximum over~$\theta$.
  \end{enumerate}
  \item \emph{An implementation}, \texttt{exactcounts}, for Python and R, and a web page that runs the same code in the browser (Section~\ref{sec:software}). It is faster than the existing exact tools for every test and shape of our benchmark (Section~\ref{sec:fastest}).
\end{enumerate}

\begin{table}[!htbp]
\centering
\caption{The state of the art and our results. Costs of one p-value, for $n$ observations ($N$ for a table) and a fixed number of categories, for a fixed $p$: $p$ does not go to $0$ as $n$ grows. A smaller $p$ costs more; the theorems of Section~\ref{sec:sum} give this factor, a power of $1 + \log(1/p)$. For tables, our costs are for $X^2$, when each row and column total is at least $\gamma N$; for the probability statistic, the bound has one more factor, a power of $\log N$, except for $2 \times 3$ tables (Theorem~\ref{thm:dpmitm}, Proposition~\ref{prop:t23}). The cost of \texttt{fisher.test} has no proved bound, so we give the measured growth of its time (Section~\ref{sec:scaling}). Our results are exact, except where the table says ``numerically exact'' (an error of at most $\varepsilon$, with certainty, for a cost that grows as a power of $\log(1/\varepsilon)$) or ``certified bounds'' (Section~\ref{sec:kinds}). Table~\ref{tab:boundsnew} does the same for the certified bounds.}
\label{tab:map}
\footnotesize
\setlength{\tabcolsep}{3pt}
\renewcommand{\arraystretch}{1.2}
\begin{tabular}{>{\raggedright\arraybackslash}p{2.3cm}>{\raggedright\arraybackslash}p{4.3cm}>{\raggedright\arraybackslash}p{2.9cm}>{\raggedright\arraybackslash}p{5.5cm}}
\toprule
Test & Existing & Existing implementation & Our contribution (technique, section) \\
\midrule
Multinomial & Full enumeration, $O(n^{k-1})$; pruned enumeration, $O(n^{(k-1)/2})$ \citep{resin2023}; for $X^2$ and equal $\pi_i$, dynamic programming in $O(kn^4)$ \citep{banic2025} & \texttt{EMT}, \texttt{XNomial}; \texttt{ExactMultinom} & $O(n^{(k-2)/2})$, better for $k \le 4$ (last-level bypass, \ref{sec:rows})\newline $O(n^{\lceil k/2\rceil/2}\log n)$, better for $k \ge 6$ (meet in the middle, \ref{sec:groups})\newline For $X^2$ and equal $\pi_i$: numerically exact in $O(kn^2)$ (dynamic programming with value lists, \ref{sec:manycat}) \\
\addlinespace
$2 \times k$ table & Network algorithm \citep{mehta1983}, faster for $2 \times k$ tables \citep{requena2006}; no proved cost & \texttt{fisher.test}: measured $N^{\FeTwoThree}$ ($k = 3$) to $N^{\FeTwoSix}$ ($k = 6$) & $O(N^{1/2})$ for $k = 3$ (bypass, \ref{sec:rows})\newline $O(N^{\lceil k/2\rceil/2}\log N)$ for $k \ge 4$ (meet in the middle, \ref{sec:tables}) \\
$r \times c$ table, $3 \le r \le c$ & Network algorithm; primal--dual bounds of the paths \citep{suzuki2005}; no proved cost & \texttt{fisher.test}: measured $N^{\FeThreeThree}$ ($3 \times 3$), $N^{\FeFourFour}$ ($4 \times 4$) & $O(N^{3/2})$ for $3 \times 3$ (bypass, \ref{sec:rows})\newline $O(N^e\log N)$ for $c \ge 4$, $e = (\lfloor (r-1)c/2\rfloor + (c \bmod 2))/2$ (meet in the middle, \ref{sec:tables}) \\
\addlinespace
KS, multinomial counts & Exact law for one case \citep{pettitt1977}; from the order statistics \citep{gleser1985}; $O(n^2\log n)$ \citep{dimitrova2020} & \texttt{dgof}, \texttt{KSgeneral} & $O(kn)$ (dynamic programming, \ref{sec:ks}) \\
KS, $2 \times k$ table & $O(N^2)$ \citep{schroer1995} & \texttt{ks.test} & $O(kN\log k)$ (dynamic programming, \ref{sec:ks}) \\
Cram\'er--von Mises, Anderson--Darling, Watson & Limit law for ordered categories \citep{choulakian1994}; Monte Carlo & Limit law or Monte Carlo (\texttt{dgof}) & Numerically exact if small (value lists, \ref{sec:cvm}); certified bounds, of width $\varepsilon$ in about $n/\varepsilon$ operations (binning, \ref{sec:binning}) \\
\addlinespace
Mann--Whitney with ties, $k$ levels & Network algorithm on the counts and rank sums \citep{mehta1984}; shift algorithm \citep{streitberg1984}; characteristic function \citep{pagano1983} & \texttt{wilcox.test}, \texttt{coin}: $O(N^4)$; StatXact & Numerically exact: $O((N\log N)^{\lceil k/2\rceil/2}\log N)$ for few levels (meet in the middle, \ref{sec:mwfew}); $O(N^3\log N)$ (dynamic programming, \ref{sec:mw}) \\
\addlinespace
Barnard, Boschloo ($2 \times 2$) & Sum of all the outcomes: $O(n^2)$ per value of $\theta$ & SciPy; R packages \texttt{Exact}, \texttt{Barnard} & $O(n)$ per value of $\theta$ (bypass, \ref{sec:unconditional}) \\
Any event, to within $\varepsilon$ (multinomial law) & Greedy listing of the $N_\varepsilon$ most probable outcomes, with a priority queue and a hash table: $O(N_\varepsilon(k^2 + \log N_\varepsilon))$ \citep{lacki2017}; no bound on $N_\varepsilon$ & \texttt{IsoSpec} (mass spectrometry) & Numerically exact: threshold first, then listing; $N_\varepsilon = O((n\log\frac1\varepsilon)^{(k-1)/2})$, so a cost $O((n(\log\frac1\varepsilon + \log n))^{(k-1)/2})$ (\ref{sec:eps}) \\
\bottomrule
\end{tabular}
\end{table}

\section{Mathematical framework}\label{sec:model}

\subsection{Two null laws}\label{sec:laws}

All the tests of this paper, except Barnard's and Boschloo's (Section~\ref{sec:unconditional}), use one of two null laws.

\paragraph{Multinomial counts.} The data are $n$ observations in $k$ categories, and the null hypothesis gives the probability $\pi_i$ of each category. The counts $X = (X_1, \dots, X_k)$ have the law $\Mult(n, \pi)$:
\begin{equation}\label{eq:mult}
  \Pr(X = x) = \frac{n!}{\prod_i x_i!}\prod_i \pi_i^{x_i}, \qquad x \in \N^k,\ \sum_i x_i = n.
\end{equation}
This is the law of the multinomial tests, and of the tests on ordered categories (KS, Cram\'er--von Mises, Anderson--Darling, Watson) when they compare the counts with known probabilities.

\paragraph{Tables with fixed totals.} The data are $r$ groups (the rows) counted in $c$ categories (the columns): for example, the patients of a treated group and of a control group, by the outcome of their disease. The null hypothesis is that all the groups have the same probabilities of the categories. These probabilities are not known. But the law of the table given its row totals $n_i$ and its column totals $c_j$ does not depend on them. So the exact test uses this conditional law \citep{freeman1951}, whatever the design of the study. With $N = \sum_i n_i = \sum_j c_j$,
\begin{equation}\label{eq:rxc}
  \Pr(X = x) = \frac{\prod_i n_i!\,\prod_j c_j!}{N!\,\prod_{ij}x_{ij}!}, \qquad x \in \N^{r \times c},\ \sum_j x_{ij} = n_i,\ \sum_i x_{ij} = c_j.
\end{equation}
This is the law of the tests on contingency tables, and also of four tests on a $2 \times k$ table with ordered columns: KS, Cram\'er--von Mises, Anderson--Darling, and the Mann--Whitney test with ties.

For a $2 \times k$ table, the first row $x = (x_1, \dots, x_k)$ fixes the second row $c - x$, and~\eqref{eq:rxc} is the multivariate hypergeometric law
\begin{equation}\label{eq:hyp}
  \Pr(X = x) = \prod_{j=1}^k\binom{c_j}{x_j}\Bigm/\binom{N}{n_1}:
\end{equation}
the $n_1$ subjects of the first group are like $n_1$ draws without replacement from all the $N$ subjects, of which $c_j$ are in category $j$.

\subsection{Two groups are independent given their totals}\label{sec:independence}

\begin{figure}[!htbp]
\centering
\includegraphics[width=\linewidth]{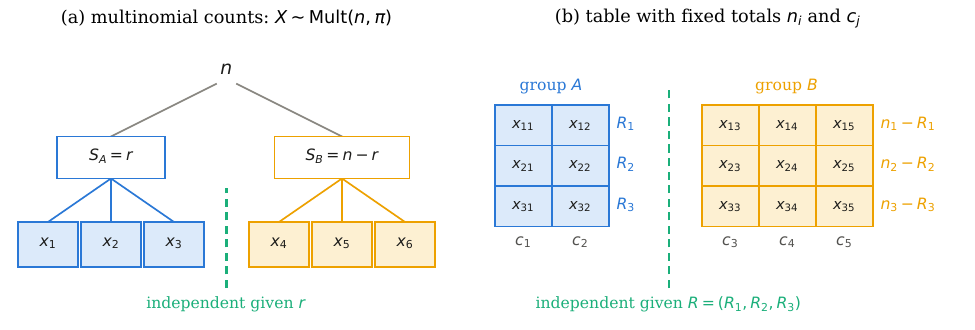}
\caption{Where the independence is. (a) Multinomial counts: given the total $r$ of group $A$, the counts of $A$ and the counts of $B$ are independent, and each group has a multinomial law (Lemma~\ref{lem:merge}). (b) Table with fixed totals: given the vector $R$ of the row totals of the columns of $A$, the two groups of columns are independent tables, each with fixed totals (Lemma~\ref{lem:mergetable}).}
\label{fig:independence}
\end{figure}

All the algorithms of this paper use one property of these laws: if we cut the categories into two groups, and fix the total of each group, the two groups are independent (Figure~\ref{fig:independence}). For example, let $X \sim \Mult(10, (0.5, 0.3, 0.2))$. The total $X_2 + X_3$ has the law $\Bin(10, 0.5)$. Given $X_2 + X_3 = 4$, the count $X_2$ has the law $\Bin(4, 0.6)$, and this law does not depend on $X_1$.

\begin{lemma}[Multinomial counts]\label{lem:merge}
Let $X \sim \Mult(n, \pi)$. Cut the categories into two groups $A$ and $B$. Let $X_A = (X_i)_{i \in A}$, $S_A = \sum_{i \in A}X_i$ and $\pi_A = \sum_{i \in A}\pi_i$, and the same for $B$.
\begin{enumerate}[label=(\alph*),nosep]
  \item $S_A \sim \Bin(n, \pi_A)$.
  \item Given $S_A = r$, $X_A$ and $X_B$ are independent, with $X_A \sim \Mult\bigl(r, (\pi_i/\pi_A)_{i \in A}\bigr)$ and $X_B \sim \Mult\bigl(n - r, (\pi_i/\pi_B)_{i \in B}\bigr)$.
\end{enumerate}
\end{lemma}
\begin{proof}
For $r = \sum_{i \in A}x_i$, the probability~\eqref{eq:mult} is a product of three factors:
\[
  \underbrace{\binom{n}{r}\pi_A^r\pi_B^{n-r}}_{\Pr(S_A = r)} \cdot \underbrace{\frac{r!}{\prod_{i \in A}x_i!}\prod_{i \in A}\Bigl(\frac{\pi_i}{\pi_A}\Bigr)^{x_i}}_{\text{law of } X_A \text{ given } S_A = r} \cdot \underbrace{\frac{(n-r)!}{\prod_{i \in B}x_i!}\prod_{i \in B}\Bigl(\frac{\pi_i}{\pi_B}\Bigr)^{x_i}}_{\text{law of } X_B \text{ given } S_A = r}. \qedhere
\]
\end{proof}

\begin{lemma}[Table with fixed totals]\label{lem:mergetable}
Let $X$ have the law~\eqref{eq:rxc}. Cut the columns into two groups $A$ and $B$, with $C_A = \sum_{j \in A}c_j$. Let $R = (R_1, \dots, R_r)$ be the row totals of the columns of $A$: $R_i = \sum_{j \in A}X_{ij}$.
\begin{enumerate}[label=(\alph*),nosep]
  \item $\Pr(R = q) = \prod_i\binom{n_i}{q_i}\bigm/\binom{N}{C_A}$, for the integer vectors $q$ with sum $C_A$.
  \item Given $R = q$, the two groups of columns are independent. The columns of $A$ are a table with the row totals $q_i$, the columns of $B$ are a table with the row totals $n_i - q_i$, and each has the law~\eqref{eq:rxc} for its own totals.
\end{enumerate}
\end{lemma}
\begin{proof}
With $C_B = N - C_A$, the probability~\eqref{eq:rxc} is a product of three factors:
\[
  \frac{\prod_i n_i!\prod_j c_j!}{N!\prod_{ij}x_{ij}!} = \frac{\prod_i\binom{n_i}{q_i}}{\binom{N}{C_A}} \cdot \frac{\prod_i q_i!\prod_{j \in A}c_j!}{C_A!\prod_{i,\,j \in A}x_{ij}!} \cdot \frac{\prod_i(n_i - q_i)!\prod_{j \in B}c_j!}{C_B!\prod_{i,\,j \in B}x_{ij}!}. \qedhere
\]
\end{proof}

\begin{lemma}[Cumulative counts]\label{lem:chain}
Let $S_c = X_1 + \dots + X_c$ be the cumulative counts, with $S_0 = 0$. They form a Markov chain: given $S_{j-1} = s$, the next count $X_j$ does not depend on $X_1, \dots, X_{j-1}$, and it has the following law.
\begin{enumerate}[label=(\alph*),nosep]
  \item Multinomial counts: $X_j \sim \Bin\bigl(n - s,\ \pi_j/(\pi_j + \dots + \pi_k)\bigr)$.
  \item First row of a $2 \times k$ table with the column totals $c_1, \dots, c_k$: $\Pr(X_j = x \mid S_{j-1} = s) = \binom{c_j}{x}\binom{N' - c_j}{n_1 - s - x}\bigm/\binom{N'}{n_1 - s}$, with $N' = c_j + \dots + c_k$.
\end{enumerate}
\end{lemma}
In words: $n - s$ observations are left for the categories $j, \dots, k$, and $X_j$ counts those that fall in category $j$. The proof is Lemma~\ref{lem:merge} or Lemma~\ref{lem:mergetable}, with the first $j - 1$ categories as group $A$, then with category $j$ as one group and the categories after it as the other.

We use the lemmas in three ways.
\begin{itemize}[nosep]
  \item \emph{The last two categories.} If $A$ has two categories $i$ and $j$, then, given $S_A = r$, the count $X_i$ has the law $\Bin\bigl(r, \pi_i/(\pi_i + \pi_j)\bigr)$. For a $2 \times k$ table, it has a hypergeometric law. The last-level bypass uses this closed form (Section~\ref{sec:rows}).
  \item \emph{Two groups of the same size.} The two groups are listed apart, then joined: this is meet in the middle (Sections~\ref{sec:groups} and~\ref{sec:tables}).
  \item \emph{One category at a time.} With $A$ = the first category, then the second, and so on, the law of the counts becomes a product with one factor per category (Lemma~\ref{lem:chain}). For a table, with the partial row totals $S^{(j)}_i = \sum_{l \le j}x_{il}$ after $j$ columns,
  \begin{equation}\label{eq:column}
    \Pr(X = x) = \prod_{j=1}^{c}\Pr\bigl(x_{\cdot j} \bigm| S^{(j-1)}\bigr) = \prod_{j=1}^c\,\prod_{i=1}^r\binom{n_i - S^{(j-1)}_i}{x_{ij}}\Bigm/\binom{c_j + \dots + c_c}{c_j}.
  \end{equation}
  Column $j$ depends on the columns before it only through their row totals. Dynamic programming uses this property (Section~\ref{sec:chain}), and meet in the middle uses it to list the tables of each group of columns (Section~\ref{sec:tables}).
\end{itemize}

\subsection{Properties of the statistics}\label{sec:statistics}

Let $t$ be the observed value of the statistic, up to a small margin for the rounding errors. The set of the outcomes that are \emph{less} extreme than the observation is
\begin{equation}\label{eq:omega}
  \Omega_t = \{x : T(x) < t\}, \qquad t = T(x^{\mathrm{obs}}) - \tau, \qquad\text{and}\qquad p(x^{\mathrm{obs}}) = 1 - P(\Omega_t),
\end{equation}
where $P(E) = \Pr(X \in E)$ for a set $E$ of outcomes.
The margin $\tau$ makes the outcomes whose statistic is equal to $T(x^{\mathrm{obs}})$ up to rounding errors count as extreme. We use $\tau = 10^{-8}\max(|T(x^{\mathrm{obs}})|, 1)$, except for the probability statistic of tables ($\tau = 10^{-7}$), for $G$ on tables ($\tau = 10^{-8}\max(G(x^{\mathrm{obs}})/2, 1)$, plus $10^{-13}$ of the internal value of the statistic for the rounding of its sums), and for the tests on ordered categories ($\tau = 10^{-9}\,T(x^{\mathrm{obs}})$). All the exact tools that we checked use such a margin, but not always the same one.\footnote{A relative $10^{-7}$ in R's \texttt{fisher.test} for $2 \times 2$ tables, and $3.5 \times 10^{-7}$ on the logarithm of the probability in its network algorithm; a relative $10^{-8}$ in \texttt{ExactMultinom}; $10^{-10}$ in \texttt{XNomial}; about $10^{-14}$ in SciPy's \texttt{fisher\_exact} and \texttt{permutation\_test}. SciPy's \texttt{barnard\_exact} uses none.}

\paragraph{Multinomial counts, or the first row of a $2 \times k$ table.} Here $x = (x_1, \dots, x_k)$ is a vector of $k$ counts. Each algorithm needs a property of the statistic. We define three properties; a statistic can have several of them.
\begin{itemize}[nosep]
  \item \emph{Separable}: $T(x) = \kappa + \sum_i g_i(x_i)$, a constant plus one term per category. Table~\ref{tab:stats} gives the usual statistics in this form.
  \item \emph{Separable convex}: separable, and each $g_i$ is convex on the integers (its increments $g_i(v+1) - g_i(v)$ do not decrease). All the statistics of Table~\ref{tab:stats} are separable convex.
  \item \emph{Chain}: $T$ can be computed by adding the categories one at a time. There are states $\sigma_0, \sigma_1, \dots, \sigma_k$, where $\sigma_c$ is a function of $\sigma_{c-1}$ and $x_c$, and $T(x)$ is a function of $\sigma_k$. In this paper, $\sigma_c = (S_c, U_c)$: the cumulative count $S_c = x_1 + \dots + x_c$, and a partial value $U_c$ of the statistic.
\end{itemize}
The chain statistics of this paper are the tests on ordered categories and all the separable statistics. The partial value $U_c$ is
\begin{itemize}[nosep]
  \item the largest $|S_l/n - \Pi_l|$ for $l \le c$, for KS;
  \item the sum of the first $c$ terms, for Cram\'er--von Mises and Anderson--Darling ($a_l(S_l - n\Pi_l)^2/n$), for the rank sum $W$ ($s_lx_l$), and for every separable statistic ($g_l(x_l)$);
  \item a pair of partial sums, for Watson (Section~\ref{sec:cvm}).
\end{itemize}
The Mann--Whitney test is two-sided: $|W - \mathrm{E}[W]|$ is not separable, but each of its two tails, $W \ge w$ and $W \le w'$, is a test of a separable statistic.

\paragraph{Tables with $r \ge 3$ rows.} Here $x$ is a matrix. The usual statistics are sums of one term $g_{ij}(x_{ij})$ per cell, so they are sums of one term per \emph{column}:
\begin{equation}\label{eq:colstat}
  T(x) = \kappa + \sum_{j=1}^c h_j(x_{\cdot j}), \qquad h_j(x_{\cdot j}) = \sum_{i=1}^r g_{ij}(x_{ij}).
\end{equation}
So the statistic is separable over the columns. A column, a vector of $r$ counts, has the role of a category, and the vector $S^{(j)}$ of the partial row totals has the role of the cumulative count $S_c$. This is the only difference between the two cases, and Section~\ref{sec:tables} uses it.

\begin{table}[!htbp]
\centering
\caption{The usual statistics as separable sums: $T(x) = \kappa + \sum_i g_i(x_i)$ for multinomial counts, with $m_i = n\pi_i$, and $T(x) = \kappa + \sum_{ij}g_{ij}(x_{ij})$ for a table, with $e_{ij} = n_ic_j/N$. For a $2 \times k$ table, the term of column $j$ is $g_{1j}(x_j) + g_{2j}(c_j - x_j)$, a convex function of the count $x_j$ of the first row. For the power-divergence family~\eqref{eq:cr} with $-1 < \lambda < 0$, $v^{\lambda+1}$ is concave but its factor is negative, so $g_i$ is convex.}
\label{tab:stats}
\small
\begin{tabular}{llll}
\toprule
Law & Statistic & Term of the count $v$ & $\kappa$ \\
\midrule
Multinomial & Probability, $-\log \Pr(X = x)$ & $\log v! - v \log \pi_i$ & $-\log n!$ \\
 & Pearson $X^2$ & $v^2 / m_i$ & $-n$ \\
 & Log-likelihood ratio $G$ & $2v \log(v / m_i)$ & $0$ \\
 & $\mathrm{CR}_\lambda$, $\lambda > -1$, $\lambda \ne 0$ & $\frac{2}{\lambda(\lambda+1)}\, v^{\lambda+1} m_i^{-\lambda}$ & $-\frac{2n}{\lambda(\lambda+1)}$ \\
\midrule
Table with & Probability, $-\log \Pr(X = x)$ & $\log v!$ & $\log\frac{N!}{\prod_in_i!\prod_jc_j!}$ \\
fixed totals & Pearson $X^2$ & $v^2/e_{ij}$ & $-N$ \\
 & $G$ & $2v\log(v/e_{ij})$ & $0$ \\
 & Rank sum $W$ (one tail) & $s_j\,v$ in the first row ($s_j$: mid-rank) & $0$ \\
\bottomrule
\end{tabular}
\end{table}

\subsection{The p-value as a recursion over the categories}\label{sec:recursion}

The exact methods are recursions over the categories, one count $X_c$ at a time.
For the multinomial law, the last count $X_k$ has the law $\Bin(n, \pi_k)$; given $X_k = x_k$, the other counts have the law $\Mult(n - x_k, \pi_{1..k-1}/(1 - \pi_k))$ (Lemma~\ref{lem:merge}), and so on. So
\begin{equation}\label{eq:recursion}
  P(\Omega_t) = \sum_{x_k}\Pr(X_k = x_k)\sum_{x_{k-1}}\Pr(X_{k-1} = x_{k-1} \mid x_k)\cdots\sum_{x_2}\Pr(X_2 = x_2 \mid x_3, \dots, x_k)\mathbf{1}[T(x) < t],
\end{equation}
with $x_1 = n - x_2 - \dots - x_k$. The same recursion with $\mathbf{1}[T(x) \ge t]$ gives the p-value $p = 1 - P(\Omega_t)$ directly.
This is $k - 1$ nested loops, and each loop has at most $n + 1$ values. The existing methods run these loops in two ways.
\begin{itemize}[nosep]
  \item \emph{Full enumeration} runs every loop over all its values: it visits all the $\binom{n+k-1}{k-1}$ outcomes, of order $n^{k-1}$.
  \item \emph{Pruned enumeration} runs each loop only over the values from which the inner loops can still reach $\Omega_t$ (or, for the branch and bound of \citealp{bejerano2004}, can still reach both $\Omega_t$ and its complement). \citet{resin2023} lists the outcomes by increasing distance from $n\pi$, shell by shell, and stops at the first shell with no outcome in $\Omega_t$. He proves that $\Omega_t$ is in a ball of radius $O(\sqrt n)$ for a fixed $p$, so that the method visits $O(n^{(k-1)/2})$ outcomes.
\end{itemize}

\paragraph{The radius of $\Omega_t$.}
The cost of every method below depends on the size of $\Omega_t$. Each count is a sum of $n$ draws, so its standard deviation is at most $\sqrt n/2$. So the outcomes that are less extreme than a typical observation are within a distance of order $\sqrt n$ of the expected counts. When $p$ is smaller, $t$ is larger, and so is $\Omega_t$. The next lemma makes this precise. It gives, for each law, a \emph{radius} $\rho$ such that $\Omega_t$ is in the ball of radius $\rho$ around the expected counts, for the Euclidean norm.

\begin{lemma}[Radius and p-value]\label{lem:pradius}
Let $p$ be the p-value of the observation, and $\Omega_t$ as in~\eqref{eq:omega}.
\begin{enumerate}[label=(\alph*),nosep]
  \item Let $X \sim \Mult(n, \pi)$, and let $T$ be $X^2$, $G$, $\mathrm{CR}_\lambda$ with $\lambda > -1$, or the probability statistic. Every $x \in \Omega_t$ has
  \[
    \|x - n\pi\|^2 \le \rho^2, \qquad \rho^2 = C\,n\,(1 + \log(1/p)).
  \]
  The constant $C$ depends only on $k$ and $\pi$ (and $\lambda$).
  \item Let $X$ be an $r \times c$ table with fixed totals. Suppose that each row total and each column total is at least $\gamma N$, for a fixed $\gamma > 0$: no row and no column becomes rare as $N$ grows. Let $T$ be $X^2$, or, for $r = 2$, also $G$ or the probability statistic. Every $x \in \Omega_t$ has
  \[
    \|x - e\|^2 \le \rho^2, \qquad \rho^2 = C\,N\,(1 + \log(1/p)), \qquad e_{ij} = n_ic_j/N.
  \]
  The constant $C$ depends only on $r$, $c$ and $\gamma$.
\end{enumerate}
\end{lemma}
The proof (Appendix~\ref{app:proofs-h}) has two steps. An upper bound of $p$ as a function of $t$ gives $t = O(1 + \log(1/p))$. Then the statistic bounds the distance to the expected counts. For example, for $X^2$ and multinomial counts, $\sum_i(x_i - m_i)^2/m_i < t$ gives $\|x - m\|^2 < nt$, because each $m_i \le n$. For a fixed $p$, $\rho$ is of order $\sqrt n$, or $\sqrt N$.

\subsection{Ignoring improbable outcomes}\label{sec:ignore}

The recursion leaves out the outcomes that cannot be in $\Omega_t$: this makes no error. A second way to do less work is to leave out outcomes because they are improbable. This makes an error, but the error has a known bound.

\begin{lemma}[Ignored outcomes]\label{lem:ignore}
Let $X$ be a random vector with a finite number of outcomes, $C$ any set of outcomes, and $f$ any function with $0 \le f \le 1$. Then
\begin{equation}\label{eq:bracket}
  \sum_{x \in C} f(x)\Pr(X = x) \le \mathrm{E}[f(X)] \le \sum_{x \in C} f(x)\Pr(X = x) + 1 - P(C).
\end{equation}
\end{lemma}
\begin{proof}
The outcomes outside $C$ add $\sum_{x \notin C}f(x)\Pr(X = x)$, which is between $0$ and $\Pr(X \notin C) = 1 - P(C)$.
\end{proof}
For a p-value, $f$ is the indicator of $T(x) \ge t$. So the sum over a set $C$ of probability at least $1 - \varepsilon$ gives $p$ to within $\varepsilon$, with certainty.

\subsubsection{The probability of any event, to within \texorpdfstring{$\varepsilon$}{epsilon}}\label{sec:eps}

Some quantities are not the p-value of one of the statistics above: the risk of an estimator, the coverage of a confidence interval, the probability that a category has the largest count. For these, we list the most probable outcomes of the multinomial law, $C_u = \{x : \Pr(X = x) > u\}$. By Lemma~\ref{lem:ignore}, a listed set of probability at least $1 - \varepsilon$ gives $\mathrm{E}[f(X)]$ to within $\varepsilon$, with certainty, for any $f$ with values in $[0, 1]$. The listing uses the last-level bypass of Section~\ref{sec:rows}.

\paragraph{The greedy listing of mass spectrometry.} The listing of the most probable outcomes is known in chemistry, for a purpose that is not statistical. \texttt{IsoSpec} \citep{lacki2017} computes the most probable masses of a molecule, given the natural frequencies of the isotopes of each element. For one element with $n$ atoms and $k$ isotopes, the numbers of atoms of each isotope have a multinomial law, and \texttt{IsoSpec} lists them in decreasing order of probability \citep[Supporting Information, Algorithm~1]{lacki2017}. It starts at the most probable outcome. Each time it takes an outcome $x$, it looks at the neighbours $x + e_i - e_j$, where one atom moves from isotope $j$ to isotope $i$. It puts each neighbour in a priority queue, if it is not yet in a hash table of the outcomes already seen. The next outcome is the first one of the queue. So each outcome costs $k(k-1)$ searches in the hash table, and $O(\log N_\varepsilon)$ operations in the queue when $N_\varepsilon$ outcomes are listed. All the outcomes must stay in memory.

\paragraph{Our listing.} The greedy listing needs the queue because it does not know where to stop: it finds the threshold $u$ by listing. We find $u$ first, and list afterwards.
\begin{enumerate}[nosep]
  \item \emph{Threshold.} $1 - P(C_u)$ is the p-value of the probability statistic at the threshold $-\log u$. So the last-level bypass of Section~\ref{sec:rows} computes it in $O(\rho^{k-2})$ operations, with $\rho$ of Lemma~\ref{lem:pradius}, and lists nothing, while $C_u$ has of order $\rho^{k-1}$ outcomes. A few passes, with secant steps and then bisection on $\log(1 - P(C_u))$, give a $u$ with $1 - \varepsilon \le P(C_u) \le 1 - \varepsilon/2$.
  \item \emph{Listing.} One more pass lists $C_u$ in the order of the loops. Each outcome is met once, so there is no hash table; the order does not matter, so there is no queue. An outcome costs a few reads in tables and one exponential.
\end{enumerate}
For $k = 5$, $\pi \propto (1, 2, 3, 4, 5)$ and $n = 300$, our listing takes \MrListOursNsFive~ns per outcome, against \MrListGreedyNsFive{} to \MrListGreedyNsFiveSmall~ns for the greedy listing (both in our C++ program): \MrListOursTimeFive~s against \MrListGreedyTimeFive~s for $\varepsilon = 10^{-6}$, and \MrListOursTimeFiveSmall~s against \MrListGreedyTimeFiveSmall~s for $\varepsilon = 10^{-10}$. The set $C_u$ is a little larger than the smallest possible set (\MrListOursSizeFive{} against \MrListGreedySizeFive{} million outcomes for $\varepsilon = 10^{-6}$). The current version of \texttt{IsoSpec} \citep[version~\MrIsoVersion]{lacki2020} has no queue and no hash table either: it lists the outcomes in layers, above a threshold that decreases step by step, and trims the last layer. It takes \MrListIsospecNsFive~ns per outcome.

\citet{lacki2017} give an approximation of the size of the set, from the normal law. The next theorem gives a bound.

\begin{theorem}[Size]\label{thm:size}
Let $k \ge 2$, let $\pi$ be a vector of $k$ probabilities, and let $N_\varepsilon$ be the smallest number of outcomes of $\Mult(n, \pi)$ with total probability at least $1 - \varepsilon$. There is a constant $C_k$ that depends only on $k$ such that $N_\varepsilon \le C_k(n\log(1/\varepsilon))^{(k-1)/2}$ for every $n \ge 1$ and every $\varepsilon \in (0, 1/2]$.
\end{theorem}
So the listing costs $O\bigl((n(\log(1/\varepsilon) + \log n))^{(k-1)/2}\bigr)$ operations, for every $n$ and $\varepsilon$ (Corollary~\ref{cor:eps}, Appendix~\ref{app:proofs-m}). This is a power of $\log(1/\varepsilon)$, against $1/\varepsilon^2$ for Monte Carlo, whose error is also random.

\subsection{Exact results, numerically exact results and certified bounds}\label{sec:kinds}

Our algorithms return three kinds of results. We count the operations in exact arithmetic; Section~\ref{sec:smallp} treats the rounding errors of floating-point numbers.
\begin{itemize}[nosep]
  \item An \emph{exact} algorithm returns $p$. It leaves out outcomes only because of their statistic, never because of their probability.
  \item A \emph{numerically exact} algorithm returns $\hat p$, or a narrow interval, with an error of at most $\varepsilon$, with certainty, for an absolute or relative $\varepsilon$ fixed in advance. Its cost grows only as a power of $\log(1/\varepsilon)$ (no bound is known for the value lists of Section~\ref{sec:cvm}), so $\varepsilon$ can be set below the rounding errors of floating-point numbers: for example $10^{-25}$ for the Mann--Whitney test. Most of these algorithms leave out improbable outcomes (Lemma~\ref{lem:ignore}); if they kept them, their cost would grow faster with $n$. When $\varepsilon$ is absolute, a p-value below $\varepsilon$ has no correct digit.
  \item \emph{Certified bounds} are an interval $p_- \le p \le p_+$. Its width is not fixed in advance: it depends on the time or the memory of the computation.
\end{itemize}
Some exact algorithms stop a sum of positive terms when a bound of the rest is below a very small share of the sum ($10^{-30}$ or $10^{-18}$). This error is relative and far below the rounding errors, and the cost does not need the stop (Remark~\ref{rem:delta}), so we still call these algorithms exact. Table~\ref{tab:kinds}, at the end of Section~\ref{sec:extensions}, gives the kind of each algorithm of this paper.

\section{Algorithms}\label{sec:sum}

The recursion~\eqref{eq:recursion} has $k - 1$ nested loops. Three techniques remove a part of this work. Each of them uses the independence of Section~\ref{sec:independence} with a different choice of the groups.
\begin{itemize}[nosep]
  \item \emph{Last-level bypass} (Section~\ref{sec:rows}), for a separable convex statistic. Given all the counts but two, the last two counts have a closed-form law. So the innermost loop becomes one difference of two distribution functions, and the recursion stops one level early. With $\rho$ the radius of $\Omega_t$ (Lemma~\ref{lem:pradius}), the cost goes from $\rho^{k-1}$ to $\rho^{k-2}$.
  \item \emph{Meet in the middle} (Section~\ref{sec:groups} for multinomial tests, Section~\ref{sec:tables} for tables), for a separable statistic. The categories are cut into two groups. Given the totals, the groups are independent. So their outcomes are listed apart, and each outcome of one group is joined to all the outcomes of the other group by one search in a sorted list. The cost is of order $\rho^{\lceil k/2\rceil}\log\rho$.
  \item \emph{Dynamic programming} (Section~\ref{sec:chain}), for a chain statistic. Given the cumulative count $S_c$, the counts after category $c$ do not depend on the counts before. So the partial outcomes with the same state are merged, and the recursion keeps one probability per state instead of one per partial outcome.
\end{itemize}
Table~\ref{tab:map} gives the technique of each test. The Mann--Whitney test uses the last two: meet in the middle for few levels, and dynamic programming for many levels.

All the costs below count arithmetic operations, for a fixed number of categories. An operation on numbers is exact, and an operation on a hash table costs $O(1)$. Section~\ref{sec:smallp} and Appendix~\ref{app:impl} say how our implementation controls the rounding errors.

\subsection{Last-level bypass}\label{sec:rows}

\begin{figure}[!htbp]
\centering
\includegraphics[width=0.6\linewidth]{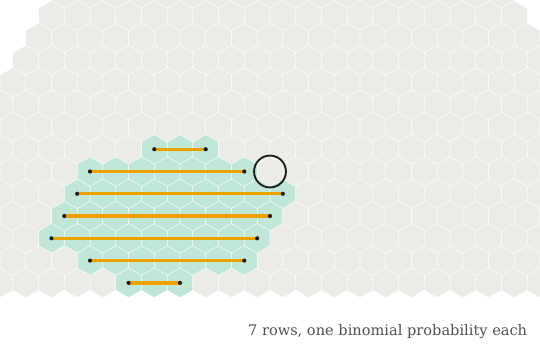}
\caption{The last-level bypass for a multinomial test with $k = 3$, $n = 30$ and $X^2$. Green: the set $\Omega_t$ of the outcomes less extreme than the observation (circled). The outcomes with the same $x_3$ form a row; each row meets $\Omega_t$ in one interval; the other outcomes of the row are in the tail, and their probability is two binomial tails.}
\label{fig:rowsplane}
\end{figure}

\begin{figure}[!htbp]
\centering
\includegraphics[width=0.9\linewidth]{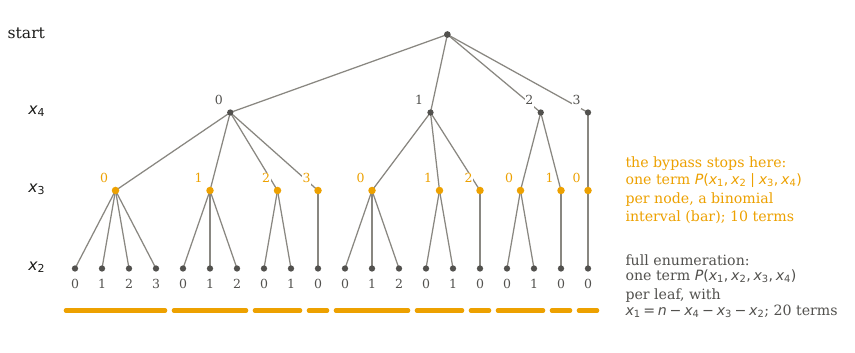}
\caption{The recursion~\eqref{eq:recursion} for $k = 4$ and $n = 3$, which fixes $x_4$, then $x_3$, then $x_2$. Full enumeration ends at the $20$ leaves, with one term $P(x_1, x_2, x_3, x_4)$ per outcome. The last-level bypass stops one level earlier: for each of the $10$ nodes of the level of $x_3$, it takes one term: the probability of a binomial interval (orange bar), or of the two tails outside it.}
\label{fig:rowstree}
\end{figure}

This technique needs a separable convex statistic. We use it for multinomial tests with $k \le 4$ categories, and for $2 \times 3$ and $3 \times 3$ tables. The categories are sorted by decreasing probability $\pi_1 \ge \pi_2 \ge \dots \ge \pi_k$, and the recursion~\eqref{eq:recursion} fixes $x_k$ first and $x_2$ last.
\begin{definition}[Row]\label{def:row}
A \emph{row} is the set of the outcomes that have the same counts $x_3, \dots, x_k$. In a row, $M = x_1 + x_2 = n - x_3 - \dots - x_k$ is fixed, and the outcomes differ only in the split of $M$ between the categories $1$ and $2$. We index them by $x_2 \in \{0, \dots, M\}$.
\end{definition}
A row is a line of outcomes (Figure~\ref{fig:rowsplane}). It is not a row of a contingency table: in this section, we write \emph{row of outcomes} where the two meanings meet, and \emph{row of the table} for the other one. Figure~\ref{fig:rowstree} shows where the bypass stops in the recursion.

The sort matters for the cost. The bypass replaces each row by two binomial tails. So its cost is the number of rows that meet $\Omega_t$: the number of the values of $(x_3, \dots, x_k)$ in $\Omega_t$. The set $\Omega_t$ is close to an ellipsoid. For $X^2$, $\Omega_t = \{\sum_i(x_i - m_i)^2/m_i < t\}$, and the axis in the direction of category $i$ has a length of about $\rho\sqrt{\pi_i}$. The two categories that the bypass removes take away two of these lengths. So the number of rows is smallest, and each row is longest, when these two categories have the largest probabilities: categories $1$ and $2$ after the sort. The order of the categories $3, \dots, k$ does not change the number of rows. It changes only the order in which the loops visit them. \citet{resin2023} sorts the categories in the same order, ``for optimal performance''. \citet{bejerano2004} found by experiment that it is fastest to fix the categories of smallest probability first. Neither method uses a closed form for the last two counts.

\begin{lemma}[Intervals]\label{lem:interval}
Let $g_1, \dots, g_k$ be convex functions on the integers, with values in $\R \cup \{+\infty\}$: each $g_i$ is finite on an interval, and its increments do not decrease on it. Let $t \in \R$, and let $\Omega_t$ be the set of the outcomes $x$ (vectors of $k$ non-negative integers with sum $n$) with $\sum_i g_i(x_i) < t$.
\begin{enumerate}[label=(\alph*),nosep]
  \item Fix $c \ge 2$ and the counts $x_{c+1}, \dots, x_k$. The values of $x_c$ for which at least one outcome of $\Omega_t$ has these counts form an interval.
  \item In each row, the outcomes of $\Omega_t$ are the outcomes with $a \le x_2 \le b$, for an interval $[a, b]$ (which can be empty).
\end{enumerate}
\end{lemma}
Each part removes work from the recursion.
Part~(a) says that each loop of~\eqref{eq:recursion} needs only one interval of values. The loop starts at a value in the interval and stops at its two ends. No value outside the interval is visited. The branch and bound of \citet{bejerano2004} uses intervals of the next count, from bounds on the statistic. \citet{resin2023} does not use intervals, and tests each outcome of a shell.
Part~(b) removes the innermost loop. By Lemma~\ref{lem:merge}, the probability of the outcomes of a row with $x_2$ outside $[a, b]$, which are in the tail, is
\begin{equation}\label{eq:row}
  \Pr(X_3 = x_3, \dots, X_k = x_k)\cdot\bigl[\Pr(Z < a) + \Pr(Z > b)\bigr], \qquad Z \sim \Bin\bigl(M, \pi_2/(\pi_1 + \pi_2)\bigr).
\end{equation}
So the innermost loop is two binomial tails, not $M + a - b$ terms.

Algorithm~\ref{alg:rows} is the recursion~\eqref{eq:recursion} for $p$ with these two changes. It adds the probability of whole blocks of the tail. The outcomes whose count $x_c$ is outside the interval $[a, b]$ of a loop are all in the tail. Given the counts already fixed, $X_c$ is a binomial count of $M$ trials (Lemma~\ref{lem:merge}), so their probability is a binomial tail. Each outcome of the tail is counted once: at the first level where its count is outside the interval of the loop, or in its row. If an interval is empty, the whole probability $w$ is in the tail. All the terms are positive, so a small p-value keeps its relative precision (Section~\ref{sec:smallp}).
For part~(a), the loop over $x_c$ must know if a value $s$ can lead to $\Omega_t$. This is true if and only if $T_0 + g_c(s) + \Tmin_{c-1}(M - s) < t$. Here $T_0$ is the partial statistic of the counts already fixed, and $\Tmin_{c-1}(r)$ is the smallest value of $\sum_{i < c}g_i(x_i)$ over the counts of the first $c - 1$ categories with sum $r$. For separable convex functions, the greedy method of \citet{fox1966} computes $\Tmin_{c-1}$ one unit at a time (Lemma~\ref{lem:sums}).

\begin{algorithm}[t]
\caption{Last-level bypass: the p-value $\Pr(T \ge t)$ for a separable convex statistic}\label{alg:rows}
\begin{algorithmic}[1]
\Function{Bypass}{$c, M, T_0, w$} \Comment{$x_{c+1}, \dots, x_k$ fixed: $M$ units left, partial statistic $T_0$, probability $w$}
  \If{$c = 2$}
    \State $[a, b] \gets \{s : T_0 + g_2(s) + g_1(M - s) < t\}$ \Comment{an interval, Lemma~\ref{lem:interval}(b)}
    \State \Return $w \cdot \bigl[\Pr(Z < a) + \Pr(Z > b)\bigr]$, $Z$ as in~\eqref{eq:row} \Comment{the row outside $[a, b]$}
  \EndIf
  \State $[a, b] \gets \{s : T_0 + g_c(s) + \Tmin_{c-1}(M - s) < t\}$ \Comment{an interval, Lemma~\ref{lem:interval}(a)}
  \State $q \gets w \cdot \bigl[\Pr(X_c < a) + \Pr(X_c > b)\bigr]$ \Comment{the outcomes with $x_c$ outside $[a, b]$}
  \State \Return $q + \sum_{s = a}^{b} {}$\Call{Bypass}{$c-1,\ M - s,\ T_0 + g_c(s),\ w \cdot \Pr(X_c = s \mid x_{c+1}, \dots, x_k)$}
\EndFunction
\State \Return \Call{Bypass}{$k,\ n,\ \kappa,\ 1$}
\end{algorithmic}
\end{algorithm}

\paragraph{From $O(\log n + \sqrt n)$ to $O(1)$ per row.}
A direct implementation of Algorithm~\ref{alg:rows} has three costs in each row. It finds a first point of the interval of the row: the minimizer $s^\star$ of $s \mapsto g_2(s) + g_1(M - s)$. It finds the two ends $a$ and $b$ by bisection on $[0, M]$, with $O(\log n)$ evaluations of $T$. Then it sums the two tails of~\eqref{eq:row} from their ends, until the rest is negligible. A binomial law of $M \le n$ trials has a standard deviation of at most $\sqrt n/2$, so each tail has of order $\sqrt n$ terms (Lemma~\ref{lem:tailsum}). So each row costs $O(\log n + \sqrt n)$ operations.
But consecutive rows of a loop are not independent: their sums are $M$ and $M \pm 1$, and their intervals are close. Three changes remove these costs. Each one uses the result of the previous call at the same level.
\begin{enumerate}[nosep]
  \item \emph{First point.} When $M$ changes by one unit, the smallest minimizer $s^\star$ changes by at most one unit (Lemma~\ref{lem:walk}). So the search for $s^\star$ starts at the minimizer of the previous call at the same level. It makes steps of $1, 2, 4, \dots$ until it passes $s^\star$, and then a bisection. It costs $O(1)$ evaluations when $M$ changed by one unit, and $O(\log\rho)$ at the first call of a loop. At the first call of a level, the search starts at the integer nearest to $M\pi_c/\Pi_c$, the expected count of category $c$ when the categories $1, \dots, c$ hold $M$ trials.
  \item \emph{Ends.} The ends of the rows of one loop follow the boundary of a convex set: the set $\{T < t\}$ in the plane of the two last loops. So over the $h$ rows of a loop, they move by $O(\rho)$ units in total. A search that starts at the end of the previous row, at distance $j$ from the new end, costs $O(1 + \log(1 + j))$ evaluations. Over the loop, this is $O(h + \rho)$ (Lemma~\ref{lem:gallop}).
  \item \emph{Tails.} Write $Z_M$ for the binomial count $Z$ of a row with the sum $M$. The identities
  \[
  \begin{aligned}
    \Pr(Z_M \le j + 1) &= \Pr(Z_M \le j) + \Pr(Z_M = j + 1), \\
    \Pr(Z_{M+1} \le j) &= \Pr(Z_M \le j) - \tfrac{\pi_2}{\pi_1 + \pi_2}\Pr(Z_M = j)
  \end{aligned}
  \]
  give the two tails of the new row from those of the previous row, with one term for each unit that $M$, $a$ or $b$ moves: $O(h + \rho)$ terms over a loop of $h$ rows. The same holds for the tails of $X_c$ at the other levels. Each level keeps its last two tails, also from one loop to the next. The loops visit their intervals upward and downward in turn, so the last call of a loop and the first call of the next loop are close. A tail is computed anew only at the first call of each level, or when an update would be longer than a new computation. Then it is $1$ minus the probability of the interval $[a, b]$ of the call: a sum of $b - a + 1$ terms, which is $O(\rho)$, because the values of the interval are counts of outcomes of $\Omega_t$. (In floating-point arithmetic, our implementation sums the tail itself; Remark~\ref{rem:delta}.)
\end{enumerate}
So a loop of $h$ rows costs $O(h + \rho)$ operations, not $O(h(\log n + \sqrt n))$. With $O(\rho^{k-2})$ rows and $O(\rho^{k-3})$ loops of rows, the total is $O(\rho^{k-2})$, the bound on the number of rows. This is the meaning of ``$O(1)$ per row on average''. Some rows cost more: the first row of a loop, or a row where an end moves far. But the total is of the order of the number of rows. With the radius $\rho$ of Lemma~\ref{lem:pradius}, this gives the cost as a function of $n$ and $p$.

\begin{theorem}[Cost of the last-level bypass]\label{thm:cost}
Let $X \sim \Mult(n, \pi)$ with $k \ge 3$ categories, and let $T$ be $X^2$, $G$, $\mathrm{CR}_\lambda$ with $\lambda > -1$, or the probability statistic. Let $p < 1$ be the p-value. In exact arithmetic, Algorithm~\ref{alg:rows} with the three changes returns $p$, and costs
\[
  O\Bigl(\bigl(n\,(1 + \log(1/p))\bigr)^{(k-2)/2}\Bigr)
\]
operations: $O(n^{(k-2)/2})$ for a fixed $p$. The constant depends only on $k$ and $\pi$ (and $\lambda$).
\end{theorem}
The cost grows with $\log(1/p)$, not with $1/p$. Appendix~\ref{app:proofs-cost} proves a more general form, for any separable convex statistic and for the first row of a $2 \times k$ table (Proposition~\ref{prop:costgen}).

\begin{remark}[The tails in floating-point arithmetic]\label{rem:delta}
In floating-point arithmetic, $1 - \Pr(a \le Z \le b)$ loses the relative precision of a small tail (Section~\ref{sec:smallp}). So our implementation computes a new tail as a sum of the tail itself, from its end outward. After the mode, the terms decrease faster than a geometric series, so the rest after each term has a simple bound, and the sum stops when this bound is below a share $\delta$ of the sum ($\delta = 10^{-30}$). By Lemma~\ref{lem:tailsum}, such a sum has at most $3 + \sqrt{(M + 2)(\max(\log(1/\delta), 4) + 0.02)/2}$ terms after the mode: of order $\sqrt{n\log(1/\delta)} \le \rho\sqrt{\log(1/\delta)}$, in place of the $O(\rho)$ terms of the interval. So the stop changes the cost by at most a constant factor, of order $\sqrt{\log(1/\delta)}$ on the new tails only: the bound of Theorem~\ref{thm:cost} holds with a constant that depends also on $\delta$ (Proposition~\ref{prop:costgen}(b)). For $k \ge 4$, the new tails, $O(k)$ of them in a pass, are not even the main term of the cost. The result $\hat p$ has $p - 2(k-1)\delta \le \hat p \le p$. This error is absolute, because the updates keep the error of the first sum of a tail, also when the tail becomes smaller; for our $\delta$, it is far below the rounding errors. Our implementation also keeps the rounding error of each tail below $10^{-13}$ of its value (Section~\ref{sec:smallp}).
\end{remark}

\paragraph{$2 \times 3$ and $3 \times 3$ tables.} For a table with fixed totals, fix all the cells except those of two rows of the table and two columns. The four free cells have fixed row and column sums, so one of them, $Z$, fixes the others, and $Z$ has a hypergeometric law. The bypass replaces the loop over $Z$ by this closed form. We sum the tail directly: for each row of outcomes, we add the probability of the values of $Z$ outside its interval $[a, b]$.

For a $2 \times 3$ table with the columns sorted by increasing total, one loop over the first count $x_1$ of the first row is left:
\begin{equation}\label{eq:t23}
  p = \sum_{x_1}\Pr(X_1 = x_1)\bigl[\Pr(Z < a) + \Pr(Z > b)\bigr], \qquad \Pr(Z = z) = \binom{c_2}{z}\binom{c_3}{M - z}\Bigm/\binom{c_2 + c_3}{M}.
\end{equation}
Here $M = n_1 - x_1$ is the number of subjects of the first row of the table that are left for the columns $2$ and $3$, and $Z = X_2$ is their split. The interval $[a, b]$ holds the values of $Z$ with $T < t$; it depends on $x_1$, and when it is empty, the bracket is $1$. As above, $a$, $b$ and the two tails of~\eqref{eq:t23} follow from those of the previous $x_1$, with one term for each unit that $M$, $a$ or $b$ moves.

For a $3 \times 3$ table, the loops are over the first column $x_{\cdot 1}$ and over the first count $x_{12}$ of the second column, and $Z = X_{22}$:
\begin{equation}\label{eq:t33}
  p = \sum_{x_{\cdot 1}}\Pr(x_{\cdot 1})\sum_{x_{12}}\Pr(x_{12} \mid x_{\cdot 1})\bigl[\Pr(Z < a) + \Pr(Z > b)\bigr].
\end{equation}
When all the completions of a first column are in the tail, its whole probability is added at once (the lower bound of Section~\ref{sec:mitmtables} decides this). The values of $x_{12}$ with a non-empty interval $[a, b]$ are consecutive (Lemma~\ref{lem:interval}(a)). The loop lists only these values, and adds the probability of the other values, whose completions are all in the tail, as two tails of the law of $x_{12}$. As for $2 \times 3$ tables, the interval and the two tails follow from those of the previous value of $x_{12}$.

\begin{proposition}[$2 \times 3$ and $3 \times 3$ tables]\label{prop:t23}
Suppose that each row total and each column total is at least $\gamma N$, for a fixed $\gamma > 0$, and let $p < 1$. Work in exact arithmetic, compute the sums below with the updates of the ends and of the tails described above, and compute each new tail as $1$ minus the probability of the interval of its row.
\begin{enumerate}[label=(\alph*),nosep]
  \item For a $2 \times 3$ table, with $X^2$ or the probability statistic, the sum~\eqref{eq:t23} costs $O\bigl((N(1 + \log(1/p)))^{1/2}\bigr)$ operations: $O(\sqrt N)$ for a fixed $p$.
  \item For a $3 \times 3$ table, with $X^2$, the sum~\eqref{eq:t33} costs $O\bigl((N(1 + \log(1/p)))^{3/2}\bigr)$ operations: $O(N^{3/2})$ for a fixed $p$. For the probability statistic, $\log(1/p) + \log N$ replaces $1 + \log(1/p)$.
\end{enumerate}
The constants depend only on $\gamma$.
\end{proposition}
As for Theorem~\ref{thm:cost} (Remark~\ref{rem:delta}), our implementation sums each new tail from its end, with a stop at the relative precision $10^{-18}$; the bounds hold for these sums too, with another constant (Lemma~\ref{lem:drawtail}(b)). The measured times agree with these bounds: for $2 \times 3$ tables at $p$ near $10^{-8}$, the time grows as $N^{\MrTailTabExpUpdate}$ from $N = 10^4$ to $10^7$, and for $3 \times 3$ tables, up to $N = 262\,144$ (Appendix~\ref{app:tables}). For the larger tables, we use meet in the middle over the columns (Section~\ref{sec:tables}). In general, the bypass visits of order $N^{((r-1)(c-1)-1)/2}$ rows of outcomes. For a $3 \times 3$ table, this exponent is smaller than that of meet in the middle ($3/2$ against $2$). For the other tables, the exponent of meet in the middle is smaller, except for $2 \times 4$ and $2 \times 5$ tables, where the two exponents are equal and meet in the middle has one more factor $\log N$. For these two shapes, we timed both methods on the same tables, with $N$ from $64$ to $2^{23}$ and $p$ near $0.5$, $10^{-3}$ and $10^{-8}$. For $2 \times 5$ tables, meet in the middle was $\RtRatioFiveProbLo$ to $\RtRatioFiveChisqHi$ times faster. For $2 \times 4$ tables, the two methods are close: meet in the middle was up to $\RtMitmGainFour$ times faster, and the bypass was faster only for $p$ near $10^{-3}$ or $10^{-8}$ and $N \ge \RtBypassFasterFourN$, by up to $\RtBypassGainFour$ times. So we use meet in the middle for all the tables larger than $2 \times 3$, except $3 \times 3$. For $2 \times 4$ and $2 \times 5$ tables, when meet in the middle stops at its memory limit, our implementation runs the bypass, which needs no memory, with half of the time that is left.

\paragraph{Power.} For the power of a multinomial test at an alternative $q$ (Section~\ref{sec:exact-intro}), the bypass runs without change with the law $\Mult(n, q)$: the intervals of Lemma~\ref{lem:interval} depend only on the statistic, and~\eqref{eq:row} uses $\Bin(M, q_2/(q_1 + q_2))$. So the exact power costs one p-value, for any $q$.

\subsection{Meet in the middle}\label{sec:groups}

\subsubsection{The method and its cost}\label{sec:mitmcost}

\begin{figure}[!htbp]
\centering
\includegraphics[width=\linewidth]{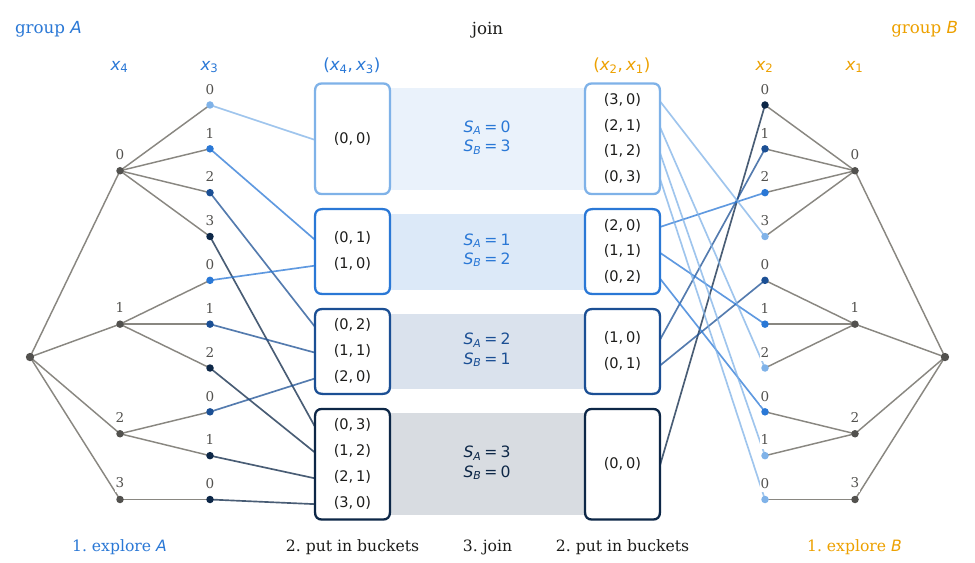}
\caption{Meet in the middle for $k = 4$ and $n = 3$. Each group has its own exploration tree: $(x_4, x_3)$ for group $A$ on the left, $(x_1, x_2)$ for group $B$ on the right. Each outcome of a group goes into the bucket of its total (one color per value of $S_A$). The bucket $S_A = r$ is then joined with the bucket $S_B = n - r$: each pair of outcomes is one outcome of the full recursion. The two trees have $10$ leaves each, against $20$ for the full recursion; for large $n$, they have of order $n^{k/2}$ leaves, against $n^{k-1}$.}
\label{fig:mitm}
\end{figure}

This technique needs a separable statistic. We use it for multinomial tests with $k \ge 5$ categories. Cut the categories into two groups $A$ and $B$ of about the same size. The method has three steps (Figure~\ref{fig:mitm}): explore the outcomes of each group apart; put them in buckets by the total of the group; and join the buckets of $A$ and $B$ whose totals add up to $n$.

The statistic is a sum over the two groups, $T(x) = \kappa + u + u'$, with $u = \sum_{i \in A}g_i(x_i)$ and $u' = \sum_{i \in B}g_i(x_i)$.
For each total $r$ of group $A$, let $F_r$ be the list of the pairs $(u, w)$ of the outcomes of $A$ with total $r$, where $w$ is the probability of the outcome given $S_A = r$. Let $B_r$ be the list of the pairs $(u', w')$ of the outcomes of $B$ with total $n - r$, where $w'$ is their probability given $S_B = n - r$. The lists hold only the outcomes that an outcome of the other group can complete into an outcome of $\Omega_t$. The other outcomes of a group are in the tail with every outcome of the other group; let $q_r$ and $q'_r$ be their probabilities, given the totals. By Lemma~\ref{lem:merge}, the two groups are independent given their totals, so
\begin{equation}\label{eq:mitm}
  p = \sum_r \Pr(S_A = r)\Bigl[q_r + \sum_{(u, w) \in F_r} w\Bigl(q'_r + \sum_{(u', w') \in B_r,\ \kappa + u + u' \ge t} w'\Bigr)\Bigr].
\end{equation}
All the terms are positive. We sort each list $B_r$ by $u'$ and keep the cumulative sums of $w'$ from the end. Then the inner sum is the cumulative sum at the position of $t - \kappa - u$ in the sorted list: one search for each outcome of $A$. The outcomes of $A$ are not stored.
All the statistics of Table~\ref{tab:stats} for the multinomial law are also convex. So each group is explored with the loops of Algorithm~\ref{alg:rows}. They prune the outcomes that no outcome of the other group can complete into an outcome of $\Omega_t$ (Lemma~\ref{lem:interval}(a)), and add the probability of the pruned outcomes to $q_r$ or $q'_r$ as binomial tails. For the values of $r$ outside an interval, no outcome is listed and $q_r = 1$; the sum of $\Pr(S_A = r)$ over these values is two binomial tails.

This is the technique of \citet{horowitz1974} for the subset-sum and knapsack problems. It splits the items into two groups, lists the sums of each group, sorts one list, and searches it for each sum of the other list. The technique is general under the name ``meet in the middle'': for example, the attack of \citet{diffie1977} on double encryption uses it, and books on algorithms for programming contests teach it \citep[Section 8.2.4]{halim2013}. In statistics, the earliest use that we found is the split-up algorithm of \citet{vandewiel2001}, for the exact p-values of permutation tests on ranks or scores (in the R package \texttt{coin}, \citealp{hothorn2008}). We come back to it in Section~\ref{sec:mw}. \citet{abraham2020bloom} use it to decode group tests.

\begin{theorem}[Cost of meet in the middle]\label{thm:mitm}
Let $X \sim \Mult(n, \pi)$ with $k \ge 4$ categories, and let $T$ be $X^2$, $G$, $\mathrm{CR}_\lambda$ with $\lambda > -1$, or the probability statistic. Let $p < 1$ be the p-value. In exact arithmetic, meet in the middle, with $\lceil k/2\rceil$ categories in group $A$, and with each new tail computed as $1$ minus the probability of the interval of its loop, returns $p$, and costs
\[
  O\Bigl(\bigl(n\,(1 + \log(1/p))\bigr)^{\lceil k/2\rceil/2}\log n\Bigr)
\]
operations: $O(n^{\lceil k/2\rceil/2}\log n)$ for a fixed $p$. The constant depends only on $k$ and $\pi$ (and $\lambda$).
\end{theorem}
With the stop of the tails of Remark~\ref{rem:delta}, the same bound holds with a constant that depends also on $\delta$, and $p - 2(k-1)\delta \le \hat p \le p$ (Proposition~\ref{prop:mitmgen}(b)). The exponent $\lceil k/2\rceil/2$ is smaller than the exponent $(k-2)/2$ of the last-level bypass from $k = 6$ ($1.5$ against $2$), and equal for $k = 4$ and $k = 5$. Our implementation uses meet in the middle from $k = 5$, where it was faster than the bypass in our measurements, although its bound has one more factor $\log n$.

\subsubsection{Is the exponent optimal?}\label{sec:lower}

The $m$-SUM problem asks if $m$ lists of $N$ integers contain one number from each list with sum $0$. Meet in the middle solves it in $O(N^{\lceil m/2\rceil}\log N)$ operations. The \emph{$m$-SUM hypothesis} of fine-grained complexity \citep{patrascu2010,abboud2013} says that no algorithm does better by a factor $N^{\varepsilon}$. In the form that we use, for integers in $[-N^a, N^a]$: for every $\varepsilon > 0$, no randomized algorithm decides, with an error probability of at most $1/3$, whether $m$ lists of $N$ integers in $[-N^a, N^a]$ contain one number from each list with sum $0$, in $O(N^{\lceil m/2\rceil - \varepsilon})$ operations. The model is a computer with words of $O(\log N)$ bits, which may draw random numbers. The next theorem transfers this hypothesis to p-values.
\begin{theorem}[A conditional lower bound]\label{thm:lower}
Let $k \ge 4$ and $j = \lfloor k/2\rfloor$. Assume the $2j$-SUM hypothesis for integers in $[-N^{2k}, N^{2k}]$. Then, for every $\varepsilon > 0$, no randomized algorithm does the following in $O(n^{j/2 - \varepsilon})$ operations: given $n$, an integer $t$, and functions $g_1, \dots, g_k$ from $\{0, \dots, n\}$ to the integers of $[0, n^{5k}]$, each value computed in $O(1)$ operations, output, with a probability of at least $2/3$, a number within $n^{-k}$ of
\[
  p = \Pr\Bigl(\sum_i g_i(X_i) \ge t\Bigr), \qquad X \sim \Mult\bigl(n, (1/k, \dots, 1/k)\bigr).
\]
This holds also for the inputs with $p \ge 1/2$ and with $\{x : \sum_i g_i(x_i) < t\}$ inside a given ball of radius $k\sqrt n$ around $(n/k, \dots, n/k)$.
\end{theorem}
The proof (Appendix~\ref{app:proofs-lower}) builds, from $2j$ lists, a multinomial test whose p-values at two consecutive thresholds differ if and only if the lists have a solution. For even $k$, $j/2 = \lceil k/2\rceil/2$, and on the inputs of the theorem meet in the middle costs $O(n^{k/4}\log n)$: for general separable statistics, its exponent cannot be improved unless the hypothesis is false. For odd $k$, a factor $n^{1/2}$ is left. The hypothesis for an odd number of lists would close it, but it was refuted in 2026 \citep{chan2026}, as was the hypothesis for $3$SUM \citep{alman2026}. The hypothesis for an even number of lists was still open when we wrote this paper.

The functions $g_i$ of the proof are not convex. For convex terms, the exponent of meet in the middle is not always optimal. For $X^2$ with equal probabilities, $(n/k)X^2 = \sum_i x_i^2 - n^2/k$ is an integer plus a constant, and it takes $O(n)$ values on $\Omega_t$. So the value lists of Section~\ref{sec:manycat} (a dynamic programming that keeps, for each likely value of the cumulative count $S_c$, the list of the values of the partial statistic), have $O(n^{3/2})$ states per category and cost $O(kn^2)$ operations, less than $n^{\lceil k/2\rceil/2}$ from $k = 9$. This is numerically exact, not exact, because the likely values of $S_c$ leave out improbable states. For $k = 5$, the next proposition gives a counterexample for the usual statistics, which have convex terms with a small curvature.
\begin{proposition}[Five categories]\label{prop:five}
Let $X \sim \Mult(n, \pi)$ with $k = 5$ categories and every $\pi_i > 0$. Let $T$ be $X^2$, $G$, $\mathrm{CR}_\lambda$ with $\lambda > -1$, or the probability statistic, let $p$ be the p-value, and let $0 < \varepsilon < 1$. There are constants $\zeta, K > 0$ that depend only on $\pi$ (and $\lambda$) with this property. If $1 + \log(1/p) \le \zeta n$, the block method of Appendix~\ref{app:proofs-five} returns $\hat p$ with $|\hat p - p| \le \varepsilon p$ in at most
\[
  K\bigl(n(1 + \log(1/p))\bigr)^{4/3}\log^2 n\,\bigl(1 + \log(1/\varepsilon)/\log n\bigr)
\]
operations. Operations on numbers are exact, and $\exp$, $\log\Gamma$ and a binomial tail count as one operation each.
\end{proposition}
The method splits the categories into the pair $P = \{1, 2\}$, the middle category $3$, and the pair $Q = \{4, 5\}$. A pair of counts of $P$ and a pair of $Q$ fix the outcome. They interact only through the term of category $3$, a function of $s = x_1 + x_2 + x_4 + x_5$. On each block of about $\rho^{1/3}$ consecutive values of $s$, this term is replaced by its secant. The condition $T \ge t$ then compares a number of the pair of $P$ with a number of the pair of $Q$, as in meet in the middle. The outcomes whose statistic is within the error of the secant from $t$ are then computed exactly. There are $O(\rho^{8/3}\log n)$ of them (Lemma~\ref{lem:band}), and the $\rho^{2/3}$ blocks cost $O(\rho^2)$ each, up to logarithms. We have not implemented the method. For odd $k \ge 7$, the same method costs at least as much as meet in the middle.

The method is numerically exact (Section~\ref{sec:kinds}), with a relative error $\varepsilon$. Its cost grows only as $\log(1/\varepsilon)$. With $\varepsilon = n^{-k}$, the precision of Theorem~\ref{thm:lower}, the last factor is $1 + k$. So, at $k = 5$, the best exponent that we know for the usual statistics is $4/3$, against $3/2$ for meet in the middle, and the lower bound of Theorem~\ref{thm:lower}, with the exponent $1$, is proved only with terms that are not convex. The exponent for convex terms is an open question.

\subsection{Meet in the middle for tables}\label{sec:tables}

We use this method for the contingency tables larger than $2 \times 3$, except $3 \times 3$: $2 \times k$ tables with $k \ge 4$, and $r \times c$ tables. The idea is that of Section~\ref{sec:groups}, with columns in place of categories. By~\eqref{eq:colstat}, the statistic is separable over the columns. By Lemma~\ref{lem:mergetable}, two groups of columns are independent given the vector $R$ of the row totals of the first group. So there are two differences: an outcome of a group is now a \emph{partial table} (some columns of the table), and the key of the join is now the vector $R$, not one number.

\subsubsection{Contingency tables}\label{sec:mitmtables}

\paragraph{Method.} Let group $A$ be the first $j^\star$ columns, and group $B$ the others. For each vector $R$ of partial row totals,
\begin{itemize}[nosep]
  \item the \emph{forward list} $F_R$ holds one pair $(u, w)$ for each partial table of the columns of $A$ with the row totals $R$: $u = \sum_{j \le j^\star}h_j(x_{\cdot j})$ is its part of the statistic, and $w$ is its probability;
  \item the \emph{backward list} $B_R$ holds one pair $(u', w')$ for each partial table of the columns of $B$ with the row totals $n_i - R_i$: $u' = \sum_{j > j^\star}h_j(x_{\cdot j})$, and $w'$ is its probability given $R$.
\end{itemize}
A table is a partial table of $A$ and a partial table of $B$ with the same $R$, and $T = \kappa + u + u'$. So
\begin{equation}\label{eq:join}
  p = \sum_R\ \sum_{(u, w) \in F_R} w \cdot \sum_{(u', w') \in B_R,\ \kappa + u + u' \ge t} w'.
\end{equation}
As in~\eqref{eq:mitm}, the list $B_R$ is sorted, and the inner sum is one search. Here we sum the tail, not its complement, so that a small p-value keeps its relative precision.
Two devices make the lists shorter. First, the partial tables with the same pair $(R, u)$ are stored as one entry: we call them \emph{merged partial tables}. Second, a \emph{pruning bound} adds at once to $p$ the partial tables whose completions are all in the tail, and removes them from the lists. The paragraphs below describe how the lists are made, then the two devices.

\paragraph{How the lists are made.} The forward lists are made column by column. From the partial tables of $j$ columns with the row totals $S^{(j)}$, we list the possible next columns, multiply the probabilities by~\eqref{eq:column}, and add the term $h_{j+1}$ to $u$. Each new list is first collected in a hash table keyed by $u$. It is then sorted with a radix sort on an integer key that rounds $u$ to the precision of the merge (below): at most $8$ passes of $8$ bits, with the same order as a comparison sort. A list of fewer than $64$ pairs uses a comparison sort. The backward lists are made in the same way from the last column. The two directions meet at a column $j^\star$ that is chosen during the run: at each step, the method extends the direction whose next list is shorter.

\paragraph{First device: merged partial tables.} Two partial tables with the same $R$ and the same $u$ become one pair, with the sum of their probabilities, as in the network algorithm of \citet{mehta1983}. This matters when the statistic takes few values. We counted the partial tables per pair at $p$ near $10^{-3}$.
\begin{itemize}[nosep]
  \item \emph{All the row totals equal, and all the column totals equal.} At $N = \MrGrowFourFourN$, for $X^2$, one pair holds on average \MrGrowFourFourTables{} partial tables for a $4 \times 4$ table, and \MrGrowThreeSixTables{} for a $3 \times 6$ table.
  \item \emph{Only the row totals equal}, as in our benchmark (Section~\ref{sec:protocol}). At $N = 192$, one pair holds \MrTablesThreeSixRowsChisq{} partial tables ($X^2$) and \MrTablesThreeSixRowsProb{} (probability statistic) for a $3 \times 6$ table, and \MrTablesFourFourRowsChisq{} ($X^2$) for a $4 \times 4$ table.
  \item \emph{Unequal totals.} For the probability statistic, the merge still matters: \MrTablesFourFourUnequalProb{} partial tables per pair for a $4 \times 4$ table, and \MrTablesThreeSixUnequalProb{} for a $3 \times 6$ table ($N = 192$). For $X^2$, there are at most \MrTablesUnequalChisqMax{} partial tables per pair, and the gain of our method comes from the join.
\end{itemize}

\paragraph{Second device: a pruning bound.} For a partial table with the row totals $R$, let $\ell(R)$ be a lower bound of the statistic $u'$ of the remaining columns, over all their completions. If $\kappa + u + \ell(R) \ge t$, all the completions are in the tail: the probability $w$ is added to $p$ at once, and the partial table leaves the lists. For $X^2$, we start from the smallest value of $u'$ over the real (not only integer) tables with the remaining totals. It is reached at the table of the expected counts given these totals, so it has a closed form. The bound $\ell(R)$ is this value, or a little more, because the counts are integers. For the probability statistic, we use a Lagrange bound. For any real numbers $\lambda_i$ (one per row) and $\mu_l$ (one per remaining column), every completion $v$ has
\[
  \sum_{il}g_{il}(v_{il}) \ge \sum_i\lambda_i(n_i - R_i) + \sum_l\mu_lc_l + \sum_{il}\min_{v'}\bigl(g_{il}(v') - (\lambda_i + \mu_l)v'\bigr),
\]
because the row and column sums of $v$ fix $\sum_{il}(\lambda_i + \mu_l)v_{il}$. We take $e^{\lambda_i} = (n_i - R_i + \frac12)/\sqrt S$ and $e^{\mu_l} = (c_l + \frac12)/\sqrt S$, where $S$ is the total of the remaining columns (Appendix~\ref{app:proofs-dpmitm}).
For the probability statistic, the smallest value of $u'$ is a convex transportation problem: the longest path of the network algorithm. \citet{suzuki2005} solve it exactly, with the primal--dual method. They start from dual values in closed form, from the expected counts, and improve them in at most $rc$ iterations. We keep only the dual value at our closed-form multipliers, with no iteration. By weak duality, it is a valid lower bound, and it costs $O(rc)$ operations per node.

\emph{What the bound brings.} The lower bound $\ell$ is needed for the cost. The proof of Theorem~\ref{thm:dpmitm} uses it to show that a partial table that stays in the lists is a part of a real table within the radius $\rho$ of the expected counts (Appendix~\ref{app:proofs-dpmitm}). Without $\ell$, the lists keep the partial tables whose completions are all in the tail, and the number of transitions between the partial row totals grows as about $N^{2(r-1)}$ in place of $N^{r-1}$. We measured this on $2 \times 6$, $3 \times 4$, $3 \times 6$ and $4 \times 4$ tables: for example, for $3 \times 4$ tables, the fitted exponent of the transitions goes from $\RtExpTransBothThreeFourLo$--$\RtExpTransBothThreeFourHi$ to $\RtExpTransNoLowerThreeFourHi$, and the time is $\RtNoLowerTimeThreeFourLo$ to $\RtNoLowerTimeThreeFourHi$ times larger. We also tried an upper bound $\bar\ell$ of $u'$, to drop the partial tables with no completion in the tail. It brought nothing measurable: without it, on \RtWideUbCases{} cases of \RtWideUbShapes{} shapes from $2 \times 4$ to $5 \times 5$, the time changed by a factor $\RtWideUbRatioLo$ to $\RtWideUbRatioHi$ (median $\RtWideUbRatioMed$), and the p-values did not change. The proof does not use it either. So our implementation does not use it.

\paragraph{Cost.} For $X^2$ and a fixed $p$, the tables of $\Omega_t$ are within a distance $\rho$ of order $\sqrt N$ of the expected counts, and a partial table of $j$ columns has $(r-1)j$ free counts. So there are of order $\rho^{(r-1)j}$ partial tables of $j$ columns. The method always extends the direction whose next list is shorter, so no list is longer than this bound for $j = \lceil c/2\rceil$ columns. The sort and the searches add a factor $\log N$.

For the probability statistic, the threshold $t$ is the probability of one table, $-\log\Pr(X = x^{\mathrm{obs}})$, not the p-value. There are at most $(N + 1)^{rc}$ tables, and those in the tail each have a probability of at most $\Pr(X = x^{\mathrm{obs}})$. So $p \le (N + 1)^{rc}\Pr(X = x^{\mathrm{obs}})$, and $\log(1/\Pr(X = x^{\mathrm{obs}})) \le \log(1/p) + rc\log(N + 1)$. The term $\log N$ of the next theorem comes from this inequality. It needs no condition on the totals.

\begin{theorem}[Cost of meet in the middle for tables]\label{thm:dpmitm}
Let $X$ be an $r \times c$ table with fixed totals, $2 \le r \le c$ and $c \ge 4$. Suppose that each row total and each column total is at least $\gamma N$, for a fixed $\gamma > 0$. Work in exact arithmetic, and run the method of this section, with its lower bound $\ell$, and with each new tail of a hypergeometric draw computed as $1$ minus the probability of the interval of its row. For $X^2$, it computes a p-value $p < 1$ in
\[
  O\Bigl(\bigl(N\,(1 + \log(1/p))\bigr)^{e}\log N\Bigr), \qquad e = (\lfloor (r-1)c/2\rfloor + (c \bmod 2))/2,
\]
operations: $O(N^e\log N)$ for a fixed $p$. For an odd $c$, this needs the join inside the middle column (below).\footnote{An earlier version of this paper gave the cost $O(N^{(r-1)\lceil c/2\rceil/2}\log N)$, with the join between two columns. We are grateful to Lucian Bicsi, who proposed the join inside the middle column and showed that it gives the smaller exponent for an odd $c$ and $r \ge 4$. Our implementation uses the join between two columns, which is faster for practical use cases, as demonstrated above.} With the join between two columns, $e = (r-1)\lceil c/2\rceil/2$: the same for an even $c$ or $r \le 3$, and larger by $(\lfloor r/2\rfloor - 1)/2$ for an odd $c$ and $r \ge 4$. For the probability statistic, the same bounds hold with $\log(1/p) + \log N$ in place of $1 + \log(1/p)$, for any row and column totals. The constants depend only on $r$, $c$ and $\gamma$.
\end{theorem}
For a $2 \times k$ table, this is $O(N^{\lceil k/2\rceil/2}\log N)$, the cost of Theorem~\ref{thm:mitm}. As for Proposition~\ref{prop:t23}, the bound holds also for the tail sums of our implementation, which stop at the relative precision $10^{-18}$ (Lemma~\ref{lem:drawtail}(b)). Without the join, the lists of the last columns would have of order $N^{(r-1)(c-1)/2}$ pairs, one for each table near the expected counts. Appendix~\ref{app:proofs-dpmitm} gives the proof and the conditions on the implementation. Our implementation also gives the $G$-test for tables. The theorem does not cover it: for $r \ge 3$, we have no bound of the radius of $\Omega_t$ for $G$ (Lemma~\ref{lem:pradius}(b) covers $G$ only for $r = 2$), so its cost is measured, not proved.
The operation counts of our implementation follow the theorem with $e = (r-1)\lceil c/2\rceil/2$, in $N$ and in $1 + \log(1/p)$ (Appendix~\ref{app:tables}, Figure~\ref{fig:dpmitm}).

\paragraph{A join inside the middle column.} For an odd $c$, let $m = (c + 1)/2$. The two sides can meet inside column $m$: the forward side fills the columns before $m$ and the first $\lfloor r/2\rfloor$ cells of column $m$, and the backward side fills the other cells. The key of the join is then the vector of the $r$ partial row totals, whose sum is no longer fixed. The backward side does not know the sum of the first cells of column $m$, so its $\lceil r/2\rceil$ cells of this column are all free. So the larger side has $(r-1)(c-1)/2 + \lceil r/2\rceil = \lfloor (r-1)c/2\rfloor + 1$ free counts, against $(r-1)(c+1)/2$ for a join between two columns (Proposition~\ref{prop:dpgen}(c)). For $5 \times 5$ tables, the bound goes from $N^6$ to $N^{5.5}$, up to the factor $\log N$.

We implemented this join and compared it with the join between two columns on $5 \times 5$ and $4 \times 5$ tables (probability statistic, one run at a time). Its entries made grow more slowly, as the theorem says, but the time also counts the entries kept after the merges of the first device. Its join stage has many more states (\JiStates{} times more for $5 \times 5$ tables at $N = \JiFiveN$), so fewer partial tables merge: one entry made in \JiKeptIn{} is kept, against one in \JiKeptBetween{} for the join between two columns. Near the largest $N$ that our implementation reaches in $10$~s (Table~\ref{tab:frontier}), the join inside the middle column was about $2$ times slower (\JiFiveRatio{} times for $5 \times 5$ tables at $N = \JiFiveN$, and \JiFourRatio{} times for $4 \times 5$ tables at $N = \JiFourN$). It also needed more memory: \JiMemIn~GB of lists against \JiMemBetween~GB ($5 \times 5$, $N = \JiFiveN$). It was faster only for $4 \times 5$ tables at $N = \JiCrossN$ (\JiCrossRatio{} times the time), where one p-value takes about \JiCrossSec~s. So our implementation joins between two columns.

\subsubsection{The Mann--Whitney test with few levels}\label{sec:mwfew}

The data are a $2 \times k$ table with fixed totals, and its columns are the $k$ levels. Let $X = (X_1, \dots, X_k)$ be the first row, with the law~\eqref{eq:hyp}. The statistic is the rank sum $W = \sum_js_jX_j$, and the p-value is $\Pr(W \ge w)$ or $\Pr(W \le w)$ (for the two-sided test, twice the smaller one). $W$ is separable, so the method above applies: two groups of levels are listed apart and joined on the total of the first row in the first group.

The only difference is the set that is listed. $W$ is linear in the counts, so the tail $\{W \ge w\}$ is a half-space: the outcomes on one side of a plane. It holds outcomes near the expected counts and outcomes far from them. So $\Omega_t$ is not in a ball, and the statistic does not say which outcomes can be left out. We list only the most probable outcomes, $C = \{x : \Pr(X = x) > e^{-L}\}$. There are at most $\prod_j(c_j + 1)$ outcomes in all, so those outside $C$ have a total probability of at most $\prod_j(c_j + 1)e^{-L}$. We take $L = \sum_j\log(c_j + 1) + 25\log 10$, so that this probability, and so the error (Lemma~\ref{lem:ignore}), is at most $10^{-25}$. The result is numerically exact (Section~\ref{sec:kinds}).

The set $C$ has the role of $\Omega_t$ in Theorem~\ref{thm:dpmitm}. An outcome of probability above $e^{-L}$ is at a distance of order $\sqrt{NL}$ from the expected counts, and $L$ is of order $k\log N$. So $C$ is in a ball of radius $\rho$ with $\rho^2$ of order $N\log N$, in place of $N(1 + \log(1/p))$. This gives the factor $N\log N$ in the next proposition.

\begin{proposition}[Mann--Whitney, few levels]\label{prop:ranklist}
For a $2 \times k$ table with a fixed number $k \ge 3$ of levels and any totals, meet in the middle over the outcomes of probability above $e^{-L}$, with $L = \sum_j\log(c_j + 1) + 25\log 10$, costs
\[
  O\bigl((N\log N)^{\lceil k/2\rceil/2}\log N\bigr)
\]
operations, for every $p$. Its error is at most $10^{-25}$.
\end{proposition}
The cost does not depend on $p$, but it grows fast with $k$, through the exponent $\lceil k/2\rceil/2$ and through $L$. The dynamic programming of Section~\ref{sec:mw} costs $O(N^3)$ for any $k$. So we use meet in the middle for few levels, and the dynamic programming for the others. To choose the limit, we timed both methods on the same \MrChoiceTables{} random tables, with $N$ from $20$ to $2\,400$ and $3$ to $12$ levels. Meet in the middle was faster up to $6$ levels. With this limit, the time of our implementation is on average \MrChoiceMeanSix{} times the time of the faster of the two methods on the same table, and at most \MrChoiceWorstSix{} times (on a table where the faster method takes \MrChoiceWorstSixUs~$\mu$s).

\subsection{Dynamic programming}\label{sec:chain}

\begin{figure}[!htbp]
\centering
\includegraphics[width=0.8\linewidth]{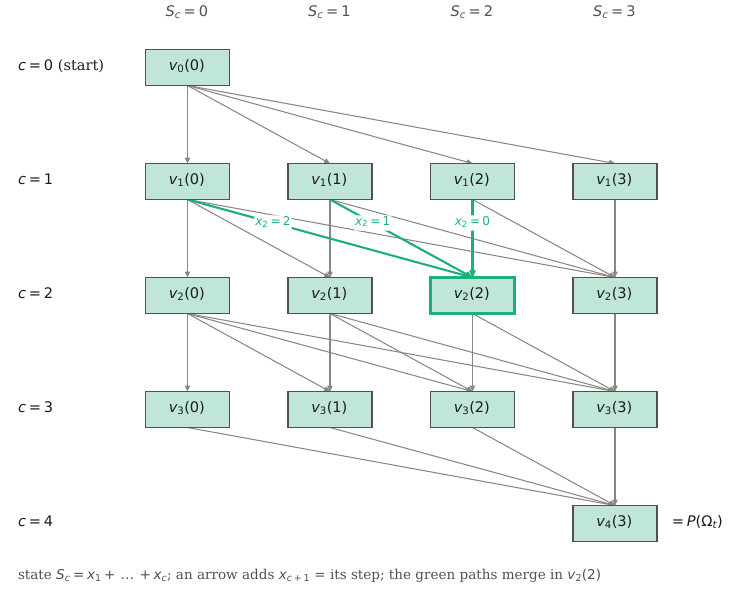}
\caption{Dynamic programming for $k = 4$ and $n = 3$. Level $c$ keeps one box $v_c(s)$ for each state $S_c = x_1 + \dots + x_c = s$. Each arrow adds the next count $x_{c+1}$ and updates the level below; the paths that reach the same state merge (green: the three paths into $v_2(2)$). So the work is one step per arrow, not one per path.}
\label{fig:dp}
\end{figure}

This technique needs a chain statistic (Section~\ref{sec:statistics}). We use it for the tests on ordered categories (KS, Cram\'er--von Mises, Anderson--Darling, Watson), for the Mann--Whitney test with many levels, and for multinomial tests with many categories. It adds the categories one at a time. Given the cumulative count $S_c$, the counts after category $c$ do not depend on how the $S_c$ observations are split between the first $c$ categories (Lemma~\ref{lem:chain} and Figure~\ref{fig:dp}).

The state $\sigma_c$ after category $c$ is a function of the state before and of the next count: $\sigma_c = f_c(\sigma_{c-1}, x_c)$ (Section~\ref{sec:statistics}). Dynamic programming keeps, for each state $\sigma$, the total probability $v_c(\sigma)$ of the partial outcomes $(x_1, \dots, x_c)$ that reach it. One step adds category $c$:
\begin{equation}\label{eq:dp}
  v_c(\sigma') = \sum_{(\sigma,\,x)\,:\,f_c(\sigma, x) = \sigma'} v_{c-1}(\sigma)\,\Pr(X_c = x \mid S_{c-1} = s_\sigma),
\end{equation}
where $s_\sigma$ is the cumulative count of the state $\sigma$, and the law of $X_c$ is that of Lemma~\ref{lem:chain}. Each pair (state, next count) costs one operation. So the cost depends on the number of states, not on the number of partial outcomes. The tests differ by their state:
\begin{itemize}[nosep]
  \item \emph{The cumulative count.} For KS, $D < d$ is a condition on each $S_c$ separately. So the state is $S_c$ alone, with at most $n + 1$ values (Section~\ref{sec:ks}).
  \item \emph{The cumulative count and a partial sum.} For $W^2$, $U^2$ and the separable statistics, $T < t$ is a condition on a sum of terms. So the state is $(S_c, U_c)$, with $U_c$ the partial sum (a pair of sums for $U^2$). For each value of $S_c$, we keep the list of the values of $U_c$: the \emph{value lists}. They leave out only states of very small probability, so their result is numerically exact (Section~\ref{sec:kinds}). This is fast when the lists are short: for integer scores (Section~\ref{sec:mw}), for few categories, and for $X^2$ with equal $\pi_i$ (Section~\ref{sec:manycat}).
\end{itemize}
When the lists are too long, \emph{binning} rounds each term to a grid, and gives certified bounds $p_- \le p \le p_+$ in place of $p$ (Section~\ref{sec:binning}).

\subsubsection{Multinomial tests with many categories}\label{sec:manycat}

For many categories and a large $n$, the last-level bypass and meet in the middle are too slow. For example, a test of Benford's law on the first digits of reported numbers has $k = 9$, and $n$ is often in the thousands; meet in the middle then costs $O(n^{5/2}\log n)$ operations (Theorem~\ref{thm:mitm}). The dynamic programming applies to every separable statistic $T = \kappa + \sum_cg_c(x_c)$, with the state $(S_c, U_c)$ and $U_c = \sum_{l \le c}g_l(x_l)$: the term of category $c$ depends on the count $x_c = S_c - S_{c-1}$. Only the values of $S_c$ within $12$ standard deviations of $n\Pi_c$ are kept; the probability of the others is a binomial tail, which is part of the certified error. Our implementation uses this dynamic programming when the predicted time of meet in the middle is above the time limit, or when meet in the middle does not end in half of the time limit or within its memory budget.

It first runs the value lists. If they end, their result is numerically exact. This is the case when the partial sums take few values. An example is $X^2$ with equal probabilities $\pi_i$: the terms are multiples of $k/n$ up to a constant, so the partial sums below the threshold take $O(n)$ values for each value of $S_c$, and the value lists cost $O(kn^2)$ operations. For $k = 10$, $n = 1000$ and $p$ from $0.5$ to $10^{-6}$, they take at most \DpMultDpSecHi~s, and meet in the middle at least \DpMultMitmSecLo~s. For $X^2$ with equal $\pi_i$, \citet{banic2025} compute the exact law by dynamic programming, with $O(kn^4)$ operations. When a list becomes too long, our implementation gives certified bounds by binning (Section~\ref{sec:binmult}).

\subsubsection{The Kolmogorov--Smirnov test}\label{sec:ks}

\paragraph{Multinomial counts.}
The statistic is $D = \max_c|S_c - n\Pi_c|/n$. So $D < d$ if and only if each cumulative count $S_c$ is in the interval $I_c = \{j : |j - n\Pi_c| < nd\}$. The state is $S_c$, and $v_c(j) = \Pr(S_c = j,\ S_1 \in I_1, \dots, S_c \in I_c)$ follows from
\begin{equation}\label{eq:ks}
  v_c(j) = \mathbf{1}[j \in I_c] \sum_{s \le j} v_{c-1}(s)\, \Pr(X_c = j - s \mid S_{c-1} = s).
\end{equation}
The p-value $\Pr(D \ge d)$ is the probability that some $S_c$ is outside its interval. At each step $c$, we add to $p$ the probability of the steps from a state of $I_{c-1}$ to a value outside $I_c$. This is a sum of positive terms, so a small p-value keeps its relative precision.

Each interval $I_c$ has at most $2nd + 1$ values, and each step goes from a value of $I_{c-1}$ to a value of $I_c$. So the cost is $O(k(nd + 1)^2)$. The inequality of \citet{dvoretzky1956}, with the constant of \citet{massart1990}, holds for any distribution function, and so for ordered categories: $p \le 2e^{-2nd^2}$. So $(nd)^2 \le n\log(2/p)/2$, and the cost is $O(kn(1 + \log(1/p)))$: $O(kn)$ for a fixed $p$. Our implementation skips the steps of probability below $10^{-40}$, and keeps a bound of the probability that they leave out. When this bound is above $10^{-12}p$, it computes the p-value again with a smaller cut (at most twice, down to $10^{-300}$). The cost of the algorithm does not need this cut.

\paragraph{$2 \times k$ tables.}
The table has fixed totals: the row totals are $n_1$ and $n_2$, with $N = n_1 + n_2$, and $C_c = \sum_{j \le c}c_j$ is the total of the first $c$ columns. The cumulative count of the first row, $S_c$, fixes that of the second row, $C_c - S_c$. So
\begin{equation}\label{eq:ks2}
  D = \max_c\Bigl|\frac{S_c}{n_1} - \frac{C_c - S_c}{n_2}\Bigr| = \max_c\frac{N}{n_1n_2}\Bigl|S_c - \frac{n_1C_c}{N}\Bigr|.
\end{equation}
This is the statistic of multinomial counts with other constants: $D < d$ if and only if each $S_c$ is in the interval of half-width $d\,n_1n_2/N$ around its expected value $n_1C_c/N$. So the recursion~\eqref{eq:ks} applies with these intervals, and with the hypergeometric steps of Lemma~\ref{lem:chain}(b).

Each $S_c$ is a hypergeometric count. The inequality of \citet{hoeffding1963} for draws without replacement, at each of the $k$ ends of the categories, and a union bound give $p \le 2ke^{-md^2}$, with $m = n_1n_2/N$. So each interval has $O(\sqrt{m\log(2k/p)})$ values, and the cost is $O(kN(\log k + \log(1/p)))$.

\paragraph{Comparison with existing methods.} \citet{pettitt1977} study the KS statistic for discrete and grouped data, and tabulate its exact law for one case. \citet{gleser1985} computes the exact p-value for a null law with jumps from the order statistics of the observations, as the probability of a rectangle. The R package \texttt{dgof} \citep{arnold2011} implements this method, with of order $n^2$ operations; its documentation advises against it above $30$ observations, because of rounding errors. \texttt{KSgeneral} \citep{dimitrova2020} computes the exact p-value with $O(n^2\log n)$ operations, and R's \texttt{ks.test} computes the exact p-value of a $2 \times k$ table in $O(N^2)$ operations \citep{schroer1995}.

\subsubsection{Cram\'er--von Mises, Anderson--Darling and Watson}\label{sec:cvm}

$W^2 = \sum_c a_c(S_c - n\Pi_c)^2/n$ is a sum along the chain. So the state must also hold the partial sum $U_c = \sum_{l \le c}a_l(S_l - n\Pi_l)^2/n$. For a $2 \times k$ table, $n\Pi_c$ becomes $n_1C_c/N$, as for KS. We write $t$ for the observed value.

\paragraph{Value lists.} At each value $s$ of $S_c$, we keep the list of the distinct values of $U_c$, each with the probability of the partial outcomes that reach it. One step adds the term of category $c + 1$ to each value of each list, and merges the values that become equal. The last step builds no list: the probability of the outcomes with $U_k \ge t$ is a sum over the states of the step before. The lists are short for few categories or moderate $n$. For $p$ near $0.05$ or $0.5$, they take at most \DpCvmMaxMs~ms for a uniform $\pi$ ($k = 5$ with $n = 200$, $k = 4$ with $n = 3000$, and $2 \times k$ tables with $k \le 5$ and two row totals of $500$), and at most \DpCvmLinMaxMs~ms for $\pi_c \propto 1 + c/k$ ($k = 5$ with $n = 200$, $k = 4$ with $n = 3000$). When a list would have too many values, our implementation gives certified bounds by binning (Section~\ref{sec:binning}).

\paragraph{Watson.}
For categories on a circle (months, directions), \citet{choulakian1994} use Watson's $U^2 = (B - A^2)/n$, with $A = \sum_c t_cZ_c$, $B = \sum_c t_cZ_c^2$ and $Z_c = S_c - n\Pi_c$. The weights are the $t_c = (\pi_c + \pi_{c+1})/2$ of Section~\ref{sec:tests}, with $\pi_{k+1} = \pi_1$ on a circle. $U^2$ is not a sum of one term per step, so the state holds both partial sums: $(S_c, A_c, B_c)$. The value lists hold the pairs $(A_c, B_c)$. They are short for small tests: for $k = 6$ and $n = 100$, they take at most \DpWatsonListSecHi~s.
When the lists are too long, our implementation gives certified bounds by binning (Section~\ref{sec:binning}).

\paragraph{Comparison with existing methods.} For the Cram\'er--von Mises, Anderson--Darling and Watson tests on ordered categories, the existing tools give approximate p-values (Section~\ref{sec:tests} and Table~\ref{tab:map}). The limit law of \citet{choulakian1994}, a weighted sum of $\chi^2_1$ laws, has no bound of its error at a given $n$. The R package \texttt{dgof} \citep{arnold2011} gives this limit law, or a Monte Carlo p-value, whose error is random. SciPy's \texttt{cramervonmises\_2samp} compares two lists of observations: it is exact only for $n \le 20$, and it does not condition on the ties, so it is not the exact test of a $2 \times k$ table. Binning itself is known for multinomial tests \citep{rahmann2003,keich2006} (Section~\ref{sec:binmult}). We give the first certified results for these three tests on ordered categories: numerically exact p-values with the value lists, and certified bounds with binning (Section~\ref{sec:binning}).

\subsubsection{The Mann--Whitney test with many levels}\label{sec:mw}

The rank sum $W = \sum_js_jX_j$ is also a sum along the chain. The state after the first $c$ levels is the pair $(j, s)$: $j = S_c$ is the number of observations of the first row in these levels, and $s = \sum_{l \le c}s_lX_l$ is their rank sum. The mid-ranks are multiples of $1/2$ and at most $N$, so $2s$ is an integer between $0$ and $2n_1N$. So many partial outcomes have the same state, and there are at most $(n_1 + 1)(2n_1N + 1)$ states after each level. This is of order $N^3$, and all the steps together cost of order $N^4$ operations, as in R's \texttt{wilcox.test}. We prune the states in two ways.
\begin{itemize}[nosep]
  \item \emph{Decided states.} The first row has $n_1 - j$ observations left for the last $k - c$ levels. Their rank sum is between the sum of the $n_1 - j$ smallest mid-ranks and the sum of the $n_1 - j$ largest mid-ranks of these levels. When all the completions of a state are in the tail, its probability is added to $p$ at once. When none is, the state is removed. This is the rule of the pruning bound of Section~\ref{sec:mitmtables}, with an upper bound in addition.
  \item \emph{Improbable states.} We drop the states and the steps of probability below a threshold $\eta$. This is Lemma~\ref{lem:ignore}: $C$ is the set of the outcomes that pass through no dropped state or step, so the error is at most the dropped probability.
\end{itemize}
The second rule changes the exponent of the cost, not only the constant. The number $j$ has a standard deviation of order $\sqrt N$, and for a given $j$ the rank sum $s$ has a standard deviation of order $N\sqrt N$. So of order $\sqrt N \cdot N\sqrt N = N^2$ states are left after each level, instead of $N^3$, and the cost goes from $N^4$ to $N^3$, times a factor $\log(2/\eta)$.

\begin{proposition}[Mann--Whitney, many levels]\label{prop:rankdp}
Consider a $2 \times k$ table with $k \le N$ levels, any totals, and $n_1$ observations in the first row, and the dynamic programming on the states $(j, s)$ that drops the states and the steps of probability below a threshold $0 < \eta < 1$.
\begin{enumerate}[label=(\alph*),nosep]
  \item It costs $V = O\bigl(N^2L\min(N, \sqrt{kNL})\bigr)$ operations, with $L = \log(2/\eta)$, for every $p$. The error of each tail is at most the dropped probability.
  \item At most $D = k(n_1 + 1)(2n_1N + 1) + (n_1 + 1)(N + k)$ states and steps can be dropped. So, for $0 < \varepsilon < 1$ and $\eta = \varepsilon/D$, the error of each tail is at most $\varepsilon$, and the cost is $O\bigl(N^3\log(N/\varepsilon)\bigr)$: $O(N^3\log N)$ for a fixed $\varepsilon$.
\end{enumerate}
\end{proposition}
In the bound of~(a), $\sqrt{kN}$ is the number of likely values of the next count, summed over the levels. We use $\varepsilon = 10^{-25}$, as for few levels. Then $L = \log(2D/\varepsilon)$ is between $73$ and $95$ for $N$ from $100$ to $10^4$. The minimum in~(a) is $N$ when $N < kL$; for $k = 7$, this holds up to $N$ near $600$, and above, the bound grows as $N^{5/2}$, times $L^{3/2}$. At the time limit, or at the memory limit (an option of the test, $1$~GB by default), our implementation returns certified bounds: the probability of the states already decided to be in the tail, and this probability plus the probability of the states not yet decided and of the dropped states.

\paragraph{What the drop changes, in measurements.} We counted the operations with and without the drop of the improbable states, for $k = 10$ and $k = 30$ levels. Up to $N = 200$, the two counts are equal: no state has a probability below $\eta$. From $N = 200$ to $1\,000$, the count grows as $N^{\MrDpExpDropMidLo}$ to $N^{\MrDpExpDropMidHi}$ with the drop, and as $N^{\MrDpExpNodropMidLo}$ to $N^{\MrDpExpNodropMidHi}$ without it. At $N = 1\,000$, the count with the drop is \MrDropGainLoNthousand{} to \MrDropGainHiNthousand{} times smaller. From $N = 1\,000$ to $3\,000$, the count with the drop grows as $N^{\MrDpExpDropHighLo}$ to $N^{\MrDpExpDropHighHi}$, near the exponent $3$ of Proposition~\ref{prop:rankdp}. So the drop takes effect only from a few hundred observations, and the cost reaches the bound from below (Figure~\ref{fig:dpmitm}).

\paragraph{Comparison with existing methods.} The state $(j, s)$ is that of the network algorithm of \citet{mehta1984} for the Wilcoxon--Mann--Whitney test on ordered categories, which StatXact implements. Its nodes are the levels and the counts of the first row, its paths hold the partial rank sum, and bounds at the nodes decide the paths \citep{cheung1997}: these are our decided states. Earlier, \citet{klotz1966} enumerates the $2 \times k$ tables with the observed totals. The shift algorithm of \citet{streitberg1984}, in \texttt{coin}, is a recursion on the number of observations and their score sum, with of order $N^4$ operations for the mid-ranks. \citet{pagano1983} compute the law of a linear statistic, with ties, from its characteristic function, in polynomial time. The split-up algorithm of \citet{vandewiel2001} computes the law of the partial rank sum for two groups of the scores, and joins the two laws. With our pruning, such a join would change only the constant of the cost, so we do not use it. What is new is the drop of the improbable states, which changes the exponent from $4$ to $3$ for a numerically exact p-value, and the bound of the cost of Proposition~\ref{prop:rankdp}.

\section{Other results}\label{sec:extensions}

Section~\ref{sec:sum} gives one p-value of ordinary size, for a test that is not too large and a null law that is known. This section treats three other cases.
\begin{itemize}[nosep]
  \item \emph{The p-value is very small}: a direct sum of the tail keeps its relative precision (Section~\ref{sec:smallp}).
  \item \emph{The test is too large for an exact p-value}: certified bounds replace it (Section~\ref{sec:bounds}).
  \item \emph{The null law has an unknown parameter}: the p-value is a maximum over this parameter (Section~\ref{sec:unconditional}).
\end{itemize}

\subsection{Small p-values with full relative precision}\label{sec:smallp}

Recall that $\Omega_t = \{x : T(x) < t\}$ is the set of the outcomes that are less extreme than the observation, so that $p = 1 - P(\Omega_t)$. A method that sums the probabilities of $\Omega_t$ computes $p$ as a difference of two numbers near $1$, with an absolute error of a few $10^{-16}$. So the relative error of $p$ is about $10^{-6}$ for $p = 10^{-10}$, and no digit is correct below $p = 10^{-16}$. \texttt{ExactMultinom} has this problem \citep{resin2023}. Such small p-values occur when many tests are made at once. For example, with the correction of Bonferroni for $10^6$ tests at the level $0.05$, each p-value is compared with $5 \times 10^{-8}$, and the strongest effects have p-values far below this threshold.

Each of our algorithms avoids this difference. It sums the probabilities of the tail $\{x : T(x) \ge t\}$ directly, as a sum of positive terms, so its relative error is small at any $p$:
\begin{itemize}[nosep]
  \item the last-level bypass sums the binomial tails of Algorithm~\ref{alg:rows}, and the sums~\eqref{eq:t23} and~\eqref{eq:t33} for $2 \times 3$ and $3 \times 3$ tables;
  \item meet in the middle sums the terms of~\eqref{eq:mitm}, and of the join~\eqref{eq:join} for the larger tables;
  \item the dynamic programming of the KS test sums the probability of the steps that leave the intervals $I_c$ of~\eqref{eq:ks}.
\end{itemize}
For the Mann--Whitney test, the numerically exact algorithms have an absolute error of at most $10^{-25}$ for each tail (Propositions~\ref{prop:ranklist} and~\ref{prop:rankdp}). So their relative error is below $10^{-13}$ for $p \ge 10^{-11}$.

\paragraph{Rounding errors of the updates.} The last-level bypass updates each tail from the tail of the previous row (change~3 of Section~\ref{sec:rows}), and some updates subtract a term. In floating-point arithmetic, each update adds a rounding error. So our implementation keeps a bound of the rounding error of each tail, and sums the tail again from its end when this bound is more than $10^{-13}$ of the tail. With numbers of $16$ digits, this would happen after a few hundred updates, and these new sums would take most of the time. So the updates use pairs of numbers, which have about $32$ digits \citep{dekker1971,joldes2017}. We measured the effect for $n$ from $10^3$ to $10^7$ and $p$ from $0.5$ to $10^{-20}$. The new sums were \MrTailThreeErrTermsPct\% of the terms for $k = 3$ and \MrTailFourErrTermsPct\% for $k = 4$. At $p$ near $10^{-8}$, the time grows as $n^{\MrTailThreeExpUpdate}$ for $k = 3$ and as $n^{\MrTailFourExpUpdate}$ for $k = 4$, as Theorem~\ref{thm:cost} says ($1/2$ and $1$). With a new sum of each tail at each row, it would grow as $n^{\MrTailThreeExpDirect}$ and $n^{\MrTailFourExpDirect}$.

\paragraph{Check.} We compared our multinomial tests with full enumeration in exact integer arithmetic, on \SpSweepCases{} cases: $k = 2$ to $8$ categories; $X^2$, $G$ and the probability statistic; null probabilities near $\pi_c \propto 1 + c/k$, random, or with one very small $\pi_i$; and $p$ down to $\SpSweepMinP$. The relative error of the p-value is at most $\SpSweepErr$. Section~\ref{sec:smallpbench} compares the existing tools at small p-values.

\subsection{Certified bounds for tests that are too large}\label{sec:bounds}

When the exact p-value is too slow, an interval $p_- \le p \le p_+$ that is certain is enough for the decision at a level $\alpha$, as soon as $\alpha$ is not in the interval. The existing exact tools for tables give no interval: \texttt{fisher.test} stops with an error when its workspace is too small, and SPSS returns no exact result at its time limit \citep{spssexact}. We give three kinds of bounds. \emph{Binning} rounds the partial sums of the dynamic programming to a grid: it gives both bounds for the chain statistics, the tests on ordered categories and the multinomial tests with many categories (Sections~\ref{sec:binning} and~\ref{sec:binmult}). It does not work for tables with $r \ge 3$ rows: their state is a vector, so binning has too many states. For tables, the case decides which bound is useful.
\begin{itemize}[nosep]
  \item \emph{$p$ is far below $\alpha$.} Then an upper bound $p_+ < \alpha$ is enough, and it can be much larger than $p$. A \emph{Chernoff bound} gives it at a small cost, for multinomial tests and for tables (Section~\ref{sec:chernoff}). This is the case of most large tests, because with many observations a small effect gives a very small p-value. The same bound helps when only the decision is needed, for many tests at once: for example a screen of many genes with a threshold corrected for multiple tests.
  \item \emph{$p$ is near $\alpha$, or above it.} Then we need both bounds, and they must be close to $p$. A \emph{Fourier method} gives them for tables (Section~\ref{sec:fourier}).
\end{itemize}

\paragraph{Comparison with existing methods.} The mathematical tools are known: rounding to a grid, the inequalities of Chernoff and of Young, the Fourier transform on a lattice, and the polynomials of \citet{vaaler1985}. For multinomial tests, certified bounds were known and implemented. We give the first certified bounds for $r \times c$ tables larger than $2 \times 2$ and for ordered categories: the use of these tools for these tests, with a proof of each bound (Section~\ref{sec:binning} and Appendix~\ref{app:proofs-bounds}), and the implementation. For tables, the interval also includes the rounding errors. Table~\ref{tab:boundsnew} gives the details.

\begin{table}[!htbp]
\centering
\caption{The certified bounds of this paper: the state of the art and our results. ``none'': no existing implementation in the papers and software that we searched (December 2026).}
\label{tab:boundsnew}
\footnotesize
\setlength{\tabcolsep}{4pt}
\renewcommand{\arraystretch}{1.15}
\begin{tabular}{>{\raggedright\arraybackslash}p{2.6cm}>{\raggedright\arraybackslash}p{4.7cm}>{\raggedright\arraybackslash}p{3.3cm}>{\raggedright\arraybackslash}p{4.2cm}}
\toprule
Bound & Existing & Existing implementation & Our contribution \\
\midrule
\multicolumn{4}{l}{\emph{Multinomial tests}} \\
Binning (Sec.~\ref{sec:binmult}) & Grid with dynamic programming \citep{rahmann2003} or a Fourier transform \citep{baglivo1992}; FFT, lower and upper bounds for $G$ \citep{keich2006} & Yes, for $G$: \texttt{bagFFT} \citep{keich2006}; its web page is no longer online & Every separable statistic; only the likely values of $S_c$; FFT steps with a bound of the rounding error \\
Chernoff (Sec.~\ref{sec:chernoff}) & Chernoff's inequality; Poisson form of the law; closed-form bounds for $G$, the same for every $\pi$ \citep{agrawal2020,guo2021} & none & Bound computed for the given $n$ and $\pi$, for every separable statistic \\
\addlinespace
\multicolumn{4}{l}{\emph{Contingency tables}} \\
Chernoff, Young (Sec.~\ref{sec:chernoff}) & The two inequalities; for $2 \times 2$ tables, upper bounds of Fisher's p-value \citep{hamalainen2016} & none for $r \times c$ tables & Use for $r \times c$ tables with fixed totals; windows \\
Fourier method (Sec.~\ref{sec:fourier}) & Characteristic function for tables, and an approximate p-value \citep{dwyer2026}; polynomials of \citet{vaaler1985}; bounds of a law on $\R$ from its characteristic function \citep{prawitz1972} & Only the approximate p-value \citep{dwyer2026} & Lower and upper bounds of the p-value, with all the errors \\
\addlinespace
\multicolumn{4}{l}{\emph{Ordered categories}} \\
Binning (Sec.~\ref{sec:binning}) & The grid, for multinomial tests & none & Bounds for Cram\'er--von Mises, Anderson--Darling and Watson; FFT steps for the first two \\
Inequality for KS & \citet{dvoretzky1956,massart1990} & Not needed (one formula) & none \\
\bottomrule
\end{tabular}
\end{table}

\subsubsection{Binning}\label{sec:binning}

Binning replaces the value lists of the dynamic programming (Section~\ref{sec:chain}) when they are too long. We describe it for the Cram\'er--von Mises and Anderson--Darling statistics of Section~\ref{sec:cvm}, where the term of category $c$ depends only on the cumulative count $S_c$; Section~\ref{sec:binmult} gives the changes for multinomial tests.

\paragraph{The grid.} When a value list would have more than $\nu$ values ($\nu = 2000$ by default; the measurements below use $\nu = 2048$), we round the partial sums to a grid of step $\Delta = t/\nu$. Let
\[
  q_c(j) = \bigl\lfloor a_c(j - n\Pi_c)^2/(n\Delta)\bigr\rfloor
\]
be the term of category $c$ at $S_c = j$, rounded down, in units of $\Delta$. The state is $(S_c, g)$, where $g = q_1(S_1) + \dots + q_c(S_c)$ is the rounded partial sum. The rounding only makes the sum smaller, so an outcome that reaches $g \ge \nu$ is surely in the tail. So $g$ needs only the $\nu$ values $0, \dots, \nu - 1$. Let $v_c(s, g)$ be the probability of the partial outcomes that reach the state $(s, g)$. By Lemma~\ref{lem:chain}, one step is
\begin{equation}\label{eq:bindirect}
  v_c(j, g) = \sum_{s \le j} v_{c-1}\bigl(s,\ g - q_c(j)\bigr)\,\Pr(X_c = j - s \mid S_{c-1} = s), \qquad 0 \le g < \nu.
\end{equation}
The probability of the pairs (state, next count) that reach $g \ge \nu$ is added to the lower bound $p_-$ at once. We drop the states with a probability below $10^{-18}$ and the pairs below $10^{-30}$, and we add their probability to $p_+$ (Lemma~\ref{lem:ignore}). After the last step, the rounding errors of an outcome add up to less than $k - 2$ units of $\Delta$: $W^2$ has $k - 1$ terms, and the rounding of the last term does not change the comparison of $g$ with $\nu$, because both are integers. So an outcome in the tail ends with $g \ge \nu - (k - 2)$, and
\[
  p_+ = p_- + \sum_s\ \sum_{g = \nu - k + 2}^{\nu - 1} v_{k-1}(s, g) + (\text{dropped probability}).
\]
The width $p_+ - p_-$ is about $(k - 2)\,p\log(1/p)/\nu$ (measured within \FbWidthPct\%). Binning starts from the states of the value lists, at the step where a list became too long, and rounds each of their partial sums once. So the steps of the value lists add no width.

\paragraph{Binning with the FFT.} In~\eqref{eq:bindirect}, the factor $\Pr(X_c = j - s \mid S_{c-1} = s)$ depends on $s$, so the sum is not a convolution. A product form of the law removes this dependence. For multinomial counts, let $Y_1, \dots, Y_k$ be independent, with $Y_c \sim \Pois(n\pi_c)$. Then $\Pr(X = x) = \prod_c\Pr(Y_c = x_c)/\Pr(\Pois(n) = n)$. For the first row of a $2 \times k$ table, the same holds with $Y_j \sim \Bin(c_j, n_1/N)$ for column $j$, and the constant $\Pr(\Bin(N, n_1/N) = n_1)$. Let $\tilde v_c(s, g)$ be the probability that $Y_1 + \dots + Y_c = s$ and that the rounded partial sum is $g$. Then
\begin{equation}\label{eq:binfft}
  \tilde v_c(j, g) = \sum_x \tilde v_{c-1}\bigl(j - x,\ g - q_c(j)\bigr)\,\Pr(Y_c = x), \qquad 0 \le g < \nu.
\end{equation}
For each $g$, the sum over $x$ is a convolution in $s$, with the same kernel $\Pr(Y_c = x)$ for every $g$; then row $j$ moves by $q_c(j)$ cells. The fast Fourier transform (FFT) computes each convolution. The two forms give the same probabilities: $v_c(s, g) = \tilde v_c(s, g)\,w_c(s)$, with $w_c(s) = \Pr(Y_{c+1} + \dots + Y_k = n - s)/\Pr(Y_1 + \dots + Y_k = n)$ ($n_1$ in place of $n$ for a $2 \times k$ table). So the bounds are those of the direct sums. The convolution is computed only for the values $j$ with $q_c(j) < \nu$. They form an interval, because the term is convex in $j$. The probability that a state leaves this interval is a binomial or hypergeometric tail (Lemma~\ref{lem:chain}), which goes to $p_-$.

\paragraph{Cost.} The two forms have $k - 1$ steps and the same states: $\nu$ values of $g$ for each likely value of $S_c$. $S_c$ is a binomial or hypergeometric count with a standard deviation of at most $\sqrt n/2$ ($\sqrt{n_1}/2$ for a $2 \times k$ table). So, by Hoeffding's inequality, it is farther than $5\sqrt n$ from $n\Pi_c$ with a probability below $10^{-21}$. Such a state is dropped (its probability is below $10^{-18}$), so at most $10\sqrt n + 1$ values of $S_c$ are left. For the same reason, the next count has $O(\sqrt n)$ likely values. The value lists drop the same states. Table~\ref{tab:bincost} gives the costs. With direct sums, one step adds $O(\sqrt n)$ next counts to each of the $O(\sqrt n)$ values of $S_{c-1}$, and each pair moves a row of at most $\nu$ values of $g$. With the FFT, one step is $\nu$ convolutions of $O(\sqrt n)$ values, and each convolution costs $O(\sqrt n\log n)$ operations.

\begin{table}[!htbp]
\centering
\caption{Cost of binning for the Cram\'er--von Mises and Anderson--Darling tests, with $\nu$ values of the rounded partial sum $g$.}
\label{tab:bincost}
\small
\begin{tabular}{lcccc}
\toprule
Method & Steps & States of one step & One step & All the steps \\
\midrule
Direct sums~\eqref{eq:bindirect} & $k - 1$ & $O(\nu\sqrt n)$ & $O(\nu n)$ & $O(k\nu n)$ \\
FFT~\eqref{eq:binfft} & $k - 1$ & $O(\nu\sqrt n)$ & $O(\nu\sqrt n\log n)$ & $O(k\nu\sqrt n\log n)$ \\
\bottomrule
\end{tabular}
\end{table}

\paragraph{Rounding error of the FFT.} With direct sums, all the numbers are positive or zero, so each value has a small relative rounding error, and our implementation widens the interval by this relative error. The FFT is different. Each value of a convolution is a sum of all the values of the array, with complex factors of modulus~$1$, so the large values and the small values mix. The rounding error has a bound only for the Euclidean norm of the whole result: about $1.6 \times 10^{-15}\log_2 M$ times this norm, for $M$ points \citep[Theorem 24.2]{higham2002}. With the weight of each cell in the p-value and the Cauchy--Schwarz inequality, this gives a bound $E_{\mathrm{FFT}}$ of the error of the p-value. Our implementation subtracts $E_{\mathrm{FFT}}$ from $p_-$ and adds it to $p_+$ (Appendix~\ref{app:impl}).

$E_{\mathrm{FFT}}$ is an absolute error: it depends on the norms of the arrays, not on $p$. It does not become smaller when $\nu$ grows, because the probability is then split between more cells. So the interval of the FFT is never narrower than $2E_{\mathrm{FFT}}$. In our measurements, $E_{\mathrm{FFT}}$ was between $\FbErrMin$ and $\FbErrMax$. For $p$ near $10^{-12}$, the interval of the FFT is wider than $p$, while the interval of the direct sums keeps a width proportional to $p$.

\paragraph{Direct sums or FFT.} The FFT has the smaller exponent of $n$, but a larger constant. It works with complex numbers, on full arrays whose sizes are powers of $2$, while the direct sums visit only the cells with a probability above $10^{-30}$. For the Cram\'er--von Mises test with $k = 10$, a uniform $\pi$, $\nu = 2048$ and $p$ near $0.05$, the direct sums are faster up to $n = \FbCvmDirectUpTo$, and the FFT is faster from $n = \FbCvmFftFrom$ ($\FbCvmSpeedTop$ times faster at $n = \FbCvmNTop$). So our implementation chooses the method for each test, with a trial on a grid of $\nu/16$ values. Both costs are proportional to $\nu$, with constants that depend on the data (Table~\ref{tab:bincost}), so the method with fewer operations on this grid also has fewer operations on the final grid. The trial runs the direct sums on this grid and, if they are slow, the FFT. The final grid uses the FFT if the FFT needed fewer operations and if its error bound is small against the expected width (Appendix~\ref{app:impl} gives the rule). The trial costs about $1/16$ of the final run. It is needed because two quantities are known only after a run: the error bound $E_{\mathrm{FFT}}$, and the cost of the direct sums, which visit only the cells above $10^{-30}$.

\paragraph{Watson.} When the value lists of Watson's test (Section~\ref{sec:cvm}) are too long, $A$ and $B$ are rounded to a grid of two dimensions ($10^7$ cells by default; the measurements below use $10^8$). At the end, a state is surely extreme, surely not extreme, or uncertain, given the largest rounding errors of $A$ and $B$, and this gives certified bounds. Because the grid has two dimensions, its interval is wider than for Cram\'er--von Mises: with $10^8$ cells and $p$ near $0.05$, the width is up to \DpWatsonWidthUnifLargeFive{} for a uniform null at $n = \DpWatsonGridNHi$, in at most \DpWatsonGridSecHi~s, and it is larger for $p$ near $0.5$ (up to \DpWatsonWidthUnifLargeHalf). Watson's test has no FFT steps.

\subsubsection{Binning for multinomial tests with many categories}\label{sec:binmult}

When the value lists of a multinomial test with many categories are too long (Section~\ref{sec:manycat}), our implementation gives certified bounds $p_- \le p \le p_+$ by binning, for every separable statistic $T = \kappa + \sum_cg_c(x_c)$ (Table~\ref{tab:stats}).

\paragraph{The state and the steps.} The state is $(S_c, g)$, as in Section~\ref{sec:binning}, with three changes.
\begin{enumerate}[nosep]
  \item \emph{Terms that are not negative.} Rounding down needs terms that are not negative, and small near the expected counts. Because $\sum_cx_c = n$, we can add $\beta x_c$ to each term, with one constant $\beta$ for all the categories ($\beta = -2$ for $X^2$ and $G$). Let $\mu_c$ be the smallest value of $g_c(x) + \beta x$ on the integers, and $e_c(x) = g_c(x) + \beta x - \mu_c \ge 0$. Then $T \ge t$ if and only if $\sum_ce_c(x_c) \ge t'$, with $t' = t - \kappa + \beta n - \sum_c\mu_c$. For $X^2$, $e_c(x)$ is $(x - n\pi_c)^2/(n\pi_c)$ minus its smallest value on the integers. The grid has the step $\Delta = t'/\nu$, and $q_c(x) = \lfloor e_c(x)/\Delta\rfloor$.
  \item \emph{The term depends on the count $x_c = S_c - S_{c-1}$, not on $S_c$.} So the move of $g$ depends on the pair $(s, j)$. The steps~\eqref{eq:bindirect} and~\eqref{eq:binfft} become
  \begin{align}
    v_c(j, g) &= \sum_{s \le j} v_{c-1}\bigl(s,\ g - q_c(j - s)\bigr)\,\Pr(X_c = j - s \mid S_{c-1} = s), \label{eq:binmultdirect}\\
    \tilde v_c(j, g) &= \sum_x \tilde v_{c-1}\bigl(j - x,\ g - q_c(x)\bigr)\,\Pr(Y_c = x), \qquad Y_c \sim \Pois(n\pi_c). \label{eq:binmultfft}
  \end{align}
  The second step is a convolution in two dimensions, $s$ and $g$. Its kernel has the value $\Pr(Y_c = x)$ at the point $(x, q_c(x))$, and $0$ elsewhere. The FFT computes a cyclic convolution: a value that passes the end of the array comes back at its start. So the array of the FFT has $2\nu$ values of $g$, and no value passes its end.
  \item \emph{Decided states.} As for the Mann--Whitney test (Section~\ref{sec:mw}), a state goes to $p_-$ as soon as all its completions are in the tail: $(j, g)$ with $g\Delta + L_c(n - j) \ge t'$, where $L_c(r)$ is the smallest value of $\sum_{l > c}e_l(x_l)$ over the counts with $\sum_{l > c}x_l = r$. The terms are convex, so one merge of their sorted increments gives $L_c(r)$ for all $r$.
\end{enumerate}
The categories are in increasing order of $\pi_c$, and the term of the last one is not rounded. So the rounding errors add up to less than $k - 1$ units of $\Delta$, and the bounds follow as in Section~\ref{sec:binning}. The probability of the values of $S_c$ that are not kept (Section~\ref{sec:manycat}) goes to $p_+$.

\paragraph{Grids of increasing size.} When a list becomes too long, binning starts again from the first category, with $\nu = 256$. Then it runs larger grids, until $p_+ - p_- \le 10^{-3}p_+$ or until the time limit. The width decreases about as $1/\nu$, so each new grid is the one predicted to reach this width, at least $2$ and at most $16$ times larger than the one before. The result is the intersection of the intervals of all the grids.

\paragraph{Cost.} The steps are those of Table~\ref{tab:bincost}, with one change for the FFT: one step is an FFT in two dimensions, on $O(\sqrt n)$ values of $s$ and $2\nu$ values of $g$. So one step costs $O(\nu\sqrt n\log(n\nu))$ operations. Binning costs $O(k\nu n)$ operations with direct sums, and $O(k\nu\sqrt n\log(n\nu))$ with the FFT. In both costs, the exponent of $n$ does not depend on $k$; for the exact methods, it grows with $k$.

\paragraph{Direct sums or FFT.} Here the FFT has a larger constant than in Section~\ref{sec:binning}: its array has $2\nu$ values of $g$ in place of $\nu$, and it computes FFTs in both dimensions. For Benford's law ($k = 9$, $X^2$) with $\nu = 2048$ and $p$ near $0.05$, the direct sums are faster up to $n = \FbMultDirectUpTo$, and the FFT from $n = \FbMultFftFrom$. The choice follows the rule of Section~\ref{sec:binning}, on the first grid of the refinement ($\nu = 256$): both methods run on this grid, and the larger grids use the FFT if it needed fewer operations and if its error bound is small against the requested width. Here the two runs on the first grid are not lost: their intervals are part of the intersection.

\paragraph{Comparison with existing methods.} Binning is known for multinomial tests. \citet{rahmann2003} rounds the statistic to a grid in a dynamic programming. \citet{baglivo1992} compute the law of the statistic with a Fourier transform. \citet{keich2006} use the FFT for $G$, with a lower and an upper bound of the p-value, in their program \texttt{bagFFT}. We give the first version of binning with three properties together: it applies to every separable statistic, it keeps only the $O(\sqrt n)$ likely values of $S_c$, and its interval includes the rounding error of the FFT.

\paragraph{Binning against Monte Carlo.} For a fixed $k$ and a fixed $p$, the width of binning decreases as $1/\nu$. So a width $\varepsilon$ needs $\nu$ of order $1/\varepsilon$, and the cost of binning grows as $1/\varepsilon$, and as $n$ (direct sums) or $\sqrt n\log n$ (FFT). A Monte Carlo estimate with a standard error $\varepsilon$ needs $p(1-p)/\varepsilon^2$ samples of $O(k)$ operations each. So its cost grows as $1/\varepsilon^2$, and its error is random, not certified. But its cost does not grow with $n$: for a very large $n$, this is an advantage of Monte Carlo. For the Cram\'er--von Mises test with $k = 10$, $n = 500$ and $p$ near $0.05$, binning gives a certified width of $10^{-4}$ in $\FbMcCvmBin$~s. Monte Carlo needs $5 \times 10^6$ samples for a standard error of $10^{-4}$, in $\FbMcCvmMc$~s (NumPy). For Benford's law ($k = 9$, $X^2$) with $n = 1000$ and a width below $10^{-4}$, the two times are $\FbMcBenBin$~s and $\FbMcBenMc$~s.

\subsubsection{Chernoff bounds: \texorpdfstring{$p$}{p} far below \texorpdfstring{$\alpha$}{alpha}}\label{sec:chernoff}

For every $s \ge 0$, the indicator of $T \ge t$ is at most $e^{s(T - t)}$. So
\begin{equation}\label{eq:chernoffgen}
  p = \Pr(T(X) \ge t) \le e^{-st}\,\mathrm{E}\bigl[e^{sT(X)}\bigr].
\end{equation}
Every $s$ gives a valid bound, and we keep the smallest one that we find. The difficulty is the expectation, because the counts are not independent: they have fixed totals. We treat the two null laws apart.

\paragraph{Multinomial tests.} For $G$, closed-form bounds of this type are known; they hold for every $\pi$ \citep{agrawal2020,guo2021}. We compute instead the bound for the given $n$ and $\pi$, and for any separable statistic. A multinomial vector is a vector of independent Poisson counts with a fixed sum. Let $Y_1, \dots, Y_k$ be independent, with $Y_i \sim \Pois(n\pi_i)$, and $S = \sum_iY_i$. Then $X$ has the law of $Y$ given $S = n$, so $p = \Pr(T(Y) \ge t \text{ and } S = n)/\Pr(S = n)$. On the event of the numerator, $1 \le e^{s(T(Y) - t) + u(S - n)}$ for every $s \ge 0$ and every real $u$, because $S - n = 0$ there. The exponent is a sum of one term per category, and the $Y_i$ are independent. So, for a separable statistic $T = \kappa + \sum_ig_i$,
\begin{equation}\label{eq:chernoff}
  p \le \frac{e^{-s(t - \kappa) - un}}{\Pr(\Pois(n) = n)}\prod_{i=1}^k\sum_{y=0}^{n}\Pr(Y_i = y)\,e^{sg_i(y) + uy}.
\end{equation}
One evaluation costs $O(kn)$ operations, for any $k$. For each $s$, Newton steps give the best $u$ (the logarithm of the bound is convex in $(s, u)$), and a search on a logarithmic grid gives $s$. The bound is larger than $p$ by a factor of order $\sqrt n$, the value of $1/\Pr(\Pois(n) = n)$, times the loss of~\eqref{eq:chernoffgen}. So it decides only when $p$ is well below $\alpha$.

\paragraph{Tables.} By~\eqref{eq:rxc}, the expectation is a sum over the tables of a product over the cells. With $\phi_{ij}(x) = e^{sg_{ij}(x)}/x!$,
\begin{equation}\label{eq:mgf}
  \mathrm{E}\bigl[e^{sT}\bigr] = e^{s\kappa}\,\frac{\Phi(s)}{\Phi_0}, \qquad \Phi(s) = \sum_{x}\prod_{ij}\phi_{ij}(x_{ij}), \qquad \Phi_0 = \frac{N!}{\prod_in_i!\prod_jc_j!}.
\end{equation}
We bound $\Phi(s)$ in two steps (proofs in Appendix~\ref{app:proofs-bounds}).
\begin{enumerate}[nosep]
  \item \emph{Windows.} We keep each cell in an interval of values around its mode. The tables with a cell outside its interval have a probability of at most $\varepsilon_G$, a sum of hypergeometric tails, which we add to the bound (Lemma~\ref{lem:ignore}). Without this step, a few tables of tiny probability but of very large $T$ dominate the sum.
  \item \emph{Convolutions.} A table with fixed totals is a set of $r$ rows whose sum is the vector of the column totals. So $\Phi(s)$ is a value of a convolution of $r$ functions, one per row, and Young's inequality bounds it by a product of norms: $\Phi(s) \le \prod_i\|U_i\|_{p_i}$, where $U_i(y) = \prod_j\phi_{ij}(y_j)$ for the vectors $y$ with sum $n_i$, for any exponents $p_i \ge 1$ with $\sum_i1/p_i = r - 1$. We take $1/p_i = \beta/n_i$ for the largest rows and $p_i = 1$ for the others, with $\beta$ given by the condition on the sum. This is the best choice when the rows are near normal vectors. Each norm is a convolution in one dimension of the $c$ sequences $\phi_{ij}$ of the row, each of the length $w$ of a window, of order $\sqrt N$. With direct sums, it costs $O(c^2w^2) = O(c^2N)$ operations, so one value of $s$ costs $O(rc^2N)$ operations.
\end{enumerate}

\subsubsection{A Fourier method: \texorpdfstring{$p$}{p} near \texorpdfstring{$\alpha$}{alpha}, for tables}\label{sec:fourier}

The method computes the characteristic function of $T$, and deduces two bounds of $\Pr(T \ge t)$ from a finite number of its values.
\begin{enumerate}[nosep]
  \item \emph{The characteristic function.} In~\eqref{eq:mgf}, replace $s$ by an imaginary number $i\xi$: $\chi(\xi) = \mathrm{E}[e^{i\xi T}]$ is $e^{i\xi\kappa}\Phi(i\xi)/\Phi_0$. Here we need $\Phi$ itself, not a bound. We take the columns as units: $\Phi$ is a value of a convolution of $c$ functions of the first $r - 1$ row totals, and we compute it with the fast Fourier transform on a periodic lattice. The errors of the period and of the rounding have known bounds \citep[Theorem 24.2]{higham2002}, which we add. \citet{dwyer2026} computes the same function with a recursion over the cells.
  \item \emph{From $\chi$ to the p-value.} We map $T$ to a point of a circle, $Y = (T - T_0)/P \bmod 1$, with $T_0$ and $P$ such that $T$ is in $[T_0, T_0 + P)$ except for a probability that a Chernoff bound makes small. The tail $T \ge t$ is then an arc of the circle. The trigonometric polynomials of \citet{vaaler1985}, of degree $H$, are one above and one below the indicator of an arc, with a difference of order $1/H$. Their expectations are sums of $2H + 1$ values of $\chi$, so they give $p_+$ and $p_-$. This step makes the result certain: \citet{dwyer2026} inverts $\chi$ with a cosine series, which gives an approximate p-value. For a law on $\R$, \citet{prawitz1972} gives bounds of the same type.
\end{enumerate}
The width of the interval is about $P f(t)/(H + 1)$, where $f$ is the density of $T$ near $t$. The lattice has one coordinate for each of the first $r - 1$ row totals. Its period in each coordinate covers a few standard deviations of this total, so the lattice has $n_L$ points, of order $N^{(r-1)/2}$; our implementation allows at most $2^{25}$ points (1~GB), and it takes the rows in place of the columns when this gives a smaller lattice. One value of $\chi$ costs $c$ FFTs of $n_L$ points, $O(cn_L\log n_L)$ operations. So the method costs $O(Hcn_L\log n_L)$ operations, and a width $\varepsilon$ needs $H$ of order $1/\varepsilon$.

\subsubsection{Implementation details}\label{sec:boundsorder}

Every call has a time limit ($60$~s by default). For a table, our implementation does the following.
\begin{enumerate}[nosep]
  \item It runs the exact search for at most $1$~s (or a tenth of the limit, if this is smaller). Most tables end in this time, and need no bound.
  \item Otherwise, it computes Young's bound $p_+$, in at most a tenth of the limit, chooses the lattice of the Fourier method, and starts the exact search again.
  \item The time of this new search depends on $p_+$. If $p_+ < 10^{-10}$, the decision is certain at every usual level, and the search has only $1$~s more. If $p_+ < 10^{-5}$, or if the lattice is too large for the memory, the Fourier method is not used, and the search has all the time that is left. Otherwise, the search keeps back, for the Fourier method, the time of $1\,000$ evaluations of $\chi$ on the lattice (at most $0.8$ of the limit), and it stops when only this time is left.
  \item If the search does not end, the Fourier method uses the time that is left, until the limit or until the width of its interval is at most $2\%$ of $p_+$.
\end{enumerate}
The two bounds hold together, so the result is the largest $p_-$ and the smallest $p_+$.

\subsubsection{Evaluation on synthetic tables}\label{sec:boundseval}

\begin{figure}[!htbp]
\centering
\includegraphics[width=\linewidth]{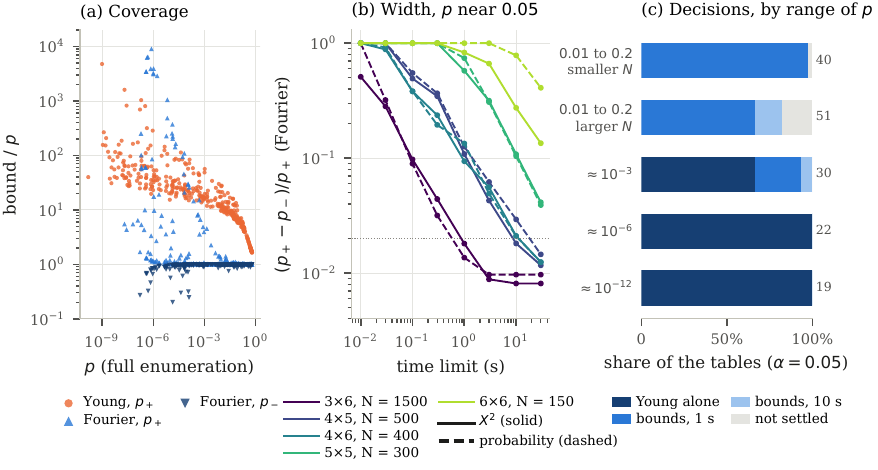}
\caption{Certified bounds of the p-value of $r \times c$ tables. (a) Each bound divided by the p-value of full enumeration, for \TbCovCases{} cases (\TbCovShapes; $X^2$ and the probability statistic), with the options of our implementation. Lower bounds equal to $0$ are not shown. No point is on the wrong side of the line at $1$. (b) Relative width of the Fourier interval against the time limit, for tables for which the exact search does not end in $10$~s, with $p$ near $0.05$. Solid lines: $X^2$; dashed lines: probability statistic; dotted line: $2\%$. (c) Share of the tables where the decision at $\alpha = 0.05$ is settled by Young's bound alone, and by the two bounds with a time limit of $1$~s and of $10$~s. The range of $p$ comes from the exact search, the Fourier interval or the limit law; the number of tables is at the right. Other jobs ran on the machine (load \TbLoadLo{} to \TbLoadHi{} on $16$ cores), so the times are pessimistic.}
\label{fig:tbounds}
\end{figure}

We evaluated the two bounds on synthetic tables, for $X^2$ and for the probability statistic (Figure~\ref{fig:tbounds}). The tables have random totals. Their counts are the expected counts, moved toward an extreme table with the same totals until $p$ is near a target.
\begin{itemize}[nosep]
  \item \emph{Coverage.} On \TbCovCases{} cases (\TbCovShapes; $N$ from $\TbCovNMin$ to $\TbCovNMax$; $p$ from $\TbCovPMin$ to $\TbCovPMax$), we compared each bound with full enumeration. No bound was on the wrong side of $p$. For $p \ge 10^{-3}$, the median width of the Fourier interval was \TbCovFourierMedWidth\% of $p$. Its largest width was $\TbCovFourierMaxWidth$ times $p$, on a small table whose statistic has a large atom near the threshold. For $p < 10^{-3}$, Young's $p_+$ was $\TbCovYoungMinRatio$ to $\TbCovYoungMaxRatio$ times $p$ (median $\TbCovYoungMedRatio$).
  \item \emph{Width against time.} We took tables for which the exact search does not end in $10$~s, with $p$ near $0.05$. After $10$~s, the width of the Fourier interval was \TbWidthTenThreeBySix\% of $p_+$ for a $3 \times 6$ table ($N = \TbWidthNThreeBySix$), \TbWidthTenFourBySix\% for $4 \times 6$ ($N = \TbWidthNFourBySix$), \TbWidthTenFourByFive\% for $4 \times 5$ ($N = \TbWidthNFourByFive$), \TbWidthTenFiveByFive\% for $5 \times 5$ ($N = \TbWidthNFiveByFive$), and \TbWidthTenSixBySix\% for $6 \times 6$ ($N = \TbWidthNSixBySix$). The width falls about as $1/\text{time}$, as $1/(H + 1)$ says. For \TbWidthTooLarge, the lattice would need $\TbWidthTooLargeNeed$ points, more than the limit of $2^{25}$, and only Young's bound is left.
  \item \emph{Decisions at $\alpha = 0.05$.} On \TbDecTables{} tables (\TbDecShapes), Young's bound took \TbDecYoungTimeMed{} (median), and at most \TbDecYoungTimeMax. It settled the decision for every table with $p$ below $\TbDecFarEdge$, and for \TbDecYoungThree\% of the tables with $p$ near $10^{-3}$. For $p$ from $0.01$ to $0.2$, Young's bound settled none. With a limit of $10$~s, the two bounds together settled \TbDecTenNearSmall\% of these decisions for the smaller $N$, and \TbDecTenNearLarge\% for the larger $N$, beyond the largest $N$ that the exact search solves in $10$~s.
\end{itemize}
For some $3 \times 6$ tables with the probability statistic (\TbDecPeriodFail{} of the tables of the decisions), the Fourier method of our implementation returned the interval $[0, 1]$: its bound of the probability outside the period was too large. This interval is valid, but useless.

\subsection{Unconditional tests of a \texorpdfstring{$2 \times 2$}{2 x 2} table}\label{sec:unconditional}

The tests of \citet{barnard1945} and \citet{boschloo1970} do not condition on the column totals of a $2 \times 2$ table. So they are outside the framework of Section~\ref{sec:model}, but the last-level bypass applies to them.

\paragraph{The p-value.} The two rows are independent, $X_1 \sim \Bin(n_1, \theta)$ and $X_2 \sim \Bin(n_2, \theta)$, with the same unknown $\theta$ under $H_0$. The p-value is the largest tail probability over $\theta$:
\begin{equation}\label{eq:barnard}
  p = \max_{0 \le \theta \le 1} P_\theta, \qquad P_\theta = \sum_{x_1, x_2}\Pr(X_1 = x_1)\Pr(X_2 = x_2)\,\mathbf{1}[T(x_1, x_2) \ge T(x^{\mathrm{obs}})].
\end{equation}
Barnard's test uses Wald's statistic $T = (\hat\theta_1 - \hat\theta_2)/\sqrt{\hat\theta(1 - \hat\theta)(1/n_1 + 1/n_2)}$, with the observed proportions $\hat\theta_i = x_i/n_i$ and $\hat\theta = (x_1 + x_2)/(n_1 + n_2)$. A variant uses the separate variances of the two rows. Boschloo's test uses Fisher's p-value as the statistic (small values are extreme).

There are two costs: the sum $P_\theta$ for one value of $\theta$, and the search of the maximum. SciPy sums all the $(n_1 + 1)(n_2 + 1)$ terms, and maximizes with the global optimizer \texttt{shgo} from $32$ points. We change both.

\paragraph{The sum for one value of $\theta$.} For a fixed $x_1$, both statistics are monotone in $x_2$. So the extreme values of $x_2$ are $x_2 \le a(x_1)$, or $x_2 \ge b(x_1)$, or both for the two-sided Barnard test. These intervals do not depend on $\theta$, so we compute them once. Then
\[
  P_\theta = \sum_{x_1 = 0}^{n_1}\Pr(X_1 = x_1)\bigl[\Pr(X_2 \le a(x_1)) + \Pr(X_2 \ge b(x_1))\bigr].
\]
This is a sum of $n_1 + 1$ terms. The distribution function of $X_2$ is computed once for each $\theta$. So one value of $\theta$ costs $O(n_1 + n_2)$ operations, instead of $O(n_1n_2)$.

\paragraph{The maximum over $\theta$.} $P_\theta$ is a polynomial in $\theta$ that can have several local maxima, and narrow ones. We evaluate it on $\max(128, 4\sqrt n)$ uniform points and as many Chebyshev points, where $n = n_1 + n_2$. Then we refine the $12$ best local maxima by golden-section search (for equal row totals and a two-sided test, $P_\theta$ is symmetric, so these are $6$ different ones). So the whole test costs $O(n^{3/2})$ operations. As for SciPy's optimizer, the maximum is not certified: a narrow peak between two points of the grid can be missed.

\paragraph{Which change matters?}
We measured the four combinations of the two sums and of the two optimizers (Table~\ref{tab:ablation}).
\begin{itemize}[nosep]
  \item \emph{The speed comes from the sum.} With SciPy's optimizer in both cases, our sum is \AbSumGainSciOptMid{} times faster at $n = \AbNMid$, and the exponent of $n$ goes from \AbExpSciSci{} to \AbExpOursSci. One value of $\theta$ costs \AbPerThetaSciMid{} with SciPy's sum, and \AbPerThetaOursMid{} with ours.
  \item \emph{The correct maximum comes from the optimizer.} With SciPy's optimizer, both sums give a p-value that is too small in the same \AbMissSciSci{} of \AbCalls{} calls, by up to \AbGapSciSci. With ours, none is. A p-value that is too small is the error that a test must not make. Our optimizer does not make the test faster: it evaluates \AbEvalRatioLo{} to \AbEvalRatioHi{} times more values of $\theta$. The narrow maxima that SciPy misses for large $n$ are near $\theta = 0$ and $\theta = 1$, where the Chebyshev points are dense.
\end{itemize}
Our optimizer is not perfect. On $100$ larger tables for each $n$, it misses no maximum up to $n = \AbLargeNE$, and \AbLargeMissOursF{} of them for $n = \AbLargeNF$, by at most \AbLargeGapOursF. For $n = \AbLargeND$ and above, SciPy's optimizer misses at least \AbLargeMissSciE{} of the $100$, by up to \AbLargeGapSciF.

\begin{table}[!htbp]
\centering
\caption{Barnard's test with the two sums and the two optimizers. Time per p-value: median of $5$ cases of the benchmark. Missed maxima: calls where the p-value is below the true maximum by more than $10^{-8}$, out of \AbCalls{} (\AbTables{} random tables with at most $400$ observations, three alternatives, the two variances of Wald's statistic). SciPy~\AbScipyVersion.}
\label{tab:ablation}
\footnotesize
\setlength{\tabcolsep}{4pt}
\begin{tabular}{llrrrrrr}
\toprule
Sum for one $\theta$ & Maximum over $\theta$ & \multicolumn{3}{c}{Time per p-value} & Exponent & Missed & Largest \\
\cmidrule(lr){3-5}
 & & $n = 256$ & $n = 2\,048$ & $n = 65\,536$ & of $n$ & maxima & gap \\
\midrule
SciPy & SciPy (\texttt{shgo}) & 13~ms & 680~ms & $> 10$~s & $2.2$ & 357 & 0.19 \\
SciPy & ours & 63~ms & 3.7~s & $> 10$~s & $2.0$ & 0 & none \\
ours & SciPy (\texttt{shgo}) & 2.3~ms & 3.6~ms & 18~ms & $1.0$ & 358 & 0.19 \\
ours & ours & 0.42~ms & 2.3~ms & 53~ms & $1.0$ & 0 & none \\
\bottomrule
\end{tabular}

\end{table}

\subsection{Summary: the kind of each result}\label{sec:kindsummary}

Table~\ref{tab:kinds} gives the kind of result (Section~\ref{sec:kinds}) of each algorithm of Sections~\ref{sec:sum} and~\ref{sec:extensions}.

\begin{table}[!htbp]
\centering
\caption{The kind of result of each algorithm. ``Left out'': the outcomes or states that a numerically exact algorithm leaves out because of their probability. Last column: the cost of the same algorithm if it leaves out nothing, for a fixed $p$ (empty when the question does not apply).}
\label{tab:kinds}
\footnotesize
\setlength{\tabcolsep}{3pt}
\renewcommand{\arraystretch}{1.15}
\begin{tabular}{>{\raggedright\arraybackslash}p{5.0cm}>{\raggedright\arraybackslash}p{2.6cm}>{\raggedright\arraybackslash}p{4.6cm}>{\raggedright\arraybackslash}p{2.6cm}}
\toprule
Algorithm (section) & Kind & Left out; error & Cost if nothing is left out \\
\midrule
Last-level bypass: multinomial tests, $2 \times 3$ and $3 \times 3$ tables (\ref{sec:rows}) & Exact & none & \\
Meet in the middle: multinomial tests, tables (\ref{sec:groups}, \ref{sec:mitmtables}) & Exact & none & \\
KS, dynamic programming (\ref{sec:ks}) & Exact & none & \\
Barnard, Boschloo: $P_\theta$ for one $\theta$ (\ref{sec:unconditional}) & Exact & none; the maximum over $\theta$ is a search, not certified & \\
\addlinespace
Mann--Whitney, few levels (\ref{sec:mwfew}) & Numerically exact & Outcomes of probability below $e^{-L}$; $\varepsilon = 10^{-25}$ for each tail & $O(N^{\lceil k/2\rceil}\log N)$ \\
Mann--Whitney, many levels (\ref{sec:mw}) & Numerically exact & States and steps below $\eta = \varepsilon/D$ (Proposition~\ref{prop:rankdp}); $\varepsilon = 10^{-25}$ for each tail & $O(N^4)$ \\
Value lists: multinomial tests, Cram\'er--von Mises, Anderson--Darling, Watson (\ref{sec:manycat}, \ref{sec:cvm}) & Numerically exact & States of probability below $10^{-18}$ (ordered categories) or $10^{-22}$ (multinomial tests); an interval, of width at most $10^{-12}p$ & No bound \\
Probability of any event (\ref{sec:eps}) & Numerically exact & Outcomes of probability below $u$; $\varepsilon$ chosen by the user & $O(n^{k-1})$ \\
Five categories (\ref{sec:lower}; not implemented) & Numerically exact & Relative error $\varepsilon$ & \\
\addlinespace
Binning, with direct sums or the FFT (\ref{sec:binning}, \ref{sec:binmult}) & Certified bounds & Width set by the grid & \\
Chernoff and Young; Fourier method (\ref{sec:chernoff}, \ref{sec:fourier}) & Certified bounds & Width set by the time & \\
\bottomrule
\end{tabular}
\end{table}

\section{Our algorithms are faster than the existing exact tools}\label{sec:fastest}\label{sec:exp}

This section compares our implementation with the exact tool that an analyst uses today for each test, under one protocol. For every test and shape of the benchmark, our implementation is faster than the existing exact tools. It is faster at every $n$ above a few dozen, and for most shapes its time grows more slowly with $n$.

\subsection{Protocol and correctness}\label{sec:protocol}

The existing exact tools are the following.
\begin{itemize}[nosep]
  \item Multinomial tests: \texttt{ExactMultinom}~0.1.3 \citep{resin2023}.
  \item Tables: R's \texttt{fisher.test}, with the smallest workspace from $2 \times 10^5$ to $2 \times 10^9$ that works.
  \item KS: \texttt{KSgeneral} \citep{dimitrova2020}, and the exact option of R's \texttt{ks.test}.
  \item The Mann--Whitney test with ties: the faster of R's \texttt{wilcox.test} and \texttt{coin}~1.4.6 (algorithm \texttt{shift}; \texttt{split-up} was slower in our tests).
  \item Barnard's test: SciPy's \texttt{barnard\_exact}.
\end{itemize} We did not measure the programs of \citet{requena2006} and \citet{suzuki2005}, which their authors report to be faster than the network algorithm.
\begin{itemize}[nosep]
  \item \emph{Cases.} A case is a test, a shape ($k$ categories, or $r \times c$) and a size $n$. The null law has $\pi_c \propto 1 + c/k$ (multinomial tests, KS on multinomial counts), or the rows have equal totals and these column probabilities (tables, KS on $2 \times k$ tables, Mann--Whitney). Of 9 draws under the null, we keep the one with the median statistic, so that $p$ is near $0.5$: a typical test, not an extreme one. Each point of a curve is the median over 3 such cases, and every tool gets the same cases.
  \item \emph{Time.} One call runs in its own process and is stopped after $10$~s. If a call takes more than $0.5$~s, its time is the result; otherwise the call is repeated until the repeats take $0.2$~s, and the result is the median of 3 such means. R tools are timed inside R, so the start of R is not counted, but its call overhead is. One thread on an Apple M4 Max; six runs at the same time. Our tests run with no time limit of their own, and with memory budgets of about $8$~GB in place of their defaults ($1$~GB for the Mann--Whitney test, about $2$~GB for the search of tables), so that the time is their limit, as for the other tools (\texttt{fisher.test} also gets a larger workspace). A result that is not exact or numerically exact counts as a failure.
  \item \emph{Checks of the protocol.} We timed again \PcPoints{} points of multinomial tests and tables, with times from $1$~ms to $5$~s, with one run at a time; other jobs ran on the machine (load \PcLoadLo{} to \PcLoadHi{} on $16$ cores). The times are \PcRatioLo{} to \PcRatioHi{} times the stored times (median \PcRatioMed). For these points, the first call in a new process, after the import or \texttt{library()}, takes \PcColdOursLo{} to \PcColdOursHi{} times the time of the protocol for our implementation, and \PcColdExistingLo{} to \PcColdExistingHi{} times for the existing tools.
\end{itemize}
Table~\ref{tab:correct} compares our tests with full enumeration in exact rational arithmetic, on random small cases. The largest error is below $\CorrectMaxErr$, and the bounds of the Cram\'er--von Mises test always contain the exact value.
On the larger cases of the benchmark, where enumeration is not possible, we compare with the existing tools (Section~\ref{sec:frontier}).

\begin{table}[!htbp]
\centering
\caption{Correctness against full enumeration in exact arithmetic (random small cases).}
\label{tab:correct}
\small
\begin{tabular}{lrl}
\toprule
Test & Cases & Largest absolute error \\
\midrule
Multinomial test, $X^2$ & 40 & $4.4 \times 10^{-16}$ \\
Multinomial test, $G$ & 40 & $4.4 \times 10^{-16}$ \\
Multinomial test, probability & 40 & $5.6 \times 10^{-16}$ \\
$2 \times k$ table ($X^2$ and probability) & 60 & $2.8 \times 10^{-15}$ \\
$r \times c$ table ($X^2$ and probability) & 60 & $5.8 \times 10^{-15}$ \\
KS, multinomial & 40 & $3.9 \times 10^{-16}$ \\
KS, $2 \times k$ table & 30 & $5.3 \times 10^{-16}$ \\
Cram\'er--von Mises & 40 & $2.2 \times 10^{-16}$ \\
Cram\'er--von Mises, grid (bounds) & 40 & value outside the bounds: none; median width $0.022$ \\
Watson & 40 & $2.8 \times 10^{-16}$ \\
Mann--Whitney, ties & 39 & $4.3 \times 10^{-15}$ \\
\bottomrule
\end{tabular}

\end{table}

\subsection{Time against \texorpdfstring{$n$}{n}}\label{sec:scaling}

\begin{figure}[!htbp]
\centering
\includegraphics[width=\linewidth]{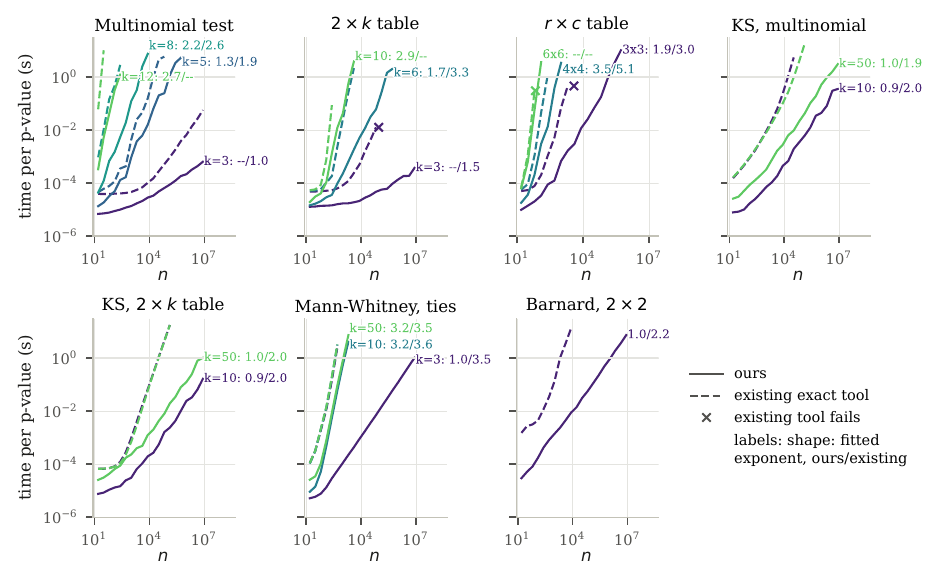}
\caption{Time per p-value against $n$, for a typical observation ($p$ near $0.5$; median over 3 cases). Solid: our implementation; dashed: the existing exact tool. A curve stops at about $10$~s, at $n = 2^{23}$, or where the tool fails.}
\label{fig:scaling}
\end{figure}

Figure~\ref{fig:scaling} shows the time per p-value against $n$ for each test and a few shapes. Our curves are below those of the existing tools, and in most panels less steep. For tables, the network algorithm of \texttt{fisher.test} has no proved cost. So we measured the growth of its time on \FeShapes{} shapes, from $2 \times 3$ to $6 \times 6$, with four values of $N$ per doubling (Appendix~\ref{app:tables}). Its exponent grows with the number $d = (r-1)(c-1)$ of free counts of the table. On the \FeLineShapes{} shapes where \texttt{fisher.test} reaches \FeCellMin{} observations per cell in $10$~s ($d \le \FeLineDhi$), the fitted exponent is near $\FeLineSlope\,d + \FeLineIntercept$ (largest gap \FeLineResMax). We chose this cut of \FeCellMin{} observations per cell after we saw the data, and the line depends on it: a cut at $15$ keeps \FeCutFifteenShapes{} shapes and gives $\FeCutFifteenSlope\,d + \FeCutFifteenIntercept$, with $R^2 = \FeCutFifteenRsq$, and a cut at $8$ keeps \FeCutEightShapes{} shapes and gives $\FeCutEightSlope\,d + \FeCutEightIntercept$, with $R^2 = \FeCutEightRsq$ (against $\FeLineRsq$). For example \FeTwoThree{} for $2 \times 3$ tables, \FeFourFour{} for $4 \times 4$ tables and \FeThreeSix{} for $3 \times 6$ tables. This is more than $d/2$, the exponent of pruned enumeration, and more than the exponent of our bounds ($1/2$ and $3$ for these two shapes). For the larger shapes, the time limit stops \texttt{fisher.test} at \FeSmallCellsLo{} to \FeSmallCellsHi{} observations per cell, and the fitted exponents (\FeSmallExpLo{} to \FeSmallExpHi) describe only the start of the curve.

Appendix~\ref{app:tables} compares the growth of our times and of our operation counts with the bounds of Section~\ref{sec:sum} (Table~\ref{tab:exponents} and Figure~\ref{fig:dpmitm}).

\subsection{Largest \texorpdfstring{$n$}{n} in ten seconds}\label{sec:frontier}

Table~\ref{tab:frontier} (Appendix~\ref{app:tables}) gives, for each test and shape, the largest $n$ that each tool solves in $10$~s, the time a user waits for one test (doubling $n$, then bisection, up to $n = 2^{23}$).
Our implementation solves a larger $n$ than the existing tool for every test and shape (for multinomial tests with $k = 3$ and for $2 \times 2$ tables, both tools reach $2^{23}$). Some searches of the existing tools stopped at an error of the tool, not at the time limit (marks a to c in Table~\ref{tab:frontier}):
\begin{itemize}[nosep]
  \item \texttt{fisher.test} stops with an error for $2 \times 3$ and $2 \times 4$ tables from $N = \FailFexactTwoK$, and for $3 \times 3$ tables from $N = \FailFexactThreeThree$, with every workspace up to $2 \times 10^9$: the key of its hash table is larger than the largest integer (FEXACT error 501). At the largest $N$ that works, it takes at most \FailFexactTwoKTime~s, far below the time limit.
  \item \texttt{fisher.test} also stops with an integer overflow in one or two of the three cases, for $2 \times 20$, $3 \times 10$ and $6 \times 6$ tables, from $N = \FailOverflowTwoTwenty$, $\FailOverflowThreeTen$ and $\FailOverflowSixSix$.
  \item \texttt{ExactMultinom} returns an error for $k \ge \FailExactMultinomK$ at $n = 16$: the exact method ``is not suited for this many outcomes''.
\end{itemize}
For these shapes, the ratio of Table~\ref{tab:frontier} measures where the existing tool fails, not its speed. For the other shapes, the ratio measures the speed. It is largest where our method has a smaller exponent: multinomial tests with many categories, $2 \times k$ tables with few columns, KS ($n$ at least \FrontierKsMin{} times larger), and the Mann--Whitney test with few levels. It is smallest, a factor of \FrontierSmallMin{} to \FrontierSmallMax, for $r \times c$ tables with $rc \ge 16$, for $2 \times k$ tables with $k \ge 12$, and for the Mann--Whitney test with $7$ levels or more. The gain in time is larger than the gain in $n$. At the largest $N$ that \texttt{fisher.test} (the network algorithm) solves in $10$~s, our time is \TabTimeLo{} to \TabTimeHi{} times smaller for \TabTimeFast{} of the \TabTimeShapes{} table shapes larger than $2 \times 2$. For the other two, \TabTimeSlowShapes{} tables, \texttt{fisher.test} stops with an integer overflow at a small $N$, where the ratio is \TabTimeSlowRatios.
Where both tools finish, the p-values differ by at most $\SpGofDiffMax$ for multinomial tests, $\SpTtwoDiffMax$ for $2 \times k$ tables and $\SpRxcDiffMax$ for larger tables. Where they differ by more than $10^{-9}$, every exact value that we could compute agrees with our implementation.
\begin{itemize}[nosep]
  \item \emph{Multinomial tests.} \texttt{ExactMultinom} computes $1$ minus a sum. Its probabilities have one common relative error, and this subtraction makes it absolute: the three cases of each $n$ give the same ratio $(p_{\mathrm{ours}} - p_{\mathrm{EM}})/(1 - p_{\mathrm{ours}})$. For $k = 3$ and $n = 2^{17}$, $2^{18}$ and $2^{21}$, we computed the exact p-value in integer arithmetic: the relative error is at most $\SpGofExactOurs$ for our implementation, and up to $\SpGofExactEmHi$ for \texttt{ExactMultinom}.
  \item \emph{Tables.} For $2 \times 3$ tables with $N = \SpTtwoSmallN$, the exact relative error is $\SpTtwoSmallErrOurs$ for our implementation and $\SpTtwoSmallErrFisher$ for \texttt{fisher.test}. For the larger tables, enumeration is not possible. There, \texttt{fisher.test} gives the larger p-value in all the \SpTabWideCases{} cases that differ by more than $5 \times 10^{-8}$. This agrees with its wider margin of the ties ($3.5 \times 10^{-7}$ on the logarithm of the probability, against our $10^{-7}$), but we did not prove that this is the cause.
\end{itemize}

\subsection{Small p-values}\label{sec:smallpbench}

The benchmark above has $p$ near $0.5$. Table~\ref{tab:smallp} compares the two tools at $p$ near $10^{-8}$ and $10^{-20}$, against exact p-values from a full enumeration in integer arithmetic ($\SpOutMin$ to $\SpOutMax$ outcomes). The enumeration limits the sizes, so all the times are below $0.2$~s.
\begin{itemize}[nosep]
  \item \emph{Precision.} Our relative error is at most $\SpOursErrMult$ for multinomial tests and $\SpOursErrTab$ for tables. \texttt{ExactMultinom} computes $1$ minus a sum, and its absolute error is between $\SpEmAbsLo$ and $\SpEmAbsHi$ at every $p$. So its relative error is up to $\SpEmErrEightHi$ at $p$ near $10^{-8}$. At $p$ near $10^{-20}$, no digit is correct, and \SpEmTwentyNeg{} of its $4$ values are negative. \texttt{fisher.test} sums the tail, and its relative error stays below $\SpFisherErr$.
  \item \emph{Time.} From $p$ near $0.05$ to $p$ near $10^{-20}$, $\log(1/p)$ grows \SpLogGrow{} times. Our time grows \SpOursGrowLo{} to \SpOursGrowHi{} times, and that of the existing tool \SpExGrowLo{} to \SpExGrowHi{} times. At $p$ near $10^{-20}$, our implementation is \SpSpeedLo{} to \SpSpeedHi{} times faster.
\end{itemize}

\begin{table}[!htbp]
\centering
\caption{Small p-values: time of one p-value and relative error $|p - p_{\mathrm{exact}}|/p_{\mathrm{exact}}$. The exact value $p_{\mathrm{exact}}$ comes from a full enumeration in exact integer arithmetic ($\SpOutMin$ to $\SpOutMax$ outcomes). $X^2$: Pearson's test of multinomial counts, with null probabilities $a_i/2^m$ near $\pi_c \propto 1 + c/k$; existing tool \texttt{ExactMultinom}~0.1.3. Fisher: Fisher--Freeman--Halton test of a table; existing tool \texttt{fisher.test}. Each p-value is within a factor \SpTargetFactor{} of $10^{-8}$ or $10^{-20}$. ``$p < 0$'': the tool returns a negative value. One call at a time; other jobs ran on the machine (load \SpLoadLo{} to \SpLoadHi{} on $16$ cores).}
\label{tab:smallp}
\footnotesize
\setlength{\tabcolsep}{4pt}
\begin{tabular}{@{}lrrrrrrrrr@{}}
\toprule
 & & \multicolumn{4}{c}{$p$ near $10^{-8}$} & \multicolumn{4}{c}{$p$ near $10^{-20}$} \\
\cmidrule(lr){3-6}\cmidrule(l){7-10}
 & & \multicolumn{2}{c}{Time (ms)} & \multicolumn{2}{c}{Relative error} & \multicolumn{2}{c}{Time (ms)} & \multicolumn{2}{c}{Relative error} \\
\cmidrule(lr){3-4}\cmidrule(lr){5-6}\cmidrule(lr){7-8}\cmidrule(l){9-10}
Test & $n$ & ours & existing & ours & existing & ours & existing & ours & existing \\
\midrule
$X^2$, $k = 3$ & 8\,192 & 0.065 & 0.36 & $5{\cdot}10^{-16}$ & $1{\cdot}10^{-3}$ & 0.098 & 0.76 & $6{\cdot}10^{-16}$ & $1{\cdot}10^{9}$ \\
$X^2$, $k = 4$ & 800 & 0.83 & 3.5 & $1{\cdot}10^{-15}$ & $4{\cdot}10^{-4}$ & 2.2 & 4.2 & $2{\cdot}10^{-15}$ & $p<0$ \\
$X^2$, $k = 5$ & 200 & 3.8 & 24 & $6{\cdot}10^{-16}$ & $1{\cdot}10^{-5}$ & 9.5 & 75 & $1{\cdot}10^{-16}$ & $1{\cdot}10^{7}$ \\
$X^2$, $k = 6$ & 100 & 2.0 & 104 & $5{\cdot}10^{-16}$ & $9{\cdot}10^{-6}$ & 3.3 & 83 & $3{\cdot}10^{-15}$ & $p<0$ \\
\midrule
Fisher, $2 \times 4$ & 2\,000 & 0.86 & 7.5 & $4{\cdot}10^{-13}$ & $4{\cdot}10^{-11}$ & 2.4 & 16 & $3{\cdot}10^{-13}$ & $4{\cdot}10^{-11}$ \\
Fisher, $3 \times 3$ & 600 & 2.2 & 70 & $2{\cdot}10^{-14}$ & $2{\cdot}10^{-11}$ & 6.9 & 142 & $5{\cdot}10^{-15}$ & $2{\cdot}10^{-11}$ \\
Fisher, $3 \times 4$ & 160 & 14 & 128 & $6{\cdot}10^{-14}$ & $1{\cdot}10^{-11}$ & 27 & 154 & $6{\cdot}10^{-14}$ & $3{\cdot}10^{-12}$ \\
\bottomrule
\end{tabular}

\end{table}

\section{Software and data}\label{sec:software}

Our implementation, \texttt{exactcounts} (Python) and \texttt{ExactCounts} (R), has one header-only C++17 library for the two languages; both packages install from the repository below. The same library, compiled to WebAssembly, runs in a web page, \url{https://louisabraham.github.io/exactcounts/}, with no installation. A user enters a table or counts per category, and the page gives the exact p-value of each test that applies to these data, with the statistic, the method and the time. The computation runs in the browser, and the counts are not sent to a server. Every test of Table~\ref{tab:map} returns the statistic and the p-value. Every test has a time limit, \texttt{max\_seconds} ($60$~s by default): if the computation ends in time, the result is exact or numerically exact (Table~\ref{tab:kinds}); otherwise it is a pair of certified bounds, or an error for the tests that have no bounds (KS, Barnard, Boschloo). The Mann--Whitney test also has a memory limit, \texttt{max\_memory\_gb} ($1$~GB by default), with the same rule.
The code, the benchmarks, and the scripts that give every number, table and figure of this paper are in the repository \url{https://github.com/louisabraham/exactcounts}.
Table~\ref{tab:api} lists its public functions, and the section that explains the algorithm of each. Each test has one function, and the names are the same in Python and in R.

\begin{table}[!htbp]
\centering
\caption{The public functions of \texttt{exactcounts}, the same in Python and in R, and the sections that explain their algorithms. Every test has \texttt{max\_seconds} ($60$~s by default): exact or numerically exact if it ends in time, else certified bounds or an error. The option \texttt{method} of \texttt{multinomial\_test}, \texttt{cvm\_test} and \texttt{watson\_test} selects the algorithm; \texttt{"auto"} (the default) chooses it.}
\label{tab:api}
\footnotesize
\setlength{\tabcolsep}{3pt}
\begin{tabular}{>{\raggedright\arraybackslash}p{4.6cm}>{\raggedright\arraybackslash}p{4.0cm}>{\raggedright\arraybackslash}p{6.7cm}}
\toprule
Function & Result & Algorithm (section) \\
\midrule
\multicolumn{3}{l}{\emph{Multinomial tests} ($X^2$, $G$, $\mathrm{CR}_\lambda$, probability)} \\
\texttt{multinomial\_test} & statistic, p-value, bounds & last-level bypass, \texttt{"bypass"} (Sec.~\ref{sec:rows}); meet in the middle, \texttt{"mitm"} (Sec.~\ref{sec:groups}); dynamic programming with value lists, then binning, \texttt{"dp"} (Sec.~\ref{sec:chain}); option \texttt{theta}: a certified upper bound of $p$ (Chernoff), returned if it is below \texttt{theta} (Sec.~\ref{sec:chernoff}) \\
\texttt{multinomial\_statistic} & value of the statistic & Table~\ref{tab:stats} \\
\texttt{multinomial\_cdf}, \texttt{multinomial\_critical\_value} & $P(T < t)$; critical value & same sums as the p-value; for the critical value, secant steps and bisection on $t$ (Sec.~\ref{sec:exact-intro}) \\
\texttt{multinomial\_power} & exact power at an alternative & same sums, with the alternative law (Sec.~\ref{sec:exact-intro} and~\ref{sec:rows}) \\
\texttt{multinomial\_outcomes}, \texttt{multinomial\_expectation} & most probable outcomes; $\mathrm{E}[f(X)]$ to within $\varepsilon$ & listing with a search on the threshold (Sec.~\ref{sec:eps}) \\
\addlinespace
\multicolumn{3}{l}{\emph{Contingency tables}} \\
\texttt{table\_test} & test of an $r \times c$ table (probability, $X^2$ or $G$; one-sided Fisher for $2 \times 2$) & $2 \times 2$: Fisher's formula (one-sided: a hypergeometric tail); $2 \times 3$ and $3 \times 3$: last-level bypass (Sec.~\ref{sec:rows}); other tables: meet in the middle (Sec.~\ref{sec:tables}); at the time limit or the memory budget, certified bounds (Sec.~\ref{sec:bounds}) \\
\addlinespace
\multicolumn{3}{l}{\emph{Ordered categories}} \\
\texttt{ks\_test} & KS test, multinomial counts or $2 \times k$ table & dynamic programming (Sec.~\ref{sec:ks}) \\
\texttt{cvm\_test} & Cram\'er--von Mises or Anderson--Darling & dynamic programming with value lists, then binning (\texttt{"binning"}: from the start) (Sec.~\ref{sec:cvm} and~\ref{sec:binning}) \\
\texttt{watson\_test} & Watson's test for categories on a circle & dynamic programming on $(S_c, A_c, B_c)$: value lists, then binning (\texttt{"binning"}: from the start) (Sec.~\ref{sec:cvm} and~\ref{sec:binning}) \\
\addlinespace
\multicolumn{3}{l}{\emph{$2 \times k$ tables with ordered columns}} \\
\texttt{mann\_whitney\_test} & Mann--Whitney test with ties & meet in the middle for at most $6$ levels (Sec.~\ref{sec:tables}), dynamic programming for more (Sec.~\ref{sec:chain}) \\
\addlinespace
\multicolumn{3}{l}{\emph{Unconditional tests of a $2 \times 2$ table}} \\
\texttt{barnard\_test}, \texttt{boschloo\_test} & Barnard's and Boschloo's tests & last-level bypass for each $\theta$, and a search on $\theta$ (Sec.~\ref{sec:unconditional}) \\
\bottomrule
\end{tabular}
\end{table}

\section*{Use of AI}

We used Claude (Anthropic; mainly the model Claude Opus~5.5), under the direction of the author, for these parts of the work:
\begin{itemize}[nosep]
  \item \emph{Code.} Claude wrote most of the code of \texttt{exactcounts} and of its tests. Table~\ref{tab:correct} compares the results with full enumeration in exact arithmetic.
  \item \emph{Proofs.} Claude wrote proofs, and other instances of Claude checked them, by reasoning and by computer on small cases.
  \item \emph{Experiments.} Claude wrote and ran the benchmarks and the measurements.
  \item \emph{Figures.} Claude wrote the scripts that draw the figures and write the tables from the stored results.
\end{itemize}

\clearpage
\bibliographystyle{plainnat}
\bibliography{refs}

\appendix
\section{Proofs}\label{app:proofs}

\paragraph{Roadmap.}
Table~\ref{tab:roadmap} gives, for each result, the section of its proof and the lemmas that this proof uses.
Sections~\ref{app:proofs-int} to~\ref{app:proofs-mitm} prove the costs of the last-level bypass and of meet in the middle in a general form, from a radius $\rho$ of $\Omega_t$ and from properties of the law (Assumption~A).
Section~\ref{app:proofs-m} is for the multinomial law. Section~\ref{app:proofs-h} is for the first row of a $2 \times k$ table, for the link between $\rho$ and the p-value, and for $2 \times 3$ tables. Section~\ref{app:proofs-dpmitm} is for the larger tables and for the Mann--Whitney test.

\begin{table}[h]
\centering
\caption{The results of the paper and their proofs.}
\label{tab:roadmap}
\small
\begin{tabular}{>{\raggedright}p{0.34\linewidth}>{\raggedright}p{0.10\linewidth}>{\raggedright\arraybackslash}p{0.46\linewidth}}
\toprule
Result & Proof in & The proof uses \\
\midrule
Lemma~\ref{lem:pradius} (radius and p-value) & \ref{app:proofs-h} & Lemmas~\ref{lem:radius}, \ref{lem:hradius}, \ref{lem:bernstein}, \ref{lem:pradiusfull} \\
Lemma~\ref{lem:interval} (intervals) & \ref{app:proofs-int} & convexity of the $g_i$ only \\
Theorem~\ref{thm:cost} (last-level bypass) & \ref{app:proofs-h} & Lemma~\ref{lem:pradius}, Proposition~\ref{prop:costgen} \\
Proposition~\ref{prop:costgen} (its general form) & \ref{app:proofs-cost} & Lemmas~\ref{lem:interval}, \ref{lem:sums}, \ref{lem:walk}, \ref{lem:lattice}, \ref{lem:gallop}, \ref{lem:tailsum} \\
Proposition~\ref{prop:t23} ($2 \times 3$ and $3 \times 3$ tables) & \ref{app:proofs-h}, \ref{app:proofs-dpmitm} & Lemmas~\ref{lem:walk}, \ref{lem:gallop}, \ref{lem:tailsum}; Proposition~\ref{prop:dpgen} \\
Theorem~\ref{thm:mitm} (meet in the middle) & \ref{app:proofs-h} & Lemma~\ref{lem:pradius}, Proposition~\ref{prop:mitmgen} \\
Proposition~\ref{prop:five} (five categories) & \ref{app:proofs-five} & Lemmas~\ref{lem:fivecurv} to~\ref{lem:pass} \\
Theorem~\ref{thm:lower} (lower bound) & \ref{app:proofs-lower} & Lemmas~\ref{lem:conv}, \ref{lem:box}, \ref{lem:embed}; \citet{abboud2013}, \citet{chanhe2020} \\
Theorem~\ref{thm:dpmitm} (tables) & \ref{app:proofs-dpmitm} & Proposition~\ref{prop:dpgen}; Lemmas~\ref{lem:reallattice}--\ref{lem:drawtail} \\
Propositions~\ref{prop:ranklist}, \ref{prop:rankdp} (Mann--Whitney) & \ref{app:proofs-dpmitm} & Lemmas~\ref{lem:ignore}, \ref{lem:hradius}, \ref{lem:reallattice}; Hoeffding's inequality \\
Theorem~\ref{thm:size}, Corollary~\ref{cor:eps} & \ref{app:proofs-m} & Lemma~\ref{lem:radius}, Proposition~\ref{prop:costgen}; \citet{agrawal2020}, \citet{cover2006} \\
Bounds for tables (Section~\ref{sec:bounds}) & \ref{app:proofs-bounds} & Lemmas~\ref{lem:windows} to~\ref{lem:alias}, Theorem~\ref{thm:fourier}; \citet{vaaler1985}, \citet[Theorem 24.2]{higham2002} \\
\bottomrule
\end{tabular}
\end{table}

\paragraph{Notation.}
The appendix uses the notation of the main text, and the following.
\begin{itemize}[nosep]
  \item The categories are numbered $1, \dots, k$, by decreasing $\pi_i$ (multinomial law) or by decreasing $c_i$ ($2 \times k$ tables).
  \item A \emph{row} is the set of the outcomes with the same counts $x_3, \dots, x_k$. In a row, $x_1$ and $x_2$ are free, and $M = x_1 + x_2$.
  \item $m$ is the center of Assumption~A (the expected counts), and $B(\rho) = \{x \in \R^k : \|x - m\| \le \rho\}$.
  \item $\Omega_{k,n} = \{x \in \N_0^k : \sum_i x_i = n\}$ is the set of all the outcomes.
  \item $\Pi_c = \pi_1 + \dots + \pi_c$.
  \item $\Delta g(s) = g(s+1) - g(s)$ is the increment of a function $g$ at $s$.
  \item $\Tmin_c(r) = \min\{\sum_{i \le c} g_i(z_i) : z \in \N_0^c,\ \sum_{i \le c} z_i = r\}$ is the smallest partial statistic of the first $c$ categories with sum $r$.
  \item $\varpi = 3.14159\ldots$, because $\pi$ is the vector of the probabilities.
\end{itemize}

\paragraph{The two laws.} We write (M) and (H) for the two cases of Section~\ref{sec:laws} where $x$ is a vector of $k$ counts.
\begin{itemize}[nosep]
  \item[(M)] $X \sim \Mult(n, \pi)$, with $k$ and $\pi$ fixed. The center is $m = n\pi$.
  \item[(H)] $X$ is the first row of a $2 \times k$ table, with the law~\eqref{eq:hyp}, also written $\Hyp(n, c)$: $c = (c_1, \dots, c_k)$ are the column totals, $N = \sum_i c_i$, and \emph{in this appendix $n$ is the total of the first row} ($n_1$ in the main text). The margins are proportional: $k$ and $\gamma \in (0, 1/2]$ are fixed, $c_i \ge \gamma N$ for every $i$, and $\gamma N \le n \le (1 - \gamma)N$. The center is $m = nc/N$.
\end{itemize}
In both cases, $m \ge 0$ and $\sum_i m_i = n$. So every outcome $x$ lies in $B(\sqrt 2\,n)$, because $\|x - m\|^2 \le \|x\|^2 + \|m\|^2 \le 2n^2$.

\paragraph{Assumption A.} The proofs of Sections~\ref{app:proofs-int} to~\ref{app:proofs-mitm} use only the following properties of the law and of the statistic. Appendix~\ref{app:assA} shows that they hold for (M) and for the first row of every $2 \times k$ table.
\begin{assumptionA}
Fix $k \ge 3$ and $\rho \ge \sqrt n$.
\begin{enumerate}[label=(A\arabic*),nosep]
  \item \emph{Statistic.} $T(x) = \kappa + \sum_i g_i(x_i)$, where each $g_i$ is convex on $\{0, \dots, \bar n_i\}$ and $+\infty$ above $\bar n_i$, for integers $\bar n_i \ge 0$ (the largest possible count of category $i$), and each value $g_i(s)$ costs $O(1)$ operations.
  \item \emph{Laws of the counts.} For $2 \le c \le k$, given $x_{c+1}, \dots, x_k$, with $M = x_1 + \dots + x_c$, the count $x_c$ has a law $Y_{c,M}$ that depends only on $c$ and $M$. We write $Z_M = Y_{2,M}$ for the law of $x_2$ in a row. For each $c$:
  \begin{enumerate}[label=(\roman*),nosep]
    \item each probability $\Pr(Y_{c,M} = s)$ costs $O(1)$ operations;
    \item $\Pr(Y_{c,M+1} \le j) = \Pr(Y_{c,M} \le j) - h_{c,M}(j)\Pr(Y_{c,M} = j)$, with $h_{c,M}(j)$ computed in $O(1)$ operations;
    \item $y \mapsto \log\Pr(Y_{c,M} = y)$ has second differences at most $-4/(M + 2)$ on its support;
    \item $Y_{c,M}$ has a mode within $2$ of $Mm_c/(m_1 + \dots + m_c)$, where $m$ is the center of (A3).
  \end{enumerate}
  \item \emph{Radius.} There is a center $m$ with $0 \le m_i \le \bar n_i$ and $\sum_i m_i = n$ such that $\Omega_t$ is not empty and $\Omega_t \subseteq B(\rho)$.
\end{enumerate}
\end{assumptionA}

\begin{proposition}[General form of Theorem~\ref{thm:cost}]\label{prop:costgen}
Under Assumption~A, in exact arithmetic, run Algorithm~\ref{alg:rows} with the three changes of Section~\ref{sec:rows}.
\begin{enumerate}[label=(\alph*),nosep]
  \item If each new tail is $1$ minus the probability of the interval of its call, the result is $p$, and the cost is $O(\rho^{k-2})$ operations, with a constant that depends only on $k$.
  \item If each new tail is summed from its end and stopped at a relative precision $\delta \in (0, 1)$ as in Lemma~\ref{lem:tailsum}, the cost is $O(\rho^{k-2})$ operations, with a constant that depends only on $k$ and $\delta$, and the result $\hat p$ has $p - 2(k-1)\delta \le \hat p \le p$.
\end{enumerate}
\end{proposition}
\begin{proposition}[General form of Theorem~\ref{thm:mitm}]\label{prop:mitmgen}
Let $k \ge 4$. Under Assumption~A, in exact arithmetic, run meet in the middle with $\lceil k/2\rceil$ categories in group $A$.
\begin{enumerate}[label=(\alph*),nosep]
  \item If each new tail is $1$ minus the probability of the interval of its loop, the result is $p$, and the cost is $O(\rho^{\lceil k/2\rceil}\log\rho)$ operations, with a constant that depends only on $k$.
  \item If each new tail is summed from its end and stopped at a relative precision $\delta \in (0, 1)$, the cost is $O(\rho^{\lceil k/2\rceil}\log\rho)$ operations, with a constant that depends only on $k$ and $\delta$, and the result $\hat p$ has $p - 2(k-1)\delta \le \hat p \le p$.
\end{enumerate}
\end{proposition}

\subsection{Intervals and smallest sums}\label{app:proofs-int}

The proof of part~(a) is an exchange argument: if two outcomes of $\Omega_t$ are on the two sides of a value $s$ of $x_c$, an exchange of one unit moves them toward each other, and one of the two new outcomes is in $\Omega_t$. Part~(b) is the convexity of $T$ along a row.

\begin{proof}[Proof of Lemma~\ref{lem:interval}]
The loop over $x_c$ has the counts $x_{c+1}, \dots, x_k$ fixed.
Each $g_i$ is finite on an interval, so $g_i$ is finite between two points where it is finite.

\emph{(a)} Let $a, b \in \Omega_t$ have the same counts $x_{c+1}, \dots, x_k$, and let $s$ be an integer with $a_c < s < b_c$.
The counts $1, \dots, c$ of $a$ and of $b$ have the same sum, and $a_c < b_c$. So $a_i > b_i$ for some $i < c$.
Let
\[
  a' = a + e_c - e_i, \qquad b' = b - e_c + e_i.
\]
The values of $g_c$ at $a_c, a_c + 1, b_c - 1, b_c$ are finite, because $a_c < b_c$.
The values of $g_i$ at $b_i, b_i + 1, a_i - 1, a_i$ are finite, because $b_i < a_i$.
Then
\[
  T(a') + T(b') - T(a) - T(b) = \bigl(\Delta g_c(a_c) - \Delta g_c(b_c - 1)\bigr) + \bigl(\Delta g_i(b_i) - \Delta g_i(a_i - 1)\bigr) \le 0,
\]
because $a_c \le b_c - 1$, $b_i \le a_i - 1$, and the increments do not decrease.
So $T(a') + T(b') < 2t$, and $a'$ or $b'$ is in $\Omega_t$.
Replace $a$ by $a'$, or $b$ by $b'$.
The new pair is in $\Omega_t$, has the same counts $x_{c+1}, \dots, x_k$, has $a_c \le s \le b_c$, and is closer in $\ell_1$ distance.
Repeat until $a_c = s$ or $b_c = s$.

\emph{(b)} In a row, $T = \text{constant} + g_2(x_2) + g_1(M - x_2)$.
This is a convex function of $x_2$, finite on an interval.
So the values of $x_2$ where it is below $t$ form an interval.
\end{proof}

Lemma~\ref{lem:sums} justifies the greedy computation of $\Tmin_c$.

\begin{lemma}[Smallest sums; \citealp{fox1966}]\label{lem:sums}
\begin{enumerate}[label=(\alph*),nosep]
  \item $\Tmin_c(r)$ is $\sum_{i \le c} g_i(0)$ plus the $r$ smallest values of the lists $\Delta g_i(0), \Delta g_i(1), \dots$, for $i \le c$. So $\Tmin_c$ is convex.
  \item $z$ attains $\Tmin_c(r)$ if and only if $\Delta g_j(z_j - 1) \le \Delta g_i(z_i)$ for all $i \ne j$ with $z_j \ge 1$. From such a $z$, adding one unit where the increment is smallest gives a minimizer for $r + 1$, and removing one unit where the last increment is largest gives a minimizer for $r - 1$.
\end{enumerate}
\end{lemma}
\begin{proof}
\emph{(a)} A vector $z$ takes the first $z_i$ increments of list $i$.
So $\sum_i g_i(z_i)$ is $\sum_i g_i(0)$ plus $r$ increments, and this is at least $\sum_i g_i(0)$ plus the $r$ smallest increments.
Each list is non-decreasing, so the $r$ smallest increments can be taken as a prefix of each list.
Then $\Tmin_c(r + 1) - \Tmin_c(r)$ is the $(r+1)$-th smallest increment, which does not decrease with $r$.

\emph{(b)} The condition says that every increment taken is at most every increment not taken. The two moves keep this true.
\end{proof}

\subsection{Searches, lattice points and ends of the rows}\label{app:proofs-tools}

Lemma~\ref{lem:walk} bounds the searches for the minimizers, Lemma~\ref{lem:lattice} counts the rows, Lemma~\ref{lem:gallop} bounds the moves of the ends of the intervals, and Lemma~\ref{lem:tailsum} bounds the length of a sum of a tail.

\begin{lemma}[Searches from the previous minimizer]\label{lem:walk}
Let $g$ and $F$ be convex functions on the integers with values in $\R \cup \{+\infty\}$, each finite on a non-empty interval. For each integer $M$ such that $\varphi_M(s) = g(s) + F(M - s)$ is finite for some $s$, let $s^\star(M)$ be the smallest minimizer of $\varphi_M$.
\begin{enumerate}[label=(\alph*),nosep]
  \item $s^\star(M) \le s^\star(M + 1) \le s^\star(M) + 1$, so $|s^\star(M') - s^\star(M)| \le |M' - M|$.
  \item A search for $s^\star(M')$ that starts at a point $h$ where $\varphi_{M'}$ is finite, with steps of $1, 2, 4, \dots$ until it passes $s^\star(M')$ and then bisection, evaluates $\varphi_{M'}$ at most $6 + 4\log_2(1 + \delta)$ times, at points within $2\delta + 1$ of $h$, where $\delta = |h - s^\star(M')|$.
\end{enumerate}
\end{lemma}

The proof is by contradiction. If $s^\star(M + 1)$ were below $s^\star(M)$, or above it by $2$ or more, the two conditions of minimality would give an increment of $F$, or of $g$, that decreases.

\begin{proof}
Let $s = s^\star(M)$ and $s' = s^\star(M + 1)$.

\emph{Step 1: $s' \ge s$.}
Suppose that $s' < s$, and let $u = M - s$ and $v = M - s'$, so $u < v$.
Because $s$ is the smallest minimizer of $\varphi_M$, $\varphi_M(s') > \varphi_M(s)$.
Because $s'$ minimizes $\varphi_{M+1}$, $\varphi_{M+1}(s') \le \varphi_{M+1}(s)$.
That is,
\[
  g(s') + F(v) > g(s) + F(u), \qquad g(s') + F(v + 1) \le g(s) + F(u + 1).
\]
The values $g(s)$, $F(u)$, $g(s')$ and $F(v + 1)$ are finite, so $F$ is finite on $[u, v + 1]$.
The difference of the two inequalities gives
\[
  F(v + 1) - F(v) < F(u + 1) - F(u), \qquad u < v.
\]
This is not possible, because the increments of $F$ do not decrease.

\emph{Step 2: $s' \le s + 1$.}
Suppose that $s' \ge s + 2$.
Because $s'$ is the smallest minimizer of $\varphi_{M+1}$ and $s + 1 < s'$, $\varphi_{M+1}(s + 1) > \varphi_{M+1}(s')$.
Because $s$ minimizes $\varphi_M$, $\varphi_M(s) \le \varphi_M(s' - 1)$.
That is,
\[
  g(s + 1) + F(M - s) > g(s') + F(M + 1 - s'), \qquad g(s) + F(M - s) \le g(s' - 1) + F(M + 1 - s').
\]
The values $g(s)$, $g(s')$, $F(M - s)$ and $F(M + 1 - s')$ are finite, so $g$ is finite on $[s, s']$.
The difference gives
\[
  g(s + 1) - g(s) > g(s') - g(s' - 1), \qquad s < s' - 1,
\]
which is not possible.

\emph{Step 3: the bound on $|s^\star(M') - s^\star(M)|$.}
The values of $M$ for which $\varphi_M$ is finite somewhere are the sums of a point where $g$ is finite and a point where $F$ is finite. So they form an interval.
Steps~1 and~2 give the bound for $|M' - M| = 1$, and an induction on $|M' - M|$ gives it for all $M'$. This proves~(a).

\emph{Step 4: the search, part~(b).}
On the interval where $\varphi_{M'}$ is finite, convexity gives: $\varphi_{M'}(v + 1) \ge \varphi_{M'}(v)$ if and only if $v \ge s^\star(M')$.
The search tests this condition, with two evaluations per test:
\begin{itemize}[nosep]
  \item one test at $h$;
  \item at most $1 + \log_2(1 + \delta)$ tests for the steps $1, 2, 4, \dots$, which pass $s^\star(M')$ at a point within $2\delta + 1$ of $h$;
  \item at most $1 + \log_2(1 + \delta)$ tests for the bisection.
\end{itemize}
This gives at most $2\bigl(3 + 2\log_2(1 + \delta)\bigr) = 6 + 4\log_2(1 + \delta)$ evaluations.
\end{proof}

\begin{lemma}[Lattice points]\label{lem:lattice}
Let $A \subseteq \Omega_{k,n} \cap B(\rho)$ and $j \le k-1$.
The outcomes of $A$ take at most $v_j(\rho + \sqrt j/2)^j$ distinct values on any $j$ coordinates, where $v_j$ is the volume of the unit ball in $\R^j$.
\end{lemma}
\begin{proof}
A projection on $j$ coordinates does not increase distances, so the values lie in a ball of radius $\rho$ in $\R^j$.
The unit cubes centered at distinct integer points of this ball do not overlap, and they lie in the ball of radius $\rho + \sqrt j/2$.
\end{proof}

\begin{lemma}[Moving ends]\label{lem:gallop}
Let $\Omega_t \subseteq B(\rho)$. For $0 \le j \le k - 2$, let $N_j$ be the number of distinct values of $(x_k, \dots, x_{k-j+1})$ on $\Omega_t$ ($N_0 = 1$). Let $1 \le j \le k - 2$, and consider the calls of Algorithm~\ref{alg:rows} with $j$ counts fixed, in the order of the recursion. Let $M$ be the number of units left in a call, and $[a, b]$ its interval.
\begin{enumerate}[label=(\alph*),nosep]
  \item From one call to the next, $M$, $a$ and $b$ move by $O(N_j + \rho N_{j-1})$ units in total.
  \item The searches for the ends of all the rows ($j = k - 2$), each from the end of the previous row, evaluate $T$ $O(N_{k-2} + \rho N_{k-3})$ times.
\end{enumerate}
\end{lemma}

The proof uses one geometric fact. In the plane of two consecutive loops, the set of the counts that lead to $\Omega_t$ is convex. So, along one loop, each end of the intervals of the next level goes up and then down, inside an interval of length $2\rho$.

\begin{proof}
Let $c = k - j$, so that the interval of the calls is an interval of values of $x_c$. Fix $(x_{c+2}, \dots, x_k)$. The calls with these counts form a group: they are the values of $x_{c+1}$ in an interval, visited in increasing or in decreasing order. Let $h$ be their number.

\emph{Step 1: inside a group.} $M$ changes by $1$ from one call to the next.
The interval of a call is $\{s : g_c(s) + \Tmin_{c-1}(M - s) < t - T_0\}$. Extend each $g_i$, and $\Tmin_{c-1}$, linearly between the integers, and past the ends of their domain with a finite slope so steep that no other integer point enters the sets below. $\Tmin_{c-1}$ is convex (Lemma~\ref{lem:sums}(a)), so the set of the points $(x_{c+1}, x_c)$ with
\[
  g_{c+1}(x_{c+1}) + g_c(x_c) + \Tmin_{c-1}(M' - x_{c+1} - x_c) < t'
\]
is convex, where $M'$ and $t'$ depend only on the fixed counts. So the upper end $b$ of the call of $x_{c+1}$ is $\lceil U(x_{c+1})\rceil - 1$ for a concave function $U$.
All the ends are coordinates of points of $\Omega_t$, so they lie within $\rho$ of $m_c$.
Along the calls, the upper ends increase and then decrease, or the reverse. So, over consecutive calls, they move by at most $4\rho$ in total. The same holds for the lower ends. So a group moves by $O(h + \rho)$ units.

\emph{Step 2: between groups.} From one group to the next, $M$ changes by at most $2\sqrt k\rho + 1$ (equation~\eqref{eq:Mrange} below), and the ends by at most $2\rho$. There are $N_{j-1}$ groups, and the sum of their $h$ is $N_j$. This gives~(a).

\emph{Step 3: the searches.}
A search that starts at distance $\delta$ from the end evaluates $T$ at most $2 + 2\log_2(1 + \delta) \le 2 + 3\delta$ times. With~(a), this gives~(b).
\end{proof}

\begin{lemma}[Length of a sum of a tail]\label{lem:tailsum}
Let $\tau_0, \tau_1, \dots$ be the consecutive probabilities of a law, from a value at or after its mode outward, and suppose that the second differences of their logarithm are at most $-4/(M + 2)$. Let $r_j = \tau_{j+1}/\tau_j$ and $0 < \delta < 1$. The sum $\tau_0 + \tau_1 + \cdots$, stopped at the first $j \ge 1$ with
\[
  \frac{r}{1 - r}\,\tau_j < \delta\,(\tau_0 + \dots + \tau_j), \qquad r = r_j \text{ or } r = r_{j-1},\ r < 1,
\]
leaves out at most a share $\delta$ of its value, and has at most $3 + \sqrt{(M + 2)(\max(\log(1/\delta), 4) + 0.02)/2}$ terms.
\end{lemma}
\begin{proof}
The ratios $r_j$ decrease. So the terms after $\tau_j$ add up to at most $\tau_j(r + r^2 + \cdots) = \tau_jr/(1 - r)$, which is the first claim.

For the second claim, suppose first that $\delta \le e^{-4}$. (If $\delta > e^{-4}$, the stop rule is weaker than for $\delta = e^{-4}$, so the sum stops at the same $j$ or before, and the bound for $e^{-4}$ holds.) After the mode, $r_0 \le 1$, so $\log r_j \le -4j/(M + 2)$ and $\tau_j \le \tau_0e^{-2j(j-1)/(M+2)}$.
Let $i = j$ if $r = r_j$, and $i = j - 1$ if $r = r_{j-1}$. The ratios before $r$ are at least $r$. So $\tau_l \ge \tau_0r^l$ for $l \le i$, and
\[
  \tau_0 + \dots + \tau_j \ge \tau_0\frac{1 - r^{i+1}}{1 - r}.
\]
So the left side of the stop rule, divided by the sum, is at most $(\tau_j/\tau_0)\,r/(1 - r^{i+1})$. Also
\[
  r^{i+1} \le e^{-4i(i+1)/(M+2)} \le e^{-4j(j-1)/(M+2)}.
\]
When $j(j - 1) \ge \frac{M+2}{2}(\log(1/\delta) + 0.02)$, this is at most $e^{-4}$, because $\log(1/\delta) \ge 4$. So the quotient is at most $e^{-2j(j-1)/(M+2)}/(1 - e^{-4}) \le \delta e^{-0.02}/(1 - e^{-4}) < \delta$, and the sum stops at this $j$ or before.
\end{proof}

The point of the lemma is that the number of terms is $O(\sqrt M)$, with a constant that depends only on the precision $\delta$: about $4.4\sqrt M$ terms for $\delta = 10^{-17}$.

\subsection{Cost of the last-level bypass}\label{app:proofs-cost}

The proof counts the evaluations of the $g_i$, of the tables $\Tmin_c$ and of the probabilities. By (A1) and (A2)(i), each evaluation costs $O(1)$ operations. Step~1 counts the calls with Lemma~\ref{lem:lattice}. Steps~2 to~6 bound the five parts of the cost: the tables $\Tmin_c$, the first points, the loops, the ends of the rows and the tails. Step~7 adds them.

\begin{proof}[Proof of Proposition~\ref{prop:costgen}]
\emph{Step 1: the number of calls.}
The calls of Algorithm~\ref{alg:rows} loop over $x_k$, then $x_{k-1}$, down to $x_3$. The calls with $x_3, \dots, x_k$ fixed are the rows.
Let $N_j$ be as in Lemma~\ref{lem:gallop}.
A call is made only for counts that extend to a point of $\Omega_t$ (Lemma~\ref{lem:interval}(a)).
So there are $N_j$ calls with $j$ counts fixed, $R = N_{k-2}$ rows, and $Q = N_{k-3}$ loops of rows.
By Lemma~\ref{lem:lattice},
\[
  N_j \le v_j(\rho + \sqrt j/2)^j = O(C_k\rho^j),
\]
where $C_k$ depends only on $k$.
For the same reason, in a call that loops over $x_c$, $M = x_1 + \dots + x_c$ for a point $x$ of $\Omega_t \subseteq B(\rho)$. So
\begin{equation}\label{eq:Mrange}
  \bigl|M - (m_1 + \dots + m_c)\bigr| \le \sqrt k\,\rho.
\end{equation}

\emph{Step 2: the tables $\Tmin_c$ cost $O(k^{5/2}\rho)$.}
Let $\hat x$ be a minimizer of $T$ on $\Omega_{k,n}$. Because $\Omega_t$ is not empty, $T(\hat x) < t$, so $\hat x \in \Omega_t \subseteq B(\rho)$.
\begin{itemize}[nosep]
  \item \emph{Start of the walk to $\hat x$.} The walk starts at a point $x^0 \in \Omega_{k,n}$ with $|x^0_i - m_i| < 1$ for every $i$: round each $m_i$ down, and add the missing units, fewer than $k$, to distinct categories where $m_i$ is not an integer. Then $x^0_i \le \bar n_i$, so $T(x^0) < \infty$, and $\|x^0 - \hat x\|_1 < k + \sqrt k\rho$.
  \item \emph{Moves of the walk.} Each move takes one unit from the category whose last increment is largest, and gives it to the category whose next increment is smallest. The walk moves while the first increment is larger than the second.
  \item \emph{Number of moves.} By Lemma~\ref{lem:sums}(b), there is a value $\mu$ such that $\hat x$ takes every increment below $\mu$ and no increment above $\mu$. Call an increment \emph{misplaced} if the current point takes it and it is above $\mu$, or does not take it and it is below $\mu$. There are at most as many misplaced increments as the $\ell_1$ distance from the current point to $\hat x$. Each move removes at least one misplaced increment and creates none: the increment that it gives up is at least $\mu$, and the increment that it takes is at most $\mu$, because otherwise the point would take one increment more, or one less, than $\hat x$. So the walk has fewer than $k + \sqrt k\rho$ moves, of $O(k)$ operations each.
  \item \emph{Extension of the tables.} The restriction of $\hat x$ to the categories $1, \dots, c$ attains $\Tmin_c$ at $\hat x_1 + \dots + \hat x_c$ (Lemma~\ref{lem:sums}(b)). The table of $\Tmin_c$ is extended from there one unit at a time, with $O(k)$ operations per unit (Lemma~\ref{lem:sums}(b)). The searches of Step~3 read $\Tmin_c$ only within $7\sqrt k\rho + 4$ of $m_1 + \dots + m_c$.
\end{itemize}
So the tables cost $O(k^{5/2}\rho)$ operations in all. This is $O(C_k\rho^{k-2})$ for $k \ge 3$.

\emph{Step 3: the first points cost $O(C_k\rho^{k-2})$.}
In a call with $M$ units that loops over $x_c$, the first value is the smallest minimizer $s^\star$ of
\[
  \varphi(s) = g_c(s) + \Tmin_{c-1}(M - s).
\]
In a row, it is the smallest minimizer of $g_2(s) + g_1(M - s)$.
The function $\varphi$ is convex (Lemma~\ref{lem:sums}(a)).
The interval of the call is not empty, so $\varphi(s^\star) < t - T_0$. So $s^\star$ is in this interval, and $s^\star$ and $M - s^\star$ are a count and a partial sum of a point of $\Omega_t$.

The search for $s^\star$ starts at the $s^\star$ of the previous call with the same $c$, moved to the nearest point where $\varphi$ is finite (this does not increase its distance to the new $s^\star$). For the first such call, it starts at the integer nearest to $Mm_c/(m_1 + \dots + m_c)$.
In the order of the recursion, the calls with the same $c$ come in groups, one group per call of the level above. Each group is visited in increasing or in decreasing order. So:
\begin{itemize}[nosep]
  \item in a group, consecutive calls have values of $M$ that differ by $1$;
  \item between two groups, $M$ changes by at most $2\sqrt k\rho + 1$, by~\eqref{eq:Mrange};
  \item for the first call, the start is within $(\sqrt k + 1)\rho + 1$ of $s^\star$: by~\eqref{eq:Mrange}, $Mm_c/(m_1 + \dots + m_c)$ is within $\sqrt k\rho$ of $m_c$, and $s^\star$ is a coordinate of a point of $\Omega_t$, within $\rho$ of $m_c$.
\end{itemize}
So, by Lemma~\ref{lem:walk}, the searches of the calls with $j + 1$ counts fixed evaluate $\varphi$ at most
\[
  10N_{j+1} + N_j\bigl(6 + 4\log_2(2 + 2\sqrt k\rho)\bigr) + 6 + 4\log_2\bigl(2 + (\sqrt k + 1)\rho\bigr)
\]
times. They read $\Tmin_{c-1}$ only at points $M - s$ within $7\sqrt k\rho + 4$ of $m_1 + \dots + m_{c-1}$.
Because $N_j\log\rho = O(C_k\rho^{j+1})$, the searches of all the levels cost $O(C_k\rho^{k-2})$.

\emph{Step 4: the loops cost $O(C_k\rho^{k-2})$.}
A call that loops over $x_c$ evaluates $\varphi$ once for each value of its interval, each of which makes one call below, and at the two values just outside. This gives
\[
  \sum_{j \le k-3}(N_{j+1} + 2N_j) = O(C_k\rho^{k-2})
\]
evaluations. Each value of the interval also costs one probability $\Pr(X_c = s \mid X_{c+1}, \dots, X_k)$.

\emph{Step 5: the ends of the rows cost $O(C_k\rho^{k-2})$.}
By Lemma~\ref{lem:gallop}(b), the searches for the ends $a$ and $b$ cost $O(R + \rho Q) = O(C_k\rho^{k-2})$ evaluations.

\emph{Step 6: the tails.}
A call with $j$ counts fixed and $M$ units left needs two tails of $Y = Y_{c,M}$, with $c = k - j$: $\Pr(Y < a)$ and $\Pr(Y > b)$. Each level keeps its last two tails.
\begin{itemize}[nosep]
  \item \emph{Updates.} When $a$ or $b$ moves by one unit, a tail changes by one term. When $M$ moves by one unit, it changes by one term, by (A2)(ii) read in one direction or the other. Each term follows from the last one by a ratio, in $O(1)$ operations. In case~(a), the level keeps the probability $\Pr(a \le Y \le b)$ of the interval in place of its two tails; it changes by one term when $a$ or $b$ moves, and by two terms when $M$ moves, because it is $\Pr(Y \le b) - \Pr(Y \le a - 1)$. By Lemma~\ref{lem:gallop}(a), the calls with $j$ counts fixed need $O(N_j + \rho N_{j-1}) = O(C_k\rho^j)$ terms, for $1 \le j \le k - 2$. When an update would cost more than a new computation, the new computation costs less than the moves, which are already counted.
  \item \emph{New tails, case (a).} The interval of the call has its values within $\rho$ of $m_c$ (they are coordinates of points of $\Omega_t$), so it has at most $2\rho + 1$ values, and its probability is a sum of $O(\rho)$ terms. The $k - 1$ first new tails cost $O(k\rho)$.
  \item \emph{New tails, case (b).} The first two tails of each level are summed from their end, and stopped at the relative precision $\delta$; the updates keep the absolute error of this cut. The end is within $\rho + 1$ of $m_c$, and by (A2)(iv) and~\eqref{eq:Mrange}, a mode of $Y$ is within $\sqrt k\,\rho + 2$ of $m_c$. So $O(\rho)$ terms come before the mode, and $O\bigl(\sqrt{n\log(1/\delta)}\bigr)$ after it, by (A2)(iii) and Lemma~\ref{lem:tailsum}. With $\rho \ge \sqrt n$, the $2(k - 1)$ first tails cost $O(k\rho\sqrt{\log(1/\delta)})$.
\end{itemize}

\emph{Step 7: total.}
The tables and the new tails cost $O(k^{5/2}\rho)$ and $O(k\rho)$ (case~(a)) or $O(k\rho\sqrt{\log(1/\delta)})$ (case~(b)), and the other parts $O(C_k\rho^{k-2})$. Because $\rho \le \rho^{k-2}$ for $k \ge 3$, the total is $O(\rho^{k-2})$, with a constant that depends only on $k$, and also on $\delta$ in case~(b).

\emph{Step 8: the error.}
In case~(a), every tail is the exact value: the new tails are complements of exact sums, and the updates add or remove exact terms. So the result is $p$. In case~(b), a sum of a tail that is stopped at the share $\delta$ leaves out at most $\delta$ times the tail (Lemma~\ref{lem:tailsum}), so at most $\delta$. An update adds or removes a term of the exact tail, by the identities of (A2)(ii) and of the ratios. So it does not change the error of the tail. So every tail that the algorithm uses is at most its exact value, and at least this value minus $\delta$. The calls of one level have different fixed counts, so the sum of their probabilities $w$ is at most $1$, and each call uses two tails. So the error is at most $2\delta$ per level. There are $k - 1$ levels ($c = k, \dots, 2$), and all the terms are non-negative. This gives $p - 2(k-1)\delta \le \hat p \le p$.
\end{proof}

\subsection{Cost of meet in the middle}\label{app:proofs-mitm}

In short, there are $O(\rho)$ values of the key $r$. For each $r$, the lists have $O(\rho^{a-1})$ and $O(\rho^{b-1})$ entries, and each entry of $A$ costs one search of $O(\log\rho)$.

\begin{proof}[Proof of Proposition~\ref{prop:mitmgen}]
Let $a = |A| = \lceil k/2\rceil$ and $b = k - a$, so $a - 1 \ge b - 1$. For a value $r$ of the key, let $L_A$ and $L_B$ be the lists of the outcomes of $A$ and of $B$.

\emph{Step 1: there are $O(\rho)$ values of $r$.}
If some $x_A$ is listed for $r$, then $(x_A, z_B) \in \Omega_t$ for a minimizer $z_B$ of $T_B$ with sum $n - r$.
So $r$ is the sum of the counts of $A$ of a point of $B(\rho)$, and $r$ lies within $\sqrt a\,\rho$ of $\sum_{i \in A}m_i$.

\emph{Step 2: the lengths of the lists.}
For a given $r$, each listed $x_A$ is the restriction to $A$ of a point of $\Omega_t \subseteq B(\rho)$ whose counts of $A$ sum to $r$.
So $x_A$ is determined by $a - 1$ coordinates of this point, and Lemma~\ref{lem:lattice} gives $|L_A| = O(\rho^{a-1})$.
In the same way, $|L_B| = O(\rho^{b-1})$.

\emph{Step 3: the cost for one $r$.}
The loops that list the outcomes visit:
\begin{itemize}[nosep]
  \item the values that lead to at least one listed outcome;
  \item two more values per loop;
  \item the points of the searches for the first values: $O(1)$ evaluations each, plus $O(\log\rho)$ at the first call of each loop, by Lemma~\ref{lem:walk}, as in Step~3 of the proof of Proposition~\ref{prop:costgen}.
\end{itemize}
For one $r$ there are $O(\rho^{a-2})$ loops, one per listed prefix (Lemma~\ref{lem:lattice}).
So, for one $r$, the listing costs $O(|L_A| + |L_B| + \rho^{a-2}\log\rho)$, the sort of $L_B$ costs at most $O(|L_B|\log\rho)$, and each of the $|L_A|$ searches costs at most $O(\log\rho)$.
Each listed outcome gets its probability from its prefix with one factor, in $O(1)$ operations, by (A2)(i).

\emph{Step 3b: the tails.} Each call of the listing adds the probability of the outcomes that it prunes: two tails of the law of its count given the counts already fixed, as in Algorithm~\ref{alg:rows}. For group $B$, these are the laws of the counts of $B$ given $S_B$; for (M) and (H), they have the properties (A2)(i)--(iv), with sums over the categories of $B$ (Appendix~\ref{app:assA}). Each level keeps its last two tails, from one call to the next and from one value of $r$ to the next. The proof of Lemma~\ref{lem:gallop}(a) applies to the calls of a level over all the values of $r$, with $r$ as one more fixed count. So the updates cost $O(\rho^{j+1})$ terms at the level with $j$ counts of the group fixed, $O(\rho^{a-1})$ in all, and the new tails cost $O(k\rho)$ in case~(a) and $O(k\rho\sqrt{\log(1/\delta)})$ in case~(b), as in Step~6 of the proof of Proposition~\ref{prop:costgen}. The values of $r$ with no listed outcome are outside an interval, and their probability is two tails of $S_A$.

\emph{Step 4: total.}
Steps~1 to~3 give $O(\rho \cdot \rho^{a-1}\log\rho) = O(\rho^{a}\log\rho)$.
The tables of the $g_i$ and of the smallest sums $\Tmin_c$ of each group add $O(k^2 n)$.
This is $O(\rho^2) \le O(\rho^a)$ for $k \ge 4$, because $\rho \ge \sqrt n$.

\emph{Step 5: the error.} In case~(a), the result is $p$, as in Step~8 of the proof of Proposition~\ref{prop:costgen}. In case~(b), as in that step, each tail has an error between $0$ and $\delta$, and the calls of one level have a total weight of at most $1$. The tails of group $B$ go into $q'_r$, which is multiplied by the weights of the outcomes of $A$ and by $\Pr(S_A = r)$; these weights also sum to at most $1$. The levels are the $a - 1$ loops of $A$, the $b - 1$ loops of $B$ and the key $r$: $k - 1$ in all. This gives $p - 2(k-1)\delta \le \hat p \le p$.
\end{proof}

\subsection{Law (M): radius, minimizers and most probable sets}\label{app:proofs-m}

Lemma~\ref{lem:radius} gives the radius under (M) (it is used for Lemma~\ref{lem:pradius}), and Lemma~\ref{lem:guess} locates the minimizers (its proof is the model of that of Lemma~\ref{lem:hguess}).

\begin{lemma}[Radius]\label{lem:radius}
Let $x \ge 0$ be a real vector with $\sum_i x_i = n$, and $t > 0$.
\begin{enumerate}[label=(\alph*),nosep]
  \item If $X^2(x) < t$ or $G(x) < t$, then $\|x - n\pi\| < \sqrt{tn}$.
  \item If $\mathrm{CR}_\lambda(x) < t$, with $\mathrm{CR}_\lambda$ the Cressie--Read statistic of Table~\ref{tab:stats} and $\lambda > -1$, and $n\pi_{\min} \ge 4t/b_\lambda$, then $\|x - n\pi\| < \sqrt{tn/b_\lambda}$, where $b_\lambda = \min(2^{1-\lambda}, (3/2)^{\lambda-1})$.
  \item If $x$ is an integer vector with $\Pr(X = x) \ge \gamma n^{-(k-1)/2}$ for a constant $\gamma > 0$, then $\|x - n\pi\| \le \sqrt{2 n \log(C_\pi/\gamma)}$ for $n \ge n_0(\gamma, k, \pi)$, where $C_\pi = e\,\varpi^{-k/2}(\prod_i \pi_i)^{-1/2}$.
\end{enumerate}
For the probability statistic, if $G(x^{\mathrm{obs}})$ stays bounded and no count of $x^{\mathrm{obs}}$ is zero, then $\Pr(X = x^{\mathrm{obs}}) \ge \sqrt{2\varpi}\, e^{-k - G(x^{\mathrm{obs}})/2}\, n^{-(k-1)/2}$ by Stirling's formula, and every outcome of $\Omega_t$ is more probable than $x^{\mathrm{obs}}$, so (c) gives $\rho = O(\sqrt n)$.
\end{lemma}
\begin{proof}
\emph{(a)} Because $m_i \le n$,
\[
  X^2(x) = \sum_i \frac{(x_i - m_i)^2}{m_i} \ge \frac{\|x - n\pi\|^2}{n}.
\]
Let $D$ be the Kullback--Leibler divergence. By Pinsker's inequality,
\[
  G(x) = 2nD(x/n\,\|\,\pi) \ge n\|x/n - \pi\|_1^2 \ge \frac{\|x - n\pi\|^2}{n}.
\]

\emph{(b)} Let $u_i = x_i/m_i$ and
\[
  h(u) = \frac{2}{\lambda(\lambda+1)}\bigl(u^{\lambda+1} - 1 - (\lambda+1)(u-1)\bigr).
\]
Because $\sum_i (x_i - m_i) = 0$, $\mathrm{CR}_\lambda(x) = \sum_i m_i h(u_i)$.
The function $h$ is convex, $h(1) = h'(1) = 0$, and $h''(u) = 2u^{\lambda-1} \ge 2b_\lambda$ on $[\frac12, \frac32]$. So $h(u) \ge b_\lambda(u-1)^2$ on $[\frac12, \frac32]$.
If $|u_i - 1| > \frac12$ for some $i$, convexity gives $h(u_i) > b_\lambda/4$, and then $m_i h(u_i) > t$, which is not possible.
So $|u_i - 1| \le \frac12$ for every $i$, and $\mathrm{CR}_\lambda(x) \ge b_\lambda\|x - n\pi\|^2/n$.

\emph{(c)} We use Stirling's bounds, for $s \ge 1$:
\[
  \sqrt{2\varpi}\, s^{s+1/2}e^{-s} \le s! \le e\, s^{s+1/2}e^{-s}.
\]
\emph{Step 1: a first radius.} The bounds give $\Pr(X = x) \le e\sqrt n\, e^{-G(x)/2}$ for every integer $x$.
With $\Pr(X = x) \ge \gamma n^{-(k-1)/2}$, this gives $G(x) \le 2\log(e/\gamma) + k\log n$. By (a),
\[
  \|x - n\pi\|^2 \le n\bigl(2\log(e/\gamma) + k\log n\bigr).
\]
\emph{Step 2: no small count.} For $n \ge n_0$, the bound of Step~1 is at most $(n\pi_{\min}/2)^2$. So $x_i \ge m_i/2 \ge 1$ for every $i$, and then the bounds give $\Pr(X = x) \le C_\pi n^{-(k-1)/2} e^{-G(x)/2}$.

\emph{Step 3: the radius.} With $\Pr(X = x) \ge \gamma n^{-(k-1)/2}$, Step~2 gives $G(x) \le 2\log(C_\pi/\gamma)$, and (a) gives the radius.
\end{proof}

\begin{lemma}[Minimizers]\label{lem:guess}
Let $T$ be a statistic of Table~\ref{tab:stats}, $1 \le c \le k$, $M \ge 0$, and let $z$ minimize $\sum_{i \le c} g_i(z_i)$ with $\sum_{i \le c} z_i = M$ and every $z_i \ge 1$.
Then $|z_i - M\pi_i/\Pi_c| \le 2\pi_i/\pi_c$ for every $i \le c$.
If $M > c + \Pi_c/\pi_c$, every minimizer has $z_i \ge 1$.
\end{lemma}

Why the lemma holds: the increment of $g_i$ at $s$ is close to a fixed increasing function of $s/m_i$. At a minimizer, the increments are balanced (Lemma~\ref{lem:sums}(b)). So the ratios $z_i/m_i$ are close to each other, and close to their weighted mean.

\begin{proof}
\emph{Step 1: the increments.} For each statistic there are an increasing $\psi$ and a constant $a_0$ with
\[
  \psi(s/m_i) \le \Delta g_i(s) - a_0 \le \psi\bigl((s+1)/m_i\bigr) \qquad \text{for all } s \ge 0.
\]
For the Cressie--Read family, $X^2$ and $G$, take $a_0 = 0$ and $\psi$ with $g_i'(s) = \psi(s/m_i)$.
For the probability statistic, $\Delta g_i(s) = \log((s+1)/m_i) + \log n$, so take $\psi = \log$ and $a_0 = \log n$.

\emph{Step 2: the ratios are close.} Let $u_i = z_i/m_i$.
By Lemma~\ref{lem:sums}(b), $\Delta g_j(z_j - 1) \le \Delta g_i(z_i)$, so $u_j - 1/m_j \le u_i + 1/m_i$.
Because $m_c$ is the smallest of $m_1, \dots, m_c$, this gives $|u_i - u_j| \le 2/m_c$.

\emph{Step 3: first claim.} The value $u^\ast = M/(n\Pi_c)$ is a weighted mean of the $u_i$. So
\[
  |z_i - M\pi_i/\Pi_c| = m_i|u_i - u^\ast| \le 2m_i/m_c = 2\pi_i/\pi_c.
\]

\emph{Step 4: second claim.} If $z_i = 0$ for some $i$, the inequalities of Step~2 with $\Delta g_i(0)$ give $z_j \le 1 + \pi_j/\pi_c$ for all $j \le c$. The sum over $j$ gives $M \le c + \Pi_c/\pi_c$.

\end{proof}

Both proofs below rest on one fact. For $g$ of order $\log(1/\varepsilon)$, the set $\{x : G(x) < g\}$ has a probability of at least $1 - \varepsilon$ for every $n$, by the bound of \citet{agrawal2020}, and it has few outcomes.

\begin{proof}[Proof of Theorem~\ref{thm:size}]
\emph{Step 1: a set of probability $1 - \varepsilon$.} As in the proof of Lemma~\ref{lem:pradiusfull}(b), the bound of \citet{agrawal2020} gives, for every $n \ge 1$ and $g > 2(k-1)$,
\[
  \Pr\bigl(G(X) \ge g\bigr) \le f(g) = e^{-g/2}\Bigl(\frac{eg}{2(k-1)}\Bigr)^{k-1}.
\]
There is $g_0(k) > 2(k-1)$ such that $f(g) \le e^{-g/4}$ for $g \ge g_0(k)$. Let $g_\varepsilon = \max(g_0(k), 4\log(1/\varepsilon))$. Then $\mathcal T = \{x : G(x) < g_\varepsilon\}$ has a probability of at least $1 - \varepsilon$, and $N_\varepsilon \le |\mathcal T|$.

\emph{Step 2: its size.} By Lemma~\ref{lem:radius}(a), every $x \in \mathcal T$ has $\|x - n\pi\|^2 < ng_\varepsilon$. So each of $x_1, \dots, x_{k-1}$ takes at most $2\sqrt{ng_\varepsilon} + 1 \le 3\sqrt{ng_\varepsilon}$ values, and $x_k$ follows. So $|\mathcal T| \le 3^{k-1}(ng_\varepsilon)^{(k-1)/2}$.

\emph{Step 3.} For $\varepsilon \le 1/2$, $\log(1/\varepsilon) \ge \log 2$, so $g_\varepsilon \le (g_0(k)/\log 2 + 4)\log(1/\varepsilon)$. This gives the bound, with $C_k = 3^{k-1}(g_0(k)/\log 2 + 4)^{(k-1)/2}$.
\end{proof}

\begin{corollary}[Cost of the listing]\label{cor:eps}
Let $X \sim \Mult(n, \pi)$ with $k \ge 3$ and every $\pi_i > 0$, and let $\varepsilon \in (0, 1/2]$. For a threshold $u$, let $C_u = \{x : \Pr(X = x) > u\}$. Let $g_{\varepsilon/2}$ be the number of the proof of Theorem~\ref{thm:size}, with $\varepsilon/2$ in place of $\varepsilon$: $g_{\varepsilon/2} = O(\log(1/\varepsilon))$, with a constant that depends only on $k$.
\begin{enumerate}[label=(\alph*),nosep]
  \item For every $n \ge 1$, every $C_u$ with $P(C_u) \le 1 - \varepsilon/2$ has at most $N_{\varepsilon/2}$ outcomes, and lies in the ball of radius $\rho_\varepsilon$ around $n\pi$, with $\rho_\varepsilon^2 = n\bigl(g_{\varepsilon/2} + 2k\log(n + 1)\bigr)$.
  \item So a pass of the search for $u$ on such a set costs $O\bigl((n(\log(1/\varepsilon) + \log n))^{(k-2)/2}\bigr)$ operations, and the listing costs this plus one operation per outcome: $O\bigl((n(\log(1/\varepsilon) + \log n))^{(k-1)/2}\bigr)$ in all. The constants depend only on $k$.
  \item For $n \ge n_0(\varepsilon, \pi)$, the same holds with $\rho_\varepsilon^2 = O(n\log(1/\varepsilon))$: the term $\log n$ can be removed.
\end{enumerate}
\end{corollary}
\begin{proof}
\emph{(a), size.} Let $\mathcal T = \{x : G(x) < g_{\varepsilon/2}\}$; by the proof of Theorem~\ref{thm:size}, $P(\mathcal T) \ge 1 - \varepsilon/2$. Order the outcomes by decreasing probability. $C_u$ is a first part of this order, and the first $N_{\varepsilon/2}$ outcomes have a probability of at least $1 - \varepsilon/2$. If $C_u$ had more outcomes, it would contain them and one more outcome, of positive probability, and $P(C_u) > 1 - \varepsilon/2$. So $|C_u| \le N_{\varepsilon/2}$.

\emph{(a), radius.} Let $u_{\mathcal T} = \min_{x \in \mathcal T}\Pr(X = x)$. If $u < u_{\mathcal T}$, then $C_u \supseteq \mathcal T$, so $P(C_u) \ge 1 - \varepsilon/2$, with equality only if $C_u = \mathcal T$. In all cases, $C_u \subseteq \{x : \Pr(X = x) \ge u_{\mathcal T}\}$. The probability of an outcome is the probability of its type class, so \citet[Theorem 11.1.4]{cover2006} gives
\[
  (n + 1)^{-k}e^{-G(x)/2} \le \Pr(X = x) \le e^{-G(x)/2},
\]
because $nD(x/n\,\|\,\pi) = G(x)/2$. So $u_{\mathcal T} \ge (n + 1)^{-k}e^{-g_{\varepsilon/2}/2}$, and every $x$ with $\Pr(X = x) \ge u_{\mathcal T}$ has $G(x) \le g_{\varepsilon/2} + 2k\log(n + 1)$. Lemma~\ref{lem:radius}(a) gives the radius.

\emph{(b)} Assumption~A holds with $\rho = \max(\sqrt n, \rho_\varepsilon)$ (Appendix~\ref{app:assA}), and Proposition~\ref{prop:costgen} gives the cost $O(\rho^{k-2})$ of a pass. The listing adds one operation per outcome. By Theorem~\ref{thm:size}, the outcomes are at most $N_{\varepsilon/2} = O((n\log(1/\varepsilon))^{(k-1)/2})$.

\emph{(c)} For $n$ large, every $x \in \mathcal T$ has $x_i \ge 1$, so the lower Stirling bound (Lemma~\ref{lem:radius}) gives $u_{\mathcal T} \ge \sqrt{2\varpi}\,e^{-k-g_{\varepsilon/2}/2}n^{-(k-1)/2}$. Lemma~\ref{lem:radius}(c) with $\gamma = \sqrt{2\varpi}\,e^{-k-g_{\varepsilon/2}/2}$ gives, for $n \ge n_0(\gamma, k, \pi)$,
\[
  \rho_\varepsilon^2 = n\bigl(g_{\varepsilon/2} + 2k + 2\log(C_\pi/\sqrt{2\varpi})\bigr),
\]
which is $O(n\log(1/\varepsilon))$.
\end{proof}

\subsection{The hypergeometric law and the p-value}\label{app:proofs-h}

This section proves the results that depend on the law (M) or (H) through the radius or the probabilities:
\begin{itemize}[nosep]
  \item Assumption~A for the multinomial law and for $2 \times k$ tables, with Lemmas~\ref{lem:hterms} to~\ref{lem:hradius};
  \item Lemma~\ref{lem:pradius}, from Lemma~\ref{lem:bernstein}, and then Theorems~\ref{thm:cost} and~\ref{thm:mitm};
  \item the cost of $2 \times 3$ tables (Proposition~\ref{prop:t23});
  \item the sizes for $r \times c$ tables.
\end{itemize}

\paragraph{Assumption~A for the two laws.}\label{app:assA}
(A1) holds for all the statistics of Table~\ref{tab:stats}, with $\bar n_i = n$ for (M) and $\bar n_i = c_i$, the column totals, for a $2 \times k$ table, and for one tail of the rank sum ($g_i(v) = \pm s_iv$): for a table, each $g_i$ is $+\infty$ above $c_i$, which keeps it convex.
(A2) holds for the multinomial law, where $Y_{c,M} \sim \Bin(M, w)$, $w = \pi_c/\Pi_c$ and $h_{c,M}(j) = w$; and for the hypergeometric law of every $2 \times k$ table, with any margins, where $Y_{c,M}$ is the count of category $c$ in $M$ draws without replacement from the categories $1, \dots, c$, and $h_{c,M}(j) = (c_c - j)/(C_c - M)$ with $C_c = c_1 + \dots + c_c$ (Lemma~\ref{lem:hterms} below). For both laws, the mean of $Y_{c,M}$ is $Mm_c/(m_1 + \dots + m_c)$, and a mode is within $2$ of it: $\lfloor (M + 1)w\rfloor$ for the binomial law, and $\lfloor (M + 1)(c_c + 1)/(C_c + 2)\rfloor$ for the hypergeometric law. The same holds for the counts of a group of categories given the total of the group, with sums over the group.
In (A3), $\Omega_t$ is not empty if and only if $p < 1$, because every outcome with $T(x) < \infty$ has a positive probability. Lemma~\ref{lem:pradius} gives (A3) with $\rho^2 = Cn(1 + \log(1/p))$, for (M) and (H). For a $2 \times k$ table with any margins, Lemma~\ref{lem:hradius}(a)--(b) gives (A3) from the threshold $t$: $\rho = \max(\sqrt n, \sigma\sqrt t)$ for $X^2$, with $\sigma^2 = n(N - n)/N$, and $\rho = \max(\sqrt n, \sqrt{Nt}/2)$ for $G$.
Lemma~\ref{lem:hguess} is used only for the walk of our implementation.

\emph{Notation for (H).} Let $f = n/N$, $m_i = c_if$, $v_i = c_if(1 - f)$ and $\sigma^2 = n(N - n)/N$. The categories are sorted by decreasing $c_i$. Then
\[
  \gamma^2N/2 \le v_i, \qquad \sigma^2 \le n \le N, \qquad \min(m_i, c_i - m_i) \ge \gamma^2N.
\]

\begin{lemma}[Hypergeometric terms]\label{lem:hterms}
Let $Z_M$ be the count of category $2$ in $M$ draws without replacement from categories $1$ and $2$, and $C = c_1 + c_2$, so that
\[
  \Pr(Z_M = y) = \binom{c_2}{y}\binom{c_1}{M - y}\Big/\binom{C}{M}.
\]
\begin{enumerate}[label=(\alph*),nosep]
  \item $\Pr(Z_{M+1} \le j) = \Pr(Z_M \le j) - \frac{c_2 - j}{C - M}\Pr(Z_M = j) = \Pr(Z_M \le j - 1) + \frac{C - M - c_2 + j}{C - M}\Pr(Z_M = j)$.
  \item $\log\Pr(Z_M = y)$ has second differences at most $-4/(M + 2)$ on its support.
\end{enumerate}
\end{lemma}
\begin{proof}
\emph{(a)} $Z_{M+1}$ is $Z_M$ plus $1$ if draw $M + 1$ is from category $2$, and plus $0$ if not.
Given $Z_M = j$, draw $M + 1$ is from category $2$ with probability $(c_2 - j)/(C - M)$.
So $Z_{M+1} \le j$ if and only if $Z_M \le j - 1$, or $Z_M = j$ and draw $M + 1$ is from category $1$.

\emph{(b)} Let
\[
  r(y) = \frac{\Pr(Z_M = y + 1)}{\Pr(Z_M = y)} = \frac{(c_2 - y)(M - y)}{(y + 1)(c_1 - M + y + 1)}.
\]
Then
\[
  \log r(y) - \log r(y + 1) = \log\tfrac{c_2 - y}{c_2 - y - 1} + \log\tfrac{M - y}{M - y - 1} + \log\tfrac{y + 2}{y + 1} + \log\tfrac{c_1 - M + y + 2}{c_1 - M + y + 1}.
\]
Each term is non-negative.
With $\log\frac{a}{a - 1} \ge \frac1a$ and $\log\frac{a + 1}{a} \ge \frac1{a + 1}$, the second and third terms are at least $\frac1{M - y} + \frac1{y + 2}$.
This is at least $\frac4{M + 2}$, because $\frac1u + \frac1v \ge \frac4{u + v}$.
\end{proof}

Lemma~\ref{lem:hterms}, with category $c$ in place of category $2$ and the categories $1, \dots, c - 1$ in place of category $1$, gives (A2)(ii) and (A2)(iii) for every $2 \times k$ table. Part~(a) gives the update of a tail from $M$ to $M \pm 1$ with $O(1)$ terms. Part~(b) bounds the length of the first sum of a tail (Lemma~\ref{lem:tailsum}). The binomial law $\Bin(M, w)$ of law (M) has the same bound: its second differences are also at most $-4/(M + 2)$, by the same two terms.

\begin{lemma}[Minimizers, law (H)]\label{lem:hguess}
Let $T$ be $X^2$, $G$ or the probability statistic of a table, $1 \le c \le k$, $C_c = c_1 + \dots + c_c$, and let $z$ minimize $\sum_{i \le c} g_i(z_i)$ with $\sum_{i \le c} z_i = M$.
If $1 \le z_i \le c_i - 1$ for every $i \le c$, then $|z_i - Mc_i/C_c| \le 2c_i/c_c$.
If $c + C_c/c_c < M < C_c - (c + C_c/c_c)$, every minimizer has $1 \le z_i \le c_i - 1$.
Otherwise, $x_c$ takes at most $c + 1 + C_c/c_c \le k + 1 + 1/\gamma$ values.
So every walk to a minimizer takes $O(1)$ steps.
\end{lemma}

The proof follows that of Lemma~\ref{lem:guess}, with $c_i$ in place of $m_i$, and with a second bound at the upper end $z_i = c_i$.

\begin{proof}
For each statistic there are an increasing $\psi$ and a constant $a_0$ with
\[
  \psi(s/c_i) \le \Delta g_i(s) - a_0 \le \psi\bigl((s + 1)/c_i\bigr) \quad \text{for } 0 \le s \le c_i - 1, \qquad \Delta g_i(c_i) = +\infty.
\]
In all three cases, $a_0 = 0$.
\begin{itemize}[nosep]
  \item For $X^2$, $g_i(s) = (s - m_i)^2/v_i$ and $\Delta g_i(s) = 2K\bigl((s + \frac12)/c_i - f\bigr)$ with $K = N^2/(n(N - n))$, so $\psi(u) = 2K(u - f)$.
  \item For $G$, $g_i(s) = 2\bigl(s\log\frac{s}{m_i} + (c_i - s)\log\frac{c_i - s}{c_i - m_i}\bigr)$ has the derivative $2(\operatorname{logit}(s/c_i) - \operatorname{logit} f)$, which is $\psi(s/c_i)$, and $\Delta g_i(s)$ is between the derivatives at $s$ and $s + 1$.
  \item For the probability statistic, $g_i(s) = -\log\binom{c_i}{s}$ and $\Delta g_i(s) = \log\frac{s + 1}{c_i - s}$, so $\psi = \operatorname{logit}$.
\end{itemize}

Let $u_i = z_i/c_i$.
By Lemma~\ref{lem:sums}(b), $\Delta g_j(z_j - 1) \le \Delta g_i(z_i)$, so $u_j - 1/c_j \le u_i + 1/c_i$, and $|u_i - u_j| \le 2/c_c$.
The value $M/C_c$ is the mean of the $u_i$ with weights $c_i$. This gives the first claim.

If $z_i = 0$, then $\Delta g_j(z_j - 1) \le \Delta g_i(0)$ gives $z_j \le 1 + c_j/c_i$ for every $j$, so $M \le c + C_c/c_c$.
If $z_i = c_i$, then $\Delta g_i(c_i - 1) \le \Delta g_j(z_j)$ gives $c_j - z_j \le 1 + c_j/c_i$, so $C_c - M \le c + C_c/c_c$.

Otherwise, $\min(M, C_c - M) \le c + C_c/c_c$.
The values of $x_c$ are in the interval $[\max(0, M - C_{c-1}), \min(c_c, M)]$. Its length is at most $\min(M, C_c - M)$.
\end{proof}

\begin{lemma}[Radius, law (H)]\label{lem:hradius}
Let $x$ be a real vector with $0 \le x_i \le c_i$ and $\sum_i x_i = n$.
\begin{enumerate}[label=(\alph*),nosep]
  \item $X^2(x) \ge \|x - m\|^2/\sigma^2$, so $X^2(x) < t$ gives $\|x - m\| < \sigma\sqrt t \le \sqrt{nt}$. This part needs no condition on $c$ or $n$.
  \item $G(x) \le 2X^2(x)$, and $G(x) \ge 4\|x - m\|^2/N$, so $G(x) < t$ gives $\|x - m\| < \sqrt{Nt}/2$.
  \item For every integer $x$, $\Pr(X = x) \le \frac{e^2}{\sqrt{2\varpi}}\,\sigma\, e^{-G(x)/2}$. If also $|x_i - m_i| \le \frac12\min(m_i, c_i - m_i)$ and $m_i \ge 2$ for every $i$, then $\Pr(X = x) \le C_H\sigma^{-(k-1)}e^{-G(x)/2}$, with $C_H = \frac{e^2}{\sqrt{2\varpi}}\bigl(\frac e\varpi\bigr)^k\prod_i (N/c_i)^{1/2} \le \frac{e^2}{\sqrt{2\varpi}}\bigl(\frac e\varpi\bigr)^k\gamma^{-k/2}$.
  \item If $x$ is an integer vector with $\Pr(X = x) \ge \gamma'\sigma^{-(k-1)}$, with $\log(1/\gamma') \le \gamma^4 N/4$ and $N \ge N_0(k, \gamma)$, then $\|x - m\|^2 \le \frac N2\log(C_H/\gamma')$.
  \item The number of outcomes with $X^2 < s$ is at most $(2\sigma\sqrt s + 1)^{k-1}$.
\end{enumerate}
\end{lemma}
\begin{proof}
\emph{(a)} The $X^2$ over the $2k$ cells of the table is
\[
  \sum_i (x_i - m_i)^2\Bigl(\frac1{m_i} + \frac1{c_i - m_i}\Bigr) = \sum_i \frac{(x_i - m_i)^2}{v_i},
\]
and $v_i \le Nf(1 - f) = \sigma^2$.

\emph{(b)} Let $O$ be the counts of the $2k$ cells and $E$ their expected counts, so $\sum O = \sum E = N$. With $\log u \le u - 1$,
\[
  G = 2\sum O\log(O/E) \le 2\sum O(O/E - 1) = 2\Bigl(\sum O^2/E - N\Bigr) = 2X^2.
\]
Also $G(x) = 2\sum_i c_i D(x_i/c_i\,\|\,f)$, with $D$ the Kullback--Leibler divergence of two Bernoulli laws. Pinsker's inequality $D(a\,\|\,f) \ge 2(a - f)^2$ gives
\[
  G(x) \ge 4\sum_i (x_i - m_i)^2/c_i \ge 4\|x - m\|^2/N.
\]

\emph{(c)} \emph{Step 1: a product.} By~\eqref{eq:hyp}, $\Pr(X = x) = \prod_i \Pr(\Bin(c_i, f) = x_i)/\Pr(\Bin(N, f) = n)$: the powers of $f$ and $1 - f$ cancel, because $\sum_ix_i = n$ and $\sum_ic_i = N$.

\emph{Step 2: bounds on each factor.} Let $H$ be the entropy in nats. For $0 \le y \le c_i$, $\binom{c_i}{y} \le e^{c_iH(y/c_i)}$, so
\[
  \Pr(\Bin(c_i, f) = y) \le e^{-c_iD(y/c_i\,\|\,f)}.
\]
For $1 \le y \le c_i - 1$, Stirling's bounds (as in Lemma~\ref{lem:radius}) give
\[
  \Pr(\Bin(c_i, f) = y) \le \frac e{2\varpi}\sqrt{\frac{c_i}{y(c_i - y)}}\,e^{-c_iD(y/c_i\,\|\,f)}.
\]

\emph{Step 3: the denominator.} $D(f\,\|\,f) = 0$, and the lower Stirling bound gives
\[
  \Pr(\Bin(N, f) = n) \ge \frac{\sqrt{2\varpi}}{e^2}\sqrt{\frac{N}{n(N - n)}} = \frac{\sqrt{2\varpi}}{e^2\sigma}.
\]

\emph{Step 4: the two claims.} The product of the first bound of Step~2, with Step~3, gives the first claim.
Under the second condition, $x_i \ge m_i/2 \ge 1$ and $c_i - x_i \ge (c_i - m_i)/2 > 0$, so $c_i - x_i \ge 1$, because it is an integer. So
\[
  \frac{c_i}{x_i(c_i - x_i)} \le \frac{4c_i}{m_i(c_i - m_i)} = \frac4{v_i}, \qquad \prod_i v_i^{-1/2} = \sigma^{-k}\prod_i (N/c_i)^{1/2}.
\]
The product of the second bound of Step~2, with Step~3, gives the second claim.

\emph{(d)} By the first claim of (c),
\[
  G(x) \le 2\log\frac{e^2}{\sqrt{2\varpi}\gamma'} + k\log\sigma^2,
\]
and by (b),
\[
  \|x - m\|^2 \le \frac N4\Bigl(2\log\frac{e^2}{\sqrt{2\varpi}\gamma'} + k\log N\Bigr).
\]
With the conditions on $\gamma'$ and $N$, this is at most $(\gamma^2 N/2)^2 \le \bigl(\frac12\min_i\min(m_i, c_i - m_i)\bigr)^2$, and $m_i \ge 2$.
So the second claim of (c) holds: $G(x) \le 2\log(C_H/\gamma')$, and (b) gives the radius.

\emph{(e)} By (a), each of $x_1, \dots, x_{k-1}$ is within $\sigma\sqrt s$ of its center, and $x_k$ follows.
\end{proof}

\begin{lemma}[Tails of $X^2$]\label{lem:bernstein}
Let $V_i = m_i$ for (M) and $V_i = v_i$ for (H), so that $X^2 = \sum_i (X_i - m_i)^2/V_i$ (for (M), the multinomial $X^2$; for (H), the $X^2$ of the table). For $0 < t \le k\min_i V_i$,
\[
  \Pr(X^2 \ge t) \le 2k\,e^{-3t/(8k)}.
\]
Also $\Pr(|X_i - m_i| > m_i/2) \le 2e^{-3m_i/28}$ for (M).
\end{lemma}
\begin{proof}
\emph{Step 1: a bound for each count.}
For (M), $X_i \sim \Bin(n, \pi_i)$, with variance at most $m_i$.
For (H), $X_i$ is the number of units of the first row among the $c_i$ units of column $i$: a draw of $c_i$ units without replacement from $N$ units, $n$ of which are marked.
By \citet[Theorem~4]{hoeffding1963}, $\mathrm{E}[e^{\eta X_i}] \le \mathrm{E}[e^{\eta Z}]$ for $Z \sim \Bin(c_i, f)$ and every real $\eta$, and $Z$ has the variance $v_i$.
Bernstein's inequality \citep[Theorem~2.10 and Corollary~2.11]{boucheron2013} is proved from this bound on $\mathrm{E}[e^{\eta X_i}]$. So in both cases
\[
  \Pr(|X_i - m_i| \ge s) \le 2\exp\Bigl(-\frac{s^2}{2(V_i + s/3)}\Bigr).
\]

\emph{Step 2: the tail of $X^2$.}
If $X^2 \ge t$, some $i$ has $(X_i - m_i)^2 \ge V_i t/k$.
Take $s = \sqrt{V_i t/k}$. Because $t/k \le V_i$, $s \le V_i$, so $V_i + s/3 \le \frac43 V_i$. The exponent of Step~1 is then at least
\[
  \frac{V_i t/k}{(8/3)V_i} = \frac{3t}{8k}.
\]
A union bound over the $k$ categories gives the claim.

\emph{Step 3: last claim.} Take $s = m_i/2$. The exponent is $\frac{m_i^2/4}{2(7/6)m_i} = \frac{3m_i}{28}$.
\end{proof}

\begin{lemma}[Radius and p-value, explicit form of Lemma~\ref{lem:pradius}]\label{lem:pradiusfull}
Let $L = \log(4k/p)$. There are $\zeta > 0$ and $n_0$, which depend only on $k$ and $\pi$ (M), or on $k$ and $\gamma$ (H), such that for $n \ge n_0$ and $L \le \zeta n$, $\Omega_t \subseteq B(\rho)$ with
\[
  \rho^2 \le C\, n (1 + \log(1/p)),
\]
where $C$ depends only on $k$ and on $\pi$ or $\gamma$ (and on $\lambda$ for the Cressie--Read family). The explicit radii are:
\begin{enumerate}[label=(\alph*),nosep]
  \item $X^2$: $\rho^2 = \tfrac{8k}{3}\, n L$ for (M); $\rho^2 = \tfrac{8k}{3}\, \sigma^2 L$ for (H), with $\sigma^2 = n(N - n)/N \le n$.
  \item $G$: $\rho^2 = \tfrac{16k}{3}\, n L$ for (M); $\rho^2 = \tfrac{4k}{3}\, N L$ for (H). For (M) and every $n$, also $\rho^2 < n t$ with $t \le 2\log(1/p) + 2(k-1)\log\bigl(e t/(2(k-1))\bigr)$ when $t > 2(k-1)$, that is $t = 2\log(1/p) + O(k\log(1 + \log(1/p)))$.
  \item Probability statistic: $\rho^2 = 2n\bigl(\log(2C_\pi/p) + (k-1)\log(1 + 2\sqrt{8kL/3})\bigr)$ for (M), and $\rho^2 = \tfrac N2\bigl(\log(2C_H/p) + (k-1)\log(1 + 2\sqrt{8kL/3})\bigr)$ for (H), where
  \[
    C_\pi = e\,\varpi^{-k/2}\Bigl(\prod_i\pi_i\Bigr)^{-1/2} \qquad\text{and}\qquad C_H = \frac{e^2}{\sqrt{2\varpi}}\Bigl(\frac e\varpi\Bigr)^k\prod_i(N/c_i)^{1/2}.
  \]
  \item Cressie--Read, (M): $\rho^2 = \tfrac{8kB_\lambda}{3b_\lambda}\, n L$, where $b_\lambda$ and $B_\lambda$ are the smaller and the larger of $2^{1-\lambda}$ and $(3/2)^{\lambda-1}$.
\end{enumerate}
\end{lemma}

The proof has the same plan in each case: Lemma~\ref{lem:bernstein} gives an upper bound on $p$ as a function of $t$. This gives $t = O(L)$. Then Lemma~\ref{lem:radius} or Lemma~\ref{lem:hradius} turns the bound on $t$ into a bound on the radius.

\begin{proof}[Proof of Lemmas~\ref{lem:pradius} and~\ref{lem:pradiusfull}]
Let $V_{\min} = \min_i V_i$, which is $n\pi_{\min}$ for (M) and at least $\gamma^2 N/2$ for (H).
Take $\zeta$ small enough that $L \le \zeta n$ gives $\frac{8k}3 L < kV_{\min}$ (strict), and the conditions below.

\emph{(a) $X^2$.} Let $t' = \min(t, kV_{\min})$. By Lemma~\ref{lem:bernstein},
\[
  p = \Pr(X^2 \ge t) \le \Pr(X^2 \ge t') \le 2ke^{-3t'/(8k)},
\]
so $t' \le \frac{8k}3\log\frac{2k}p < \frac{8k}{3}L \le kV_{\min}$. So $t' = t$, and $t < \frac{8k}3 L$.
For (M), Lemma~\ref{lem:radius}(a) gives $\|x - n\pi\|^2 < nt$. For (H), Lemma~\ref{lem:hradius}(a) gives $\|x - m\|^2 < \sigma^2 t$.

\emph{(b) $G$.} By Lemma~\ref{lem:hradius}(b), $G \le 2X^2$; the same computation holds for (M), with $k$ cells.
So $p = \Pr(G \ge t) \le \Pr(X^2 \ge t/2)$, and the argument of (a) gives $t < \frac{16k}3 L$.
Then use Lemma~\ref{lem:radius}(a) or Lemma~\ref{lem:hradius}(b).

For the second claim, let $D = D(X/n\,\|\,\pi)$. By \citet{agrawal2020}, for $0 \le \eta < n$,
\[
  \mathrm{E}[\exp(\eta D)] \le (1 - \eta/n)^{-(k-1)},
\]
which is the bound of a gamma law with shape $k - 1$ and rate $n$.
Markov's inequality with $\eta = n - (k-1)/\varepsilon$ gives, for $n\varepsilon > k - 1$,
\[
  \Pr(D \ge \varepsilon) \le e^{-n\varepsilon}\bigl(e n\varepsilon/(k-1)\bigr)^{k-1}.
\]
With $G = 2nD$ and $\varepsilon = t/(2n)$, $p \le e^{-t/2}\bigl(et/(2(k-1))\bigr)^{k-1}$, which is the claim.

\emph{(c) Probability statistic.} Let $s = \frac{8k}3 L$. Then $s \le kV_{\min}$, and $\Pr(X^2 \ge s) \le 2ke^{-3s/(8k)} = p/2$.
Here $\Omega_t = \{x : \Pr(X = x) > e^{-t}\}$, and $p$ is the probability of the outcomes with $\Pr(X = x) \le e^{-t}$.
Split these outcomes by $X^2(x) < s$ or not:
\[
  p \le |\{X^2 < s\}|\,e^{-t} + p/2.
\]
For (M), every $x$ with $X^2(x) < s$ has $|x_i - n\pi_i| < \sqrt{sn}$, so $|\{X^2 < s\}| \le (2\sqrt{sn} + 1)^{k-1}$. For (H), Lemma~\ref{lem:hradius}(e) gives $(2\sigma\sqrt s + 1)^{k-1}$.
So every $x \in \Omega_t$ has $\Pr(X = x) > e^{-t} \ge \gamma' n^{-(k-1)/2}$ (M) or $\gamma'\sigma^{-(k-1)}$ (H), with $\gamma' = \frac p2(1 + 2\sqrt s)^{-(k-1)}$ (we use $n, \sigma \ge 1$).
Lemma~\ref{lem:radius}(c) (M) or Lemma~\ref{lem:hradius}(d) (H) gives the radius, with
\[
  \log(1/\gamma') = \log(2/p) + (k-1)\log(1 + 2\sqrt s) = O(L).
\]
Their conditions on $n$ hold when $L \le \zeta n$ and $n \ge n_0$. For (M), the proof of Lemma~\ref{lem:radius}(c) needs $n\bigl(2\log(e/\gamma') + k\log n\bigr) \le (n\pi_{\min}/2)^2$.

\emph{(d) Cressie--Read.} If every $|u_i - 1| \le \frac12$, then $h(u_i) \le B_\lambda(u_i - 1)^2$, because $h'' = 2u^{\lambda - 1} \le 2B_\lambda$ on $[\frac12, \frac32]$ (proof of Lemma~\ref{lem:radius}(b)). So $\mathrm{CR}_\lambda \le B_\lambda X^2$.
So, by Lemma~\ref{lem:bernstein},
\[
  p \le \Pr(X^2 \ge t/B_\lambda) + 2ke^{-3n\pi_{\min}/28},
\]
and the second term is at most $p/2$ when $L \le 3n\pi_{\min}/28$.
So $\Pr(X^2 \ge t/B_\lambda) \ge p/2$. Let $t'' = \min(t/B_\lambda, kV_{\min})$. As in (a), $p/2 \le 2ke^{-3t''/(8k)}$, so $t'' \le \frac{8k}3\log\frac{4k}p = \frac{8k}3 L < kV_{\min}$. So $t'' = t/B_\lambda$, and $t \le \frac{8kB_\lambda}3 L$. Lemma~\ref{lem:radius}(b) gives $\|x - n\pi\|^2 < tn/b_\lambda$. Its condition $n\pi_{\min} \ge 4t/b_\lambda$ holds for $L \le \zeta n$.

\emph{From $L$ to $(1 + \log(1/p))$.} In all cases
\[
  L = \log(4k) + \log(1/p) \le (1 + \log 4k)(1 + \log(1/p)),
\]
so $\rho^2 \le Cn(1 + \log(1/p))$, with $N \le n/\gamma$ for (H).

\emph{Large $n$.} Let $\zeta'$ and $n_0'$ be the constants above, $\zeta = \zeta'/2$ and $n_0 = \max\bigl(n_0', 2\log(4k)/\zeta'\bigr)$. Then $n \ge n_0$ and $\log(1/p) \le \zeta n$ give $L \le \zeta'n$, and the bound holds.

\emph{All $n$ and $p$.} Every outcome lies in $B(\sqrt 2\,n)$. If $\log(1/p) > \zeta n$, then $2n^2 < (2/\zeta)\,n\log(1/p)$. If $n < n_0$, then $2n^2 < 2n_0n$. So the bound $\rho^2 = Cn(1 + \log(1/p))$ holds for all $n$ and $p$ when $C$ is replaced by $\max(C, 2/\zeta, 2n_0)$. In particular $C \ge 1$, so $\rho \ge \sqrt n$.

\emph{Part~(b) of Lemma~\ref{lem:pradius}.} For $r = 2$, the table $x$ has the rows $x_{1\cdot}$ and $c - x_{1\cdot}$, so its distance to $e$ is $\sqrt 2$ times the distance of $x_{1\cdot}$ to $m$, and $n \le N$. For $r \ge 3$ and $X^2$, parts (a) and (b) of the paragraph on $r \times c$ tables below give the bound for $\log(1/p) \le \zeta N$ and $N \ge N_0$. For the other $N$ and $p$, use $\|x - e\|^2 \le \|x\|^2 + \|e\|^2 \le 2N^2$ as above.
\end{proof}

\begin{proof}[Proof of Theorems~\ref{thm:cost} and~\ref{thm:mitm}]
By Lemma~\ref{lem:pradius}(a), $\Omega_t \subseteq B(\rho)$ with $\rho^2 = Cn(1 + \log(1/p)) \ge n$, and $\Omega_t$ is not empty, because $p < 1$. So (A3) holds. (A1) and (A2) hold (Appendix~\ref{app:assA}).
Proposition~\ref{prop:costgen}(a) gives the cost $O(\rho^{k-2})$ and the exact result, and Proposition~\ref{prop:mitmgen}(a) gives the cost $O(\rho^{\lceil k/2\rceil}\log\rho)$ and the exact result. In the second one, we can take $\rho \le \sqrt 2\,n$, so $\log\rho = O(\log n)$.
\end{proof}

\paragraph{$2 \times 3$ tables.}

This paragraph proves part~(a) of Proposition~\ref{prop:t23}; part~(b) is in Appendix~\ref{app:proofs-dpmitm}. The proof follows that of Proposition~\ref{prop:costgen} for $k = 3$: one loop of at most $2\rho + 1$ rows, where the minimizer, the ends and the tails follow from those of the previous row.

\begin{proof}[Proof of Proposition~\ref{prop:t23}(a)]
\emph{Numbering.} In this proof only, the columns are numbered $1, 2, 3$ by increasing total, which is the order of our implementation (and not by decreasing total, as in the rest of the appendix).
Our implementation runs one loop over the count $x_1$ of the first row in column $1$, with $M = n - x_1$ units left for columns $2$ and $3$. Let $Z_M$ be the count of column $2$, which has a hypergeometric law (Lemma~\ref{lem:mergetable}). Let
\[
  F(M) = \min_s\bigl(g_2(s) + g_3(M - s)\bigr).
\]

\emph{Step 1: start, $O(\log^2 n + \rho + \sqrt n)$.}
Each value of $F$ is a search for the smallest minimizer from the last one (Lemma~\ref{lem:walk}), with $O(\log n)$ evaluations.
The searches from the mode of the law of $x_1$ find three things, each with $O(\log n)$ evaluations of $F$: the minimizer of $x_1 \mapsto g_1(x_1) + F(n - x_1)$, and the two ends of the interval of the loop. This gives $O(\log^2 n)$ in all.
The values of $x_1$ outside the interval of the loop add two hypergeometric tails. When the values inside are at most $2\sqrt{\operatorname{Var}[x_1]} + 2 \le \sqrt n + 2$, they add instead one minus the sum of the values inside.
Each tail is summed from its end. The ends are within $\rho + 1$ of $m_1$, and the mode $\lfloor (n + 1)(c_1 + 1)/(N + 2)\rfloor$ of the law of $x_1$ is within $1$ of $m_1$. So at most $2\rho + 3$ terms come before the terms decrease, and $O(\sqrt n)$ terms after them (Lemmas~\ref{lem:hterms}(b) and~\ref{lem:tailsum}). In exact arithmetic, as in the proposition, the two tails are $1$ minus the sum over the interval of the loop, of at most $2\rho + 1$ terms; the bound is the same.

\emph{Step 2: rows, $O(\rho)$.}
The values of $x_1$ in the loop are coordinates of points of $\Omega_t$, so there are at most $2\rho + 1$ rows. They are visited in increasing order of $x_1$, so $M$ decreases by $1$ from one row to the next.
In each row, the smallest minimizer of $x_2 \mapsto g_2(x_2) + g_3(M - x_2)$ is found from that of the previous row with $O(1)$ evaluations (Lemma~\ref{lem:walk}).
The ends $a < b$ of $x_2$ just outside the interval of $\Omega_t$ are found by searches from the ends of the previous row.
With the $g_i$ extended as in the proof of Lemma~\ref{lem:gallop}, $\{(x_1, x_2) : T < t\}$ is a convex set. So the upper end of the interval is $\lceil U(x_1)\rceil - 1$ for a concave function $U$, and the lower end is $\lfloor L(x_1)\rfloor + 1$ for a convex function $L$.
Along the rows, each end increases and then decreases, or the reverse, inside an interval of length $2\rho$ around $m_2$. So each end moves by at most $4\rho$ in total, and, as in the proof of Lemma~\ref{lem:gallop}, the searches cost $O(\rho)$ evaluations.

\emph{Step 3: tails, $O(\rho + \sqrt n)$.}
The row adds $\Pr(X_1 = x_1)\bigl(\Pr(Z_M \le a) + \Pr(Z_M \ge b)\bigr)$.
Each of the two tails follows from the tail of the previous row, with one term for each unit that $M$ or the end moves (Lemma~\ref{lem:hterms}(a) and ratios of terms). By Step~2, this is $O(\rho)$ terms in all.
The tails of the first row are summed from their ends. The interval of the row contains the minimizer of $T$ on the row.
\begin{itemize}[nosep]
  \item For the probability statistic, $T$ on the row is a constant minus $\log\Pr(Z_M = x_2)$, so this minimizer is a mode of $Z_M$.
  \item For $X^2$, $T$ on the row is a constant plus $K\bigl(s^2/c_2 + (M - s)^2/c_3\bigr)$ at $x_2 = s$, with $K = N^2/(n(N - n))$. Its integer minimizers are within $1/2$ of $Mc_2/(c_2 + c_3)$, and the mode $\lfloor (M + 1)(c_2 + 1)/(c_2 + c_3 + 2)\rfloor$ of $Z_M$ is within $1$ of this value.
\end{itemize}
In both cases $a$ is at most a mode, and $b$ is at least a mode. So the terms of each sum decrease from its start, and it has $O(\sqrt n)$ terms (Lemma~\ref{lem:tailsum}). In exact arithmetic, the first tails can also be $1$ minus the sum over the interval, which has $O(\rho)$ terms (as in Section~\ref{sec:rows}); the bound is the same, and the result is $p$.

\emph{Step 4: total.} Steps~1 to~3 give $O(\log^2 n + \rho + \sqrt n) = O(\rho)$, because $\rho \ge \sqrt n$. This holds for any margins. Under the condition of the proposition, Lemma~\ref{lem:pradius}(b) gives $\rho^2 = CN(1 + \log(1/p))$.
\end{proof}
As for Theorem~\ref{thm:cost}, this proof is for exact arithmetic.

\paragraph{What is proved for $r \times c$ tables.}
Let $R_i$ and $C_j$ be the margins, $e_{ij} = R_iC_j/N$, and assume $R_i, C_j \ge \gamma N$.
\begin{enumerate}[label=(\alph*),nosep]
  \item \emph{Radius.} $X^2(x) \ge \|x - e\|^2/\max_{ij} e_{ij} \ge \|x - e\|^2/N$ for every real table $x$ with these margins, so $X^2 < t$ gives $\|x - e\| < \sqrt{Nt}$.
  \item \emph{p-value.} The cell $x_{ij}$ is a draw of $R_i$ units without replacement, with $C_j$ marked units among $N$, with variance at most $e_{ij}$. Lemma~\ref{lem:bernstein} with $rc$ cells gives $\Pr(X^2 \ge t) \le 2rc\,e^{-3t/(8rc)}$ for $t \le rc\min e_{ij}$, so $\rho^2 = O(N(1 + \log(1/p)))$ when $\log(1/p) \le \zeta N$.
  \item \emph{Sizes.} Tables with fixed margins have $(r-1)(c-1)$ free counts. By Lemma~\ref{lem:lattice}, $|\Omega_t| = O(\rho^{(r-1)(c-1)})$. The keys of meet in the middle (the $r - 1$ partial row sums of $A$) take $O(\rho^{r-1})$ values. For each key, the tables of a group of $a$ columns take $O(\rho^{(r-1)(a-1)})$ values. So the lists of meet in the middle have $O(\rho^{(r-1)\lceil c/2\rceil})$ entries in all.
  \item \emph{Nodes of the network, $X^2$ only.} Suppose that the lower bound of the rest of $X^2$ is its minimum over real tables, as in our implementation. Then a node at stage $j$ is kept only if a real table through it has $X^2 < t$. That table is in $B(\sqrt{Nt})$ by (a), so the node is within $\sqrt{Nt}$ of its center, and there are $O(\rho^{r-1})$ nodes per stage.
\end{enumerate}
These are sizes. Section~\ref{app:proofs-dpmitm} bounds the cost of meet in the middle for tables with the same counts. Proposition~\ref{prop:costgen} does not apply to tables with $r \ge 3$: with $r + c - 1$ constraints, the smallest value of $T$ over the completions of a partial table is not the greedy sum of Lemma~\ref{lem:sums}, and Lemma~\ref{lem:interval}(a) is not proved for this set of outcomes.

\subsection{Tables and the Mann--Whitney test}\label{app:proofs-dpmitm}

\emph{Setting and conditions.} Let our method run on an $r \times c$ table, $2 \le r \le c$ (it transposes the table so that the rows are the smaller dimension), with margins $R_i$, $C_j \ge 1$, total $N$, and $T = X^2$ or the probability statistic, written as a sum over the cells, $T(x) = \sum_{ij} g_{ij}(x_{ij})$ with $g_{ij}(v) = (v - e_{ij})^2/e_{ij}$ or $g_{ij}(v) = \log v!$. Let $q(v) = v\log v - v$ and
\[
  Q^\star = \sum_i R_i\log R_i + \sum_j C_j\log C_j - N\log N - N,
\]
the smallest value of $\sum_{ij}q(y_{ij})$ over the real tables $y \ge 0$ with the margins. Let
\[
  \Theta = \max(t, 0)\ \ (X^2), \qquad \Theta = \max(t - Q^\star, 0) + \Gamma\ \ (\text{probability}), \qquad \rho^2 = 2N(\Theta + 2),
\]
where $\Gamma = \gamma_0 + rc\bigl(\tfrac32\log(N + 1) + 2\bigr)$, and $\gamma_0 = \tfrac{r + c}{2} + \tfrac{rc}{4}$ (Lemma~\ref{lem:restbound}(b)).

\begin{proposition}[General form of Theorem~\ref{thm:dpmitm} and of Proposition~\ref{prop:t23}(b)]\label{prop:dpgen}
Let our method run on an $r \times c$ table, $2 \le r \le c$, with any margins, for $X^2$ or the probability statistic, under the conditions below.
\begin{enumerate}[label=(\alph*),nosep]
  \item If $c \ge 4$, it costs $O(\rho^{(r-1)\lceil c/2\rceil}\log\rho)$ operations, with a constant that depends only on $r$ and $c$.
  \item For a $3 \times 3$ table, with the closed form of the last two columns, it costs $O(\rho^3)$ operations.
  \item If $c \ge 5$ is odd and the two sides meet inside the middle column (Section~\ref{sec:mitmtables}), with a lower bound $\ell$ at the nodes of the half-way stage that satisfies Lemma~\ref{lem:restbound} (for example, the Lagrange bound at the optimal multipliers of the real problem), it costs $O(\rho^{(r-1)(c-1)/2 + \lceil r/2\rceil}\log\rho)$ operations.
\end{enumerate}
\end{proposition}

\emph{Conditions.} Assume that the search is not stopped (no time limit, and no memory budget), that each operation on a hash table costs $O(1)$, and that the margin $\delta$ of the bound tests is at most $1$ (in exact arithmetic, $\delta = 0$; in our implementation, $\delta \le 1$ for $N \le 10^8$, its limit).

\paragraph{Tables.}

\emph{Our method.} Stage $j$ is the state after the columns $1, \dots, j$; $S_j = \sum_{l > j}C_l$. A \emph{prefix} $\alpha$ of $j$ columns is an integer table of the columns $1, \dots, j$ with the column totals and row sums at most $R_i$; its \emph{past} is $P(\alpha) = \sum_{i,\,l \le j}g_{il}(\alpha_{il})$. The rows of one group (rows with the same $R_i$ for $X^2$; all rows for the probability statistic) have the same functions $g_{il}$, so $T$ and the law do not change when rows of one group are permuted. A node $u$ of stage $j$ is the vector of the remaining row totals, sorted inside each group; we write $u_1, \dots, u_r$ for its components. We write $t = T(x^{\mathrm{obs}}) - \tau$, $\delta$ for the margin of the bound tests, $t' = t + \delta$, and $\ell(u)$ for the lower bound of the rest of $T$ at $u$. The lists $F_R$ and $B_R$ of Section~\ref{sec:tables} are written $\mathcal F_a(u)$ and $\mathcal B_b(u)$. The method has these parts.
\begin{enumerate}[label=(N\arabic*),nosep]
  \item \emph{Bounds.} The lower bound is
  \[
    \ell(u) = D_u(\lambda, \mu) = \sum_i\lambda_iu_i + \sum_{l > j}\mu_lC_l + \sum_{i,\,l>j}m_{il}, \qquad m_{il} = \min_{0 \le v \le \kappa_{il}}\bigl(g_{il}(v) - (\lambda_i + \mu_l)v\bigr),
  \]
  with $\kappa_{il} = \min(u_i, C_l)$. For $X^2$, $\mu = 0$ and $\lambda_i = 2(u_iN/(R_iS_j) - 1)$. For the probability statistic, $e^{\lambda_i} = (u_i + \frac12)/\sqrt{S_j}$ and $e^{\mu_l} = (C_l + \frac12)/\sqrt{S_j}$.
  \item \emph{Discovery.} The root has $p_{\min} = p_{\max} = 0$. A node is \emph{open} if $p_{\min}(u) \le p_{\max}(u)$. For an open node $u$ of stage $j$, let $\theta_i = \lambda_i + \mu_{j+1}$, $\mathrm{pen}_i(v) = g_{i,j+1}(v) - \theta_iv - m_{i,j+1} \ge 0$ and $s(u) = t' - p_{\min}(u) - \ell(u)$. The columns $x$ of $u$ with $\sum_i\mathrm{pen}_i(x_i) < s(u)$ are listed, row after row; each row is an interval, scanned one value at a time from the clipped minimizer of $\mathrm{pen}_i$, and each row except the last one sums two hypergeometric tails. A listed column $x$, with value $g = \sum_i g_{i,j+1}(x_i)$, and with the probability $\omega$ given $u$ (by~\eqref{eq:column}), leads to the node $v$: the remaining totals $u - x$, sorted inside the groups; the transition is \emph{kept} if $p_{\min}(u) + g < t' - \ell(v)$, and then $p_{\min}(v)$ becomes the minimum of its value and $p_{\min}(u) + g$.
  \item \emph{Forward lists.} $\mathcal F_0$ holds $(0, 1)$ at the root. The step $a \to a + 1$ adds, for each kept transition $u \to v$ and each entry $(P, w)$ of $\mathcal F_a(u)$ with $P + g + \ell(v) < t'$, the pair $(P + g, w\omega)$ to $v$; then the pairs of $v$ are sorted, and pairs closer than $\varepsilon$ are merged into the first one of their group, which keeps its value.
  \item \emph{Backward lists.} $\mathcal B_c(u)$ holds $(0, 1)$. The step $b \to b - 1$ adds, for each open node $u$ of stage $b - 1$, each kept transition $u \to v$ and each entry $(w', m)$ of $\mathcal B_b(v)$ with $p_{\min}(u) + g + w' < t'$ and $p_{\max}(u) + g + w' \ge t - \delta$, the pair $(g + w', m\omega)$ to $u$, with the same merge.
  \item \emph{Choice of the step.} Let $f_a$ and $\varphi_b$ be the numbers of pairs that the next forward and backward steps add. While $a < b$, the method makes the forward step if $f_a \le \varphi_b$, and the backward step otherwise.
  \item \emph{Join.} At $a = b$, for each node, one pass over the two sorted lists.
\end{enumerate}
The entries outside the windows of (N2)--(N4) go to the tail with one suffix sum, or are dropped; this does not change the counts below.

\emph{Idea.} Every entry has a representative: a partial table whose past is the value of the entry. A kept forward entry has $P + \ell < t'$; with the bounds of Lemma~\ref{lem:restbound}, its representative extends to a real table near the center (Lemma~\ref{lem:center}), and Lemma~\ref{lem:reallattice} counts these representatives. A backward entry extends, through the smallest past of its node, to an integer table of $\Omega_{t'}$. Lemma~\ref{lem:pen} bounds the columns of a node, and the rule (N5) bounds the cost of the steps by the lists of $\lceil c/2\rceil$ columns.

\begin{lemma}[Lattice points of a real ball]\label{lem:reallattice}
Let $Y \subseteq \R^D$ be a set of points with $\|y - m\| \le \rho$ for all $y \in Y$, and let $J$ be a set of $d$ coordinates. The integer vectors $z \in \mathbb Z^d$ such that $z = y_J$ for some $y \in Y$ are at most $v_d(\rho + \sqrt d/2)^d$. If $z$ is instead a function of $y$ that is $\kappa$-Lipschitz for the Euclidean norms, the bound is $v_d(\kappa\rho + \sqrt d/2)^d$.
\end{lemma}
\begin{proof}
As for Lemma~\ref{lem:lattice}: the points $z$ lie in a ball of radius $\kappa\rho$ in $\R^d$, and the unit cubes centered at them do not overlap and lie in the ball of radius $\kappa\rho + \sqrt d/2$.
\end{proof}

\begin{lemma}[Center]\label{lem:center}
Let $y \ge 0$ be a real $r \times c$ table with the margins. Then $X^2(y) \ge \|y - e\|^2/N$, and $\sum_{ij}q(y_{ij}) - Q^\star = \sum_{ij}y_{ij}\log(y_{ij}/e_{ij}) \ge \|y - e\|^2/(2N)$. In particular, $\|y - e\| < \rho$ if $X^2(y) < t + 1$ (for $X^2$), or if $\sum_{ij}q(y_{ij}) < Q^\star + \Theta + 1$ (for the probability statistic).
\end{lemma}
\begin{proof}
The first bound is part~(a) of the paragraph on $r \times c$ tables above, with $e_{ij} \le N$.
For the second, $\sum_{ij}y_{ij}\log e_{ij} = \sum_iR_i\log R_i + \sum_jC_j\log C_j - N\log N$ depends only on the margins, which gives the identity. The right side is $N$ times the Kullback--Leibler divergence of $y/N$ from $e/N$, so by Pinsker's inequality it is at least $N\cdot\frac12\|y/N - e/N\|_1^2 \ge \|y - e\|^2/(2N)$.
For the last claim, $\rho^2 = 2N(\Theta + 2)$, $t + 1 \le \Theta + 1$ for $X^2$, and $2N(\Theta + 1) < \rho^2$.
\end{proof}

\begin{lemma}[Lower bound of the rest]\label{lem:restbound}
Let $u$ be a node of stage $j$, $S = S_j$, and let the rest problem be the tables of the columns $j + 1, \dots, c$ with row totals $u_i$ and column totals $C_l$.
\begin{enumerate}[label=(\alph*),nosep]
  \item $X^2$: $\ell(u) \ge \min\{\sum_{i,\,l>j}g_{il}(z_{il}) : z \text{ real},\ z \ge 0\}$, and this minimum is attained at $z^\star_{il} = u_iC_l/S$. In particular $\ell(u) \ge 0$.
  \item Probability statistic: $\ell(u) \ge Q^\star(u) - \gamma_0$, where $Q^\star(u) = \sum_iu_i\log u_i + \sum_{l>j}C_l\log C_l - S\log S - S$ is the smallest value of $\sum q(z_{il})$ over the same real tables, attained at the same $z^\star$.
\end{enumerate}
\end{lemma}
\begin{proof}
\emph{Weak duality.} For any $(\lambda, \mu)$ and any feasible real or integer $z$ of the rest problem, $\sum g(z) = D$ plus the non-negative terms $g_{il}(z_{il}) - (\lambda_i + \mu_l)z_{il} - m_{il}$ (the row and column sums give $\sum_{il}(\lambda_i + \mu_l)z_{il} = \sum_i\lambda_iu_i + \sum_l\mu_lC_l$). So a dual value is at most the smallest value over the integer tables, and the same holds for the real problem with inner minima over the reals.

\emph{(a)} For $X^2$, $\min_{v \in \R}\bigl((v - e)^2/e - \lambda v\bigr)$ is attained at $v = e(1 + \lambda/2)$. With $e = e_{il} = R_iC_l/N$ and the $\lambda_i$ of (N1), this is $z^\star_{il} = u_iC_l/S$, which is feasible and satisfies $0 \le z^\star_{il} \le \kappa_{il}$. A feasible point that minimizes the Lagrangian is optimal and gives no gap, so $D^{\R}(\lambda, 0) = \sum g(z^\star)$, the real minimum. The integer inner minima over $\{0, \dots, \kappa_{il}\}$ are at least the real ones, so $\ell(u) = D_u(\lambda, 0) \ge D^{\R}(\lambda, 0)$.

\emph{(b), Step 1: $\log v! \ge q(v)$.} This holds for $v = 0$, and $v! \ge (v/e)^v$ for $v \ge 1$. So, for every $\theta$, $\min_{0 \le v \le \kappa}(\log v! - \theta v) \ge \min_{v \ge 0}(q(v) - \theta v) = -e^\theta$, and $D_u(\lambda, \mu) \ge D^q(\lambda, \mu) := \sum_i\lambda_iu_i + \sum_l\mu_lC_l - \sum_{il}e^{\lambda_i + \mu_l}$ for every $(\lambda, \mu)$.

\emph{Step 2: the start point.} At the start, $\sum_{il}e^{\lambda_i + \mu_l} = (S + r/2)(S + c'/2)/S \le S + (r + c')/2 + rc'/4$, with $c' = c - j$ and $S \ge 1$, and $\sum_iu_i\lambda_i + \sum_lC_l\mu_l \ge \sum_iu_i\log u_i + \sum_lC_l\log C_l - S\log S$. So $D^q \ge Q^\star(u) - (r + c)/2 - rc/4$ at the start. ($Q^\star(u)$ is the real minimum of $\sum q$: $z^\star$ is feasible and minimizes the Lagrangian of $q$ with $e^{\lambda_i} = u_i/\sqrt S$, $e^{\mu_l} = C_l/\sqrt S$.)

\emph{Step 3.} The multipliers of $\ell(u)$ are the start point of Step~2, so Steps~1 and~2 give $\ell(u) = D_u(\lambda, \mu) \ge D^q(\lambda, \mu) \ge Q^\star(u) - \gamma_0$.
\end{proof}

\begin{lemma}[Penalties]\label{lem:pen}
Let $g = g_{il}$, $0 \le \kappa \le N$, $\theta \in \R$, let $x^\ast$ be a minimizer of $g(v) - \theta v$ on $\{0, \dots, \kappa\}$, and $\mathrm{pen}(v) = g(v) - \theta v - (g(x^\ast) - \theta x^\ast)$. For $v \in \{0, \dots, \kappa\}$ and $D = |v - x^\ast|$,
\[
  \mathrm{pen}(v) \ge \frac{D(D - 1)}{2(N + 1 + D)}.
\]
So $\mathrm{pen}(v) \le s$ gives $D \le D(s) := \min\bigl(N,\ 1 + 2s + \sqrt{2s(N + 1)}\bigr)$, and $D(s) \le 1 + 3\rho$ for $s \le \Theta + 1$.
\end{lemma}
\begin{proof}
Let $v > x^\ast$. Then $x^\ast + 1 \le \kappa$, so $\Delta g(x^\ast) \ge \theta$ by minimality, and $\mathrm{pen}(v) = \sum_{d=0}^{D-1}\bigl(\Delta g(x^\ast + d) - \theta\bigr) \ge \sum_{d=0}^{D-1}\bigl(\Delta g(x^\ast + d) - \Delta g(x^\ast)\bigr)$. For $X^2$, $\Delta g$ increases by $2/e_{il} \ge 2/N$ per unit, so the sum is at least $D(D - 1)/N$. For $g = \log v!$, $\Delta g(s) = \log(s + 1)$ and $\Delta g(x^\ast + d) - \Delta g(x^\ast) = \log\bigl(1 + d/(x^\ast + 1)\bigr) \ge d/(x^\ast + 1 + d) \ge d/(N + 1 + D)$. The case $v < x^\ast$ is the same with $\Delta g(x^\ast - 1) \le \theta$.
For the second claim, $D(D - 1) \le 2s(N + 1 + D)$ gives $D \le 1 + 2s + \sqrt{2s(N + 1)}$, and $D \le \kappa \le N$. If $s \le N$, then $2s \le 2\sqrt{sN}$ and $\sqrt{2s(N + 1)} \le 2\sqrt{sN}$, and $4\sqrt{(\Theta + 1)N} \le 2\sqrt2\,\rho$. If $s > N$, then $\rho^2 > 2N^2$ and $D \le N < \rho$.
\end{proof}

\begin{lemma}[Representatives and open nodes]\label{lem:reps}
\begin{enumerate}[label=(\alph*),nosep]
  \item Every entry of $\mathcal F_a(u)$ has a representative: a prefix $\alpha$ of $a$ columns that reaches $u$ through kept transitions and whose past is the value of the entry. Distinct entries have distinct representatives. In the same way, every entry of $\mathcal B_b(u)$ has a representative suffix from $u$ (columns $b + 1, \dots, c$), whose rest value is the value of the entry.
  \item For every open node $u$ of stage $j \ge 1$ there is a prefix $\alpha$ that reaches $u$ through kept transitions with $P(\alpha) \le p_{\min}(u)$ and $P(\alpha) + \ell(u) < t'$. Also $p_{\min}(u) \ge \min_\alpha P(\alpha)$ over these prefixes.
  \item The map from the paths of the network to the partial tables in the original row order is one to one; the partial table has the same value, and its remaining row totals are a permutation of $u$ inside the groups.
\end{enumerate}
\end{lemma}
\begin{proof}
\emph{(a)} By induction on the steps: a new pair of $v$ has the value of the representative of its source entry plus the value $g$ of the column, and a merge keeps the value of one pair of its group. Distinct entries of one node have distinct values, so distinct representatives.

\emph{(b)} The root has $p_{\min} = 0 = P(\emptyset)$. Let $v$ be open at stage $j + 1$, and let $u \to v$ be the kept transition that gives the minimum in (N2). By induction there is $\alpha$ to $u$ with $P(\alpha) \le p_{\min}(u)$. Then $\alpha' = \alpha + x$ has $P(\alpha') \le p_{\min}(u) + g \le p_{\min}(v)$, and $P(\alpha') + \ell(v) \le p_{\min}(u) + g + \ell(v) < t'$ because the transition is kept. The second claim follows by induction from $p_{\min}(v) \ge \min_{u \to v}(p_{\min}(u) + g)$.

\emph{(c)} The column of a path is written in the sorted row order of its node, and the sort is a fixed function of the remaining totals. So each path gives one partial table in the original order, two paths that differ at their first different column give different tables, and the value is the same because the functions $g_{il}$ are the same inside a group.
\end{proof}

\begin{lemma}[Counts]\label{lem:dpcounts}
Let $d = r - 1$ and $V_m = v_m(\rho + \sqrt m/2)^m$. Under the conditions of Proposition~\ref{prop:dpgen}:
\begin{enumerate}[label=(\alph*),nosep]
  \item \emph{Kept prefixes.} If a prefix $\alpha$ of $j$ columns reaches a node $u$ and $P(\alpha) + \ell(u) < t'$, then $\alpha = y_{\cdot, 1..j}$ for a real table $y \ge 0$ with the margins and $\|y - e\| < \rho$. If a prefix $\alpha$ and a suffix $\sigma$ from the same node have $P(\alpha) + (\text{rest value of }\sigma) < t'$, the table $(\alpha, \sigma)$ is in $B(\rho)$.
  \item \emph{Open nodes.} An open node of stage $j$ has $|u_i - R_iS_j/N| < \sqrt j\,\rho$ for all $i$; there are at most $(2\sqrt j\rho + 1)^d$ open nodes at stage $j$.
  \item \emph{Columns of an open node.} $s(u) \le \Theta + 1$. Every listed value has $|x_i - x^\ast_i| \le 1 + 3\rho$, where $x^\ast_i$ minimizes $\mathrm{pen}_i$ on $\{0, \dots, \kappa_{i,j+1}\}$, and an open node lists at most $(6\rho + 3)^d$ columns, without the runs of (N2).
  \item \emph{Minimizers.} $|x^\ast_i - u_iC_{j+1}/S_j| \le 1$ for $X^2$, and $\le 2 + 3\rho$ for the probability statistic.
  \item \emph{All nodes.} The nodes of stage $j + 1$ (made by the listed columns of the open nodes of stage $j$) have $|v_i - R_iS_{j+1}/N| \le (\sqrt j + 6)\rho + 3$, so there are $O(\rho^d)$ of them.
  \item \emph{Lists.} $f_a \le V_{d(a+1)}$, $|\mathcal F_{a+1}| \le f_a$, $\varphi_b \le V_{d(c - b + 1)}$, $|\mathcal B_{b-1}| \le \varphi_b$.
\end{enumerate}
\end{lemma}
\begin{proof}
\emph{(a)} Let $y = (\alpha, z^\star)$, with $z^\star$ of Lemma~\ref{lem:restbound} for the remaining totals of $\alpha$ (a permutation inside the groups of $u$, which does not change $\ell$, by Lemma~\ref{lem:reps}(c)). For $X^2$, $X^2(y) = P(\alpha) + \min_{\R}(\text{rest}) \le P(\alpha) + \ell(u) < t' \le t + 1$. For the probability statistic, $\sum q(y) \le P(\alpha) + Q^\star(u) \le P(\alpha) + \ell(u) + \gamma_0 < t' + \gamma_0 \le Q^\star + \Theta + 1$, because $\log v! \ge q(v)$ on the cells of $\alpha$ and $\Theta \ge t - Q^\star + \gamma_0$. Lemma~\ref{lem:center} gives $\|y - e\| < \rho$. For the second claim, $T(\alpha, \sigma) < t' $; for $X^2$ this is $X^2 < t + 1$, and for the probability statistic $\sum q \le T < t' \le Q^\star + \Theta + 1$.

\emph{(b)} Take $\alpha$ of Lemma~\ref{lem:reps}(b) and $y$ of (a). Then $u_i - R_iS_j/N = -\sum_{l \le j}(\alpha_{il} - e_{il})$ (up to a permutation inside a group, whose rows have the same $R_i$), and this is at most $\sqrt j\|y - e\|$ in absolute value. The node is fixed by $u_1, \dots, u_{r-1}$.

\emph{(c)} For $X^2$: $p_{\min}(u) \ge 0$ (pasts are sums of squares, Lemma~\ref{lem:reps}(b)) and $\ell(u) \ge 0$, so $s(u) \le t' \le \Theta + 1$. For the probability statistic: for each $\alpha$ of Lemma~\ref{lem:reps}(b), $P(\alpha) + \ell(u) \ge \sum_{\alpha}q + Q^\star(u) - \gamma_0 \ge Q^\star - \gamma_0$, because $(\alpha, z^\star)$ is a real table with the margins; so $s(u) \le t' - Q^\star + \gamma_0 \le \Theta + 1$. A listed column has $\mathrm{pen}_i(x_i) < s(u)$ for each $i$, and Lemma~\ref{lem:pen} gives the claim. The last row is fixed by the others.

\emph{(d)} For $X^2$, $x^\ast_i$ is the integer minimizer of a quadratic with real minimizer $u_iC_{j+1}/S_j \in [0, \kappa_{i,j+1}]$ (Lemma~\ref{lem:restbound}(a)). For the probability statistic, let $z^\star$ be the real table of Lemma~\ref{lem:restbound}(b) and $\xi$ an integer table with the same margins and $|\xi_{il} - z^\star_{il}| < 1$ (it exists: the polytope of the real tables between $\lfloor z^\star\rfloor$ and $\lceil z^\star\rceil$ with the margins is not empty and its matrix is totally unimodular). Let $\hat x$ be the first column of $\xi$ and $\hat v$ its node. The duals of (N1) are also duals of the rest problem at $\hat v$, with the same multipliers and smaller caps, so
\[
  g(\hat x) + \min(\text{rest at } \hat v) \ \ge\ g(\hat x) + D_{\hat v}(\lambda, \mu) \ \ge\ \ell(u) + \sum_i\mathrm{pen}_i(\hat x_i).
\]
(The second inequality is the definition of $\mathrm{pen}_i$, the identity $\sum_i(\lambda_i + \mu_{j+1})\hat x_i = \sum_i\lambda_i\hat x_i + \mu_{j+1}C_{j+1}$, and $m'_{il} \ge m_{il}$ for smaller caps.) The left side is at most $\sum_{il}\log\xi_{il}!$, and for each cell $\log\xi! \le q(\xi) + \frac12\log(N + 1) + 1$ (Stirling) and $q(\xi) \le q(z^\star) + \log(N) + 1$ (convexity of $q$, $|\xi - z^\star| < 1$). So $\sum_i\mathrm{pen}_i(\hat x_i) \le Q^\star(u) + rc(\frac32\log(N + 1) + 2) - \ell(u) \le \Gamma$, and Lemma~\ref{lem:pen} with $\Gamma \le \Theta$ gives $|\hat x_i - x^\ast_i| \le 1 + 3\rho$.

\emph{(e)} $v_i = u_i - x_i$ and $u_i - u_iC_{j+1}/S_j = u_iS_{j+1}/S_j$. With (b), (c), (d): $|v_i - R_iS_{j+1}/N| \le (S_{j+1}/S_j)\sqrt j\rho + (1 + 3\rho) + (2 + 3\rho)$.

\emph{(f)} A pair of a forward step is an entry of $\mathcal F_a(u)$ and a kept transition $u \to v$ with $P + g + \ell(v) < t'$. Its prefix (representative plus column) has $a + 1$ columns, is kept in the sense of (a), and fixes the pair (Lemma~\ref{lem:reps}(a),(c)). By (a) it is the restriction of a real table of $B(\rho)$, and it is fixed by its rows $1, \dots, r - 1$. Lemma~\ref{lem:reallattice} with $(r - 1)(a + 1)$ coordinates gives $f_a \le V_{d(a+1)}$. A pair of a backward step is a transition $u \to v$ from an open node $u$ and an entry of $\mathcal B_b(v)$ with $p_{\min}(u) + g + w' < t'$; with the prefix $\alpha$ of Lemma~\ref{lem:reps}(b), $P(\alpha) + g + w' < t'$, so the suffix of $c - b + 1$ columns is the restriction of an integer table of $B(\rho)$ (second claim of (a)); the suffix fixes its node and its pair. The center $e$ restricted to the suffix does not change under a permutation of rows inside a group. A merge does not make more entries than pairs.
\end{proof}

\begin{lemma}[Tail sums]\label{lem:drawtail}
Consider the two tails of a hypergeometric law with $M \le N$ draws outside an interval of values that contains a point $x_0$.
\begin{enumerate}[label=(\alph*),nosep]
  \item Computed as $1$ minus the probability of the interval, they cost $O(h + 1)$ operations, for an interval of $h$ values.
  \item A sum of a tail from a start $x_s$ outward, with the stop rule of our implementation (after the mode, ratio $q < 1$ and $\tau_jq/(1 - q) < 10^{-18}$ times the sum), has at most $|x_s - \mathrm{mode}| + 4 + \sqrt{21(N + 2)}$ terms.
\end{enumerate}
In the listing of a column (N2), the interval of each row has $O(\rho)$ values and $|x_0 - \mathrm{mode}| \le r(4 + 6\rho)$, so each row that is not the last one costs $O(\rho + \sqrt N)$ operations for its two tails, with~(a) or with~(b).
\end{lemma}
\begin{proof}
Part~(a) is one term for each value of the interval. Part~(b) is Lemma~\ref{lem:tailsum} with $\delta = 10^{-18}$ and Lemma~\ref{lem:hterms}(b) for the hypergeometric law ($18\log 10 + 0.02 < 42$); the terms before the mode are at most $|x_s - \mathrm{mode}| + 1$. For the last claim, the values listed in a row are within $4 + 6\rho$ of $u_iC_{j+1}/S_j$ (Lemma~\ref{lem:dpcounts}(c),(d)), so the interval has $O(\rho)$ values, and~(a) costs $O(\rho)$. For~(b), the tail starts next to the interval of the row, which contains the clipped minimizer $x_0$. In row $i$, the draw has $\mathrm{rem} = C_{j+1} - \sum_{i' < i}x_{i'}$ draws, $u_i$ successes and $\mathrm{pop} = \sum_{i' \ge i}u_{i'}$ items, so its mode is within $2$ of $\mathrm{rem}\,u_i/\mathrm{pop}$. By Lemma~\ref{lem:dpcounts}(c),(d), each listed $x_{i'}$ is within $4 + 6\rho$ of $u_{i'}C_{j+1}/S_j$. For a run of $L$ rows, only the sum $\bar x$ of the run enters $\mathrm{rem}$, and $\bar x$ is listed only if the even spread $\bar x/L$ has a penalty below $s(u)$, so $\bar x$ is within $L(4 + 6\rho)$ of $Lu_{i'}C_{j+1}/S_j$; the values inside the run do not enter $\mathrm{rem}$. So $|\mathrm{rem} - C_{j+1}\,\mathrm{pop}/S_j| \le i(4 + 6\rho)$ and $|\mathrm{rem}\,u_i/\mathrm{pop} - u_iC_{j+1}/S_j| \le i(4 + 6\rho)$. The clip to the support of the draw moves $x_0$ toward the mode. The draw of the sum of a run is the same with $Lu_i$ successes.
\end{proof}

\begin{proof}[Proof of Proposition~\ref{prop:dpgen}(a)]
Let $d = r - 1$. Every count below is a number of operations of $O(1)$ cost, up to the hash tables (one operation each) and the sorts. By Lemma~\ref{lem:dpcounts}(b),(e), each stage has $O(\rho^d)$ nodes and $O(\rho^d)$ open nodes, and $\log N \le 2\log\rho$ because $\rho^2 \ge 4N$.

\emph{Step 1: set-up.} The tables $\log v!$ and $g_{il}$ cost $O(rN)$, and the a priori bound without search $O(rc\log(rc))$. This is $O(\rho^2)$.

\emph{Step 2: bounds of the nodes.} Each node costs $O(rc)$ for $\ell$. With $O(\rho^d)$ nodes per stage, this is $O(c\rho^d)$.

\emph{Step 3: discovery without runs.} An open node lists $O(\rho^d)$ columns (Lemma~\ref{lem:dpcounts}(c)); the scans of the intervals add at most $2$ values per row call. The row calls that are not on the last row are the partial columns of rows $1, \dots, r - 2$: $O(\rho^{d-1})$, each with two tails of $O(\rho + \sqrt N)$ terms (Lemma~\ref{lem:drawtail}). The transitions of a node are sorted in $O(\rho^d\log\rho)$, and each is tested in $O(1)$. So a stage costs $O(\rho^d \cdot \rho^d\log\rho + \rho^d\cdot\rho^{d-1}(\rho + \sqrt N)) = O(\rho^{2d}\log\rho)$, and the kept transitions of a stage are $T_j = O(\rho^{2d})$.

\emph{Step 4: runs.} Let an open node have $q$ runs of equal remaining totals inside groups, of lengths $L_1, \dots, L_q$ ($\sum L_m = r$; rows not in a run are runs of length $1$). The listing of a run of length $L$ takes the sum of the run in an interval of $O(L\rho)$ values (the even spread minimizes the sum of the convex $\mathrm{pen}$, and Lemma~\ref{lem:pen}), except for the last run, whose sum is fixed, and then all its non-increasing sequences: at most $(N + 1)^{L - 1}$. So the node costs $O\bigl(\rho^{q-1}(N + 1)^{r - q}\bigr)$, plus the tails of its non-last calls, $O\bigl(\rho^{q-2}(N + 1)^{r-q}(\rho + \sqrt N)\bigr)$. The open nodes with $q$ runs have their remaining totals equal inside each run, so by Lemma~\ref{lem:dpcounts}(b) they are $O(\rho^{q-1})$. With $N + 1 = O(\rho^2)$, the runs cost $O(\rho^{2q - 2 + 2(r - q)}\log\rho) = O(\rho^{2d}\log\rho)$ per stage.

\emph{Step 5: steps of the lists.} A forward step $a \to a + 1$ costs $O(|\mathcal F_a| + \nu_a + \nu_{a+1})$, where $\nu_j$ is the number of nodes of stage $j$, for its suffix sums and loops over the nodes, $O(T_a\log\rho)$ for two searches per transition, $f_a$ hash additions, and $O(f_a\log(f_a + 2))$ for the sorts of the new lists. A backward step costs the same with $\varphi_b$ and $T_{b-1}$. The evaluations of $f_a$ and $\varphi_b$ in (N5) cost $O(T\log\rho)$ each, and there are at most $c + 2$ of them. By (N5), the step made at $(a, b)$ costs at most $\min(f_a, \varphi_b)$ pairs, and by Lemma~\ref{lem:dpcounts}(f) this is at most $\min(V_{d(a+1)}, V_{d(c - b + 1)})$. Because $a < b$, $(a + 1) + (c - b + 1) \le c + 1$, so $\min(a + 1, c - b + 1) \le \lceil c/2\rceil$, and each step costs $O(\rho^{d\lceil c/2\rceil}\log\rho)$. The lists $\mathcal F_a$ and $\mathcal B_b$ are at most the pairs of the step that made them. There are at most $c$ steps.

\emph{Step 6: join.} One pass over the two lists of each node of the meeting stage: $O(|\mathcal F_a| + |\mathcal B_a| + \nu_a)$, at most the cost of the steps that made them.

\emph{Step 7: total.} Steps 1 to 6 give $O\bigl(c\rho^{d\lceil c/2\rceil}\log\rho + c\rho^{2d}\log\rho + c\rho^d + rN\bigr)$. For $c \ge 3$, $\lceil c/2\rceil \ge 2$, so $\rho^{2d} \le \rho^{d\lceil c/2\rceil}$, and the total is $O(\rho^{d\lceil c/2\rceil}\log\rho)$.
\end{proof}

\begin{proof}[Proof of Proposition~\ref{prop:dpgen}(b)]
Let $r = c = 3$ and $d = 2$. The method runs the discovery and the forward lists only to stage $1$, and calls the closed form of the last two columns once for each kept entry of stage $1$.

\emph{Step 1: stage $1$.} As in Steps~1 to~3 above, the root lists $O(\rho^2)$ columns, with tails of $O(\rho + \sqrt N)$ terms for the $O(\rho)$ calls on the first row, and the kept entries of stage $1$ are $O(\rho^2)$ by Lemma~\ref{lem:dpcounts}(f). This costs $O(\rho^2 + \rho\sqrt N)$. If two row totals are equal, the run of Step~4 above adds $O(\rho N)$, which is $O(\rho^3)$, because $\rho^2 \ge 4N$. If the three row totals are equal, our method lists the rows one at a time, as above, unless the sequences of the run are fewer than $10^5$ or than a constant times the columns listed in this way; so this case costs $O(\rho^2)$ too.

\emph{Step 2: the listing of one call.} A call lists the count $y_0$ of the first row in the second column: a hypergeometric draw with $M = C_2 \le N$ draws. Let $F(y_0)$ be the smallest value of the rest of the statistic over the completions of $y_0$. It is a minimum over $y$ of a sum of convex functions of $y_0$, $y$ and $y_0 + y$, so the values of $y_0$ with $F(y_0)$ below $t'$ minus the past are an interval (Lemma~\ref{lem:interval}(a) for the three counts of the second column). Their tables are in $B(\rho)$ (Lemma~\ref{lem:dpcounts}(a)), so the interval has $O(\rho)$ values. The call finds the minimizer of $F$ and the two ends of the interval by searches, with $O(\log N)$ evaluations of $F$, each a search of $O(\log N)$ evaluations of $\psi$. It lists the values of the interval in increasing order, and adds the mass of the other values as two tails of the draw, summed from the ends of the interval: $O(\rho + \sqrt N)$ terms (Lemma~\ref{lem:drawtail}). So a call lists $O(\rho)$ values of $y_0$, with $O(\rho + \sqrt N + \log^2 N)$ operations besides Step~3.

\emph{Step 3: all the values of $y_0$ of one call.} For a fixed $y_0$, the count $y$ of the second row in the second column is a hypergeometric draw, with mode $\mu$, and the rest of the statistic is a convex function $\psi$ of $y$. The method finds a minimizer $m$ of $\psi$ and the two ends $y_a \le m \le y_b$ of the values with $\psi < t'$ minus the past, and needs the two tails outside these ends. $y_0$ moves by one unit at a time, and so does the number $s = C_2 - y_0$ of draws left.
\begin{itemize}[nosep]
  \item \emph{Minimizer.} It moves by at most one unit (Lemma~\ref{lem:walk}), so it costs $O(1)$ evaluations for each $y_0$, after a first search in $O(\log N)$.
  \item \emph{Ends.} With the terms extended as in the proof of Lemma~\ref{lem:gallop}, the points $(y_0, y)$ with a statistic below $t'$ form a convex set. The values of $y_0$ with a non-empty interval are consecutive (Lemma~\ref{lem:interval}(a) for the three counts of the second column), and along them each end goes up and then down, or the reverse. A table with a statistic below $t'$ is in $B(\rho)$ (Lemma~\ref{lem:dpcounts}(a)), so each end stays in an interval of length $2\rho$. So the ends move by $O(\rho)$ units in all, and the searches for them cost $O(\rho + \sqrt N)$ evaluations.
  \item \emph{Tails.} Each tail follows from the last one with one term for each unit that $s$ or the end moves (Lemma~\ref{lem:hterms}(a)): $O(\rho + \sqrt N)$ terms in all. The first two tails of each direction are new. In exact arithmetic, they are $1$ minus the probability of the interval, of $O(\rho)$ values (Lemma~\ref{lem:drawtail}(a)). Our implementation sums them from their ends; by Lemma~\ref{lem:drawtail}(b), such a sum has at most $|m - \mu| + 4 + \sqrt{21(N + 2)}$ terms, up to the constant for a smaller precision, because the terms before the mode are at most $|m - \mu| + 1$.
  \item \emph{Empty intervals.} All the values of $y$ are in the tail, and the term is the probability of $y_0$.
\end{itemize}
It remains to bound $|m - \mu|$. For the probability statistic, $\psi$ is a constant minus the logarithm of the law of $y$, so $m$ is a mode. For $X^2$, we use the center. Write $u_i$ for the remaining row totals of the entry and $s = C_2 - y_0$ for the draws left in the second column, and let $\bar u_i$, $\bar s$ and $\bar y = e_{2,2}$ be their values at the center $e$. The real minimizer of $\psi$ is a weighted mean of four points, $e_{2,2}$, $u_2 - e_{2,3}$, $s - e_{3,2}$ and $s - u_3 + e_{3,3}$ (one per cell of $\psi$, with the weights $1/e_{il}$), and each point is $\bar y$ when $u_i = \bar u_i$ and $s = \bar s$. So $|m - \bar y| \le 1 + |u_2 - \bar u_2| + |u_3 - \bar u_3| + |s - \bar s|$. The mode is within $1$ of $su_2/(u_2 + u_3)$, which is $\bar y$ at the center and moves by at most $|s - \bar s| + |u_2 - \bar u_2| + |u_3 - \bar u_3|$. By Lemma~\ref{lem:dpcounts}(e), $|u_i - \bar u_i| \le 6\rho + 3$. The mode of $y_0$ is within $2$ of $C_2u_1/(u_1 + u_2 + u_3)$, and $\bar y_0 = e_{1,2} = C_2\bar u_1/(u_1 + u_2 + u_3)$, so with Step~2, $|s - \bar s| = |y_0 - \bar y_0| \le D^\ast + 6\rho + 5$. If $m$ is an end of the support, the bound on $|m - \mu|$ still holds: $\mu$ is in the support, so $m$ is closer to $\mu$ than the minimizer over all the integers. So $|m - \mu| = O(\rho + \sqrt N)$, and one call costs $O(\rho + \sqrt N)$.

\emph{Step 4: total.} There are $O(\rho^2)$ calls, one for each kept entry of stage $1$. Steps~1 to~3 give $O\bigl(\rho^3 + \rho^2(\rho + \sqrt N)\bigr) = O(\rho^3)$, because $\rho^2 \ge 4N$.
\end{proof}

\begin{proof}[Proof of Proposition~\ref{prop:dpgen}(c)]
Let $d = r - 1$, $m = (c + 1)/2$, $h = \lfloor r/2\rfloor$, and $E = d(c - 1)/2 + \lceil r/2\rceil$. Column $m$ becomes two steps: its first $h$ cells, then its other $r - h$ cells, with the half-way stage between them. A node of this stage is the vector of the $r$ remaining row totals; their sum is not fixed. The proof of part~(a) applies, with three changes.

\emph{Nodes and transitions.} Lemma~\ref{lem:dpcounts}(b),(e) hold at the half-way stage with the same proofs and $r$ free totals: $O(\rho^r)$ nodes. A step adds $h$ free cells, or $r - h - 1$ (the sum of the last cells is fixed by the node), so the kept transitions of the two steps are $O(\rho^{d+h} + \rho^{2r-h-1})$. Both exponents are at most $2d + \lceil r/2\rceil \le E$, because $c \ge 5$.

\emph{Lists.} Lemma~\ref{lem:dpcounts}(a) holds at the half-way nodes, because $\ell$ satisfies Lemma~\ref{lem:restbound}. A forward entry of the half-way stage has a representative prefix with $d(m - 1) + h$ free counts. A backward entry has a representative suffix with $d(c - m) + (r - h)$ free counts: the total of column $m$ does not fix its last $r - h$ cells, because the sum of the first $h$ cells is not part of the suffix. By Lemma~\ref{lem:reallattice}, the lists of the half-way stage have $O(\rho^E)$ pairs. The lists of the other stages are those of part~(a), with at most $d(m - 1)$ or $d(c - m)$ free counts.

\emph{Total.} The two sides meet at the half-way stage. Steps 1 to 7 of part~(a) give $O\bigl(c\rho^E\log\rho + c\rho^{2d + \lceil r/2\rceil}\log\rho + c\rho^r + rN\bigr) = O(\rho^E\log\rho)$.
\end{proof}

\begin{proof}[Proof of Theorem~\ref{thm:dpmitm} and of Proposition~\ref{prop:t23}(b)]
By Proposition~\ref{prop:dpgen}, it is enough to bound $\rho^2 = 2N(\Theta + 2)$. Also $\Theta = O(N\log N)$ for fixed $r$ and $c$, so $\log\rho = O(\log N)$.

\emph{$X^2$.} Here $\Theta = \max(t, 0)$. Part~(b) of the paragraph on $r \times c$ tables gives $t \le \frac{8rc}{3}\log\frac{2rc}{p} = O(1 + \log(1/p))$ when $\log(1/p) \le \zeta N$ and $N \ge N_0$, with $\zeta$ and $N_0$ that depend only on $r$, $c$ and $\gamma$. In the other cases, use $t \le X^2(x^{\mathrm{obs}}) \le (r - 1)N$: it is at most $(r - 1)\log(1/p)/\zeta$ when $\log(1/p) > \zeta N$, and at most $(r - 1)N_0$ when $N < N_0$. So $\rho^2 = O(N(1 + \log(1/p)))$ in all cases. For $c \ge 4$, Proposition~\ref{prop:dpgen}(a) gives the theorem. For a $3 \times 3$ table, part~(b) gives $O(\rho^3) = O\bigl((N(1 + \log(1/p)))^{3/2}\bigr)$.

\emph{Probability statistic.} Let $K = \sum_i\log R_i! + \sum_j\log C_j! - \log N!$, so $T(x) = K - \log\Pr(X = x)$, and $\Lambda = t - Q^\star = (K - Q^\star) + \log(1/\Pr(X = x^{\mathrm{obs}})) - \tau$.
With $\sigma(v) = \log v! - v\log v + v \in [\frac12\log(2\varpi v), \frac12\log(2\varpi v) + \frac1{12v}]$ for $v \ge 1$, $K - Q^\star = \sum_i\sigma(R_i) + \sum_j\sigma(C_j) - \sigma(N) \le \frac{r + c - 1}{2}\log(2\varpi N) + \frac{r + c}{12}$.
The tail $\{T \ge t\}$ is the set of the tables with $\Pr(X = x) \le e^\tau\Pr(X = x^{\mathrm{obs}})$. There are at most $(N + 1)^{(r-1)(c-1)}$ tables, so $p \le (N + 1)^{(r-1)(c-1)}e^\tau\Pr(X = x^{\mathrm{obs}})$, and
\[
  \Lambda \le \log(1/p) + (r - 1)(c - 1)\log(N + 1) + \frac{r + c - 1}{2}\log(2\varpi N) + \frac{r + c}{12}.
\]
So $\Theta \le \max(\Lambda, 0) + \Gamma = \log(1/p) + O(rc\log N)$, and $\rho^2 = O(N(1 + \log(1/p) + rc\log N))$. These bounds need no condition on the margins.
\end{proof}

\begin{remark}[Underflow in the tail sums]\label{rem:underflow}
In floating point, a term of a tail sum below the smallest positive double is $0$. The ratio test of the stop rule needs a positive previous term, so without care a tail sum that starts in this region would run to the end of the support of the draw, $O(N)$ terms. This can happen only when the start is more than about $\sqrt{1490\,v}$ from the mode, where $v$ is the variance of the draw, that is for $\Theta$ above several hundred ($p$ far below $10^{-100}$). Our implementation stops a tail sum at its first zero term after the mode: the terms decrease after the mode, so all the next terms are $0$ too. So Lemma~\ref{lem:drawtail} also holds in floating point. For $3 \times 3$ tables and $p$ below about $10^{-270}$, the updates of the tails stop (Appendix~\ref{app:impl}), and each tail is summed from its end; the bound $O(\rho^3)$ of Proposition~\ref{prop:dpgen}(b) is then not proved for our implementation.
\end{remark}

\paragraph{The Mann--Whitney test.}
\begin{proof}[Proof of Proposition~\ref{prop:ranklist}]
Let $L_{\mathrm{gap}} = \sum_i\log(c_i + 1) + 25\log 10$ (the $L$ of the proposition) and $\sigma^2 = n_1(N - n_1)/N$. We prove the explicit bound
\[
  O\bigl(\rho_L^{\lceil k/2\rceil}\log\rho_L + k^2N\bigr), \qquad \rho_L^2 = \tfrac N2\bigl(L_{\mathrm{gap}} + \log\sigma + 1.1\bigr),
\]
The listed outcomes have a probability above $e^{-L_{\mathrm{gap}}}$, so they lie in a ball of radius $\rho_L$ around the expected counts, for any margins; the listing is meet in the middle restricted to this ball.

Let $H = \{x : \log\Pr(X = x) > -L_{\mathrm{gap}}\}$ and $m = n_1c/N$. The groups are $A$ (the $a = \lceil k/2\rceil$ levels of largest total) and $B$ (the others); $F_P$ is the smallest sum of $-\log\binom{c_i}{x_i}$ for a given total (Lemma~\ref{lem:sums}, exact for these convex functions).

\emph{Notation of the listing.} $L_{\mathrm{cut}} = L_{\mathrm{gap}} - \log\binom{N}{n_1}$, so $H$ is the set of the outcomes with $-\sum_i\log\binom{c_i}{x_i} < L_{\mathrm{cut}}$. For a key, $p_a$ and $p_b$ are the smallest values of this sum over the outcomes of $A$ and of $B$. In a call on level $i$ of a group, $\mathrm{cap}_i$ is the total of the levels of the group up to $i$, $\phi_P(s)$ is the smallest value of the sum over the group when the counts after $i$ are those of the prefix and $x_i = s$, and $\lim_P$ is $L_{\mathrm{cut}}$ minus the smallest value of the sum over the other group.

\emph{Step 1: ignored outcomes.} A pair $(x_A, x_B)$ is not counted only if $x_A$ or $x_B$ is not listed. If $x_A$ is not listed, $-\sum_{A}\log\binom{c_i}{x_i} \ge L_{\mathrm{cut}} - F_P^B(n_1 - r)$, so $x \notin H$; the same holds for $B$. The outcomes are at most $\prod_i(c_i + 1)$, so the mass outside $H$ is at most $\prod_i(c_i + 1)e^{-L_{\mathrm{gap}}} = 10^{-25}$. By Lemma~\ref{lem:ignore}, this bounds the error of each tail.

\emph{Step 2: radius.} For $x \in H$, Lemma~\ref{lem:hradius}(c), first claim (which needs no condition on the margins), gives $e^{-L_{\mathrm{gap}}} < \frac{e^2}{\sqrt{2\varpi}}\sigma e^{-G(x)/2}$, so $G(x) < 2(L_{\mathrm{gap}} + \log\sigma + 1.09)$, and Lemma~\ref{lem:hradius}(b) gives $\|x - m\|^2 \le NG(x)/4 < \rho_L^2$.

\emph{Step 3: every call is a prefix of $H$.} For a call on the levels $i, i - 1, \dots$ of a group with total $M$ left, prefix counts $x_{>i}$ in the group and the key $r$, the call is made only if $\min_s\phi_P(s) < \lim_P$ (at the top, $p_a + p_b < L_{\mathrm{cut}}$; below, the test $\phi_P(s) < \lim_P$ of the parent loop). This says that the prefix, completed by the smallest sums of its group and of the other group, is in $H$. In the same way, each value $s$ of a loop with $\phi_P(s) < \lim_P$ is the next count of a point of $H$. So the calls and the loop values of level $i$ in group $A$ are fixed by $(S_A, x_{i+1}, \dots, x_{a})$ for a point of $H$; this map is $\sqrt{a + 1}$-Lipschitz, and Lemma~\ref{lem:reallattice} bounds their number by $O(\rho_L^{a - i + 1})$ over all keys. The leaves (one count left) are $O(\rho_L^a)$, the other calls $O(\rho_L^{a-1})$, and the same for $B$ with $\lfloor k/2\rfloor \le a$.

\emph{Step 4: cost of a call.} A call walks from $s_0 = \mathrm{round}(Mc_i/\mathrm{cap}_i)$ to a minimizer $s^\ast$ of the convex $\phi_P$, then scans its two loops. The scan visits the values with $\phi_P(s) < \lim_P$, counted in Step~3, plus two. For the walk, $s^\ast$ is a coordinate of a point $x$ of $H$ (Step 3), $M$ is the sum of the coordinates of $x$ on the levels left in the group, and $\sum_{\text{these levels}}m_l\,c_i/\mathrm{cap}_i = m_i$; so $|s_0 - s^\ast| \le |Mc_i/\mathrm{cap}_i - m_i| + |m_i - s^\ast| + 1 \le (\sqrt k + 1)\rho_L + 1$. The non-leaf calls are $O(\rho_L^{a-1})$, so the walks cost $O(\rho_L^a)$. Under (H), Lemma~\ref{lem:hguess} bounds each walk by a constant.

\emph{Step 5: keys, sorts and searches.} The loop over the keys has at most $N + 1$ values, each with $O(1)$ tests. A key $r$ with a listing has $r = S_A(x)$ for some $x \in H$. For each key, the list of $B$ is sorted ($O(|L_B|\log|L_B|)$), and each leaf of $A$ makes one search (two for the two-sided test) in it, $O(\log\rho_L)$. With Step~3 this is $O(\rho_L^a\log\rho_L)$.

\emph{Step 6: tables.} The smallest sums of each group cost $O(k^2N)$ (greedy over the group for each total up to $n_1$), and the table of $\log j!$ costs $O(N)$.

Steps 3 to 6 give the explicit bound. With $L_{\mathrm{gap}} \le k\log(N + 1) + 57.6$ and $\log\sigma \le \frac12\log N$, $\rho_L^2 = O(kN\log N)$. For a fixed $k$, this gives the bound of the proposition.
\end{proof}

\begin{proof}[Proof of Proposition~\ref{prop:rankdp}]
\emph{Part (a).} Let $n_\ast = \min(n_1, N - n_1)$ and $L_\eta = \log(2/\eta)$. We prove that the pass over the levels costs
\[
  V = O\bigl(Nn_\ast L_\eta\,(k + \min(N, \sqrt{kNL_\eta}))\bigr)
\]
operations and drops a probability of at most $\eta V$. Because $k \le N$, $k \le \min(N, \sqrt{kNL_\eta})$, and this gives the bound of the proposition.

Write $J_c$ and $S_c$ for the count of the first row and its partial score sum after $c$ levels of the pass, $C_c$ for the number of items of these levels, and $L = L_\eta$. The scores of our implementation are $T_l = 2\,\mathrm{midrank}_l - (N + 1)$, integers; the scores of the first $C_c$ items of a pass lie in an interval of width $w_c \le 2C_c \le 2N$.

\emph{Step 1: computed values.} Each computed entry is the sum of the probabilities of the paths that were not pruned, so it is at most $\Pr(J_c = j, S_c = s)$, and each computed row mass is at most $\Pr(J_c = j) \le 1$.

\emph{Step 2: concentration.} Under the null law, $J_c$ is hypergeometric, and its law is the same if the roles of the draws and of the marked items, or of the two rows, are exchanged. By the inequality of \citet{hoeffding1963} for draws without replacement, $\Pr(|J_c - \mathrm{E}[J_c]| \ge v) \le 2e^{-2v^2/n_\ast}$. Given $J_c = j$, the first row takes a uniform set of $j$ of the $C_c$ items, so, with $m_j = \min(j, C_c - j) \le n_\ast$ (the complement has $C_c - j$ items and the same sum up to a constant), $\Pr(|S_c - \mathrm{E}[S_c \mid j]| \ge v \mid J_c = j) \le 2e^{-2v^2/(m_jw_c^2)}$. Given $J_{c-1} = j$, the count $X_c$ of the level is hypergeometric with $c_i$ draws, and $\Pr(|X_c - \mathrm{E}[X_c \mid j]| \ge v \mid J_{c-1} = j) \le 2e^{-2v^2/c_i}$.

\emph{Step 3: sizes.} The two prunings remove entries at the ends of each row, first the decided states and then the entries below $\eta$. After this trim, a non-empty row has its two end entries at least $\eta$; by Step~1 these states have $\Pr(J_c = j, S_c = s) \ge \eta$, so $\Pr(J_c = j) \ge \eta$ and $\Pr(S_c = s \mid j) \ge \eta$. Step~2 gives at most $\bar R = \sqrt{2n_\ast L} + 1$ rows, each of length at most $\bar L = w_c\sqrt{2n_\ast L} + 1 \le 2N\sqrt{2n_\ast L} + 1$. A step $(j, x)$ is kept only if $w\cdot\mathrm{mass} \ge \eta$, so $\Pr(X_c = x \mid j) \ge \eta$, and a row has at most $X_i = \min(c_i + 1, \sqrt{2c_iL} + 1)$ kept steps. Before the trim, a new row is the union of the shifted source rows: the sources lie within $w_{c-1}\sqrt{n_\ast L/2}$ of $j\mu_{c-1}$ ($\mu_{c-1}$ the mean score of the first $C_{c-1}$ items), and $s + T_ix = j'\mu_{c-1} + x(T_i - \mu_{c-1}) + (s - j\mu_{c-1})$ with $|T_i - \mu_{c-1}| \le 2N$ and at most $\bar R$ values of $x$ for a fixed $j' = j + x$; so a new row has at most $2\bar L$ entries, and the new rows are at most $\bar R$ (their $j'$ has $\Pr(J_c = j') \ge \eta$).

\emph{Step 4: work of a level.} The level evaluates $\Pr(X_c = x \mid j)$ for every row and every $x$: $\bar R(c_i + 1)$. The multiply-adds are at most $\bar R\bar L X_i$. The allocation and the trim are at most $2\bar R\bar L$: with the cumulative sums $G(m)$ of the $m$ smallest scores of the $N$ items, the rank sum of $r$ items taken after the first $C_c$ ones is between $G(C_c + r) - G(C_c)$ and $G(N) - G(N - r)$, so one entry is tested in $O(1)$. The sort of the steps costs $O(\bar RX_i\log(\bar RX_i))$. Over the levels, with $\sum_iX_i \le \min(N + k,\ k + \sqrt{2L}\sum_i\sqrt{c_i})$ and $\sum_i\sqrt{c_i} \le \sqrt{kN}$, and $\bar R\bar L = O(Nn_\ast L)$, the pass costs $O\bigl(Nn_\ast L(k + \min(N, \sqrt{kNL}))\bigr)$.

\emph{Step 5: error.} The pass drops only steps with a probability below $\eta$ and end entries below $\eta$. Each is counted in the work of Step~4, so the dropped probability is at most $\eta V$. Every outcome is in exactly one of three cases: it passes through a dropped step or state; or it passes through a decided state, and its side of $w$ is known; or it reaches the end with $W = w$, because after the last level every state with $W \ne w$ is decided. The outcomes of the first case have together the dropped probability, because the steps of a row have probabilities that sum to $1$. So Lemma~\ref{lem:ignore}, with $C$ the outcomes of the two other cases, bounds the error of each tail by the dropped probability.

\emph{Step 6: tables.} The tables of $\log j!$ and of $G$ cost $O(N)$, at most $O(V)$.

\emph{Part (b).} A step or a state is dropped at most once. At each level, the steps are the pairs of a row $j \le n_1$ and a count $x \le c_i$: at most $(n_1 + 1)(c_i + 1)$, so at most $(n_1 + 1)(N + k)$ over the levels. The states of a level are the pairs $(j, s)$ with $j \le n_1$, and the scores of $j$ items have a sum in an interval of at most $2jN + 1$ integers: at most $(n_1 + 1)(2n_1N + 1)$ states, so at most $k(n_1 + 1)(2n_1N + 1)$ over the levels. So at most $D$ steps and states are dropped, each with a probability below $\eta$, and the dropped probability is at most $\eta D = \varepsilon$. Because $n_1 \le N$ and $k \le N$, $D \le N(N + 1)(2N^2 + 3) \le 10N^4$, so $L = \log(2D/\varepsilon) \le \log(20N^4/\varepsilon) = O(\log(N/\varepsilon))$ for $N \ge 2$. With $\min(N, \sqrt{kNL}) \le N$, Part~(a) gives the cost $O(N^3\log(N/\varepsilon))$.
\end{proof}

\subsection{Certified bounds for tables}\label{app:proofs-bounds}

This section proves the bounds for tables of Sections~\ref{sec:chernoff} and~\ref{sec:fourier}. A note in the repository (folder \texttt{benchmarks/table\_bounds/note}) bounds the rounding errors of each step; the implementation adds these bounds to the results. Write the table with $r \le c$, margins $n_i$ and $c_j$, total $N$, the law~\eqref{eq:rxc}, and $T = \sum_{ij}g_{ij}(x_{ij})$, where $g_{ij}$ is the term of a cell of $X^2$ or of the probability statistic (the constant $\kappa$ of Section~\ref{sec:chernoff} is included in the $g_{ij}$). Let $t$ be the threshold of the p-value, $p = \Pr(T \ge t)$.

\begin{lemma}[Windows]\label{lem:windows}
Let $[l_{ij}, h_{ij}]$ be any intervals of values, $G$ the set of the tables with $x_{ij} \in [l_{ij}, h_{ij}]$ for every cell, and $\varepsilon_G$ the sum over the cells of the probability of $x_{ij}$ outside $[l_{ij}, h_{ij}]$. Then $\Pr(X \notin G) \le \varepsilon_G$. Each $x_{ij}$ has a hypergeometric law, and its tail beyond a value $x_0$ past the mode is at most $h(x_0)/(1 - q)$, with $h$ the probabilities of the law and $q = h(x_0 + 1)/h(x_0)$.
\end{lemma}
\begin{proof}
The first claim is the union bound. The cell $x_{ij}$ counts the subjects of row $i$ among the $c_j$ subjects of column $j$, so it is hypergeometric. The ratio $h(x + 1)/h(x)$ decreases with $x$ (Lemma~\ref{lem:hterms}(b)), so after $x_0$ each ratio is at most $q < 1$, and the tail is at most a geometric series.
\end{proof}

\begin{lemma}[Moment generating function]\label{lem:mgf}
For a real or complex $z$, let $\phi_{ij}(x) = e^{zg_{ij}(x)}/x!$ for $x \in [l_{ij}, h_{ij}]$, and $\phi_{ij}(x) = 0$ otherwise. Then $\mathrm{E}[e^{zT}\mathbf{1}_G] = \Phi(z)/\Phi_0$, with $\Phi(z) = \sum_x\prod_{ij}\phi_{ij}(x_{ij})$ over the integer tables $x$ with the margins, and $\Phi_0 = N!/(\prod_in_i!\prod_jc_j!)$. For $s > 0$,
\[
  p \le \varepsilon_G + e^{-st}\,\frac{\Phi(s)}{\Phi_0}, \qquad 1 - p \le \varepsilon_G + e^{st}\,\frac{\Phi(-s)}{\Phi_0}.
\]
\end{lemma}
\begin{proof}
By~\eqref{eq:rxc}, $\Pr(X = x) = \prod_{ij}(1/x_{ij}!)/\Phi_0$, so $\mathrm{E}[e^{zT}\mathbf{1}_G] = \sum_{x \in G}\Pr(X = x)\prod_{ij}e^{zg_{ij}(x_{ij})} = \Phi(z)/\Phi_0$. For the first bound, $p \le \Pr(X \notin G) + \Pr(T \ge t, X \in G)$, and $\mathbf{1}[T \ge t] \le e^{s(T - t)}$; take the expectation on $G$. The second bound is the same with $\mathbf{1}[T < t] \le e^{s(t - T)}$.
\end{proof}

\begin{lemma}[Young's inequality]\label{lem:young}
For a row $i$, let $U_i(y) = \prod_j\phi_{ij}(y_j)$ for $y \in \mathbb{Z}^c$ with $\sum_jy_j = n_i$, and $U_i(y) = 0$ otherwise. For real $s$ and exponents $p_i \in [1, \infty]$ with $\sum_i1/p_i = r - 1$,
\[
  \Phi(s) \le \prod_i\|U_i\|_{p_i}, \qquad \|U_i\|_{p}^{p} = \bigl(\phi_{i1}^{p} * \cdots * \phi_{ic}^{p}\bigr)(n_i),
\]
where the last convolution is on $\mathbb{Z}$.
\end{lemma}
\begin{proof}
The tables with the margins are the $r$-tuples of rows $(y_1, \dots, y_r)$ with $\sum_iy_i = (c_1, \dots, c_c)$, so $\Phi(s) = (U_1 * \cdots * U_r)(c_1, \dots, c_c)$, a convolution on $\mathbb{Z}^c$ with the counting measure. Young's inequality, $\|f * g\|_{\rho} \le \|f\|_{p}\|g\|_{q}$ for $1/p + 1/q = 1 + 1/\rho$, gives by induction $\|f_1 * \cdots * f_r\|_\infty \le \prod_i\|f_i\|_{p_i}$ when $\sum_i1/p_i = r - 1$. The value at one point is at most the sup norm. The norm of $U_i$: $\|U_i\|_p^p$ is the sum over $y$ with $\sum_jy_j = n_i$ of $\prod_j\phi_{ij}(y_j)^p$, the value at $n_i$ of the convolution of the sequences $\phi_{ij}^p$.
\end{proof}

\begin{lemma}[Periodic lattice]\label{lem:alias}
Let $K_j$ be the function of column $j$ on $\mathbb{Z}^{r-1}$ (the counts of the first $r - 1$ rows), so that $\Phi(z) = (K_1 * \cdots * K_c)(n_1, \dots, n_{r-1})$. For periods $M_1, \dots, M_{r-1}$, let $V$ be the value at $(n_1, \dots, n_{r-1})$ modulo $M$ of the cyclic convolution of the periodized $K_j$. Then $V = \Phi(z) + \sum_{a \ne 0}(K_1 * \cdots * K_c)(n + Ma)$, over the integer vectors $a$. For $z = i\xi$ with a real $\xi$, $|V - \Phi(z)| \le V_0 - \Phi(0)$, where $V_0$ is the value of $V$ for $z = 0$, and $\Phi(0) = \Phi_0\Pr(X \in G) \ge \Phi_0(1 - \varepsilon_G)$.
\end{lemma}
\begin{proof}
Periodization commutes with convolution, which gives the first identity. For $z = i\xi$, $|\phi_{ij}(x)| = 1/x!$ is the value of $\phi_{ij}$ for $z = 0$, so each term of the sum has a modulus at most the same term for $z = 0$; these terms sum to $V_0 - \Phi(0)$, and $\Phi(0)/\Phi_0 = \Pr(X \in G)$ by Lemma~\ref{lem:mgf} with $z = 0$.
\end{proof}
The cyclic convolution is computed with the fast Fourier transform; Theorem~24.2 of \citet{higham2002} bounds its rounding error, and the implementation adds this bound (with the errors of the entries of the $K_j$), so the computed interval of $\chi(\xi) = \Phi(i\xi)/\Phi_0$ is certified.

\begin{theorem}[Fourier bounds]\label{thm:fourier}
Let $T_0 \in \R$ and $P > 0$, $Y = (T - T_0)/P \bmod 1$, and let $\mathrm{wrap} \ge \Pr(T \notin [T_0, T_0 + P), X \in G)$. Let $S_+$ and $S_-$ be the trigonometric polynomials of degree $H$ of \citet[Theorem~18]{vaaler1985} with $S_-(y) \le \mathbf{1}[y \in I] \le S_+(y)$ for all $y \in \R/\mathbb{Z}$, for the arcs $I = [a_+, 1]$ and $I = [a_-, 1)$, with $a_+ < (t - T_0)/P < a_-$. Then
\[
  \mathrm{E}\bigl[S_-(Y)\mathbf{1}_G\bigr] - \mathrm{wrap} \le p \le \mathrm{E}\bigl[S_+(Y)\mathbf{1}_G\bigr] + \mathrm{wrap} + \varepsilon_G,
\]
and $\mathrm{E}[S(Y)\mathbf{1}_G] = \sum_{|q| \le H}\hat S(q)\,e^{-2\varpi iqT_0/P}\chi(2\varpi q/P)$, with $\hat S(q)$ the coefficients of $S$.
\end{theorem}
\begin{proof}
On $G$, if $T \in [T_0, T_0 + P)$, then $Y = (T - T_0)/P \in [0, 1)$, and $T \ge t$ gives $Y > a_+$, so $S_+(Y) \ge 1$; also $S_+ \ge 0$ everywhere. So $\mathbf{1}[T \ge t]\mathbf{1}_G \le S_+(Y)\mathbf{1}_G + \mathbf{1}[T \notin [T_0, T_0 + P)]\mathbf{1}_G$, and $p \le \Pr(X \notin G) + \mathrm{E}[S_+(Y)\mathbf{1}_G] + \mathrm{wrap}$. For the lower bound, $S_- \le 1$ everywhere, and $S_-(Y) > 0$ needs $Y \ge a_-$, so, for $T \in [T_0, T_0 + P)$, $T \ge t$: $S_-(Y)\mathbf{1}_G \le \mathbf{1}[T \ge t] + \mathbf{1}[T \notin [T_0, T_0 + P)]\mathbf{1}_G$. The last identity holds because $e^{2\varpi iqY} = e^{2\varpi iq(T - T_0)/P}$ for an integer $q$.
\end{proof}
The interval has a width of about $Pf(t)/(H + 1)$, where $f$ is the density of $T$ near $t$, because $S_+ - S_-$ is at most a Fej\'er kernel of mass $1/(H + 1)$ at each end of the arc. The implementation takes $T_0$ and $P$ such that Chernoff bounds (Lemmas~\ref{lem:mgf} and~\ref{lem:young}) make $\mathrm{wrap}$ at most $10^{-4}$ of the target, and computes the two bounds for $H = 1, \dots, 16$, then each time $H$ grows by a sixteenth, until the width is at most $2\%$ of $p_+$ or the time limit; a sum that cannot finish in the time left is not started.

\subsection{The conditional lower bound}\label{app:proofs-lower}

We prove Theorem~\ref{thm:lower}. Lemma~\ref{lem:conv} gives the form of $k$-SUM with a sum of indices; Lemma~\ref{lem:box} bounds from below the probabilities near the expected counts; Lemma~\ref{lem:embed} builds the test. The lists are indexed from $0$. The model is the one of Theorem~\ref{thm:lower}: words of $O(\log N)$ bits, and random draws.

\begin{lemma}[$k$-SUM with a sum of indices]\label{lem:conv}
Let $k \ge 3$ and $\beta \ge 1$. \emph{Convolution-$k$-SUM} is the following problem: given lists $L_1, \dots, L_{k-1}$ of $N$ integers and a list $b$ of $(k-1)(N-1) + 1$ integers, decide if there are indices $v_1, \dots, v_{k-1}$ with
\[
  L_1[v_1] + \dots + L_{k-1}[v_{k-1}] + b[v_1 + \dots + v_{k-1}] = 0.
\]
Suppose that, for some $\varepsilon > 0$, a randomized algorithm decides Convolution-$k$-SUM on integers of absolute value at most $N^{4\beta}$, with an error probability of at most $1/3$, in $O(N^{\lceil k/2\rceil - \varepsilon})$ operations. Then, for some $\delta > 0$, a randomized algorithm decides with an error probability of at most $1/3$ whether $k$ lists of $N$ integers of absolute value at most $N^\beta$ contain one number from each list with sum $0$, in $O(N^{\lceil k/2\rceil - \delta})$ operations.
\end{lemma}
This is Lemma~7 of \citet{abboud2013}, whose proof is written for odd $k$; we need even $k$. We follow their proof, with the hashing modulo a random prime of \citet{chanhe2020}.
\begin{proof}
Let $L'_1, \dots, L'_k$ be the $k$ lists, $U = N^\beta$, $\gamma = \varepsilon/(k + 2\varepsilon)$, and $q = \lceil N^{1-\gamma}\rceil$.

\emph{Step 1: hashing.} Draw a prime $P$ uniformly among the primes of $[q, 2q]$ (draw numbers of $[q, 2q]$ until one is prime: $O(\log q)$ draws on average, each tested in $O(\log^{O(1)} q)$ operations), and let $h(x) = x \bmod P$. If $a_1 + \dots + a_k = 0$, then $h(a_k) \equiv -(h(a_1) + \dots + h(a_{k-1})) \pmod P$. For $x \ne y$ in $[-U, U]$, the nonzero integer $x - y$ has at most $\log(2U)/\log q$ prime factors in $[q, 2q]$, and $[q, 2q]$ holds at least $q/(2\log q)$ primes for $q$ large. So $\Pr(h(x) = h(y)) \le 2\log(2U)/q$.

\emph{Step 2: buckets.} Put the numbers of each list $L'_i$ in the $P$ buckets of their hash values. Let $R = \lceil 6k(1 + 2N\log(2U)/q)\rceil$. Fix a solution $(a_1, \dots, a_k)$. By Step~1, the bucket of $a_i$ holds at most $1 + 2N\log(2U)/q$ numbers of $L'_i$ in expectation, so it holds more than $R$ numbers with a probability of at most $1/(6k)$ (Markov's inequality). So the $k$ buckets of the solution hold at most $R$ numbers each with a probability of at least $5/6$.

\emph{Step 3: instances.} Let $D = 3kU$. For each $(r_1, \dots, r_k) \in \{1, \dots, R\}^k$, let $L_i[v]$, for $i < k$ and $0 \le v < P$, be the $r_i$-th number of bucket $v$ of $L'_i$, and $b[s]$, for $0 \le s \le (k-1)(P-1)$, be the $r_k$-th number of bucket $(-s) \bmod P$ of $L'_k$; when a bucket has fewer numbers, the value is $D$. A solution of this instance is a solution of $k$-SUM: a sum with a value $D$ is at least $D - (k-1)U > 0$. Conversely, a solution of $k$-SUM whose buckets hold at most $R$ numbers is a solution of the instance where $r_i$ is the rank of $a_i$ in its bucket, with $v_i = h(a_i)$. The values are at most $D \le P^{4\beta}$ for $N$ large, because $U = N^\beta \le (2P)^{\beta/(1-\gamma)} \le (2P)^{2\beta}$.

\emph{Step 4: cost and error.} Decide each of the $R^k$ instances with the algorithm of the lemma, repeated $O(k\log R)$ times with a majority vote, so that its error probability is at most $1/(6R^k)$; answer ``yes'' if one instance has a solution. If there is no solution, the answer is wrong with a probability of at most $1/6$. If there is one, it is wrong with a probability of at most $1/6 + 1/6$ (Steps~2 and~4). The cost is $O(kN + R^k k\log R\,(kP + P^{\lceil k/2\rceil - \varepsilon}))$. With $R = O(k^2N^{\gamma}\log N)$ and $P \le 2N^{1-\gamma}$, this is $O(N^{k\gamma + (1-\gamma)(\lceil k/2\rceil - \varepsilon)}\log^{k+1} N)$. For even $k$, the exponent is $k/2 - \varepsilon + \gamma(k/2 + \varepsilon) = k/2 - \varepsilon/2$; for odd $k$, it is at most $\lceil k/2\rceil - \varepsilon/2$. Take $\delta = \varepsilon/3$.
\end{proof}

\begin{lemma}[Probabilities near the expected counts]\label{lem:box}
Let $k \ge 2$ and $A \ge 2$. Let $X$ have the multinomial law of $n$ draws in $k$ categories of equal probabilities, with $m = n/k$ an integer and $n \ge 36A^2k^2$. Every $x$ with $\sum_i x_i = n$ and $|x_i - m| \le A\sqrt n$ for all $i$ has
\[
  \Pr(X = x) \ge \tfrac34(3A)^{-(k-1)}e^{-6A^2k^2}\,n^{-(k-1)/2}.
\]
\end{lemma}
\begin{proof}
Let $\mathrm{Box}$ be the set of these $x$.
\emph{Step 1.} $\operatorname{Var}[X_i] = n(1/k)(1 - 1/k)$, so Chebyshev's inequality and a union bound give $\Pr(X \notin \mathrm{Box}) \le 1/A^2 \le 1/4$.
\emph{Step 2.} An outcome of $\mathrm{Box}$ is fixed by its first $k - 1$ counts, so $|\mathrm{Box}| \le (2A\sqrt n + 1)^{k-1} \le (3A\sqrt n)^{k-1}$. So some $y \in \mathrm{Box}$ has $\Pr(X = y) \ge \frac34(3A\sqrt n)^{-(k-1)}$.
\emph{Step 3.} Let $x \in \mathrm{Box}$. Go from $y$ to $x$ by moves of one unit, each from a category where the current point is above $x$ to one where it is below. Each count stays between $y_i$ and $x_i$, so the path stays in $\mathrm{Box}$, and it has $L = \frac12\sum_i|x_i - y_i| \le kA\sqrt n$ moves. A move $z \mapsto z - e_i + e_l$ multiplies the probability by $z_i/(z_l + 1) \ge (m - A\sqrt n)/(m + A\sqrt n + 1) \ge 1 - u$, with $u = 3Ak/\sqrt n \le 1/2$. With $1 - u \ge e^{-2u}$, the path multiplies the probability by at least $e^{-2uL} \ge e^{-6A^2k^2}$.
\end{proof}

\begin{lemma}[The test]\label{lem:embed}
Let $k \ge 3$, $V \ge 1$, lists $L_1, \dots, L_{k-1}$ of $N$ integers in $[0, V]$, a list $b$ of $(k-1)(N-1) + 1$ integers in $[0, V]$, and $S \in [0, kV]$. Let
\[
  m = \lceil 4N^2\rceil, \quad n = km, \quad \ell = m - \lfloor N/2\rfloor, \quad \ell_k = n - (k-1)\ell, \quad \Lambda = kV + 1,
\]
$W = \{\ell, \dots, \ell + N - 1\}$,
$g_i(v) = L_i[v - \ell]$ for $v \in W$ and $g_i(v) = \Lambda$ otherwise ($i < k$), and $g_k(v) = b[\ell_k - v]$ for $0 \le \ell_k - v \le (k-1)(N-1)$ and $g_k(v) = 0$ otherwise. Let $T = \sum_i g_i(x_i)$ and $p(t) = \Pr(T(X) \ge t)$ for $X \sim \Mult(n, (1/k, \dots, 1/k))$. These functions are built in $O(kN)$ operations, and each value costs $O(1)$. For $N \ge N_0(k)$:
\begin{enumerate}[label=(\alph*),nosep]
  \item $p(S) - p(S + 1)$ is $0$ if no indices $v_1, \dots, v_{k-1}$ have $\sum_{i < k}L_i[v_i] + b[\sum_{i<k} v_i] = S$, and at least $c_k n^{-(k-1)/2}$ otherwise, with $c_k > 0$ depending only on $k$;
  \item the outcomes with $T(x) < S + 1$ are in the ball of radius $k\sqrt n$ around $(m, \dots, m)$;
  \item $p(S + 1) \ge 1/2$.
\end{enumerate}
\end{lemma}
\begin{proof}
For an outcome with $x_i \in W$ for all $i < k$, write $v_i = x_i - \ell$ and $s = \sum_{i<k}v_i \in [0, (k-1)(N-1)]$. Then $x_k = \ell_k - s$, so $T(x) = \sum_{i<k}L_i[v_i] + b[s] \le kV$, and $x_k \ge m - (k-1)N/2 \ge 0$ because $m \ge kN$ for $N \ge k$. An outcome with some $x_i \notin W$, $i < k$, has $T(x) \ge \Lambda \ge S + 1$.

\emph{(a)} $T$ takes integer values, so $p(S) - p(S+1) = \Pr(T = S)$. By the first paragraph, the outcomes with $T = S$ are the outcomes $x(v)$ with $x(v)_i = \ell + v_i$ for $i < k$ and $x(v)_k = \ell_k - \sum_{i<k}v_i$, for the solutions $v$. Each count of $x(v)$ is within $kN \le \frac{\sqrt k}{2}\sqrt n$ of $m$, because $n \ge 4kN^2$. Lemma~\ref{lem:box} with $A' = \sqrt k + 2$ gives $\Pr(X = x(v)) \ge c_kn^{-(k-1)/2}$ for $n \ge 36A'^2k^2$.

\emph{(b)} By the first paragraph, these outcomes have all their counts within $kN/2$ of $m$, so their distance to $(m, \dots, m)$ is at most $k^{3/2}N/2 \le k\sqrt n/4$.

\emph{(c)} $p(S + 1) \ge \Pr(X_1 \notin W)$. By Stirling's formula, the largest probability of $\Bin(n, 1/k)$ is at most $1/\sqrt{n/k}$ for $n$ large. So $\Pr(X_1 \in W) \le N\sqrt{k/n} \le N\sqrt{k}/(2N\sqrt k) = 1/2$.
\end{proof}

\begin{proof}[Proof of Theorem~\ref{thm:lower}]
Let $\varepsilon > 0$, and let $\mathcal A$ be an algorithm that does what the theorem excludes, in $O(n^{j/2 - \varepsilon})$ operations. Repeat each call of $\mathcal A$ $O(\log N)$ times and take the median: the error is then at most $n^{-k}$ with a probability of at least $1 - 1/(6N)$.

\emph{Odd $k = 2j + 1$.} Take $2j$ lists $L'_1, \dots, L'_{2j}$ of $N$ integers in $[-N^{2k}, N^{2k}]$. Let $L_i = L'_i + N^{2k}$, $V = 2N^{2k}$, $b = 0$ and $S = 2jN^{2k}$, so that the solutions of Lemma~\ref{lem:embed}(a) are the solutions of $2j$-SUM. Build the test, and compute $d$, the difference of the outputs of $\mathcal A$ at $t = S$ and $t = S + 1$. Answer ``yes'' if $d > c_kn^{-(k-1)/2}/2$. Because $2n^{-k} < c_kn^{-(k-1)/2}/2$ for $N$ large, the answer is right with a probability of at least $2/3$. The values of the $g_i$ are at most $kV + 1 \le n^{5k}$, and the inputs satisfy the last sentence of the theorem (Lemma~\ref{lem:embed}(b) and (c)). With $n = \Theta(N^2)$, the cost is $O(kN + n^{j/2-\varepsilon}\log N) = O(N^{j - \varepsilon})$, against the hypothesis.

\emph{Even $k = 2j$.} By Lemma~\ref{lem:conv} with $\beta = 2k$, it is enough to decide Convolution-$k$-SUM on integers of absolute value at most $N^{8k}$ in $O(N^{j - \varepsilon})$ operations. Add $N^{8k}$ to every value, and take $V = 2N^{8k}$ and $S = kN^{8k}$. The rest is as for odd $k$, with values of the $g_i$ at most $kV + 1 \le n^{5k}$.
\end{proof}

On the inputs of Lemma~\ref{lem:embed}, the outcomes of $\{T < t\}$ have their first $k - 1$ counts in $W$, and the outcomes with a count outside $W$ have a probability that is a sum of binomial terms. So meet in the middle restricted to the windows lists $O(N^{\lfloor k/2\rfloor})$ partial outcomes per group for each of the $O(kN)$ values of the key, and costs $O(N^{\lceil k/2\rceil}\log N) = O(n^{\lceil k/2\rceil/2}\log n)$ operations. For even $k$ this matches the theorem.

\subsection{Five categories}\label{app:proofs-five}

We prove Proposition~\ref{prop:five}. In this section $k = 5$, $X \sim \Mult(n, \pi)$ with every $\pi_i > 0$, $m_i = n\pi_i$, and $T(x) = \kappa + \sum_i g_i(x_i)$. For $\rho \ge 1$, let $W_i = [m_i - \rho, m_i + \rho]$ and $\mathrm{Box} = \{x \in \N_0^5 : \sum_i x_i = n,\ x_i \in W_i \text{ for all } i\}$. Lemma~\ref{lem:fivecurv} bounds the curvature of the terms. Lemmas~\ref{lem:arc} to~\ref{lem:band} count the outcomes near the threshold. Lemmas~\ref{lem:secant} to~\ref{lem:pass} give one block of the method.

\begin{lemma}[Curvature of the terms]\label{lem:fivecurv}
Let $1 \le \rho \le \min_i m_i/2$, and let $T$ be $X^2$, $G$, $\mathrm{CR}_\lambda$ with $\lambda > -1$, or the probability statistic. Then each $g_i$ is, on the integers of $W_i$, the restriction of a function $\tilde g_i$ that is twice differentiable on $W_i$ with $c_0/n \le \tilde g_i'' \le C_0/n$, where $c_0, C_0 > 0$ depend only on $\pi$ (and $\lambda$).
\end{lemma}
\begin{proof}
On $W_i$, $v/m_i \in [1/2, 3/2]$. Up to terms that are linear in $v$, which do not change $\tilde g_i''$:
\begin{itemize}[nosep]
  \item $X^2$: $\tilde g_i(v) = v^2/m_i$, and $\tilde g_i'' = 2/m_i$.
  \item $G$: $\tilde g_i(v) = 2v\log(v/m_i)$, and $\tilde g_i'' = 2/v \in [4/(3m_i), 4/m_i]$.
  \item $\mathrm{CR}_\lambda$, $\lambda \ne 0$: $\tilde g_i'' = (2/m_i)(v/m_i)^{\lambda - 1}$, and $(v/m_i)^{\lambda-1}$ is between $2^{-|\lambda-1|}$ and $2^{|\lambda-1|}$.
  \item Probability statistic: $\tilde g_i(v) = \log\Gamma(v + 1) - v\log\pi_i$, and $\tilde g_i'' = \psi'(v + 1)$, where $\psi'(z) = \sum_{j \ge 0}(z + j)^{-2}$ is between $1/z$ and $1/z + 1/z^2$. With $v \ge m_i/2 \ge 1$, $\tilde g_i'' \in [1/(2m_i), 4/m_i]$.
\end{itemize}
With $m_i = n\pi_i$, each bound is a constant times $1/n$.
\end{proof}

\begin{lemma}[Integer points near a convex arc]\label{lem:arc}
Let $I$ be an interval of length $L \ge 1$, let $F$ be twice differentiable on $I$ with $0 < \mu_- \le F'' \le \mu_+$, let $0 \le w < 1/2$, and let $\ell = 1 + \ln(1 + 4\sqrt{w/\mu_-})$. The number $N$ of $(x, y) \in \mathbb{Z}^2$ with $x \in I$ and $|y - F(x)| \le w$ satisfies
\[
  N \le 2 + 12L\mu_+^{1/3} + (16 + 8\ell\mu_+/\mu_-)Lw + 40w/\mu_- + 48\ell\sqrt{w/\mu_-}.
\]
\end{lemma}
\begin{proof}
\emph{Step 1: pieces.} Because $2w < 1$, each abscissa has at most one point. Cut $I$ into at most $L/H + 1$ half-open pieces of length $H = \min((4/\mu_+)^{1/3}, 1/(8w))$.

\emph{Step 2: the points of a piece are on one line.} Take three points $(x_j, y_j)$ of one piece, with $x_1 < x_2 < x_3$. The number $D = (x_2 - x_1)(y_3 - y_1) - (x_3 - x_1)(y_2 - y_1)$ is an integer. With $y_j$ replaced by $F(x_j)$, it is $(x_2 - x_1)(x_3 - x_1)(x_3 - x_2)F''(\xi)/2$ for some $\xi \in I$, of absolute value less than $\mu_+ H^3/8$; the replacement changes it by less than $4wH$. So $|D| < \mu_+ H^3/8 + 4wH \le 1$, $D = 0$, and the three points are on one line.

\emph{Step 3: a piece with three points or more.} Its points are on one line, of slope $p/q$ with $q \ge 1$ and $\gcd(p, q) = 1$. The function $h = F - \text{line}$ is convex with $h'' \ge \mu_-$, so $\{x : |h(x)| \le w\}$ is at most two intervals, each of length at most $4\sqrt{w/\mu_-}$. Two integer points of the line have abscissas that differ by a multiple of $q$. So the piece has at most $m/q + 2$ points, with $m = 2\min(H, 4\sqrt{w/\mu_-})$, and $q \le Q = \min(H, 4\sqrt{w/\mu_-})$.

\emph{Step 4: which slopes.} For two of these points, at $x_a < x_b$, the mean value theorem gives $\xi$ in the piece with $|F'(\xi) - p/q| \le 2w/(x_b - x_a) \le 2w/q$. So the piece meets $E = \{x \in I : |F'(x) - p/q| \le 2w/q\}$, an interval of length at most $4w/(q\mu_-)$, which meets at most $4w/(q\mu_- H) + 2$ pieces. For each $q$, at most $q\mu_+ L + 3$ slopes $p/q$ have a non-empty $E$.

\emph{Step 5: count.} $N \le 2(L/H + 1) + \sum_{q \le Q}(m/q)(q\mu_+ L + 3)(4w/(q\mu_- H) + 2)$. The bound follows from $m \le 2H$, $m \le 8\sqrt{w/\mu_-}$, $Q \le H$, $\sum_{q \le Q}1/q \le \ell$ and $\sum_q 1/q^2 \le \varpi^2/6$.
\end{proof}
\citet{branton1994} give the sharper bound $O(L\mu_+^{1/3} + Lw + \sqrt{w/\mu_-} + 1)$ (we read its statement in \citealp[Theorem~3.3]{zhao2024}); Lemma~\ref{lem:arc} is enough here, and its proof is short.

\begin{lemma}[One plane]\label{lem:plane}
Let $n \ge 1$, $0 < \lambda_0 \le \Lambda_0$, and let $\psi$ be twice differentiable on $\R^2$ with $(\lambda_0/n)I \preceq \nabla^2\psi \preceq (\Lambda_0/n)I$. Let $D \subset \R^2$ be convex, of diameter at most $d \ge 1$. For every $t'$ and every $\delta \ge 0$,
\[
  \#\{z \in \mathbb{Z}^2 \cap D : |\psi(z) - t'| \le \delta\} \le A\,(d^{2/3} + n\delta)\log(2 + n\delta),
\]
where $A$ depends only on $\lambda_0$ and $\Lambda_0$.
\end{lemma}
\begin{proof}
Let $z^\star$ be the minimizer of $\psi$, $H = t' - \psi(z^\star)$, and $\mathcal{A}$ the set to count. For all $z$, $(\lambda_0/2n)|z - z^\star|^2 \le \psi(z) - \psi(z^\star) \le (\Lambda_0/2n)|z - z^\star|^2$ and $|\nabla\psi(z)| \ge (\lambda_0/n)|z - z^\star|$.

\emph{Case $H \le 2\delta$.} Every $z \in \mathcal{A}$ has $\psi(z) - \psi(z^\star) \le 3\delta$, so $|z - z^\star| \le \sqrt{6n\delta/\lambda_0}$: $O(n\delta + 1)$ points.

\emph{Case $H > 2\delta$.} Every $z \in \mathcal{A}$ has $\psi(z) - \psi(z^\star) \in [H/2, 3H/2]$, so $r \le |z - z^\star| \le R_1$ with $r = \sqrt{nH/\Lambda_0}$ and $R_1 = \sqrt{3\Lambda_0/\lambda_0}\,r$. On this ring, $|\nabla\psi| \ge \gamma = \lambda_0r/n$. Let $w_0 = \delta/\gamma$, so that $rw_0 = n\delta/\lambda_0$.
\begin{itemize}[nosep]
  \item If $r < 8\Lambda_0/\lambda_0$, the ring has a bounded radius: $O(1)$ points.
  \item If $w_0 \ge 1/8$: $\mathcal{A}$ is in $K^+ \setminus K^-$, with the convex sets $K^\pm = \{\psi \le t' \pm \delta\}$ ($K^-$ with $<$), both in the disk of radius $R_1$ around $z^\star$. By the coarea formula, $\mathrm{area}(K^+ \setminus K^-) \le 2\delta \cdot 2\varpi R_1/\gamma$, because each level curve is a convex curve of length at most $2\varpi R_1$. The unit squares centered at the points of $\mathcal{A}$ do not overlap, and they lie in the set of the points within $a = \sqrt2/2$ of $K^+$ that are not at distance more than $a$ inside $K^-$. By Steiner's formula for convex sets, its area is at most $\mathrm{area}(K^+ \setminus K^-) + a(\mathrm{per}(K^+) + \mathrm{per}(K^-)) + \varpi a^2$. So $|\mathcal{A}| = O(R_1w_0 + R_1 + 1) = O(rw_0 + 1) = O(n\delta + 1)$.
  \item If $w_0 < 1/8$ and $r \ge 8\Lambda_0/\lambda_0$: sort the points of $\mathcal{A}$ into four classes by the direction of $\nabla\psi$; take the class with $\psi_y \ge |\psi_x|$ (the others are the same after a symmetry). Let $\mathcal{G}(x) = \max\{y : \psi(x, y) \le t' + \delta\}$, a concave function. For a point $(x, y)$ of the class, $\psi(x, \cdot)$ is convex and $\psi_y \ge |\nabla\psi|/\sqrt2 \ge \gamma/\sqrt2$ at $(x, y)$, so $0 \le \mathcal{G}(x) - y \le 2\sqrt2\,w_0$. Between $(x, y)$ and $(x, \mathcal{G}(x))$, $\nabla\psi$ changes by at most $(\Lambda_0/n)2\sqrt2\,w_0 \le \gamma/20$, so $|\mathcal{G}'(x)| = |\psi_x/\psi_y| \le 2$ at $(x, \mathcal{G}(x))$. Because $\mathcal{G}'$ is monotone, the abscissas of the class lie in an interval $I$ on which $|\mathcal{G}'| \le 2$, of length $L \le \min(d, 2R_1)$. On $I$, $-\mathcal{G}'' = (\psi_y^2\psi_{xx} - 2\psi_x\psi_y\psi_{xy} + \psi_x^2\psi_{yy})/\psi_y^3$, whose numerator is between $(\lambda_0/n)|\nabla\psi|^2$ and $(\Lambda_0/n)|\nabla\psi|^2$, with $|\nabla\psi|/\sqrt5 \le \psi_y$ and $\gamma \le |\nabla\psi| \le \Lambda_0R_1/n$. So $-\mathcal{G}''$ is between $\mu_- = \lambda_0/(\Lambda_0R_1)$ and $\mu_+ = 5\sqrt5\,\Lambda_0/(\lambda_0r)$, both of order $1/r$. Lemma~\ref{lem:arc}, applied to $F = -\mathcal{G}$, the points $(x, -y)$ and $w = 2\sqrt2\,w_0 < 1/2$, gives the bound: $L\mu_+^{1/3} \le d^{2/3}(2R_1)^{1/3}\mu_+^{1/3} = O(d^{2/3})$, $Lw = O(rw_0) = O(n\delta)$, $\mu_+/\mu_- = O(1)$, and $w/\mu_- = O(rw_0) = O(n\delta)$.
\end{itemize}
\end{proof}

\begin{lemma}[Outcomes near the threshold]\label{lem:band}
Let $\rho \ge 1$, and let each $g_i$ be, on the integers of $W_i$, the restriction of a twice differentiable function $\tilde g_i$ with $c_0/n \le \tilde g_i'' \le C_0/n$ on $W_i$, for constants $0 < c_0 \le C_0$. For every $t$ and every $\delta \ge 0$,
\[
  \#\{x \in \mathrm{Box} : |T(x) - t| \le \delta\} \le A\,(\rho^{8/3} + n\delta\rho^2)\log(2 + n\delta),
\]
where $A$ depends only on $c_0$ and $C_0$.
\end{lemma}
\begin{proof}
Extend each $\tilde g_i$ outside $W_i$ by its Taylor polynomial of degree $2$ at the nearest end of $W_i$: it keeps the bounds on $\tilde g_i''$ and does not change $T$ on $\mathrm{Box}$. Group the outcomes of $\mathrm{Box}$ by $(x_4, x_5)$: there are at most $(2\rho + 1)^2$ groups. In a group, $M = n - x_4 - x_5$ is fixed, $x_1 = M - x_2 - x_3$, and the statistic is $\psi(x_2, x_3) + \kappa + \tilde g_4(x_4) + \tilde g_5(x_5)$, with $\psi(x_2, x_3) = \tilde g_1(M - x_2 - x_3) + \tilde g_2(x_2) + \tilde g_3(x_3)$. The Hessian of $\psi$ has a trace at most $4C_0/n$ and a determinant $\tilde g_1''\tilde g_2'' + \tilde g_1''\tilde g_3'' + \tilde g_2''\tilde g_3'' \ge 3c_0^2/n^2$, so its eigenvalues are between $\lambda_0/n$ and $\Lambda_0/n$, with $\lambda_0 = 3c_0^2/(4C_0)$ and $\Lambda_0 = 4C_0$. The points $(x_2, x_3)$ of the group are in the convex set $\{|x_i - m_i| \le \rho,\ i = 1, 2, 3\}$, of diameter at most $2\sqrt2\,\rho$. Lemma~\ref{lem:plane} gives $O((\rho^{2/3} + n\delta)\log(2 + n\delta))$ per group.
\end{proof}

For the method, a \emph{$P$-pair} is a pair $(x_1, x_2) \in W_1 \times W_2$ of integers, with $s_P = x_1 + x_2$, $u_P = g_1(x_1) + g_2(x_2)$ and $w_P = \pi_1^{x_1}\pi_2^{x_2}/(x_1!\,x_2!)$; a $Q$-pair is the same for the categories $4$ and $5$. A $P$-pair and a $Q$-pair with $s = s_P + s_Q$ in $J = \{s \in \mathbb{Z} : n - s \in W_3\}$ give the outcome of $\mathrm{Box}$ with $x_3 = n - s$, and
\[
\begin{aligned}
  \Pr(X = x) &= n!\,w_Pw_Q\,\omega(s), & \omega(s) &= \pi_3^{n-s}/(n - s)!, \\
  T(x) &= \kappa + u_P + u_Q + \Phi(s), & \Phi(s) &= \tilde g_3(n - s).
\end{aligned}
\]
Cut $J$ into $B$ blocks of at most $h = \lceil 2\rho/B\rceil$ consecutive integers.

\begin{lemma}[Secant]\label{lem:secant}
Let $c_0/n \le \tilde g_3'' \le C_0/n$ on $W_3$. On a block $I$, let $\hat\Phi(s) = \alpha + \beta s$ be the secant of $\Phi$ through the ends of $I$. Then $|\Phi(s) - \hat\Phi(s)| \le \delta_B = C_0h^2/(8n)$ on $I$, and $\kappa + u_P + u_Q + \hat\Phi(s) \ge t$ is the comparison $(u_P + \beta s_P) + (u_Q + \beta s_Q) \ge t - \kappa - \alpha$ of a number of the $P$-pair with a number of the $Q$-pair.
\end{lemma}
\begin{proof}
The error of linear interpolation at the ends of an interval of length $h$ is at most $h^2/8$ times the largest $|\Phi''|$, and $\Phi''(s) = \tilde g_3''(n - s)$. The rest is $\hat\Phi(s_P + s_Q) = \alpha + \beta s_P + \beta s_Q$.
\end{proof}

\begin{lemma}[The weight on a block]\label{lem:weight}
Let $\bar s$ be an integer with $z = n - \bar s + 1 \ge 4$, let $1 \le h \le \sqrt z$, and $0 < \varepsilon < 1$. Let $\ell(s) = \log\omega(s)$ and $E(u) = \omega(\bar s + u)/(\omega(\bar s)e^{\ell'(\bar s)u})$, and let $P_D$ be the Taylor polynomial of degree $D$ of $E$ at $0$. If $(D + 1)\log(2\sqrt z/h) \ge \log(2e^3/\varepsilon)$, then $|E(u) - P_D(u)| \le \varepsilon E(u)$ for every integer $u$ with $|u| \le h/2$. With $u = \xi + \eta$, $P_D(\xi + \eta) = \sum_{a \le D}\xi^a b_a(\eta)$ is a sum of $D + 1$ products of a function of $\xi$ and a function of $\eta$.
\end{lemma}
\begin{proof}
For $r \ge 2$, $\ell^{(r)}(\bar s) = \pm\psi^{(r-1)}(z)$, and $|\psi^{(j)}(z)| = j!\sum_{i \ge 0}(z + i)^{-j-1} \le j!/z^{j+1} + (j-1)!/z^j$. So the function $\log E(u) = \sum_{r \ge 2}\ell^{(r)}(\bar s)u^r/r!$ is analytic for $|u| < z$, and $|\log E(u)| \le 2|u|^2/z$ for $|u| \le z/2$. On the circle $|u| = \sqrt z \le z/2$, $|E| \le e^2$, so the Taylor coefficients of $E$ are at most $e^2z^{-j/2}$ (Cauchy's estimate). For $|u| \le h/2 \le \sqrt z/2$, the terms of degree above $D$ add up to at most $2e^2(h/(2\sqrt z))^{D+1}$, and $E(u) \ge e^{-2|u|^2/z} \ge e^{-1/2}$. The last claim expands $(\xi + \eta)^j$.
\end{proof}

\begin{lemma}[One pass on a block]\label{lem:pass}
Fix a block, its secant, and the $D + 1$ products of Lemma~\ref{lem:weight}. In $O(\rho^2(\log^2\rho + D\log\rho))$ operations, plus $O(1)$ per listed pair, one can add the approximate weight of the pairs of the block with $(u_P + \beta s_P) + (u_Q + \beta s_Q) > t - \kappa - \alpha + \delta_B$, and list the pairs of the block for which the two sides differ by at most $\delta_B$.
\end{lemma}
\begin{proof}
Keep the $Q$-pairs in a balanced binary tree over $s_Q$, with $O(\rho)$ leaves. Each node holds the $Q$-pairs of its subtree, sorted by $u_Q + \beta s_Q$, with the cumulative sums from the end of $w_Q$ times each of the $D + 1$ functions of $\eta$. Building the tree costs $O(\rho^2\log^2\rho)$ for the sorts and $O(D\rho^2\log\rho)$ for the sums. For a $P$-pair, the $Q$-pairs that put $s$ in the block have $s_Q$ in an interval, which is the union of $O(\log\rho)$ nodes. In each node, one search finds the position of the threshold; the cumulative sums give the weight above it, and the pairs near it are consecutive in the sorted order. There are $O(\rho^2)$ $P$-pairs.
\end{proof}

\begin{proof}[Proof of Proposition~\ref{prop:five}]
By Lemma~\ref{lem:pradius}(a), $\Omega_t$ is in the ball of radius $\rho$ around $m$, with $\rho^2 = Cn(1 + \log(1/p))$; so $\Omega_t \subseteq \mathrm{Box}$. The proof below needs $n \ge n_0$ for a number $n_0$ that depends only on $\pi$ (and $\lambda$): Lemma~\ref{lem:weight} needs $z \ge 4$ and $h \le \sqrt z$, and the cost needs $\log(2\sqrt z/h) \ge (\log n)/12$. These hold for $n$ large: $z \ge m_3/2$ and $h \le 2\rho^{1/3} + 1 \le 3n^{1/3}$, so $2\sqrt z/h$ grows as $n^{1/6}$. Let $\zeta = \min\bigl(\min_i\pi_i^2/(4C),\ 1/n_0\bigr)$. Then $1 + \log(1/p) \le \zeta n$ gives $\rho \le \min_i m_i/2$, so Lemma~\ref{lem:fivecurv} holds. It also gives $n \ge 1/\zeta \ge n_0$, because $1 + \log(1/p) \ge 1$. The method has four steps.
\begin{enumerate}[nosep]
  \item Take $B = \lceil\rho^{2/3}\rceil$ blocks.
  \item On each block, run the pass of Lemma~\ref{lem:pass}, with the secant of Lemma~\ref{lem:secant} and the products of Lemma~\ref{lem:weight} with the relative precision $\varepsilon$, at the center $\bar s$ of the block ($\xi = s_P - \bar s_P$, $\eta = s_Q - \bar s_Q$, $\bar s_P + \bar s_Q = \bar s$).
  \item For each listed pair, compute $T(x)$ and $\Pr(X = x)$ exactly, and add the probability if $T(x) \ge t$.
  \item Add $\Pr(X \notin \mathrm{Box})$, by dynamic programming over the partial sums $S_i = X_1 + \dots + X_i$. Given $S_{i-1} = s$, $X_i \sim \Bin(n - s, \pi_i/(\pi_i + \dots + \pi_5))$ (Lemma~\ref{lem:merge}). With $f_0(0) = 1$ and $f_i(s + x) = \sum_{x \in W_i} f_{i-1}(s)\Pr(X_i = x \mid S_{i-1} = s)$,
  \[
    \Pr(X \notin \mathrm{Box}) = \sum_{i=1}^{4}\sum_s f_{i-1}(s)\Pr(X_i \notin W_i \mid S_{i-1} = s) + \sum_s f_4(s)\mathbf{1}[n - s \notin W_5].
  \]
  Each $f_i$ has at most $2i\rho + 1$ values, so this costs $O(\rho^2)$ operations.
\end{enumerate}

\emph{Correctness.} Every outcome of $\mathrm{Box}$ is in exactly one block, fixed by its $s$. Let $\hat T = T - \Phi + \hat\Phi$, so that $|\hat T - T| \le \delta_B$. If $\hat T > t + \delta_B$, then $T > t$; if $\hat T < t - \delta_B$, then $T < t$; the other pairs are listed and settled exactly. The outcomes outside $\mathrm{Box}$ are not in $\Omega_t$, so they are in the tail, and step~4 adds them. All the terms are positive, and each has a relative error of at most $\varepsilon$ (Lemma~\ref{lem:weight}, with $z \ge m_3/2 \ge 4$ and $h \le 2\rho^{1/3} + 1 \le \sqrt z$, because $n \ge n_0$), so $|\hat p - p| \le \varepsilon p$.

\emph{Cost.} With $\log(2\sqrt z/h) \ge (\log n)/12$, Lemma~\ref{lem:weight} needs $D + 1 = O(1 + \log(1/\varepsilon)/\log n)$ products. Step~2 costs $O(B\rho^2(\log^2\rho + D\log\rho))$, plus $O(\log\rho)$ per listed pair. A listed pair has $|T - t| \le 2\delta_B$, so by Lemma~\ref{lem:band} there are $O((\rho^{8/3} + n\delta_B\rho^2)\log(2 + n\delta_B))$ of them, and step~3 costs $O(1)$ each. With $h = O(\rho^{1/3})$, $n\delta_B = O(\rho^{2/3})$ and $n\delta_B\rho^2 = O(\rho^{8/3})$. Step~4 costs $O(\rho^2)$. The total is $O(\rho^{8/3}(\log^2\rho + D\log\rho))$, and $\rho^2 = Cn(1 + \log(1/p))$ with $\log\rho = O(\log n)$ gives the bound.
\end{proof}

\section{Implementation}\label{app:impl}

\paragraph{Last-level bypass.}
Section~\ref{sec:rows} gives the three changes that make the cost $O(1)$ per row on average. Two more details matter for the cost.
\begin{itemize}[nosep]
  \item \emph{Tables of $g_c$ and $\Tmin_c$.} The loops read $g_c(s)$ and $\Tmin_c(r)$ only for $s$ near $n\pi_c$ and $r$ near $n\Pi_c$, within $O(\rho)$. We compute them only there, in $O(k^2\rho)$ operations instead of $O(kn)$; this matters for $k = 3$, where the rest costs $O(\rho) = O(\sqrt n)$. The tables use the searches of change~1 of Section~\ref{sec:rows}.
  \item \emph{Option $\theta$.} With $\theta > 0$, the Chernoff bound of Section~\ref{sec:chernoff} is computed first, in $O(kn)$ operations, and returned if it is below $\theta$; else the p-value is computed as with $\theta = 0$.
\end{itemize}

\paragraph{Meet in the middle.}
For each value $r$ of $S_A$, the list of $B$ holds the pairs $(T_B(x_B), \Pr(X_B = x_B \mid S_B = n - r))$; we sort it by $T_B$ and keep the cumulative sums of the probabilities from the end, so that the inner sum of~\eqref{eq:mitm} is the cumulative sum from the position of $t - \kappa - T_A(x_A)$ to the end.
For $A$, each listed outcome $x_A$ adds its probability times $q'_r$ plus this cumulative sum: the outcomes of $A$ are not stored.
$B$ is the smaller group, so the stored list is the shorter one.
The sort is a counting sort into $|L_B|$ buckets of equal width in $T_B$, followed by a sort inside each bucket, and a search reads the cumulative sum after the bucket of its value and searches inside this bucket.
When the values of $T_B$ are spread, each bucket has $O(1)$ points on average, and the sort and each search cost $O(1)$; buckets with many points come from tied values, and cost a factor $O(\log\rho)$ at most.

\paragraph{Updates of the tails.} The updates of Section~\ref{sec:rows} (multinomial tests, $2 \times 3$ and $3 \times 3$ tables) keep the tail and its end term as pairs of doubles (Section~\ref{sec:smallp}). For the step from one term to the next, we use a product and a quotient with only one division; its relative error is at most $25 \times 2^{-106}$. So we count $4 \times 10^{-31}$ per operation. The ratios of two consecutive terms are quotients of integers that are exact in one double for $N < 1.8 \times 10^8$ (for the binomial law, with one constant as a pair).

The method keeps a bound $\mathrm{err}$ of the absolute error: each step adds $4 \times 10^{-31}$ times the size of its two numbers, and the size of the term times the error bound of the term. A tail is summed again from its end in four cases: $\mathrm{err}$ is more than $10^{-13}$ of the tail; the move is longer than the last sum, as at a jump between two loops; the end term is below $10^{-270}$, where a pair of doubles loses digits; or the end is at the border of the support. The bound $\mathrm{err}$ also counts the part of the tail that the first sum left out (a share $10^{-30}$).

All the terms of a sum have the scale of its first term. The error of the logarithm of this first term is therefore one common factor, which the updates do not change and which $\mathrm{err}$ does not include. For multinomial tests and $2 \times 3$ tables, this logarithm has the precise form given below. For $3 \times 3$ tables, it is a difference of log-factorials, and its error grows with $N$: we expect a relative error of about $10^{-10}$ at $N = 10^5$.

\paragraph{Precise probabilities.} A binomial or multinomial probability computed as a difference of log-factorials, $\log n! - \sum_i\log x_i!$, loses digits: the terms are of order $n\log n$, and their difference is of order $\log n$. We use the form of \citet{loader2000}: $\log\Pr(\Bin(M, w) = x) = \delta(M) - \delta(x) - \delta(M - x) - \tfrac12\log(2\varpi x(M-x)/M) - D(x, Mw) - D(M - x, M(1-w))$, where $\delta$ is the error of Stirling's formula, computed by its series, and $D(x, m) = x\log(x/m) + m - x$ is computed without cancellation when $x$ is near $m$. Every term is small, so the result has full relative precision.

\paragraph{Rounding errors of binning with the FFT.} Let $z_c$ be the exact result of the convolutions of step $c$ (Section~\ref{sec:binning}), $z'_c$ the computed one, and $\varepsilon_c$ a bound of $\|z'_c - z_c\|_2$. A cell $(j, g)$ has the weight $w_c(j)$ in the p-value. So, by the Cauchy--Schwarz inequality, step $c$ moves the p-value by at most $\varepsilon_c\,\omega_c$, with $\omega_c^2 = \sum_{(j, g)}w_c(j)^2$ over the cells of the step, and our implementation adds $E_{\mathrm{FFT}} = \sum_c\varepsilon_c\,\omega_c$ to the interval. Here are the bound $\varepsilon_c$, and the proof that the steps after step $c$ do not increase its error. For a radix-2 FFT of $M$ points, \citet[Theorem 24.2]{higham2002} gives $\|\mathrm{fl}(Fa) - Fa\|_2 \le e_M\|Fa\|_2$, with $e_M = \eta\log_2M/(1 - \eta\log_2M)$ and $\eta = \mu + \gamma_4(\sqrt2 + \mu)$. Here $\gamma_m = mu/(1 - mu)$, $u = 2^{-53}$, and $\mu = 10^{-15}$ is a bound of the error of each complex factor $e^{-2\pi ik/N}$, which we compute from an angle in $[0, \pi/4]$; so $\eta \approx 1.6 \times 10^{-15}$. A convolution of an array $a$ with a kernel $\kappa$ is one FFT of $a$, a product with the FFT of $\kappa$, and one inverse FFT. To first order, its error $z' - z$ has
\[
  \|z' - z\|_2 \le (2e_M + \sqrt2\gamma_2)\,\|\kappa\|_1\|a\|_2 + \Delta_\kappa\|a\|_2,
\]
where $\Delta_\kappa$ bounds the error of each value of the FFT of $\kappa$. When two real arrays share one complex FFT, in its real and imaginary parts, $\omega_c$ counts the cells of both. Our implementation uses this bound with its terms of second order, and $\varepsilon_c$ is its sum over the FFTs of step $c$. A negative value is replaced by $0$, which does not move it away from the exact value. Also $\sum_x\Pr(Y_c = x)\,w_c(s + x) = w_{c-1}(s)$, so the error of a state, with its weight, is shared between the states of the next step without growth. The same bound holds for the convolutions in two dimensions of multinomial tests (Section~\ref{sec:binmult}), with $e_M$ replaced by the error of the FFTs in the two dimensions.

\paragraph{Choice between direct sums and the FFT (Section~\ref{sec:binning}).} For $\nu < 1024$, our implementation uses the direct sums. For $\nu \ge 1024$, it makes the choice on a first grid with $\nu/16$ values of $g$:
\begin{enumerate}[nosep]
  \item It runs the direct sums on the first grid, and counts their operations.
  \item If they needed more than $10^7$ operations, it also runs the FFT on the first grid. This gives the operations of the FFT, its error bound $E_{\mathrm{FFT}}$, and the width $w$ of the first grid.
  \item The final grid uses the FFT if the FFT needed fewer operations and if $4E_{\mathrm{FFT}} \le 0.05\,w/16$. Here $w/16$ is the expected width with $\nu$ values, because the width decreases as $1/\nu$; and $4E_{\mathrm{FFT}}$ is the expected error bound, because our implementation assumes that it grows as $\sqrt\nu$. Otherwise, the final grid uses the direct sums.
\end{enumerate}
Each run on the first grid costs about $1/16$ of the same method on the final grid. These runs measure two quantities that a formula in $n$ and $\nu$ does not give: the number of cells above $10^{-30}$, which sets the cost of the direct sums and depends on $\pi$, $t$ and the steps of the value lists; and $E_{\mathrm{FFT}}$, which is known only after a run of the FFT. The choice counts operations, not time, so it does not depend on the load of the computer.

\section{Measured growth of the costs}\label{app:tables}

\begin{figure}[h]
\centering
\includegraphics[width=\linewidth]{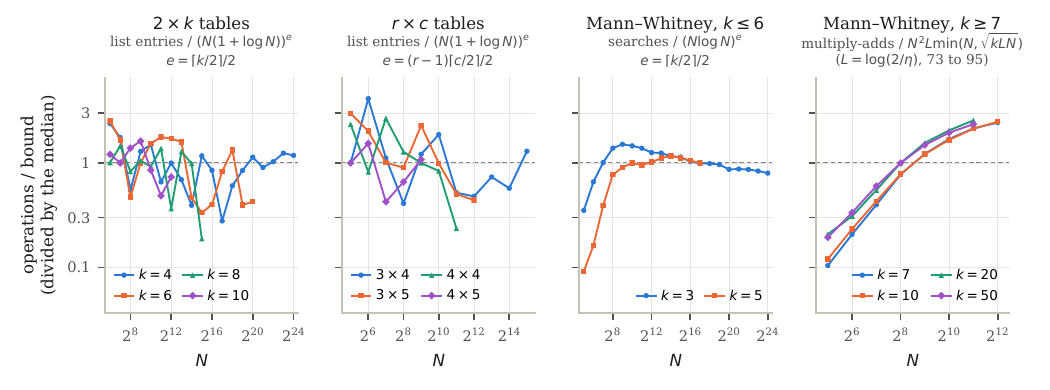}
\caption{Operation counts of our methods for tables and for the Mann--Whitney test, divided by the bound with its log factors (Theorem~\ref{thm:dpmitm} with $e = (r-1)\lceil c/2\rceil/2$, Propositions~\ref{prop:ranklist} and~\ref{prop:rankdp}), then by the median of each curve, against $N$, at $p$ near $0.5$. A flat curve follows the bound. Tables: probability statistic, list entries. Mann--Whitney: searches of meet in the middle ($k \le 6$) and multiply-adds of the dynamic programming ($k \ge 7$). One random case per $N$. The $3 \times 3$ tables are left out: their count holds only the first column (Figure~\ref{fig:scaling} gives their time).}
\label{fig:dpmitm}
\end{figure}

Table~\ref{tab:exponents} compares our times with the bounds of Section~\ref{sec:sum}. For each shape, it gives the bound, the slope of the bound with its log factors, and the measured slope of the times, both fitted on the same $n$. The log factors matter at these sizes. For example, the bound $N^3\log^4 N$ of $4 \times 4$ tables (Theorem~\ref{thm:dpmitm}, probability statistic) has a slope of $\ExpFourFourBound$, and the measured slope is $\ExpFourFourFit$. For $3 \times 3$ tables, the bound $N^{3/2}\log^{3/2}N$ (Proposition~\ref{prop:t23}) has a slope of $\ExpThreeThreeBound$, and the measured slope is $\ExpThreeThreeFit$; at a fixed $p$ near $10^{-3}$, with $N$ from $\ExpThreeThreeFixedPNLo$ to $\ExpThreeThreeFixedPNHi$, it is $\ExpThreeThreeFixedP$. Of the \ExpShapes{} shapes, \ExpAgree{} have a measured slope at most $\ExpTol$ above the slope of the bound (and \ExpBelow{} of these \ExpAgree{} are more than $\ExpTol$ below it). The other shapes grow faster than the bound, in two groups:
\begin{itemize}[nosep]
  \item $2 \times 12$ tables: $\ExpTwoTwelveFit$ against $\ExpTwoTwelveBound$, for $N$ from $256$ to $1\,024$. At these $N$, the column totals, of the order of $N/12$, are not large against the radius $\rho$. We think that the totals then limit the lists, so that the ratio of the lists to the bound grows toward its limit; we did not check it with operation counts.
  \item The Mann--Whitney test with \ExpRanksDpKLo{} to \ExpRanksDpKHi{} levels: $\ExpRanksDpFitLo$ to $\ExpRanksDpFitHi$ against $\ExpRanksDpBoundLo$ to $\ExpRanksDpBoundHi$. Below $N$ near $200$, the drop of the improbable states has almost no effect, so the cost is far below the bound; Figure~\ref{fig:dpmitm} shows the ratio of the operations to the bound grow toward its limit (Section~\ref{sec:mw}).
\end{itemize}
These are upper bounds: a measured slope above the slope of the bound means that the cost is far below the bound at the small sizes, not that the bound is wrong.

For meet in the middle for tables, we counted the operations of our implementation, with its memory budgets lifted, for $N$ doubled up to about $20$~s per p-value, at $p$ near $0.5$, $10^{-3}$ and $10^{-8}$. The lengths of the lists follow Theorem~\ref{thm:dpmitm} with $e = (r-1)\lceil c/2\rceil/2$, the join between two columns that our implementation uses, in $N$ and in $1 + \log(1/p)$. Figure~\ref{fig:dpmitm} divides the counts at $p$ near $0.5$ by the bound, with its log factors. For tables, this ratio does not grow with $N$: its fitted exponent of $N$ is between $\DmTabSlopeLo$ and $\DmTabSlopeHi$. Each curve stays within a factor \DmTabSpread{} of its median; this spread comes from the cases, one random case per $N$.

\begin{table}[h]
\centering
\caption{Largest $n$ with a p-value in less than $10$~s, typical observation ($p$ near $0.5$), one thread. $\geq 2^{23}$: the search stopped at $n = 2^{23} = 8\,388\,608$. Ratio: ours over existing. Marks: the search of the existing tool stopped at the next $n$ because of an error of the tool, not because of the time limit; then the ratio does not measure the speed. a: \texttt{fisher.test}, FEXACT error 501 (the key of the hash table is too large) with every workspace up to $2 \times 10^9$. b: \texttt{fisher.test}, integer overflow in at least one of the three cases. c: \texttt{ExactMultinom} returns an error at $n = 16$ (the exact method ``is not suited for this many outcomes''); ``none'': no $n$.}
\label{tab:frontier}
\footnotesize
\renewcommand{\arraystretch}{0.94}
\IfFileExists{generated/table_frontier.tex}{\begin{tabular}{lllrrr}
\toprule
Test & Existing exact tool & Shape & \multicolumn{2}{c}{Largest $n$ in 10~s} & Ratio \\
\cmidrule(lr){4-5}
 & & & existing & ours & \\
\midrule
Multinomial test & ExactMultinom & $k = 3$ & $\geq 2^{23}$ & $\geq 2^{23}$ &  \\
 &  & $k = 4$ & 1\,841\,564 & $\geq 2^{23}$ & $\geq$ 4.6 \\
 &  & $k = 5$ & 65\,536 & 623\,487 & 9.5 \\
 &  & $k = 6$ & 3\,922 & 230\,195 & 59 \\
 &  & $k = 8$ & 332 & 9\,329 & 28 \\
 &  & $k = 10$ & 64 & 1\,448 & 23 \\
 &  & $k = 12$ & 30 & 431 & 14 \\
 &  & $k = 16$ & none$^c$ & 87 &  \\
 &  & $k = 20$ & none$^c$ & 43 &  \\
\addlinespace
$2 \times k$ table & \texttt{fisher.test} & $k = 2$ & $\geq 2^{23}$ & $\geq 2^{23}$ &  \\
 &  & $k = 3$ & 88\,753$^a$ & $\geq 2^{23}$ & $\geq$ 95$^a$ \\
 &  & $k = 4$ & 88\,753$^a$ & $\geq 2^{23}$ & $\geq$ 95$^a$ \\
 &  & $k = 5$ & 24\,196 & 1\,194\,106 & 49 \\
 &  & $k = 6$ & 5\,793 & 571\,740 & 99 \\
 &  & $k = 8$ & 1\,166 & 23\,170 & 20 \\
 &  & $k = 10$ & 491 & 4\,096 & 8.3 \\
 &  & $k = 12$ & 450 & 1\,387 & 3.1 \\
 &  & $k = 16$ & 395 & 724 & 1.8 \\
 &  & $k = 20$ & 123$^b$ & 609 & 5.0$^b$ \\
\addlinespace
$r \times c$ table & \texttt{fisher.test} & $3 \times 3$ & 3\,756$^a$ & 502\,060 & 134$^a$ \\
 &  & $3 \times 4$ & 1\,272 & 19\,484 & 15 \\
 &  & $3 \times 5$ & 378 & 2\,435 & 6.4 \\
 &  & $3 \times 6$ & 279 & 1\,272 & 4.6 \\
 &  & $3 \times 8$ & 235 & 450 & 1.9 \\
 &  & $3 \times 10$ & 159$^b$ & 378 & 2.4$^b$ \\
 &  & $4 \times 4$ & 279 & 1\,272 & 4.6 \\
 &  & $4 \times 5$ & 173 & 491 & 2.8 \\
 &  & $4 \times 6$ & 166 & 347 & 2.1 \\
 &  & $5 \times 5$ & 123 & 291 & 2.4 \\
 &  & $5 \times 6$ & 113 & 225 & 2.0 \\
 &  & $6 \times 6$ & 67$^b$ & 133 & 2.0$^b$ \\
\addlinespace
KS, multinomial & \texttt{KSgeneral} & $k = 5$ & 28\,774 & $\geq 2^{23}$ & $\geq$ 292 \\
 &  & $k = 10$ & 42\,495 & $\geq 2^{23}$ & $\geq$ 197 \\
 &  & $k = 20$ & 57\,549 & $\geq 2^{23}$ & $\geq$ 146 \\
 &  & $k = 50$ & 96\,785 & $\geq 2^{23}$ & $\geq$ 87 \\
\addlinespace
KS, $2 \times k$ table & \texttt{ks.test} & $k = 5$ & 96\,785 & $\geq 2^{23}$ & $\geq$ 87 \\
 &  & $k = 10$ & 96\,785 & $\geq 2^{23}$ & $\geq$ 87 \\
 &  & $k = 20$ & 96\,785 & $\geq 2^{23}$ & $\geq$ 87 \\
 &  & $k = 50$ & 96\,785 & $\geq 2^{23}$ & $\geq$ 87 \\
\addlinespace
Mann--Whitney, ties & \texttt{wilcox.test}, \texttt{coin} & $k = 3$ & 693 & $\geq 2^{23}$ & $\geq$ 12\,105 \\
 &  & $k = 5$ & 664 & 74\,632 & 112 \\
 &  & $k = 7$ & 636 & 3\,158 & 5.0 \\
 &  & $k = 10$ & 636 & 2\,773 & 4.4 \\
 &  & $k = 15$ & 636 & 2\,435 & 3.8 \\
 &  & $k = 20$ & 636 & 2\,332 & 3.7 \\
 &  & $k = 30$ & 664 & 2\,233 & 3.4 \\
 &  & $k = 50$ & 664 & 2\,139 & 3.2 \\
\addlinespace
Barnard, $2 \times 2$ & SciPy \texttt{barnard\_exact} &  & 6\,889 & $\geq 2^{23}$ & $\geq$ 1\,218 \\
\bottomrule
\end{tabular}
}{\tbd{table}}
\end{table}

\begin{table}[p]
\centering
\caption{Measured growth of the time against $n$ ($N$ for a table), and the bounds. Ours: ``range of $n$'': the $5$ largest values of $n$ among the powers of $2$ with a time of at least $1$~ms (at least $3$ values; ---: fewer values). ``Bound'': the bound of Section~\ref{sec:sum} for the statistic of the benchmark ($X^2$ for multinomial tests, the probability statistic for tables), for a fixed $p$, with its log factors (for tables, with the join between two columns that our implementation uses); for the Mann--Whitney test with $k \ge 7$ levels, $L = \log(2/\eta)$ with the $\eta$ of Proposition~\ref{prop:rankdp}. ``Slope of the bound'': the slope of $\log(\text{bound})$ against $\log n$ on these values of $n$; because of the log factors, it is larger than the exponent of $n$ in the bound. ``Measured slope'': the slope of $\log(\text{time})$ against $\log n$ on these values of $n$. A measured slope at most the slope of the bound means that the time grows no faster than the bound on these $n$. Existing tool: the measured slope on its own $5$ largest values of $n$, and the bound of Table~\ref{tab:map} (---: no bound known). For \texttt{fisher.test}, the fit uses a grid of four values of $N$ per doubling, with the values of $N$ within a factor $16$ of the largest one (Section~\ref{sec:scaling}); the shapes $2 \times 7$, $2 \times 9$ and $3 \times 7$ of that grid are not in this table.}
\label{tab:exponents}
\scriptsize
\setlength{\tabcolsep}{3pt}
\renewcommand{\arraystretch}{0.92}
\begin{tabular}{llrlrrrl}
\toprule
Test & Shape & \multicolumn{4}{c}{Ours} & \multicolumn{2}{c}{Existing tool} \\
\cmidrule(lr){3-6}\cmidrule(lr){7-8}
 & & range of $n$ & bound & \shortstack{slope of\\the bound} & \shortstack{measured\\slope} & \shortstack{measured\\slope} & bound \\
\midrule
Multinomial test & $k = 3$ &  &  & --- & --- & 0.98 & $n$ \\
 & $k = 4$ & 524\,288--8\,388\,608 & $n$ & 1.00 & 0.88 & 1.70 & $n^{1.5}$ \\
 & $k = 5$ & 32\,768--524\,288 & $n^{1.5}\log n$ & 1.59 & 1.32 & 1.88 & $n^{2}$ \\
 & $k = 6$ & 16\,384--262\,144 & $n^{1.5}\log n$ & 1.59 & 1.59 & 2.11 & $n^{2.5}$ \\
 & $k = 8$ & 512--8\,192 & $n^{2}\log n$ & 2.13 & 2.16 & 2.60 & $n^{3.5}$ \\
 & $k = 10$ & 128--2\,048 & $n^{2.5}\log n$ & 2.66 & 2.43 & 5.12 & $n^{4.5}$ \\
 & $k = 12$ & 32--256 & $n^{3}\log n$ & 3.23 & 2.66 & --- & $n^{5.5}$ \\
 & $k = 16$ & 16--64 & $n^{4}\log n$ & 4.29 & 4.46 & --- & $n^{7.5}$ \\
\addlinespace
$2 \times k$ table & $k = 2$ &  &  & --- & --- & 1.02 & --- \\
 & $k = 3$ &  &  & --- & --- & 1.38 & --- \\
 & $k = 4$ & 524\,288--8\,388\,608 & $N\log^{2} N$ & 1.14 & 0.98 & 1.78 & --- \\
 & $k = 5$ & 65\,536--1\,048\,576 & $N^{1.5}\log^{2.5} N$ & 1.70 & 1.39 & 2.43 & --- \\
 & $k = 6$ & 32\,768--524\,288 & $N^{1.5}\log^{2.5} N$ & 1.71 & 1.66 & 3.23 & --- \\
 & $k = 8$ & 1\,024--16\,384 & $N^{2}\log^{3} N$ & 2.36 & 2.45 & 3.99 & --- \\
 & $k = 10$ & 256--4\,096 & $N^{2.5}\log^{3.5} N$ & 3.01 & 2.86 & 5.45 & --- \\
 & $k = 12$ & 256--1\,024 & $N^{3}\log^{4} N$ & 3.64 & 4.97 & 6.73 & --- \\
 & $k = 16$ &  &  & --- & --- & 6.45 & --- \\
\addlinespace
$r \times c$ table & $3 \times 3$ & 32\,768--524\,288 & $N^{1.5}\log^{1.5} N$ & 1.63 & 1.86 & 2.91 & --- \\
 & $3 \times 4$ & 1\,024--16\,384 & $N^{2}\log^{3} N$ & 2.36 & 2.17 & 3.57 & --- \\
 & $3 \times 5$ & 256--2\,048 & $N^{3}\log^{4} N$ & 3.61 & 2.71 & 5.13 & --- \\
 & $3 \times 6$ & 128--1\,024 & $N^{3}\log^{4} N$ & 3.69 & 3.51 & 6.70 & --- \\
 & $3 \times 8$ &  &  & --- & --- & 5.43 & --- \\
 & $3 \times 10$ &  &  & --- & --- & 6.35 & --- \\
 & $4 \times 4$ & 128--1\,024 & $N^{3}\log^{4} N$ & 3.69 & 3.52 & 5.56 & --- \\
 & $4 \times 5$ &  &  & --- & --- & 5.37 & --- \\
 & $4 \times 6$ & 64--256 & $N^{4.5}\log^{5.5} N$ & 5.64 & 4.28 & 6.22 & --- \\
 & $5 \times 5$ & 64--256 & $N^{6}\log^{7} N$ & 7.45 & 4.09 & 7.44 & --- \\
 & $5 \times 6$ &  &  & --- & --- & 7.64 & --- \\
 & $6 \times 6$ &  &  & --- & --- & 7.44 & --- \\
\addlinespace
KS, multinomial & $k = 5$ & 524\,288--8\,388\,608 & $n$ & 1.00 & 1.15 & 2.20 & $n^2\log n$ \\
 & $k = 10$ & 524\,288--8\,388\,608 & $n$ & 1.00 & 0.95 & 2.00 & $n^2\log n$ \\
 & $k = 20$ & 524\,288--8\,388\,608 & $n$ & 1.00 & 0.91 & 2.05 & $n^2\log n$ \\
 & $k = 50$ & 524\,288--8\,388\,608 & $n$ & 1.00 & 0.97 & 1.89 & $n^2\log n$ \\
\addlinespace
KS, $2 \times k$ table & $k = 5$ & 524\,288--8\,388\,608 & $N$ & 1.00 & 1.06 & 2.01 & $N^2$ \\
 & $k = 10$ & 524\,288--8\,388\,608 & $N$ & 1.00 & 0.94 & 2.01 & $N^2$ \\
 & $k = 20$ & 524\,288--8\,388\,608 & $N$ & 1.00 & 1.19 & 2.02 & $N^2$ \\
 & $k = 50$ & 524\,288--8\,388\,608 & $N$ & 1.00 & 1.00 & 2.05 & $N^2$ \\
\addlinespace
Mann--Whitney, ties & $k = 3$ & 524\,288--8\,388\,608 & $N\log^{2} N$ & 1.14 & 1.03 & 3.49 & $N^4$ \\
 & $k = 5$ & 4\,096--65\,536 & $N^{1.5}\log^{2.5} N$ & 1.76 & 1.60 & 3.50 & $N^4$ \\
 & $k = 7$ & 256--2\,048 & $N^2L\min(N, \sqrt{kLN})$ & 2.72 & 3.10 & 3.55 & $N^4$ \\
 & $k = 10$ & 256--2\,048 & $N^2L\min(N, \sqrt{kLN})$ & 2.82 & 3.19 & 3.55 & $N^4$ \\
 & $k = 15$ & 256--2\,048 & $N^2L\min(N, \sqrt{kLN})$ & 2.93 & 3.23 & 3.57 & $N^4$ \\
 & $k = 20$ & 256--2\,048 & $N^2L\min(N, \sqrt{kLN})$ & 2.99 & 3.28 & 3.57 & $N^4$ \\
 & $k = 30$ & 256--2\,048 & $N^2L\min(N, \sqrt{kLN})$ & 3.04 & 3.25 & 3.53 & $N^4$ \\
 & $k = 50$ & 256--2\,048 & $N^2L\min(N, \sqrt{kLN})$ & 3.04 & 3.23 & 3.54 & $N^4$ \\
\addlinespace
Barnard, $2 \times 2$ &  & 524\,288--8\,388\,608 & $n^{1.5}$ & 1.50 & 0.99 & 2.19 & $n^2$ \\
\bottomrule
\end{tabular}

\end{table}

\end{document}